%% file: main.tex
\documentclass[a4paper,11pt]{article}

\usepackage[dvipsnames]{xcolor}
\usepackage{jheppub}

\makeatletter
\gdef\@fpheader{}
\makeatother

\usepackage[T1]{fontenc}
\usepackage[utf8]{inputenc}
\usepackage{microtype}
\usepackage{booktabs}
\usepackage{subcaption}
\usepackage{enumitem}
\usepackage{xurl}
\usepackage[bottom]{footmisc}
\usepackage{flafter}
\usepackage[section]{placeins}
\usepackage[capitalise,noabbrev]{cleveref}

\graphicspath{{figures/}}
\setlist{itemsep=1.5pt,topsep=3pt,parsep=0pt}
\renewcommand{\baselinestretch}{1.00}\normalsize
\renewcommand{\arraystretch}{1.10}
\let\oldtableofcontents\tableofcontents
\makeatletter
\renewcommand{\tableofcontents}{{%
  \small\linespread{0.84}\selectfont
  \patchcmd{\l@section}{1.0em \@plus\p@}{0.55em \@plus\p@}{}{}%
  \oldtableofcontents
}}
\makeatother
\AtBeginDocument{%
  \setlength{\abovedisplayskip}{6pt plus 2pt minus 2pt}%
  \setlength{\belowdisplayskip}{6pt plus 2pt minus 2pt}%
}

\newcommand{\nutmeg}{\textsc{nutmeg}}
\newcommand{\GeV}{\,\mathrm{GeV}}
\newcommand{\MeV}{\,\mathrm{MeV}}
\newcommand{\ndof}{\mathrm{ndof}}

\title{\boldmath NUTMEG: A Neural Neutrino Event Generator with Uncertainty Quantification and Theory Constraints}

\author{Pablo Barham Alz\'as}
\affiliation{Tel Aviv University}
\emailAdd{pablo.barham@cern.ch}

\abstract{%
Next-generation precision accelerator neutrino experiments like DUNE and Hyper-Kamiokande will be for the first time systematics-limited, with nuclear modeling uncertainties dominating the error budget.
A failure to properly constrain such uncertainties can degrade physics reach and bias crucial measurements like $\delta_{\mathrm{CP}}$. Succeeding in this objective largely depends on the Monte Carlo event generators used in simulation and analysis, but conventional codes share nuclear physics approximations, are non-differentiable and expensive to tune, lack unified physics uncertainties, and cannot systematically incorporate constraints from electron-- or hadron--nucleus data. To tackle these issues we introduce \nutmeg{}, a general neural event-generator framework, and evaluate its $21.5\mathrm{M}$-parameter foundation checkpoint (\texttt{nutmeg-m2-50gev}), pretrained on 16 neutrino--nucleus interaction models from GENIE, NuWro, NEUT, and GiBUU across 18 reaction channels ($\nu_\mu, \bar{\nu}_\mu, \nu_e, \bar{\nu}_e$ on $^{40}\mathrm{Ar}$, $^{12}\mathrm{C}$, $^{16}\mathrm{O}$, $p$, plus $\nu_\mu, \bar{\nu}_\mu$ on $n$) between $0.11$ and $50\GeV$.
Training on this ensemble of generators endows the network with a solid physics prior and a shared internal representation of neutrino--nucleus scattering, and subsequent tuning on real-world data then learns beyond the underlying simulation models. \nutmeg{} enforces exact quantum-number and four-momentum conservation and provides a closed-form differentiable log-likelihood per event by factorizing total cross section, topology, and sequential center-of-mass cascade kinematics. Embedding a low-dimensional representation of the pretrained interaction models into a shared continuous latent space, within a 112-dimensional tangent basis, enables smooth model interpolation, zero-shot cross-channel transfer, Riemannian feature extrapolation, and modular observable-level transplants.
To propagate calibrated uncertainties to unmeasured observables, nuclei, and far detectors, we formulate a unified framework combining experimental and physics-modeling errors via Woodbury nuisance profiling, Fisher-metric ensemble priors, and an exposure-invariant out-of-ensemble term. In a DUNE-like 2D oscillation study, this brings $68\%/90\%$ CL coverage from $13.1\%/30.2\%$ (data-only) up to $72.2\%/94.0\%$, and coverage holds when excluding entire generator families or testing on a $^{40}\mathrm{Ar}$ model left out of training. Soft weak-scattering theory penalties also suppress unphysical high-energy cross-section blow-ups by over two orders of magnitude and improve blind cross-energy $\mathrm{CH}$ transfer by $32\%$ (as well as MicroBooNE holdout fits and global-fit stability). On few-GeV $\nu_\mu$--$^{40}\mathrm{Ar}$ and $\nu_\mu$--$\mathrm{CH}$ charged-current data, adapting \texttt{nutmeg-m2-50gev} solely to MicroBooNE $^{40}\mathrm{Ar}$ measurements (released as \texttt{nutmeg-m2-microboone-tune}) predicts unfitted multi-differential spectra at correlated $\chi^2/\ndof = 1.41$ (vs.\ $1.55$ for the best base generator, also beating the GENIE MicroBooNE tune). Without any carbon data in the fit, the same model transfers blindly to MINERvA $\mathrm{CH}$ transverse-imbalance spectra at $2.08/\ndof$ (vs.\ $2.37$ best base model, beating the \texttt{MnvGENIE} tune). Joint MicroBooNE$+$MINERvA conditioning predicts blind T2K measurements at $1.16/\ndof$ (vs.\ $1.48$ best base model; symmetric cross-nucleus transfer is also tested). A separate 8-panel global fit reaches $3.26/\ndof$ (vs.\ $4.65$ for the optimal 16-model convex mixture, beating all 16 base models on both the full suite and non-$\mathrm{CCinc}$ subsets), though clear MINERvA-driven tension remains between experiments. The code (tagged release \texttt{v0.1} at \url{https://github.com/NUTMEG-Generator/nutmeg}), Hugging Face checkpoints, and pure-CPU uncertainty bundles are publicly available. We also discuss future directions including cross-domain priors, theory-space geometry, and event-by-event likelihood inversion.%
}


\begin{document}
\maketitle
\flushbottom

\input{sections/01_introduction}
\input{sections/02_model_and_learning}
\input{sections/03_latent_space}
\input{sections/04_uncertainty_quantification}
\input{sections/05_theory_constraints}
\input{sections/06_experimental_results}
\input{sections/07_release_and_scope}
\input{sections/08_future_avenues}
\input{sections/09_conclusions}

\acknowledgments
We thank the GENIE, NEUT, NuWro, and GiBUU collaborations and authors for maintaining open event generators, as well as our experimental and theoretical colleagues across the neutrino-scattering community for public cross-section data releases. Computing resources were provided by NERSC, CERN, and CC-IN2P3.

\clearpage
\appendix
\crefalias{section}{appendix}
\input{sections/app_a_architecture}
\input{sections/app_b_uq_and_theory_math}
\input{sections/app_c_datasets_and_worlds}

\bibliographystyle{JHEP}
\bibliography{references}

\end{document}

%% file: sections/01_introduction.tex
\section{Introduction}
\label{sec:intro}

\subsection{Precision oscillation demands vs.\ current Monte Carlo reality}
\label{sec:intro_crisis}

\begin{figure}[htbp]
  \centering
  \includegraphics[width=0.95\linewidth]{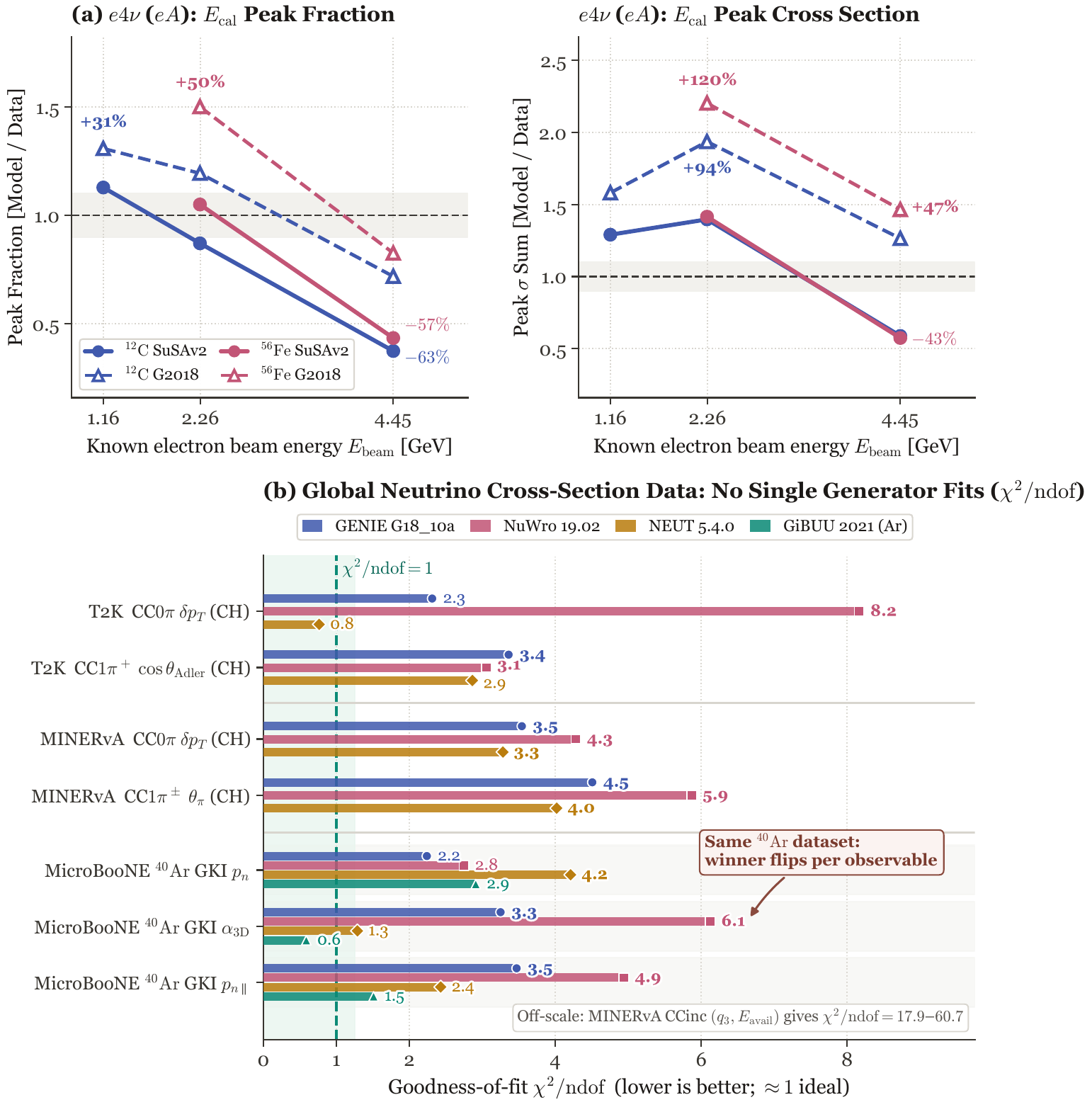}
  \caption{Empirical evidence of the lepton--nucleus modeling crisis.
  \textbf{(a)} CLAS/$e4\nu$~\cite{Khachatryan:2021_e4nu} $(e,e'p)\,1p0\pi$ beam-energy reconstruction on $^{12}\mathrm{C}$ and $^{56}\mathrm{Fe}$ at $E_e \in \{1.159, 2.257, 4.453\}\GeV$: e-GENIE deviations reach $30\text{--}120\%$ and reverse sign with beam energy.
  \textbf{(b)} $\chi^2/\ndof$ of major conventional generators (\texttt{GENIE}~\cite{Andreopoulos:2009rq}, \texttt{NuWro}~\cite{Golan:2012wx}, \texttt{NEUT}~\cite{Hayato:2021heg}, \texttt{GiBUU}~\cite{Buss:2011mx}) across T2K~\cite{T2K:2018_CC0pi,T2K:2020_CC1pi}, MINERvA~\cite{MINERvA:2018_STV,MINERvA:2015_CC1pi}, and MicroBooNE~\cite{MicroBooNE:2024GKI} (extending Ref.~\cite{NuSTEC:2022}; inset notes MINERvA 2D $\mathrm{CCinc}$~\cite{MINERvA:2016_LowRecoil}, $\chi^2/\ndof = 17.9\text{--}60.7$).}
  \label{fig:generator_crisis}
\end{figure}

Next-generation accelerator neutrino oscillation experiments, including DUNE~\cite{DUNE:2020ypp}, Hyper-Kamiokande~\cite{Hyper-Kamiokande:2018ofw}, and the Fermilab Short-Baseline Neutrino (SBN) program~\cite{SBN:2015}, will operate in a regime where systematics dominate over statistical uncertainties. Achieving their physics goals requires percent-level control over neutrino--nucleus cross sections, energy reconstruction, and exclusive hadronic final states from $0.1\GeV$ to tens of $\GeV$.
Because accelerator beams are broad in energy and oscillation probabilities depend sharply on the unknown true neutrino energy $E_\nu$, biases in reconstructing $E_\nu$ from exclusive final states propagate directly into $\Delta m^2_{32}$, $\sin^2\theta_{23}$, and $\delta_{\mathrm{CP}}$.
Yet benchmarks against fixed-energy electron scattering~\cite{Khachatryan:2021_e4nu,Papadopoulou:2021_e4nu} and multi-experiment neutrino cross sections~\cite{NuSTEC:2022,MicroBooNE:2024GKI} reveal persistent, large discrepancies both among Monte Carlo (MC) generators and between predictions and nature (\cref{fig:generator_crisis}).

\subsection{Why conventional event generators struggle to represent nature}
\label{sec:intro_why_struggle}
Accelerator neutrino--nucleus scattering is a uniquely hard theoretical problem: a strongly coupled, relativistic nuclear many-body system probed by weak vector and axial currents with no separation of scales across $0.1\text{--}50\GeV$.
Within the same experimental phase space, distinct and overlapping degrees of freedom (collective nuclear modes, quasi-free nucleons, correlated nucleon pairs and clusters, baryon resonances, quarks and gluons, and hadronizing jets) coexist and interfere, ruling out a single tractable first-principles calculation across all exclusive final states.
Precisely because no microscopic theory spans this full multi-scale regime cleanly, neutrino--nucleus scattering is an ideal domain for physics-informed machine learning: a differentiable generative framework can learn continuous exclusive final-state distributions directly from multi-model priors and experimental data while enforcing physical conservation laws and soft scattering-theory guardrails.

\begin{figure}[htbp]
  \centering
  \includegraphics[width=0.99\linewidth]{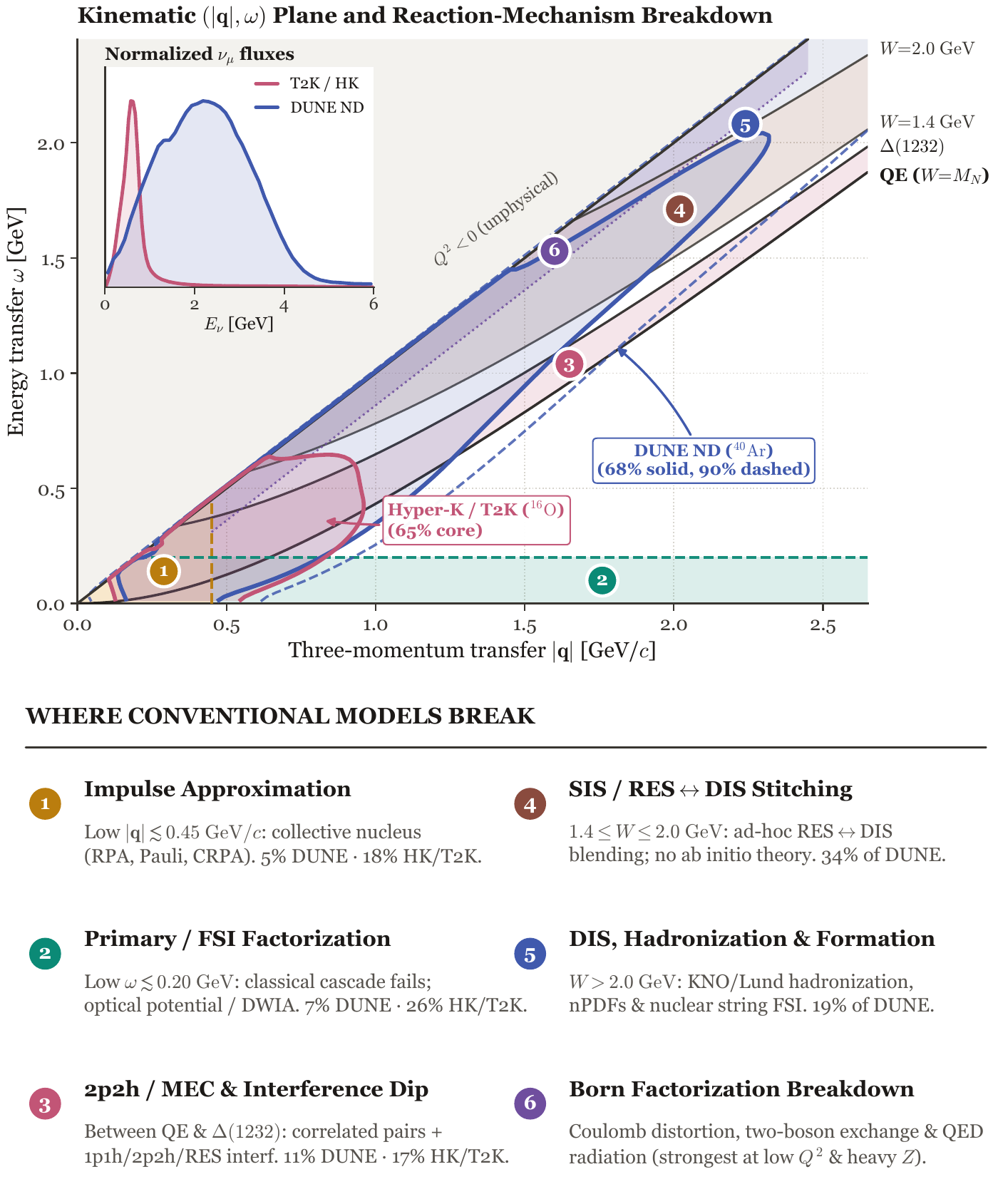}
  \caption{Neutrino--nucleus scattering in $(|\mathbf{q}|, \omega)$ showing flux-weighted charged-current contours from \texttt{GENIE 3.2 G18\_10a} for the DUNE near detector on $^{40}\mathrm{Ar}$ ($68\%$ solid, $90\%$ dashed) and the unoscillated T2K/Hyper-K flux on $^{16}\mathrm{O}$ ($65\%$ core), normalized $\nu_\mu$ fluxes (inset), and six representative breakdown regimes summarized below the plot, matching items~1--6 in \cref{sec:intro_why_struggle}. Percentages give flux-weighted event shares in each kinematic region from the corresponding \texttt{GENIE 3.2 G18\_10a} simulations. Fixed-beam electron--nucleus experiments such as CLAS12 probe the electromagnetic vector response across overlapping $(|\mathbf{q}|, \omega)$ kinematics, while weak scattering adds axial and vector--axial interference terms.}
  \label{fig:q_omega_breakdown}
\end{figure}

The discrepancies in \cref{fig:generator_crisis} are therefore not merely un-tuned free parameters; they reflect structural approximations shared across conventional neutrino--nucleus event generators (\texttt{GENIE}, \texttt{NEUT}, \texttt{NuWro}, and transport codes such as \texttt{GiBUU}).
A map of accelerator neutrino rates in the three-momentum transfer $|\mathbf{q}|$ and energy transfer $\omega$ plane highlights several coupled regimes where standard approximations break down (\cref{fig:q_omega_breakdown}):
\begin{enumerate}
  \item \textbf{Impulse approximation at low momentum transfer ($|\mathbf{q}| \lesssim 0.45\GeV/c$):} Below $|\mathbf{q}| \lesssim 2k_F$, the virtual-boson wavelength $\lambda = 2\pi/|\mathbf{q}| \gtrsim 2.8\text{ fm}$ exceeds the inter-nucleon spacing ($\sim 1.8\text{ fm}$), exciting collective nuclear modes, RPA screening, and Pauli blocking beyond the single-nucleon impulse picture~\cite{Benhar:2005_SF}.
  \item \textbf{Primary-vertex and semiclassical FSI factorization ($\omega \lesssim 0.20\GeV$):} Generators separate a local primary interaction from a classical intranuclear cascade propagating on-shell hadrons. Because a semiclassical cascade is unitary in the lepton sector on a fixed primary vertex (outside transport models with mean-field potentials or cascade-stage Pauli blocking), it reshuffles final hadrons without modifying inclusive $(e,e')$ or $(\nu,\ell)$ rates or capturing optical-potential / relativistic mean-field (RMF/DWIA) shifts at low $\omega$.
  \item \textbf{Two-body currents and missing interference in the QE--$\Delta$ dip:} Between the quasielastic (QE) ridge ($W \approx M_N$, with $M_N$ the nucleon mass) and the $\Delta(1232)$ peak ($W \approx 1.232\GeV$), generators add 2p2h meson-exchange currents (MEC)~\cite{Nieves:2011_2p2h} incoherently onto 1p1h and resonance channels, omitting quantum interference between amplitudes feeding common final states and using simplified two-nucleon exit kinematics.
  \item \textbf{Ad-hoc shallow-inelastic stitching ($1.4 \le W \le 2.0\GeV$):} Because no unified microscopic theory spans from threshold to tens of $\GeV$, generators stitch separate QE, 2p2h, resonance (RES), and deep-inelastic (DIS) modules across empirical invariant-mass boundaries with ad-hoc scaling to avoid double-counting.
  \item \textbf{DIS, hadronization, and nuclear formation zone ($W > 2.0\GeV$):} Even on free nucleons, conventional hadronization mismodels exclusive multiplicities and transverse kinematics by stitching empirical KNO/AGKY parameterizations onto \texttt{PYTHIA} Lund fragmentation tuned mainly to high-energy $e^+e^-$ and $ep$ data. At sufficiently high $W$, hadronization can begin inside the nuclear medium, where nuclear PDFs and formation-zone delays further complicate the picture and no concrete microscopic hadronization model exists.
  \item \textbf{Born (one-boson-exchange) breakdown:} Conventional generators assume pure one-boson exchange, whereas real lepton--nucleus scattering receives outgoing-lepton Coulomb distortion, two-boson exchange, and QED radiative corrections~\cite{Tomalak:2022_QED} that break Born factorization across the $(|\mathbf{q}|, \omega)$ plane.
\end{enumerate}

Because different codebases share many of the approximations~(1)--(6), and beyond, their predictions can cluster tightly where all of them omit the same physics: naive multi-generator envelopes may appear reassuringly narrow and still miss nature.

\subsection{Operational gaps in conventional generator workflows}
\label{sec:intro_gaps}
Beyond these nuclear-physics approximations, conventional workflows face several operational limitations:
\begin{enumerate}
  \item \textbf{Rigid, non-differentiable event generation:} C++/Fortrain generators rely on branching rejection loops and cascade tables that do not expose a closed-form, differentiable per-event log-likelihood $\log p_\theta(\text{event} \mid \text{initial state}, \text{model})$. This contrasts with normalizing-flow event-generation methods emerging in collider physics~\cite{Bothmann:2020_iflow,Butter:2023_MLGen} and recent neutrino-scattering prototypes targeting exclusive $1p1h$ channels~\cite{ElBaz:2025} or differentiable physics-module tuning~\cite{JesusValls:2026}, whose derivatives remain tied to underlying parametric physics models. Without event-level differentiability, one cannot perform gradient-based full-event adaptation, continuous multi-generator interpolation, or analytic Fisher uncertainty propagation across models, channels, and arbitrary exclusive final states.
  \item \textbf{Unquantified physics-modeling uncertainty:} Single-generator reweighting systematically under-covers when nature lies outside that model's dial space, whereas ad-hoc multi-generator envelopes lack full bin-to-bin correlations, break under tune duplication, and miss shared blind spots. Furthermore, despite ongoing efforts to derive correlated parameter uncertainties within individual interaction sectors~\cite{PinzonGuerra:2019_FSI,NOvA:2020_Tune,GENIE:2021_Tunes,MicroBooNE:2022_uBTune,GENIE:2022_CC0pi,Chakrani:2024_SF,Ruso:2025_TheoryTools,Bathe-Peters:2025_DUNE2p2h}, default generator dial uncertainties remain largely ad hoc and uncorrelated across processes, with no unified covariance spanning primary vertices, multinucleon dynamics, hadronization, and FSI simultaneously.
  \item \textbf{Lossy, brittle tuning:} Conventional tuning pipelines~\cite{Stowell:2017_NUISANCE,GENIE:2021_Tunes} rely on experimental data released as sparse 1D/2D binned observables rather than rich exclusive event-level distributions, while differing conventions, cuts, and tools across analyses erase correlations between, and often even within, individual measurements. Because the underlying generators cannot fully represent nature, rigid dials are forced to absorb unrepresented physics, breaking generalization to unfitted multi-differential spectra and across targets (e.g., $^{40}\mathrm{Ar} \leftrightarrow \mathrm{CH}$)~\cite{Wolfs:2025}. Moreover, tuning is computationally expensive, and choosing observables, datasets, and dials remains manual and non-obvious.
  \item \textbf{Disconnected cross-domain constraints:} Electron--nucleus ($eA$), hadron--nucleus ($hA$), elementary weak ($\nu\mathrm{H}$, $\nu\mathrm{D}$), and first-principles scattering-theory constraints cannot be incorporated systematically into a single differentiable statistical framework.
\end{enumerate}

\subsection{The \nutmeg{} paradigm and paper overview}
\label{sec:intro_roadmap}
\nutmeg{} addresses these gaps with a general, exact-conservation, differentiable neural event-generator framework trainable on arbitrary projectiles, nuclear targets, energy ranges, and model ensembles.
Rather than treating Monte Carlo generators as ground truth, \nutmeg{} follows a two-stage paradigm: pretraining across diverse generators constructs a structured physics prior (an empirical Monte Carlo manifold of interaction models) along with an internal representation of neutrino--nucleus scattering and a smooth basis for exploring theory space, after which differentiable adaptation to real experimental measurements refines that learned representation and lifts the model off the Monte Carlo manifold.
Mechanistically, \nutmeg{} can move beyond the generator hull because it models complete exclusive final states directly, without factorizing a local primary vertex from a semiclassical cascade and without hard-coded QE, 2p2h, RES, or DIS mode boundaries. Gradient-based adaptation therefore updates all $21.5\mathrm{M}$ network weights (or low-rank adapters), constrained by physical conservation laws, Kullback--Leibler (KL) anchoring toward the pretrained prior $\theta_0$ along unmeasured degrees of freedom (\cref{sec:uq_data}), and soft scattering-theory guardrails.
Throughout this paper we distinguish the general \nutmeg{} paradigm from the specific v0.1 released checkpoints: the $21.5\mathrm{M}$-parameter foundation model \texttt{nutmeg-m2-50gev} ($16$ interaction models, $18$ channels, $0.11\text{--}50\GeV$) and experimentally adapted releases such as \texttt{nutmeg-m2-microboone-tune}.
In v0.1, real-data adaptation still consumes published binned histograms (under their missing cross-observable covariances) across few-GeV $\nu_\mu$ charged-current measurements on $^{40}\mathrm{Ar}$ and $\mathrm{CH}$, while real $eA/hA/\nu\mathrm{H}$ data ingestion and unbinned event-level inversion belong to the roadmap of \cref{sec:future}.
This release paper focuses on physics capabilities, experimental and physics-modeling uncertainty quantification, soft scattering-theory constraints, real-data performance, community release, and future directions; low-level architectural and optimization details will appear in a companion technical paper.

\Cref{sec:model} introduces the generative factorization, conservation mechanics, and validation of \texttt{nutmeg-m2-50gev}.
\Cref{sec:latent} examines the continuous latent space of interaction models learned by \nutmeg{} and physics-directed manipulation in an extended tangent space.
\Cref{sec:uq} develops our unified experimental and physics-modeling uncertainty framework and DUNE-like oscillation closure.
\Cref{sec:theory} presents model-independent soft weak-scattering constraints and training-time extrapolation control.
\Cref{sec:exp_results} demonstrates real-data MicroBooNE, T2K, and MINERvA tuning, cross-nucleus transfer, global reconciliation, and adaptation-time theory-constraint gains.
\Cref{sec:release} documents the public release, pure-CPU uncertainty workflow, and scope boundaries.
\Cref{sec:future} outlines the roadmap toward cross-domain priors, theory-space geometry, and event-by-event likelihood inversion, followed by conclusions in \cref{sec:conclusions}.

%% file: sections/02_model_and_learning.tex
\section{The \nutmeg{} Event Generator and Multi-Generator Learning}
\label{sec:model}

\subsection{Exact physical conservation and differentiable event likelihood}
\label{sec:model_conservation}
The \nutmeg{} framework formulates lepton--nucleus event generation as a conditional, closed-form likelihood density directly over complete exclusive final states, without factorizing a local primary vertex from a semiclassical cascade or imposing hard-coded reaction-mode boundaries.
\nutmeg{}'s conservation masks and kinematic coordinate charts are parameterized generically by projectile species, target nucleus $(Z, N, A)$ and mass $M_T$, energy interval, and multiplicity limit. Therefore, it can be pretrained on arbitrary multi-generator ensembles to establish a physically consistent prior and internal scattering representation, before full-weight or low-rank adaptation moves beyond the discrete generator manifold on real data (\cref{sec:uq,sec:exp_results}).
Here we benchmark and release a $21.5\mathrm{M}$-parameter reference checkpoint, \texttt{nutmeg-m2-50gev}, covering $E_\nu \in [0.11, 50.0)\GeV$, $18$ reaction channels, $16$ interaction models, and up to $119$ ordinary final-state particles per event plus an unrestricted nuclear remnant ($120$ slots total).

\begin{figure}[htbp]
  \centering
  \includegraphics[width=0.95\linewidth]{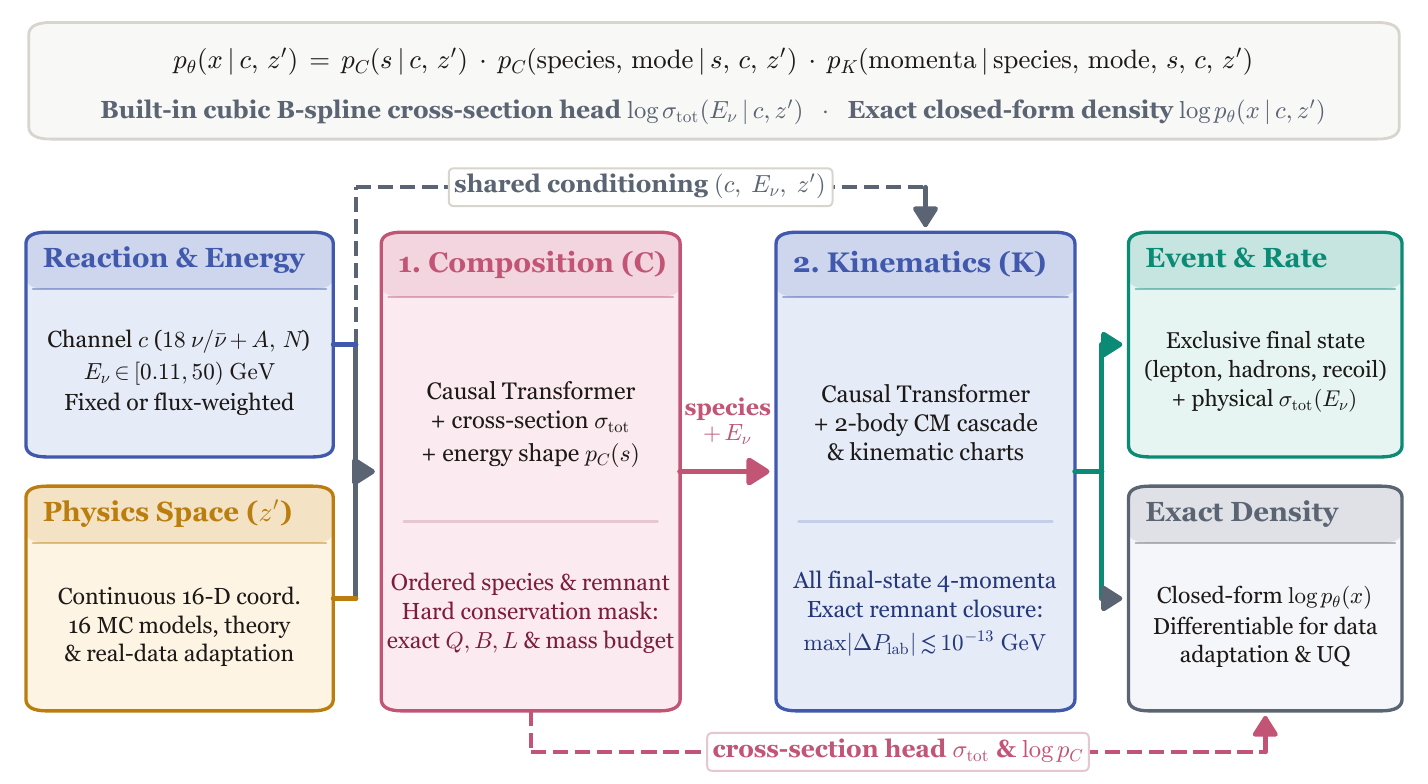}
  \caption{High-level factorized \nutmeg{} architecture (\texttt{nutmeg-m2-50gev}). Inputs $(E_\nu, c, z')$ condition the built-in cubic B-spline cross-section head, exact-conservation composition block ($p_C$), and sequential center-of-mass kinematics block ($p_K$), yielding unit-weight exclusive events and closed-form differentiable log-likelihoods (\cref{eq:exact_loglik}; technical details in \cref{app:arch}).}
  \label{fig:arch_highlevel}
\end{figure}

Each interaction model in the training ensemble (hereafter a \emph{world}, denoting a specific generator configuration or tune) is assigned a continuous learned coordinate vector $z' \in \mathbb{R}^{16}$ (\cref{sec:latent}).
Let $c = (\text{projectile}, \text{target})$ index the reaction channel, and let $s = (p_\nu + p_T)^2 = M_T^2 + 2 M_T E_\nu$ denote the Mandelstam squared center-of-mass energy.
A complete event $x = (s, \text{species}, \text{mode}, \text{momenta})$ specifies $s$, the emitted outgoing particle identities ($\text{species}$), a discrete remnant indicator ($\text{mode}$, distinguishing open-remnant from remnant-free final states), and all outgoing on-shell four-momenta ($\text{momenta}$). During training, non-remnant particles are canonically ordered, whereas at generation time $p_C$ emits particles sequentially (\cref{app:arch}).
\nutmeg{} factorizes the event density into an autoregressive composition network $p_C$ and a conditional sequential kinematics network $p_K$ (\cref{fig:arch_highlevel}):
\begin{equation}
  \begin{aligned}
    p_\theta(x \mid c, z')
    &= p_C(s \mid c, z')\, p_C(\text{species}, \text{mode} \mid s, c, z') \\
    &\quad \times p_K(\text{momenta} \mid \text{species}, \text{mode}, s, c, z'),
  \end{aligned}
  \label{eq:factorization}
\end{equation}
where $\theta$ collects all network weights.
In parallel, a built-in cubic B-spline cross-section head ($16$ knots in $\log E_\nu$) predicts $\log \sigma_{\mathrm{tot}}(E_\nu \mid c, z')$ in units of $10^{-38}\,\mathrm{cm}^2/\text{target}$ from the prefix state of $p_C$.
Complete architectural, conservation-masking, and coordinate-chart details are documented in \cref{app:arch}.

Two design choices distinguish \nutmeg{} from implicit neural surrogates (GANs and diffusion models) and from fixed-multiplicity normalizing-flow phase-space samplers~\cite{Bothmann:2020_iflow,Butter:2023_MLGen,ElBaz:2025}:
\begin{itemize}
  \item \textbf{Exact conservation by construction:} Across arbitrary variable multiplicities, $p_C$ generates canonically ordered particle lists under exact dynamic masking of electric charge, baryon number, lepton flavor, and $2{,}259$ residual nuclides, while $p_K$ decodes internal sequential center-of-mass coordinates $u$ deterministically onto on-shell four-momenta with machine-precision four-momentum closure ($\max|\Delta P_{\mathrm{lab}}| \lesssim 10^{-13}\GeV$).
  \item \textbf{Closed-form differentiable log-likelihood:} Let $d\Phi$ denote the Lorentz-invariant phase-space measure in the emitted particle order---$\delta^{(4)}\!\bigl(P_{\mathrm{in}} - \sum_{i=1}^N p_i\bigr)\,\prod_{i=1}^N \frac{d^3\mathbf{p}_i}{2E_i}$ ($3N - 4$ continuous degrees of freedom) for $N$ fixed-mass particles, or $\prod_{i=1}^n \frac{d^3\mathbf{p}_i}{2E_i}$ ($3n$ continuous degrees of freedom) after integrating out the four-momentum of an open excited nuclear remnant of unconstrained mass $M_{\mathrm{rem}}$ via $\delta^{(4)}(P_{\mathrm{in}} - \sum_{i=1}^n p_i - p_{\mathrm{rem}})$. When discrete sequential topology-chooser, branch-routing, and partner-line selection probabilities are included inside $p_K$ and marginalized over overlapping chart routes conditioned on the sampled emission order (\cref{app:arch}), every event carries an analytically invertible coordinate Jacobian $J(\Phi) = \partial u / \partial \Phi$ and a closed-form differentiable conditional log-likelihood
  \begin{equation}
    \begin{aligned}
      &\log p_\theta(\text{species}, \text{mode}, \text{momenta} \mid E_\nu, c, z') \\
      &\quad = \log p_C(\text{species}, \text{mode} \mid s, c, z')
      + \log p_K\bigl(u(\Phi) \mid \text{species}, \text{mode}, s, c, z'\bigr) \\
      &\qquad + \log \left|\det \frac{\partial u}{\partial \Phi}\right|,
    \end{aligned}
    \label{eq:exact_loglik}
  \end{equation}
  where $\log|\det(\partial u/\partial \Phi)| = -\log|\det(\partial \Phi/\partial u)|$. Downstream Fisher scores and importance weights evaluate \cref{eq:exact_loglik} strictly in that emitted order (see \cref{app:arch} for the explicit route-summed form, particle-ordering conventions, and augmented-density properties).
\end{itemize}

\begin{figure}[htbp]
  \centering
  \includegraphics[width=0.9\linewidth]{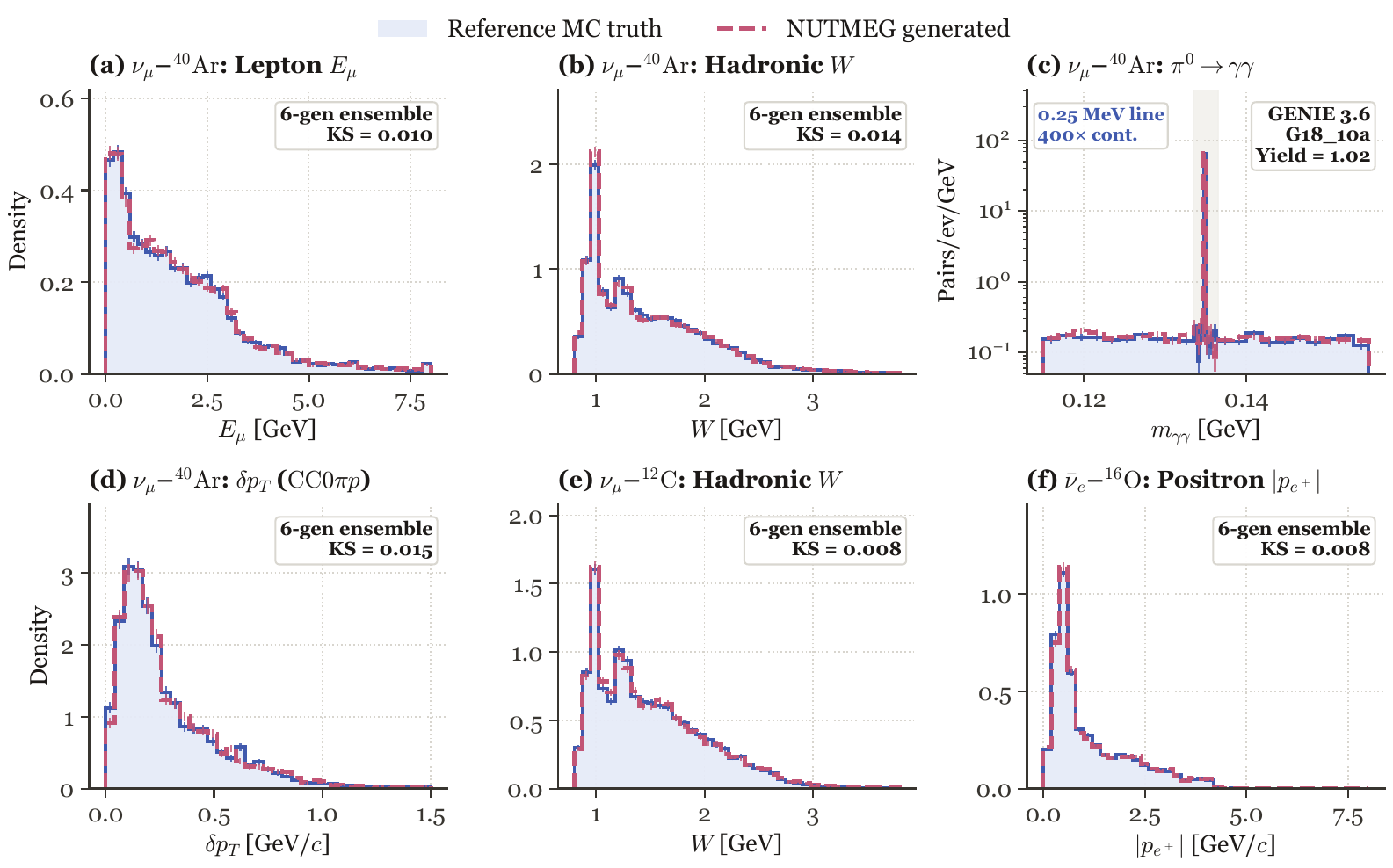}
  \caption{Exclusive kinematics and narrow decay-line validation comparing MC truth (shaded histograms) against \nutmeg{} (dashed curves). Panels (a, b, d, e, f) evaluate an intermediate $[0.11, 9.0)\GeV$ multi-channel checkpoint across a six-generator validation ensemble on $\nu_\mu\text{--}^{40}\mathrm{Ar}$ ($E_\mu$, $W$, $\mathrm{CC}0\pi+p$ $\delta p_T$), $\nu_\mu\text{--}^{12}\mathrm{C}$ ($W$), and $\bar{\nu}_e\text{--}^{16}\mathrm{O}$ ($|p_{e^+}|$); (c) shows $\pi^0 \to \gamma\gamma$ invariant mass on the single-channel $\nu_\mu\text{--}^{40}\mathrm{Ar}$ benchmark (\texttt{GENIE 3.6 G18\_10a}, $E_\nu \in [0.2, 9.0)\GeV$).}
  \label{fig:multichannel_kinematics}
\end{figure}

\begin{figure}[htbp]
  \centering
  \includegraphics[width=0.9\linewidth]{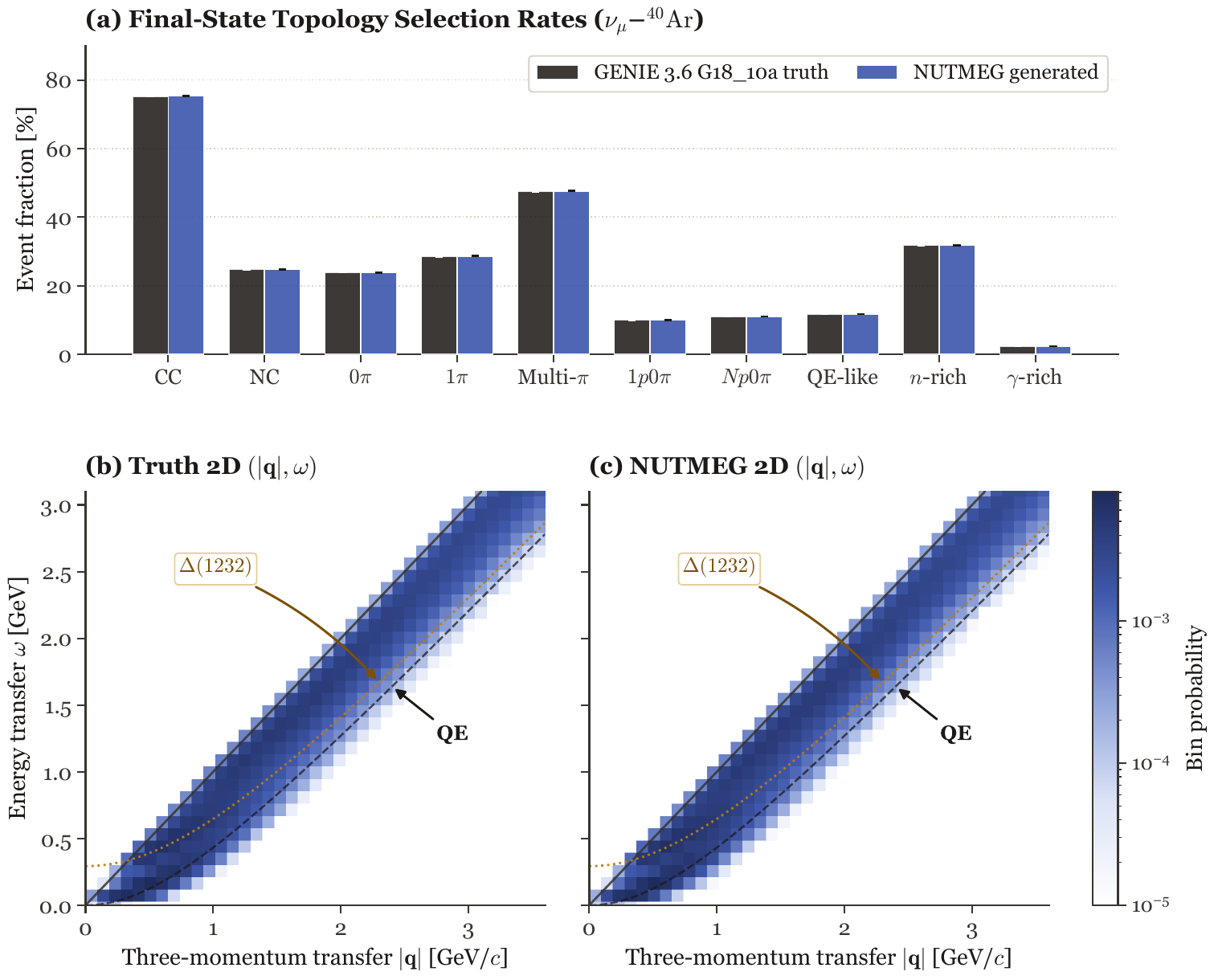}
  \caption{Final-state topology selection rates and 2D $(|\mathbf{q}|, \omega)$ correlations on the single-channel $\nu_\mu\text{--}^{40}\mathrm{Ar}$ benchmark (\texttt{GENIE 3.6 G18\_10a}, $E_\nu \in [0.2, 9.0)\GeV$).
  \textbf{(a)} Ten topology selection rates (\texttt{QE-like}: $n_\pi = 0$ and $n_p + n_n + n_\gamma \le 2$; $n$-rich: $n_n > n_p$; $\gamma$-rich: $n_\gamma \ge 2$).
  \textbf{(b, c)} Two-dimensional $(|\mathbf{q}|, \omega)$ density for held-out truth versus \nutmeg{}, preserving the quasielastic ridge, 2p2h dip, $\Delta(1232)$ peak, and continuum.}
  \label{fig:topology_2d}
\end{figure}

\paragraph{Physics-inspired coordinate charts.}
Sequential center-of-mass and angular--radial coordinate charts allow a compact $21.5\mathrm{M}$-parameter network to resolve both broad multi-hadron continua and sharp phase-space structures simultaneously, from near-threshold muons and narrow $\pi^0 \to \gamma\gamma$ decay lines to $\Delta(1232)$ resonances, transverse momentum imbalance ($\delta p_T$), and $e^+$ spectra across multiple targets (\cref{fig:multichannel_kinematics}), while faithfully reproducing inclusive and semi-exclusive topology rates and 2D $(|\mathbf{q}|, \omega)$ correlations (\cref{fig:topology_2d}).

\subsection{Multi-generator, multi-flavor, and multi-target unification}
\label{sec:model_multigen}
The foundation checkpoint \texttt{nutmeg-m2-50gev} is trained jointly on $177.25\mathrm{M}$ events and covers $18$ \texttt{(projectile, target)} channels ($\nu_\mu, \bar{\nu}_\mu, \nu_e, \bar{\nu}_e \times \{^{40}\mathrm{Ar}, ^{12}\mathrm{C}, ^{16}\mathrm{O}, p\}$ plus $\nu_\mu, \bar{\nu}_\mu \times n$) and $16$ interaction models from four codebases (\cref{app:datasets,tab:training_banks}):
\begin{itemize}
  \item \textbf{GENIE (9 models)~\cite{Andreopoulos:2009rq}:} We include \texttt{GENIE 3.6 G18\_10a} (paired with a GENIE systematic reweighting dial bank; \cref{app:arch}) and \texttt{G18\_10a\_no\_res}.\footnote{\texttt{G18\_10a\_no\_res} is a diagnostic \texttt{GENIE 3.6 G18\_10a} variant with resonant pion production disabled.} From GENIE v3.2.0, we include \texttt{G18\_10a},\footnote{\texttt{GENIE 3.6 G18\_10a} (flat-flux production from GENIE v3.6.0) and \texttt{GENIE 3.2 G18\_10a} (18-channel GENIE v3.2.0 NUISANCE production) differ in release version, cross-section splines, and channel coverage and are therefore retained as distinct entries.} \texttt{G18\_10b} (\texttt{hN}), \texttt{G18\_10c} (\texttt{INCL++}), and \texttt{CRPA21\_04a}. The remaining configurations are \texttt{GENIE 3.4} \texttt{AR23\_20i} and \texttt{G21\_11a} (SuSAv2), along with CC-selected \texttt{GENIE 3.0.6 G18\_02a} (RFG).
  \item \textbf{NEUT (3 models)~\cite{Hayato:2021heg}:} \texttt{5.8.0 default}, \texttt{5.8.0 DCC}, and \texttt{5.4.0 Pittsburgh2019}.
  \item \textbf{NuWro (3 models)~\cite{Golan:2012wx}:} \texttt{19.02.2 LFG+RPA}, \texttt{19.02.2 SF}, and \texttt{25.3.1 default}.
  \item \textbf{GiBUU (1 model)~\cite{Buss:2011mx}:} CC-selected \texttt{2025p1 default}.
\end{itemize}
CC-only banks enter training cleanly via the prefix probability $\log P_C(\mathrm{CC} \mid s, c, z')$ without biasing neutral-current branching, while the cross-section head supervises absolute-rate CC-only worlds via $\log\sigma_{\mathrm{CC}} = \log\sigma_{\mathrm{tot}} + \log P_C(\mathrm{CC} \mid s, c, z')$ with $\log P_C$ stop-gradient detached (with zero rate-head gradient on the uncalibrated shape-only worlds \texttt{GENIE 3.0.6 G18\_02a}, \texttt{NEUT 5.4.0}, and \texttt{NuWro 19.02.2 SF}; \cref{tab:training_banks}). Inclusive generation at a CC-only coordinate interpolates neutral-current rates and kinematics from inclusive worlds, while cross-section predictions on the three shape-only worlds represent zero-shot extrapolations from the calibrated subset (audited on hydrocarbon data in \cref{app:datasets,tab:app_ch_parity}).
Three held-out models (\texttt{GENIE G18\_10a\_hf\_qel}\footnote{\texttt{G18\_10a\_hf\_qel} replaces the local Fermi gas quasielastic model of \texttt{G18\_10a} with a modified Hartree--Fock nuclear model.} on $^{40}\mathrm{Ar}$, \texttt{NEUT 5.9.2} on $\mathrm{CH}$, and \texttt{NuWro 25.11.1} on $\mathrm{CH}$) are withheld completely from training for blind uncertainty tests (\cref{sec:uq_validation}).

\begin{figure}[htbp]
  \centering
  \includegraphics[width=0.96\linewidth]{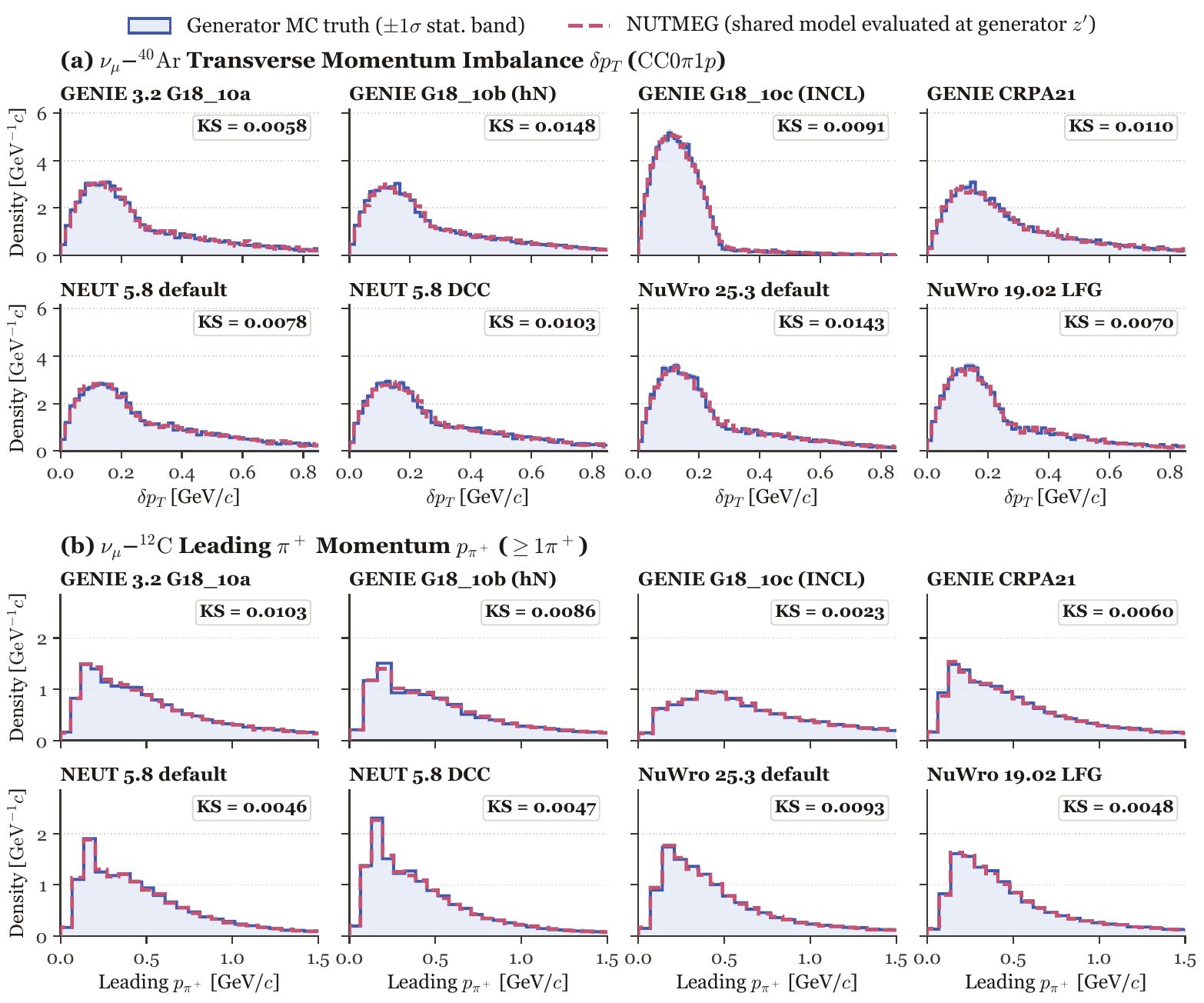}
  \caption{Multi-generator conditioning fidelity of released \texttt{nutmeg-m2-50gev} ($131{,}072$ draws/pair), evaluated at each generator's learned $z'$ vector (dashed) against held-out truth (shaded, $\pm 1\sigma$ MC statistical band) without changing network weights across eight GENIE, NEUT, and NuWro models: \textbf{(a)} $\nu_\mu\text{--}^{40}\mathrm{Ar}$ $\mathrm{CC}0\pi 1p$ $\delta p_T$ (top two rows, $\mathrm{KS} = 0.006\text{--}0.015$) and \textbf{(b)} $\nu_\mu\text{--}^{12}\mathrm{C}$ leading $\pi^+$ momentum $p_{\pi^+}$ ($\ge\!1\pi^+$, bottom two rows, $\mathrm{KS} = 0.002\text{--}0.010$; overall $\mathrm{KS} = 0.002\text{--}0.015$).}
  \label{fig:multigen_fidelity}
\end{figure}

\subsection{Validation fidelity, high-energy closure, and total cross sections}
\label{sec:model_validation}
High-statistics validation of \texttt{nutmeg-m2-50gev} confirms conservation and multi-channel fidelity across $6$ broadband channels ($[0.11, 50.0)\GeV$) and $2$ high-energy $9\text{--}50\GeV$ DIS slices (\cref{fig:multigen_fidelity,tab:model_validation}; complete 18-channel training inventory in \cref{app:datasets}). Across the $68$ evaluated broadband \texttt{(channel, generator)} pairs ($8.06\mathrm{M}$ draws), $>99.999\%$ of events are valid\footnote{All $7$ invalid draws arise from $20$-try charged-lepton rejection timeouts in low-energy NC-dominated regions such as $\nu_\mu\text{--}p$, and are dropped without acceptance.} with $100\%$ quantum-number and nuclear-remnant conservation, median CC and $1p0\pi$ branching-fractiona residuals of $0.04\text{--}0.23\%$, and median KS distances of $0.003\text{--}0.010$ across $p_\ell$, $Q^2$, $W$, and $\delta p_T$.
In the high-energy DIS slice ($9\text{--}50\GeV$), \nutmeg{} maintains $99.999\%$ valid events, four-momentum closure, kinematic KS distances of $0.0037\text{--}0.0055$ on $\nu_\mu\text{--}^{40}\mathrm{Ar}$ ($0.0040\text{--}0.0049$ on $\nu_\mu\text{--}^{12}\mathrm{C}$), and nuclear-remnant mass-excess distributions matching generator truth ($\mathrm{KS} = 0.008\text{--}0.016$, $W_1 = 1.0\text{--}1.7\MeV$).

\begin{figure}[htbp]
  \centering
  \includegraphics[width=0.9\linewidth]{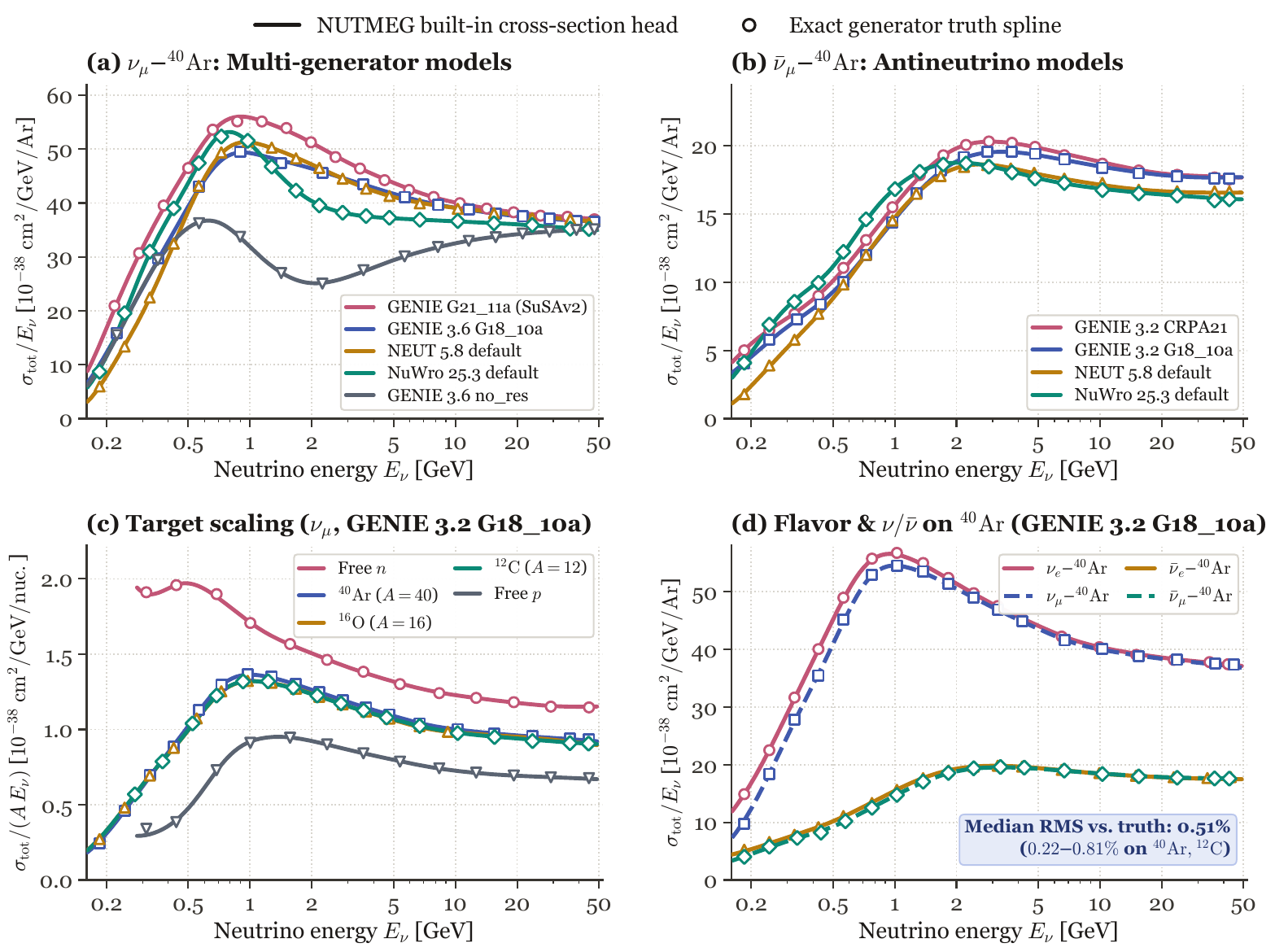}
  \caption{Total cross-section predictions $\sigma_{\mathrm{tot}}(E_\nu)/E_\nu$ (illustrated here on the $50\GeV$ post-trained theory-regularized checkpoint; solid curves) vs.\ reference generator splines (markers) across $[0.11, 50.0)\GeV$: \textbf{(a)} $\nu_\mu\text{--}^{40}\mathrm{Ar}$ and \textbf{(b)} $\bar{\nu}_\mu\text{--}^{40}\mathrm{Ar}$ across generator codebases, \textbf{(c)} target scaling $\sigma_{\mathrm{tot}}/(AE_\nu)$ from free $p, n$ to $^{40}\mathrm{Ar}$, and \textbf{(d)} flavor and $\nu/\bar{\nu}$ splitting on $^{40}\mathrm{Ar}$ ($0.51\%$ median RMS across $189$ calibrated non-GiBUU sub-banks; worst-case $3.63\%$ on sparse $\nu_e\text{--}p$, $1.73\%$ across nuclear targets). On released \texttt{nutmeg-m2-50gev}, median RMS over $37$ evaluated $^{40}\mathrm{Ar}/^{12}\mathrm{C}$ pairs is $0.41\%$ for $E_\nu \ge 0.25\GeV$ ($0.22\text{--}0.69\%$) and $0.51\%$ in validation ($1.09\%$ max).}
  \label{fig:sec2_xsec}
\end{figure}

Across $[0.11, 50.0)\GeV$, the built-in cross-section head reproduces reference generator splines over targets and neutrino flavors to $0.51\%$ median validation RMS relative error ($0.41\%$ above $0.25\GeV$, $1.09\%$ max across $37$ evaluated pairs on \texttt{nutmeg-m2-50gev}; $3.63\%$ max across all $189$ calibrated non-GiBUU training sub-banks on the 18-channel $50\GeV$ post-trained audit in \cref{fig:sec2_xsec}).

\begin{table}[htbp]
  \centering
  \footnotesize
  \setlength{\tabcolsep}{4.2pt}
  \resizebox{\linewidth}{!}{%
  \begin{tabular}{lcrcrccc}
    \toprule
    Channel / Energy Slice & Pairs & $N_{\mathrm{valid}}$ & Valid / Cons. & Med.\ $\max|\Delta P_{\mathrm{lab}}|$ (GeV) & $|\Delta\mathrm{CC}|$ & $|\Delta 1p0\pi|$ & KS range ($p_\ell, Q^2, W, \delta p_T$) \\
    \midrule
    $\nu_\mu\text{--}^{40}\mathrm{Ar}$ ($0.11\text{--}50\GeV$) & $15$ & $1{,}961{,}607$ & $100.0\% / 100\%$ & $8.5\times 10^{-14}$ & $0.0015$ & $0.0004$ & $0.0039\text{--}0.0059$ \\
    $\bar{\nu}_\mu\text{--}^{40}\mathrm{Ar}$ ($0.11\text{--}50\GeV$) & $10$ & $1{,}310{,}719$ & $100.0\% / 100\%$ & $8.2\times 10^{-14}$ & $0.0011$ & $0.0012$ & $0.0034\text{--}0.0067$ \\
    $\nu_e\text{--}^{40}\mathrm{Ar}$ ($0.11\text{--}50\GeV$) & $9$ & $1{,}179{,}648$ & $100.0\% / 100\%$ & $8.5\times 10^{-14}$ & $0.0009$ & $0.0022$ & $0.0059\text{--}0.0094$ \\
    $\nu_\mu\text{--}^{12}\mathrm{C}$ ($0.11\text{--}50\GeV$) & $15$ & $1{,}883{,}765$ & $100.0\% / 100\%$ & $4.3\times 10^{-14}$ & $0.0006$ & $0.0008$ & $0.0030\text{--}0.0060$ \\
    $\bar{\nu}_e\text{--}^{16}\mathrm{O}$ ($0.11\text{--}50\GeV$) & $9$ & $1{,}179{,}648$ & $100.0\% / 100\%$ & $2.1\times 10^{-14}$ & $0.0023$ & $0.0012$ & $0.0076\text{--}0.0089$ \\
    $\nu_\mu\text{--}p$ ($0.11\text{--}50\GeV$) & $10$ & $547{,}403$ & $99.999\% / 100\%$ & $3.9\times 10^{-14}$ & $0.0014$ & $0.0009$ & $0.0060\text{--}0.0100$ \\
    \midrule
    $\nu_\mu\text{--}^{12}\mathrm{C}$ ($9\text{--}50\GeV$) & $3$ & $393{,}216$ & $100.0\% / 100\%$ & $7.1\times 10^{-14}$ & $0.0020$ & $0.0007$ & $0.0040\text{--}0.0049$ \\
    $\nu_\mu\text{--}^{40}\mathrm{Ar}$ ($9\text{--}50\GeV$) & $4$ & $524{,}285$ & $99.999\% / 100\%$ & $1.3\times 10^{-13}$ & $0.0015$ & $0.0002$ & $0.0037\text{--}0.0055$ \\
    \bottomrule
  \end{tabular}%
  }
  \caption{High-statistics validation of \texttt{nutmeg-m2-50gev} across $68$ broadband pairs ($8.06\mathrm{M}$ draws; single-pair validity minimum $99.96\%$ on \texttt{GENIE 3.0.6 G18\_02a} $\nu_\mu\text{--}p$) and $7$ high-energy ($9\text{--}50\GeV$) pairs. Here ``Valid / Cons.'' reports the valid-event fraction passing exact quantum-number conservation, on-shell four-momentum closure, and physical nuclear-removal support ($M_{\mathrm{rem}} \ge M_{\mathrm{floor}}$) alongside exact nuclear-remnant conservation, followed by channel medians of $\max|\Delta P_{\mathrm{lab}}|$ and fractional $|\Delta\mathrm{CC}|$ / $|\Delta 1p0\pi|$ residuals, and the min--max range of channel-median KS distances across $p_\ell$, $Q^2$, $W$, and $\delta p_T$.}
  \label{tab:model_validation}
\end{table}

%% file: sections/03_latent_space.tex
\section{The Generator Space \texorpdfstring{($z'$)}{(z')} and Controllable Physics Manipulation}
\label{sec:latent}

\subsection{Geometry of the learned \texorpdfstring{$z'$}{z'} generator space}
\label{sec:latent_zprime}
Rather than indexing training generators with discrete one-hot tags, \nutmeg{} embeds every generator variant into a shared 16-dimensional manifold $z' \in \mathbb{R}^{16}$ via a factorized additive embedding (\cref{app:arch}):
\begin{equation}
  z'(g, r, t, d) = e_{\mathrm{gen}}(g) + e_{\mathrm{rel}}(r) + e_{\mathrm{tune}}(t) + D(d) - D(0),
  \label{eq:zmap}
\end{equation}
where $e_{\mathrm{gen}}(g)$, $e_{\mathrm{rel}}(r)$, and $e_{\mathrm{tune}}(t)$ are isotropically initialized learned lookup embeddings indexed by generator codebase $g$, release $r$, and tune $t$, and $D(d) - D(0)$ is a continuous MLP encoding the GENIE-specific systematic dial vector $d$ (\cref{app:arch}).

To organize $z'$ by physical prediction similarity rather than arbitrary embedding geometry, training includes an observable-space multidimensional-scaling regularizer (\cref{app:arch}) paired with a $10\%$ live convex-mixture objective.
For each pair of generators $(i, j)$ sharing a channel $c$ and selection $S \in \{\mathrm{inclusive}, \mathrm{CC}\}$, this regularizer estimates their symmetrized observable-space Kullback--Leibler divergence
\begin{equation}
  D_{ij}^{(c,S)}
  = \frac{1}{2}\!\left[
    \mathbb{E}_{x \sim p_i^{(c,S)}}\!\left(\log \frac{p_i^{\mathrm{obs}}(x)}{p_j^{\mathrm{obs}}(x)}\right)
    + \mathbb{E}_{x \sim p_j^{(c,S)}}\!\left(\log \frac{p_j^{\mathrm{obs}}(x)}{p_i^{\mathrm{obs}}(x)}\right)
  \right],
  \label{eq:obs_kl}
\end{equation}
using only observable final-state tokens and kinematics. We exclude $p_C(s \mid c, z')$ so marginal beam-flux differences do not enter directly, though outer expectations remain weighted by each bank's incoming energy distribution unless paired on matched fluxes, and condition CC-only worlds via $\log P_C(\mathrm{CC} \mid s, c, z')$.
Scale-aligning all 18 channels onto a common metric $\bar{D}_{ij}$, a Huber-protected penalty
\begin{equation}
  \mathcal{L}_{\mathrm{MDS}}
  = \lambda_{\mathrm{MDS}}\,
    \frac{\sum_{(i,j)} w_{ij}\, \rho_\delta\!\bigl(\|z'_i - z'_j\|_2^2 / s_0 - \bar{D}_{ij}\bigr)}{\sum_{(i,j)} w_{ij}}
  \label{eq:obs_mds_loss}
\end{equation}
aligns squared Euclidean distances with $\bar{D}_{ij}$ (regularization and local Fisher-metric details in \cref{app:arch}).
Simultaneously, in $10\%$ of matched-channel batches, events are sampled from generator $A$ with probability $1-\alpha$ and $B$ with probability $\alpha$ ($\alpha \sim \mathrm{Beta}(0.5, 0.5)$) and evaluated at $z'_{\mathrm{mix}} = (1-\alpha)z'_A + \alpha z'_B$, so the conditional maximum-likelihood target at fixed $s$ equals $(1-\alpha)p_A + \alpha p_B$ on flux-matched banks (or the flux-weighted mixture otherwise).

\begin{figure}[htbp]
  \centering
  \includegraphics[width=0.82\linewidth]{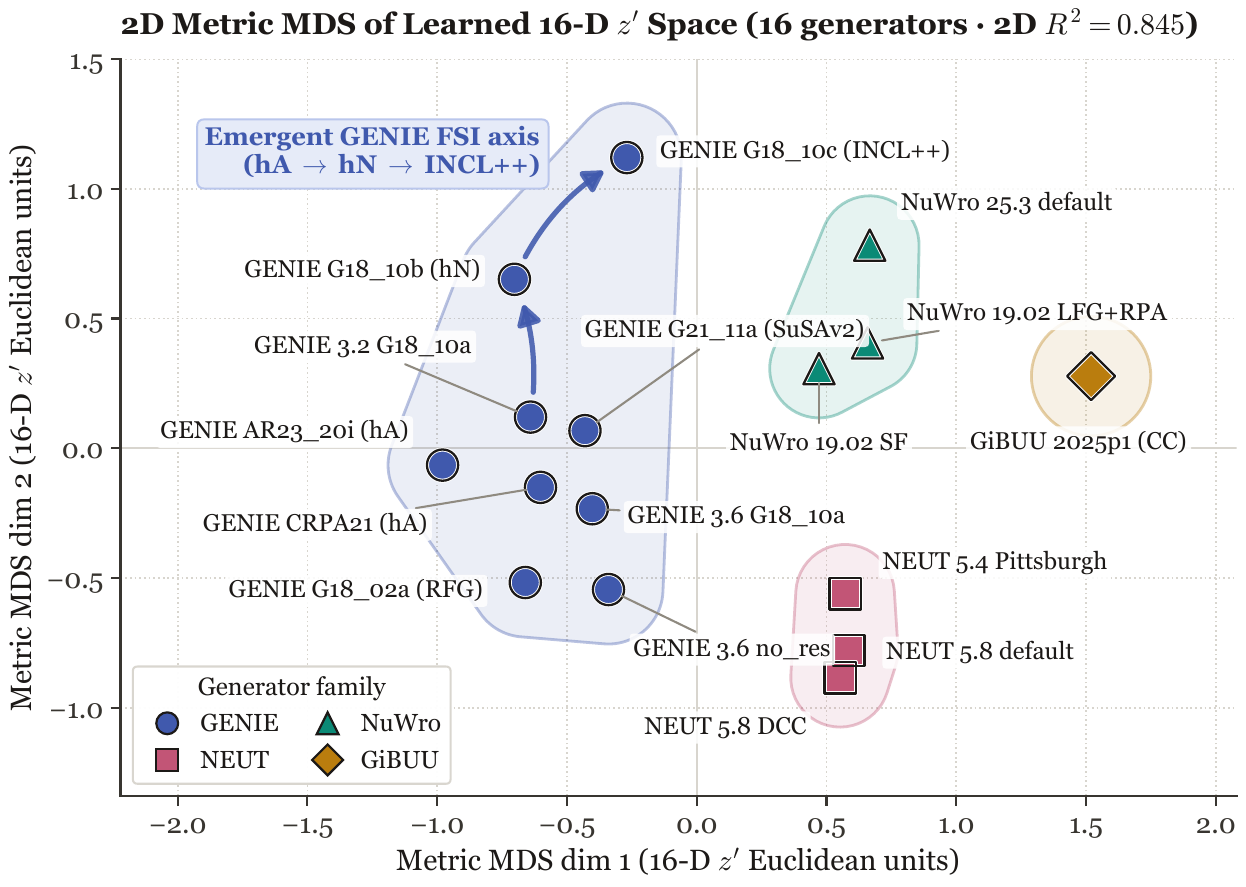}
  \caption{Two-dimensional metric MDS projection of the 16-D $z'$ manifold learned by \texttt{nutmeg-m2-50gev} ($R^2 = 0.845$). Driven by event likelihoods and observable-space multidimensional scaling (\cref{eq:obs_kl,eq:obs_mds_loss}), the embedding resolves the GENIE FSI progression (\texttt{hA} $\to$ \texttt{hN} $\to$ \texttt{INCL++}), separates nuclear models (\texttt{SuSAv2}, \texttt{CRPA21}, \texttt{RFG}, \texttt{SF}), and places \texttt{GENIE 3.6 G18\_10a} and \texttt{GENIE 3.2 G18\_10a} closely together.}
  \label{fig:zprime_mds}
\end{figure}

Although \cref{eq:zmap} gives each generator family a shared lookup offset $e_{\mathrm{gen}}(g)$, neither the observable-space regularizer nor our downstream structural prior (\cref{sec:uq_struct}) receives inter-family similarity labels.
In \texttt{nutmeg-m2-50gev}, all 16 models organize onto a hypersphere shell ($R_{\mathrm{shell}} \approx 6.3$; \cref{fig:zprime_mds}) whose squared distances track observable KL tightly ($r = 0.95$): within-family progressions (\texttt{hA} $\to$ \texttt{hN} $\to$ \texttt{INCL++}, \texttt{SuSAv2}/\texttt{CRPA21}/\texttt{RFG}) emerge purely from event likelihoods at identical $e_{\mathrm{gen}}(g)$, and pairwise distances reproduce across independent runs---including an independent $9\GeV$ run built on a disjoint generator roster excluding GiBUU.

\begin{figure}[htbp]
  \centering
  \includegraphics[width=0.95\linewidth]{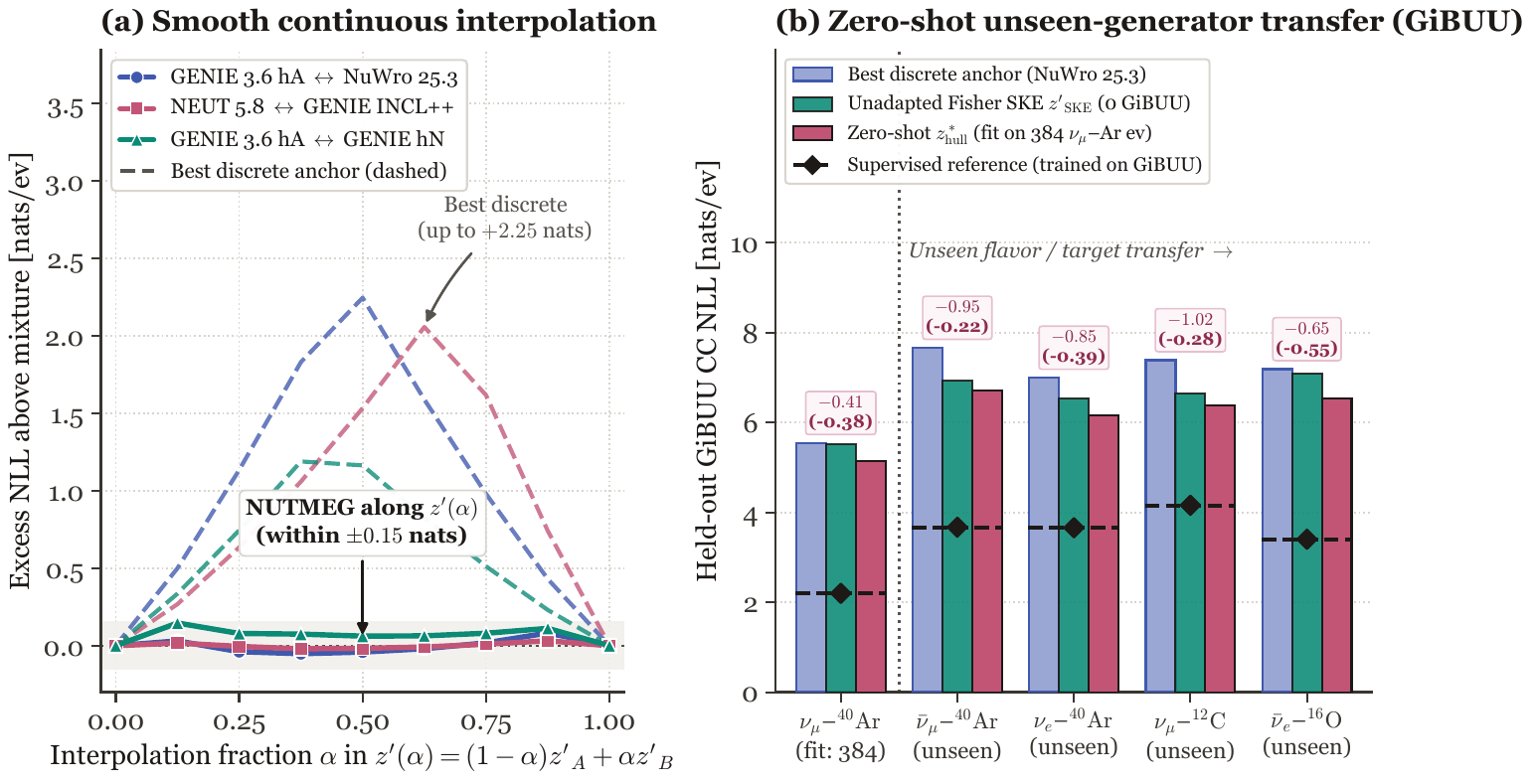}
  \caption{Smoothness and cross-channel transfer on the 16-D $z'$ manifold.
  \textbf{(a)} Non-negative excess NLL above the exact two-generator mixture $(1-\alpha)p_A + \alpha p_B$ along $z'(\alpha) = (1-\alpha)z'_A + \alpha z'_B$ for three generator pairs, staying within $0.15\text{ nats/event}$ (dashed curves: best discrete endpoint).
  \textbf{(b)} Zero-shot cross-channel transfer to unseen \texttt{GiBUU 2025p1} on a no-GiBUU checkpoint: fitting $z^*$ inside the hull on $384$ $\nu_\mu\text{--}^{40}\mathrm{Ar}$ events (rose) outperforms both the best discrete anchor on every channel (\texttt{NuWro 25.3}, indigo) and the zero-event Fisher-whitened SKE hull barycenter (teal) across all five channels (dashed diamonds: supervised GiBUU reference).}
  \label{fig:zprime_smoothness}
\end{figure}

The continuous interior is physically smooth (\cref{fig:zprime_smoothness}a): linear interpolation $z'(\alpha) = (1-\alpha)z'_A + \alpha z'_B$ tracks exact two-generator mixture likelihoods $\log[(1-\alpha)p_A + \alpha p_B]$ (evaluated on matched-flux reference draws) within $0.15\text{ nats/event}$ (non-negative excess NLL).
More striking is zero-shot cross-channel generalization to an unseen transport paradigm (\cref{fig:zprime_smoothness}b).
Even when starting from a checkpoint trained completely without \texttt{GiBUU} ($[0.2, 9.0)\GeV$, $21.5\mathrm{M}$ base architecture matching the supervised reference) with all network weights frozen, optimizing only the 16-D coordinate $z'$ inside the convex hull on just $384$ $\nu_\mu\text{--}^{40}\mathrm{Ar}$ \texttt{GiBUU} events transfers blindly to four unseen channels ($\bar{\nu}_\mu\text{--}^{40}\mathrm{Ar}$, $\nu_e\text{--}^{40}\mathrm{Ar}$, $\nu_\mu\text{--}^{12}\mathrm{C}$, and $\bar{\nu}_e\text{--}^{16}\mathrm{O}$), lowering full conditional CC NLL (\cref{eq:exact_loglik}) across all five channels (\cref{fig:zprime_smoothness}b).
While an unadapted uniform hull barycenter gives mixed performance ($7.13\text{ nats/ev}$ 5-channel mean vs.\ $6.96$ for \texttt{NuWro 25.3}, the best discrete training anchor on every channel individually) and an unadapted Fisher-whitened SKE barycenter lowers mean NLL to $6.55$ purely from mixture broadening, fitting $z^*_{\mathrm{hull}}$ on those $384$ $\nu_\mu\text{--}^{40}\mathrm{Ar}$ events improves \emph{every} channel further to $6.18\text{ nats/ev}$ ($0.41\text{--}1.02$ below \texttt{NuWro 25.3} and $0.22\text{--}0.55$ below SKE).
Because $z'$ is shared across projectiles and nuclear targets, locating an unseen model from a few hundred $\nu_\mu\text{--}^{40}\mathrm{Ar}$ events predicts its antineutrino, electron-neutrino, and light-nucleus exclusive final states automatically, confirming that the learned manifold captures transferable nuclear-scattering physics rather than channel-specific lookup tables.

\subsection{The 112-D observable-agnostic tangent space and physics-directed manipulation}
\label{sec:latent_manipulation}
The 16-D $z'$ space alone cannot represent every physically relevant deformation: because discrete training generators vary primary-vertex and final-state interaction models simultaneously, 16-D $z'$ entangles lepton and hadron physics while missing localized kinematic shifts (such as moving a quasielastic peak independently of final-state rescattering).
Conversely, optimizing directly across all $21.5\mathrm{M}$ network weights makes analytic Fisher inversion and portable pure-CPU uncertainty propagation intractable, motivating an intermediate, physics-expressive tangent basis.

We bridge this gap with a 112-dimensional universal tangent basis ($16\,z' + 32\,C + 64\,K$) built largely without hand-coded kinematic formulas (no explicit $\omega, q_3, W$, or $\delta p_T$ definitions).
On the fit half of a reference bank ($\nu_\mu\text{--}^{40}\mathrm{Ar}$ under the DUNE/BNB-broadband flux; protocol in \cref{app:arch}), we assemble $128$ generic probes $\{\phi_k(x)\}$: $48$ PCA modes of lab histograms, $56$ topology-stratified raw quantile cells in $(E_\nu, p_\ell, \cos\theta_\ell)$ and $(E_\nu, E_{\mathrm{avail}})$ (where $E_{\mathrm{avail}}$ is the neutron-insensitive visible hadronic energy), and $24$ multi-scale random Fourier features on charged and neutral final-state four-momenta.
From the parameter gradients $v_k = \nabla_\theta \mathbb{E}_{p_\theta}[\phi_k(x)]$ and directional scores $s_k(x) = v_k^\top \nabla_\theta \log p_\theta(x)$, we construct the $128\times 128$ dual Fisher Gram matrix $G_{kl} = \mathbb{E}_{p_\theta}[s_k(x) s_l(x)]$. We diagonalize $G_{kl}$ separately in $C$ and $K$, orthogonalize against $z'$, and Fisher-whiten the resulting parameter directions into a basis matrix $V \in \mathbb{R}^{\dim(\theta)\times 112}$ with orthonormal score vector $\psi(x) = V^\top \nabla_\theta \log p_\theta(x) \in \mathbb{R}^{112}$ ($\mathbb{E}[\psi]=0$, $\mathbb{E}[\psi\psi^\top]=I_{112}$) calibrated on that $\nu_\mu\text{--}^{40}\mathrm{Ar}$ reference distribution.
Here the composition block covers the shared composition trunk, whereas independent cross-section spline parameters lie outside $\psi(x)$ and enter total rates via linearized cross-section projections combined with a 5-knot spline model (\cref{app:arch}). Target- or lepton-specific parameters absent on $\nu_\mu\text{--}^{40}\mathrm{Ar}$ leave cross-channel deformations supported by $16\,z'$ and the shared trunk.
To first order, any tangent shift $\Delta\alpha \in \mathbb{R}^{112}$ (weight update $\Delta\theta = V\Delta\alpha$) perturbs log-likelihoods and arbitrary expectations $G(x)$ linearly:
\begin{equation}
  \log p_{\theta + \Delta\theta}(x) - \log p_\theta(x) \approx \Delta\alpha^\top \psi(x),
  \qquad
  \Delta\mathbb{E}[G] \approx \mathrm{Cov}_{p_\theta}\!\bigl(G(x), \psi(x)\bigr)\,\Delta\alpha,
  \label{eq:tangent_linearization}
\end{equation}
where a ``$1\sigma$'' displacement corresponds to a unit Fisher--Rao step (\cref{app:math}).

To quantify whether a tangent basis resolves a localized kinematic feature rather than being blind to it, we measure its \emph{peak sensitivity} ($\MeV/\sigma$): how far a unit Fisher-distance step within the basis can shift a physical peak position.
A basis built solely from flux-integrated lab histograms smears the narrow quasielastic ridge over the incoming neutrino spectrum, limiting quasielastic $(\omega, q_3)$ peak sensitivity to $16.3\MeV/\sigma$.
Because $(p_\ell, \cos\theta_\ell)$ is bijective with $(\omega, q_3)$ at fixed $E_\nu$, conditioning raw quantile cells on $E_\nu$ doubles quasielastic peak sensitivity to $32.6\MeV/\sigma$ without hard-coding $(\omega, q_3)$ formulas.
Compared against a hand-coded physics oracle (a benchmark basis explicitly constructed from analytic formulas for $(\omega, q_3, W, \delta p_T)$), our observable-agnostic 112-D basis recovers $94\%$ of the oracle's sensitivity on the $\Delta(1232)$ peak and surpasses it by $+39\%$ on an un-programmed observable ($\mathrm{CC}1\pi$ inelasticity).

\begin{figure}[htbp]
  \centering
  \includegraphics[width=0.92\linewidth]{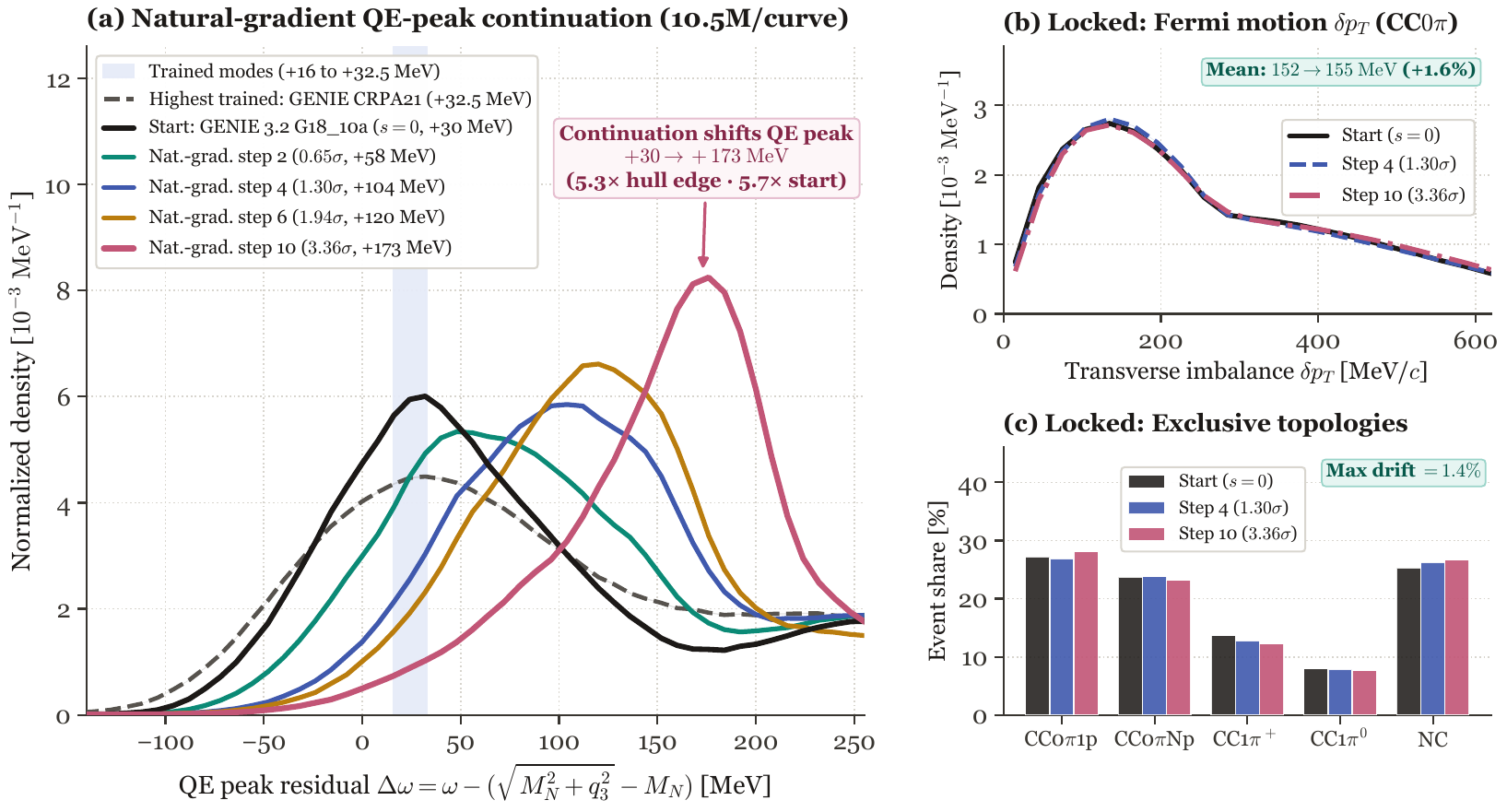}
  \caption{Constrained Fisher--Rao natural-gradient continuation in the 112-D tangent space ($\nu_\mu\text{--}^{40}\mathrm{Ar}$, $E_\nu = 1.0\GeV$, $10.5\mathrm{M}$ fresh unweighted draws/curve, $>99.9999\%$ valid).
  \textbf{(a)} Quasielastic peak residual $\Delta\omega$ stepped from \texttt{GENIE 3.2 G18\_10a} ($+30.5\MeV$) to $+173\MeV$ as an extreme mathematical stress test ($5.3\times$ past the $+32.5\MeV$ upper end of the $+16$ to $+32.5\MeV$ training range).
  \textbf{(b, c)} Locked $\mathrm{CC}0\pi$ $\delta p_T$ (mean within $+1.6\%$) and topology shares (within $1.4\%$).}
  \label{fig:qe_geodesic}
\end{figure}

\begin{figure}[htbp]
  \centering
  \includegraphics[width=1.0\linewidth]{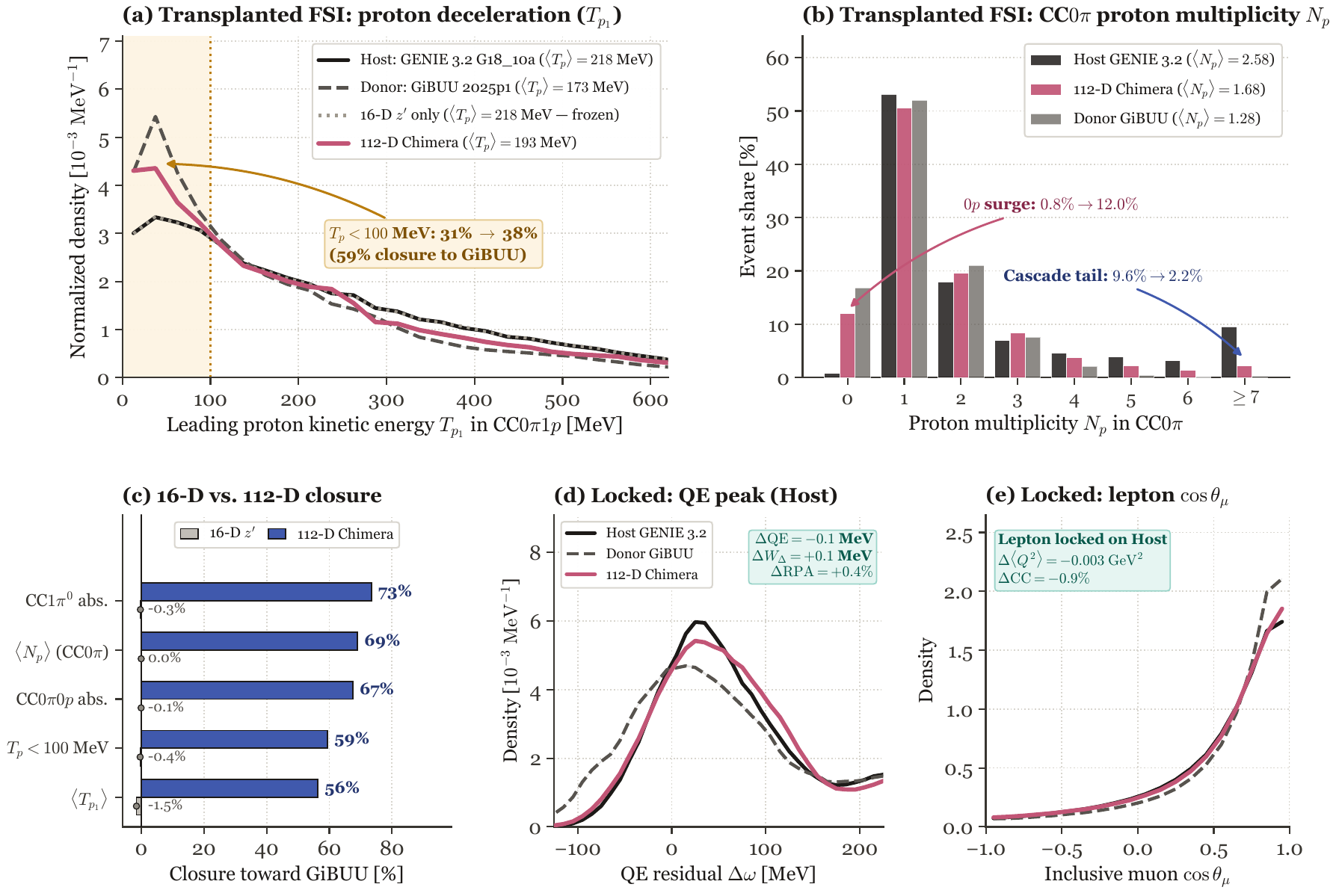}
  \caption{Modular ``Chimera'' observable-level surgery in the 112-D tangent space ($\nu_\mu\text{--}^{40}\mathrm{Ar}$, $E_\nu = 1.0\GeV$, $2.62\mathrm{M}$ draws/curve, $100\%$ valid), transplanting FSI-sensitive observable signatures from \texttt{GiBUU 2025p1} onto host \texttt{GENIE 3.2 G18\_10a}.
  \textbf{(a, b)} Leading-proton kinetic energy $T_{p_1}$ ($T_p < 100\MeV$ closure $59\%$) and $\mathrm{CC}0\pi$ proton multiplicity $N_p$ ($0p$ surge and $\ge 7p$ suppression).
  \textbf{(c)} Closure scorecard ($56\text{--}73\%$ in 112-D vs.\ stalled 16-D $z'$).
  \textbf{(d, e)} Locked host primary-vertex ($\Delta\omega$) and lepton ($\cos\theta_\mu$) invariants.}
  \label{fig:chimera_surgery}
\end{figure}

Together, closed-form likelihoods and the Fisher--Rao metric in this 112-D basis enable two controlled manipulations unavailable in conventional MC codes. In both tests, we steer selected target observables while holding a separate set of control observables fixed (\emph{locked}) at their starting values by enforcing $\Delta\mathbb{E}[G] \approx 0$ via \cref{eq:tangent_linearization}:
\begin{enumerate}
  \item \textbf{Riemannian natural-gradient continuation (\cref{fig:qe_geodesic}):} We freeze the $32$ $C$-weight tangent modes and step inside the $16\,z' + 64\,K$ subspace along directions Fisher-orthogonal to our locked control observables ($\delta p_T$, low-$Q^2$ RPA, and topology shares), refreshing the whitened Fisher metric and applying a deadzoned Gauss--Newton corrector at each step to prevent drift (\cref{app:arch}). This continuation shifts the quasielastic peak residual $\Delta\omega = \omega - (\sqrt{M_N^2 + q_3^2} - M_N)$ from \texttt{GENIE 3.2 G18\_10a} ($+30.5\MeV$) to $+173\MeV$ at Step~10 ($3.36\sigma$; halting at Step~11, cumulative Fisher--Rao path length $s_{\mathrm{cum}} = 3.81\sigma$), an extreme mathematical stress test $5.3\times$ past the $+32.5\MeV$ upper end of the training hull ($5.7\times$ above start, well above physical nuclear removal energies of $\sim 20\text{--}50\MeV$). Across $10.5\mathrm{M}$ fresh unweighted draws per curve, $>99.9999\%$ remain valid while $\delta p_T$ drifts by $+1.6\%$ and topology shares stay within $1.4\%$.
  \item \textbf{Modular ``Chimera'' observable-level surgery (\cref{fig:chimera_surgery}):} Minimizing Fisher--Rao distance to match $12$ FSI-sensitive target observables from donor \texttt{GiBUU 2025p1} while locking $17$ primary-vertex and inclusive lepton observables to host \texttt{GENIE 3.2 G18\_10a} (holding the quasielastic peak position within $-0.1\MeV$, the $\Delta(1232)$ peak position within $+0.1\MeV$, and the low-$Q^2$ fraction within $+0.4\%$, while preserving inclusive $\cos\theta_\mu$ and $\langle Q^2\rangle$) transplants FSI-sensitive observable signatures at $100\%$ validity ($2.62\mathrm{M}$ draws/curve). Whereas entangled 16-D $z'$ stalls under these host locks, the 112-D basis closes $56\text{--}73\%$ of the gap across the explicitly targeted proton-deceleration ($T_p < 100\MeV$: $31.3\% \to 38.4\%$ vs.\ $43.2\%$, $59\%$ closure) and multiplicity observables, while coherently moving five additional FSI observables that were \emph{never included in the optimization} (such as $\mathrm{CC}0\pi 1p$ missing energy $95\%$ closure, $\mathrm{CC}0\pi$ available energy $44\%$, $\mathrm{CC}1\pi$ $\langle\cos\theta_\pi\rangle$ $65\%$, $\delta p_T$ bulk width $98\%$, and $\mathrm{CC}1\pi^+$ share $109\%$).

  Because \nutmeg{} models exclusive final states directly rather than running an internal cascade, Chimera surgery acts directly on observable final-state signatures without a microscopic handle on unobserved internal transport. This is both a feature (enabling clean hybrid stress tests and data fits decoupled from one cascade code) and a limitation, as matching selected observables does not guarantee microscopic transport consistency everywhere.
\end{enumerate}

%% file: sections/04_uncertainty_quantification.tex
\section{Unified Experimental and Physics-Modeling Uncertainty Quantification}
\label{sec:uq}

\subsection{Why experimental tuning requires both data and structural uncertainties}
\label{sec:uq_motivation}
\begin{figure}[htbp]
  \centering
  \includegraphics[width=0.98\linewidth]{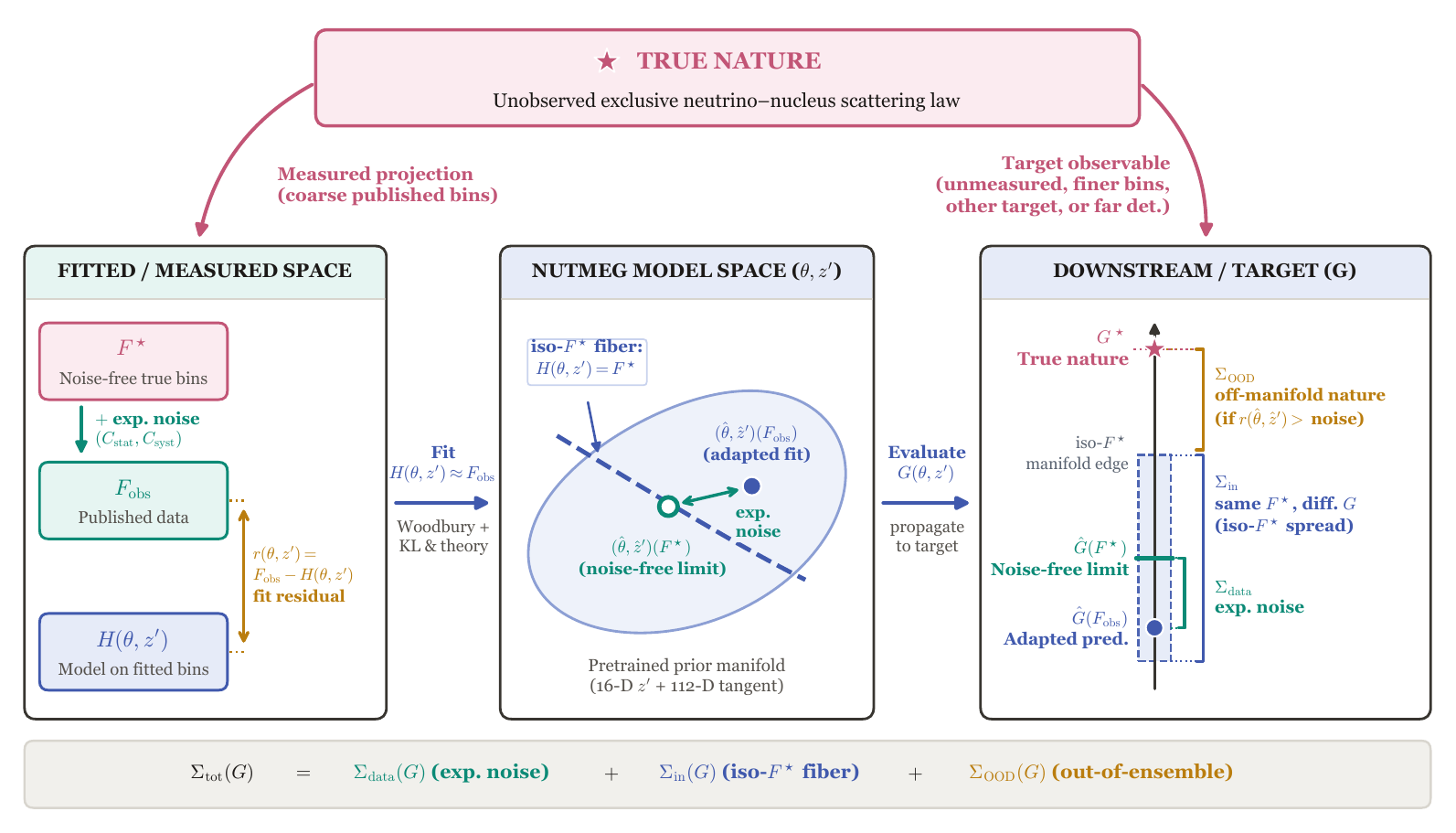}
  \caption{Conceptual map of fitted versus downstream observables and the three-term uncertainty decomposition (\cref{eq:uq_decomp}). True nature projects onto both the published measurement bins $F^\star$ (observed as noisy data $F_{\mathrm{obs}}$ with covariances $C_{\mathrm{stat}}, C_{\mathrm{syst}}$) and any downstream target observable $G^\star$ (an unmeasured channel, finer binning, different nucleus, or far-detector spectrum). Fitting \nutmeg{}'s fitted-bin prediction $H(\theta, z')$ to $F_{\mathrm{obs}}$ shifts the adapted state $(\hat{\theta}, \hat{z}')(F_{\mathrm{obs}})$ away from the noise-free limit $(\hat{\theta}, \hat{z}')(F^\star)$ ($\Sigma_{\mathrm{data}}$), while the iso-$F^\star$ fiber of models satisfying $H(\theta, z') = F^\star$ spans the irreducible in-ensemble spread on $G$ ($\Sigma_{\mathrm{in}}$) and statistically significant post-fit residuals activate $\Sigma_{\mathrm{OOD}}$ when nature lies off the pretrained manifold.}
  \label{fig:uq_hg_concept}
\end{figure}

When an event generator is tuned to an experimental measurement and then used to predict an unmeasured observable or a far detector, three distinct sources of error enter: how much the fit fluctuates under experimental noise ($\Sigma_{\mathrm{data}}$), how much equally data-consistent physical models disagree on unmeasured final states ($\Sigma_{\mathrm{in}}$), and whether nature itself lies outside the entire training ensemble ($\Sigma_{\mathrm{OOD}}$).
Even a high-precision fit can be tightly constrained on visible leptons yet incur a significant bias on unmeasured observables such as the $\mathrm{CC}0\pi\,\ge\!1n$ neutron fraction, collapsing data-only coverage.
Formally, for network weights $\theta$ and latent model coordinate $z'$, let $H(\theta, z')$ denote the generator's prediction for the \emph{fitted} cross-section bins matching published measurements $(F_{\mathrm{obs}}, C_{\mathrm{stat}}, C_{\mathrm{syst}})$ (with noise-free expectation $F^\star$ and statistical and systematic covariances $C_{\mathrm{stat}}, C_{\mathrm{syst}}$), and let $G(\theta, z')$ denote any \emph{downstream} observable vector to be predicted afterward (such as an unmeasured hadronic channel, a different nuclear target, a finer binning of an observable already in $F/H$, or a far-detector spectrum). Adapting a flexible generator so that $H(\theta, z')$ matches $F_{\mathrm{obs}}$ is an ill-posed inverse problem.
Define the \emph{noise-free limit} as the deterministic model $(\hat{\theta}, \hat{z}')(F^\star)$ and downstream prediction $\hat{G}(F^\star)$ to which the experimental adaptation fit would converge under infinite statistics and zero systematic noise ($F_{\mathrm{obs}} = F^\star$).
Even in this noise-free limit, infinitely many distinct exclusive final-state distributions (differing in unmeasured neutrons, low-momentum protons, $\pi^0$s, or energy migration) project onto the same coarse histogram $F^\star$, and true nature $G^\star$ can lie outside the convex hull of all training models (\cref{sec:intro_why_struggle}; illustrated in \cref{fig:uq_hg_concept}).

\begin{figure}[htbp]
  \centering
  \includegraphics[width=0.93\linewidth]{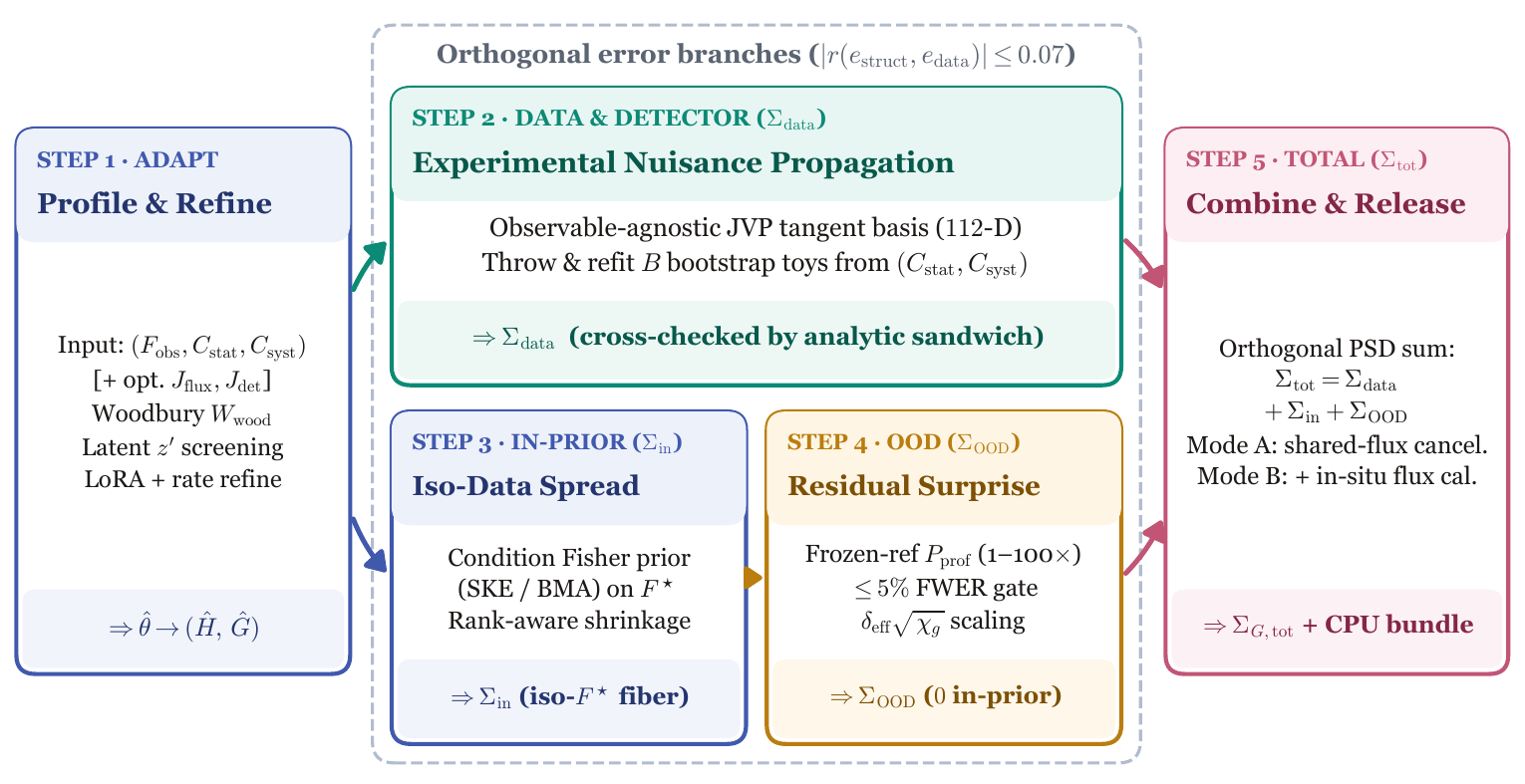}
  \caption{Five-step \nutmeg{} uncertainty pipeline mapping published cross sections $(F_{\mathrm{obs}}, C_{\mathrm{stat}}, C_{\mathrm{syst}})$ to an adapted model $(\hat{\theta}, \hat{z}')$ and PSD covariance $\Sigma_{\mathrm{tot}} = \Sigma_{\mathrm{data}} + \Sigma_{\mathrm{in}} + \Sigma_{\mathrm{OOD}}$: (1) Woodbury nuisance profiling and hierarchical adaptation, (2) tangent bootstrap and Gauss--Newton sandwich $\Sigma_{\mathrm{data}}$, (3) Fisher-geometry iso-$F^\star$ $\Sigma_{\mathrm{in}}$ with rank-aware shrinkage, (4) exposure-invariant frozen-reference $\Sigma_{\mathrm{OOD}}$, and (5) pure-CPU uncertainty release.}
  \label{fig:uq_pipeline}
\end{figure}

To propagate honest uncertainties to any downstream observable vector $G$, \nutmeg{} decomposes total predictive covariance into orthogonal experimental (data) and physics-modeling (structural) layers, splitting the structural layer into in-ensemble and out-of-ensemble parts:
\begin{equation}
  \Sigma_{\mathrm{tot}}(G)
  = \Sigma_{\mathrm{data}}(G) + \Sigma_{\mathrm{struct}}(G)
  = \Sigma_{\mathrm{data}}(G) + \Sigma_{\mathrm{in}}(G) + \Sigma_{\mathrm{OOD}}(G),
  \label{eq:uq_decomp}
\end{equation}
with scalar errors $\sigma_{\mathrm{tot}}(g) = \sqrt{\sigma_{\mathrm{data}}^2(g) + \sigma_{\mathrm{in}}^2(g) + \sigma_{\mathrm{OOD}}^2(g)}$:
\begin{itemize}
  \item \textbf{Experimental (data) uncertainty ($\Sigma_{\mathrm{data}}$):} Noise-induced fluctuation of the adapted prediction $\hat{G}(F_{\mathrm{obs}})$ around the noise-free limit $\hat{G}(F^\star)$ under experimental statistical, beam-flux, and detector systematic uncertainties.
  \item \textbf{In-ensemble physics-modeling uncertainty ($\Sigma_{\mathrm{in}}$):} Irreducible model-form offset between $\hat{G}(F^\star)$ and true nature $G^\star$ among all in-prior models matching the visible data $F^\star$ identically while differing on unmeasured observables $G$ (geometrically, the \emph{iso-$F^\star$ fiber}).
  \item \textbf{Out-of-ensemble (OOD) physics-modeling uncertainty ($\Sigma_{\mathrm{OOD}}$):} Extra discrepancy variance triggered only when observed data depart statistically from the entire training ensemble, guarding against shared blind spots with zero in-prior bloat.
\end{itemize}
Omitting $\Sigma_{\mathrm{struct}}$ collapses nominal $90\%$ experimental-only coverage down to $5\text{--}54\%$ under realistic nuclear-model mismatch (\Cref{fig:uq_data_loop}).
\Cref{fig:uq_pipeline} summarizes the five-step pipeline producing an adapted generator and positive-semidefinite (PSD) total covariance $\Sigma_{\mathrm{tot}}(G)$.

\subsection{Model adaptation and Woodbury nuisance profiling}
\label{sec:uq_data}
Experimental adaptation starts from the pretrained foundation weights $\theta_0$ and optimizes the adaptable state $(\theta, z')$ in two stages so that the predicted histogram on the fitted bins, $H(\theta, z')$, matches the published data $F_{\mathrm{obs}}$:
\begin{itemize}
  \item \textbf{Stage~1 (latent-space screening):} Holding the network weights fixed at $\theta_0$, we optimize the $16$-D latent coordinate $z'$ (plus the rate spline when needed) from multi-family generator coordinates and their spherical Bayesian model averaging (BMA) barycenter to select the best in-manifold anchor $z'_0$, defining the anchor state $(\theta_0, z'_0)$.
  \item \textbf{Stage~2 (network-weight refinement):} Starting from $(\theta_0, z'_0)$, we jointly optimize either Low-Rank Adaptation (LoRA)~\cite{Hu:2022_LoRA} adapters ($688\mathrm{k}$ parameters, $3.2\%$) or full network weights $\theta$ together with $z'$ to obtain the final adapted generator $(\hat{\theta}, \hat{z}')$, allowing the model to lift off the pretrained $z'$ manifold when data require it.
\end{itemize}
At every candidate state $(\theta, z')$ along either stage, $H(\theta, z')$ is the histogram predicted on the published bins by that candidate \nutmeg{} model.

Evaluating and differentiating $H(\theta, z')$ against published binned histograms requires neither differentiating through discrete selection cuts nor resampling events at every optimization step.
Instead, \nutmeg{} generates a fixed reference event bank $\{x_i\}$ at the anchor $(\theta_0, z'_0)$, applies the published kinematic cuts and binning once, and reweights each event using its closed-form conditional likelihood $\log p_\theta(x_i \mid E_{\nu,i}, c, z')$ (\cref{eq:exact_loglik}) and total cross section $\sigma_{\mathrm{tot}}(E_{\nu,i} \mid c, z'; \theta)$ via $w_i(\theta, z') = \bigl[\sigma_{\mathrm{tot}}(E_{\nu,i} \mid c, z'; \theta) / \sigma_{\mathrm{tot}}(E_{\nu,i} \mid c, z'_0; \theta_0)\bigr]\,\exp\bigl(\log p_\theta(x_i \mid E_{\nu,i}, c, z') - \log p_{\theta_0}(x_i \mid E_{\nu,i}, c, z'_0)\bigr)$.
This makes $H(\theta, z')$ smoothly differentiable with respect to $(\theta, z')$, refreshing the reference bank whenever the event-reweighting effective sample size ($\mathrm{ESS}$) drops.

For any candidate state $(\theta, z')$ evaluated during optimization, comparing $H(\theta, z')$ against the measurement defines its residual vector $r(\theta, z') = F_{\mathrm{obs}} - H(\theta, z')$, which is minimized across the fit from $(\theta_0, z'_0)$ to yield the post-fit residual $r(\hat{\theta}, \hat{z}')$.
Published neutrino cross-section releases carry correlated experimental systematics (beam flux, detector response, background subtraction, and unfolding) that can be represented by standardized Gaussian nuisance parameters $\nu \sim \mathcal{N}(0, I)$ shifting the expected bins linearly through a response Jacobian $J_{\mathrm{aug}}$ on top of a baseline covariance $C_{\mathrm{base}}$, i.e.\ $F_{\mathrm{obs}} \approx H(\theta, z') + J_{\mathrm{aug}}\nu + \varepsilon_{\mathrm{base}}$ with $\varepsilon_{\mathrm{base}} \sim \mathcal{N}(0, C_{\mathrm{base}})$.
Here $C_{\mathrm{base}}$ holds the experimental statistical covariance $C_{\mathrm{stat}}$, regularized for finite-MC-bank variance and augmented by any small unmodeled diagonal remainder so that $C_{\mathrm{base}}$ remains full-rank and well-conditioned.
Because experiments publish uncertainties in different formats, \nutmeg{} constructs $(C_{\mathrm{base}}, J_{\mathrm{aug}})$ from whichever release mode is supplied:
\begin{itemize}
  \item \textbf{Explicit response templates ($J_{\mathrm{det}}, C_{\mathrm{stat}}$):} When detector or flux response Jacobians $J_{\mathrm{det}}$ are provided, $\nu$ are those physical systematic pulls directly. When paired detector throws $\{(\nu_i, R_{\mathrm{det}}(\nu_i))\}$ are also available, \nutmeg{} estimates the nonlinear residual covariance $\mathrm{Cov}(R_{\mathrm{det}}(\nu) - J_{\mathrm{det}}\nu)$ (capturing finite-amplitude threshold or smearing nonlinearity), appends its top four eigenvectors $J_{\mathrm{nl4}}$ to form $J_{\mathrm{aug}} = [J_{\mathrm{det}}, J_{\mathrm{nl4}}]$, and folds the non-negative diagonal remainder $D_{\mathrm{rem}}$ into $C_{\mathrm{base}} = C_{\mathrm{stat}} + D_{\mathrm{rem}}$.\footnote{If an experiment publishes only a linear template matrix $J_{\mathrm{det}}$ without paired throws, no nonlinear residual covariance can be estimated; \nutmeg{} then sets $J_{\mathrm{aug}} = J_{\mathrm{det}}$ and keeps $C_{\mathrm{base}} = C_{\mathrm{stat}}$ (plus MC-bank variance regularization).}
  \item \textbf{Opaque separated covariances ($C_{\mathrm{stat}}, C_{\mathrm{syst}}$) or uncertainty universes:} When experiments publish separated $(C_{\mathrm{stat}}, C_{\mathrm{syst}})$ matrices without nuisance templates (or multisim uncertainty universes, which directly define $C_{\mathrm{syst}}$), eigendecomposing $C_{\mathrm{syst}}$ yields effective orthogonal nuisance modes $J_{\mathrm{aug}} = J_{\mathrm{eff}}$ capturing $99\%$ of systematic variance, while folding the remaining non-negative diagonal variance $D_{\mathrm{rem}}$ into $C_{\mathrm{base}} = C_{\mathrm{stat}} + D_{\mathrm{rem}}$.
  \item \textbf{Single total covariance ($C_{\mathrm{tot}}$):} When only a single combined covariance $C_{\mathrm{tot}}$ is supplied, Kaiser-criterion Iterative Principal Factor Analysis (IPFA) decomposes $C_{\mathrm{tot}}$ into effective correlated nuisance modes $J_{\mathrm{aug}}$ and an uncorrelated residual baseline $C_{\mathrm{base}}$.
\end{itemize}
In all three modes, profiling the joint $(\theta, z', \nu)$ objective analytically over $\nu$ at fixed $(\theta, z')$ via the Woodbury identity (\cref{eq:woodbury}) eliminates the nuisance parameters in closed form, yielding the profiled precision matrix $W_{\mathrm{wood}} = (C_{\mathrm{base}} + J_{\mathrm{aug}} J_{\mathrm{aug}}^\top)^{-1}$ and data objective $r(\theta, z')^\top W_{\mathrm{wood}} r(\theta, z')$ without inflating parameter dimension.
For same-beamline transfers, partitioning $J_{\mathrm{aug}} = [J_{\mathrm{flux}}, J_{\mathrm{det}}]$ yields a manifest-PSD transfer covariance supporting both standalone generator evaluation (Mode~A, canceling shared flux variance) and in-situ flux calibration (Mode~B).

Damped natural-gradient Gauss--Newton updates then minimize $r(\theta, z')^\top W_{\mathrm{wood}} r(\theta, z')$ (regularized by soft scattering-theory guardrails and Kullback--Leibler anchoring to $(\theta_0, z'_0)$) while auditing each update on a disjoint $8{,}192$-event bank to obtain the central adapted generator $(\hat{\theta}, \hat{z}')$ and downstream prediction $\hat{G}(F_{\mathrm{obs}}) = G(\hat{\theta}, \hat{z}')$.

\subsection{Experimental-noise propagation (\texorpdfstring{$\Sigma_{\mathrm{data}}$}{Sigma\_data})}
\label{sec:uq_sigma_data}
While \cref{sec:uq_data} determines the central adapted model $(\hat{\theta}, \hat{z}')$, repeating the same experiment with different statistical fluctuations and systematic pulls would shift $F_{\mathrm{obs}}$ around its noise-free expectation $F^\star$ and pull the fitted parameters accordingly.
\nutmeg{} propagates the full measurement covariance $C_{\mathrm{tot}} = C_{\mathrm{base}} + J_{\mathrm{aug}} J_{\mathrm{aug}}^\top$ into $\Sigma_{\mathrm{data}}(G)$ on any downstream observable $G$ using the exact same Woodbury-profiled solver as \cref{sec:uq_data}.
Specifically, we draw $100$ noisy pseudo-datasets from $C_{\mathrm{tot}}$, refit the $112$-D tangent parameters to each toy with the Woodbury-profiled Gauss--Newton solver ($<1.5\text{ s}$/toy on CPU), and evaluate the empirical covariance (and signed intervals) of the resulting predictions for $G$, cross-checked against the closed-form Gauss--Newton sandwich $\Sigma_{\mathrm{data}}(G) = J_G K_{\mathrm{GN}} C_{\mathrm{tot}} K_{\mathrm{GN}}^\top J_G^\top$ (\cref{eq:gn_sandwich}), where $K_{\mathrm{GN}} = (J_H^\top W_{\mathrm{wood}} J_H + R_\theta)^{-1} J_H^\top W_{\mathrm{wood}}$ (\cref{eq:gn_gain}) is the linearized Gauss--Newton gain mapping small data shifts $\delta F$ to fitted tangent-parameter shifts $\Delta\hat{\alpha} = K_{\mathrm{GN}}\,\delta F$, and $J_H = \partial H / \partial\alpha$ and $J_G = \partial G / \partial\alpha$ are the tangent-space Jacobians of the fitted and downstream observables.

\begin{figure}[htbp]
  \centering
  \includegraphics[width=0.92\linewidth]{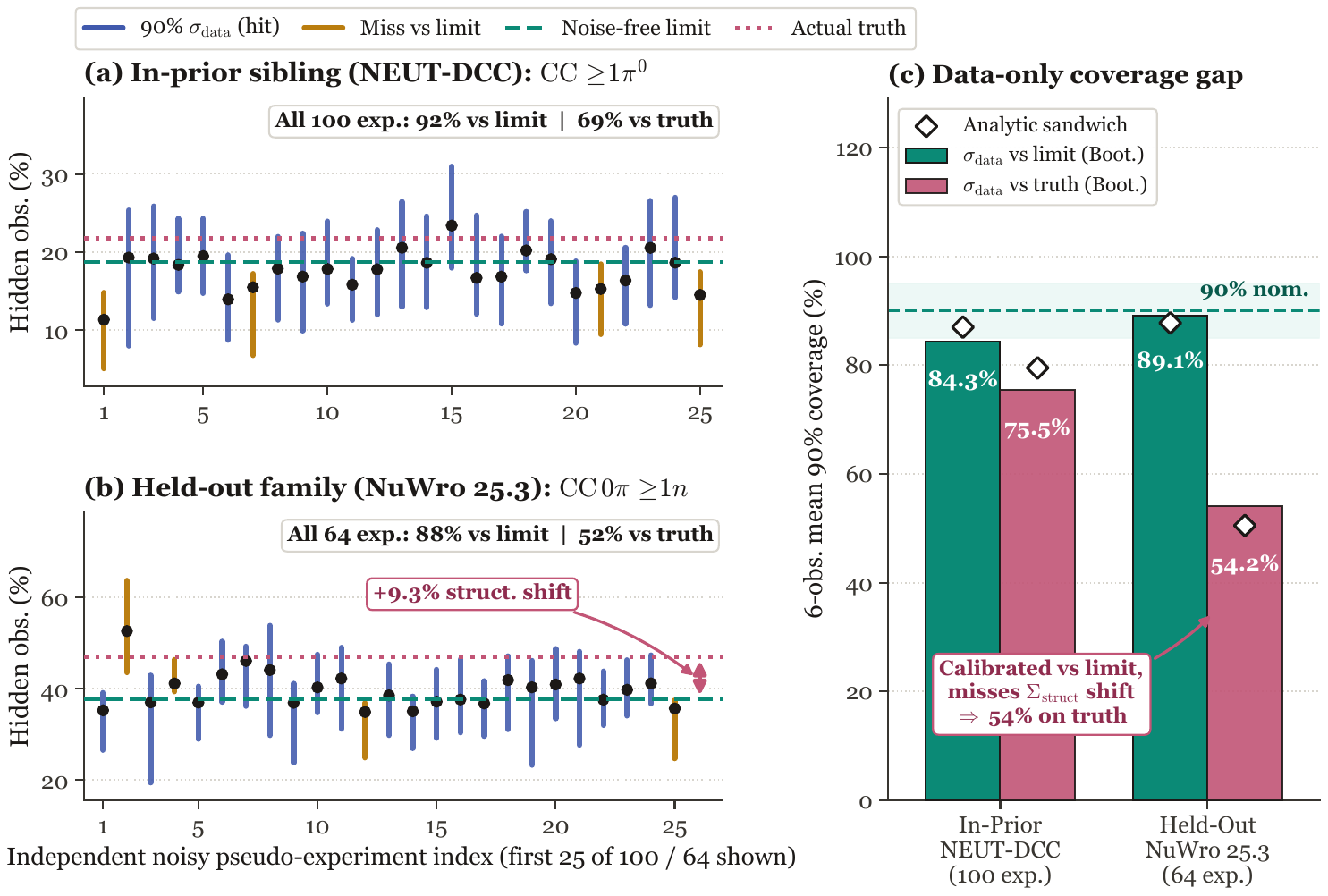}
  \caption{Repeated-experiment validation of $\Sigma_{\mathrm{data}}$ under MicroBooNE Woodbury-profiled covariances.
  \textbf{(a, b)} First 25 noisy pseudo-experiment $90\%$ intervals (indigo covering dashed noise-free limit, amber missing) for unmeasured $\mathrm{CC}\,\ge\!1\pi^0$ on in-prior sibling \texttt{NEUT-DCC} and $\mathrm{CC}0\pi\,\ge\!1n$ on held-out \texttt{NuWro 25.3} ($+9.3\%$ structural offset to dotted truth).
  \textbf{(c)} Mean $90\%$ coverage across six hidden observables (bootstrap bars vs.\ analytic sandwich diamonds): calibrated against the noise-free limit ($84\text{--}89\%$) in both cases, but dropping to $54\%$ against held-out truth without $\Sigma_{\mathrm{struct}}$.}
  \label{fig:uq_data_loop}
\end{figure}

\Cref{fig:uq_data_loop} validates $\Sigma_{\mathrm{data}}$ on noisy realizations of an in-prior sibling (\texttt{NEUT-DCC}) and a held-out family (\texttt{NuWro 25.3}): both bootstrap and sandwich hit nominal $84\text{--}89\%$ ($90\%$ target) coverage of the noise-free limit, while exposing the $+9.3\%$ offset on unseen $\mathrm{CC}0\pi\,\ge\!1n$ neutrons that drops experimental-only truth coverage to $54\%$ and necessitates $\Sigma_{\mathrm{struct}}$.

\subsection{In-ensemble physics-modeling uncertainty (\texorpdfstring{$\Sigma_{\mathrm{in}}$}{Sigma\_in}) and Fisher priors}
\label{sec:uq_struct}
Even in the noise-free limit, distinct physical models inside \nutmeg{}'s prior manifold can reproduce the fitted cross-section bins $F^\star$ identically while predicting different unmeasured observables $G$.
To cover this irreducible model-form ambiguity along the iso-$F^\star$ fiber, \nutmeg{} constructs and propagates $\Sigma_{\mathrm{in}}(G)$ in three steps:
\begin{enumerate}
  \item \textbf{Full-rank tangent-space prior ($\Sigma_{\mathrm{prior}}$):} Working in the $112$-D tangent space expanded around the adapted central checkpoint $(\hat{\theta}, \hat{z}')$ (origin $\alpha = 0$), each training generator $i$ sits at its learned latent displacement $\alpha_i \in \mathbb{R}^{112}$ inside the $16$-D $z'$ subspace. We represent the prior over plausible physical models as a weighted Gaussian mixture $\sum_i w_i\,\mathcal{N}(\alpha_i, \Sigma_{\mathrm{local}})$ centered at the individual training generators $\alpha_i$ (not solely at the fitted central value). Here $\Sigma_{\mathrm{local}}$ is a shared intra-model covariance composed of a GENIE-dial-informed correlation block and an isotropic smoothing term in $z'$ (both trace-matched to the empirical inter-generator spread), plus a small isotropic floor across the $96$ fine composition and kinematic ($C, K$) tangent directions (\cref{app:math}). Combining the weighted between-generator spread of the $\alpha_i$ with this shared within-model covariance $\Sigma_{\mathrm{local}}$ yields a strictly full-rank, translation-invariant prior covariance $\Sigma_{\mathrm{prior}}$ in $\mathbb{R}^{112}$.
  \item \textbf{Iso-$F^\star$ projection onto unconstrained directions:} A tangent perturbation $\Delta\alpha$ shifts the fitted bins by $J_H \Delta\alpha$ (with $J_H = \partial H / \partial\alpha$), of which the Gauss--Newton fit absorbs $K_{\mathrm{GN}} J_H \Delta\alpha$. The surviving residual component $(I - K_{\mathrm{GN}} J_H)\Delta\alpha$ spans the iso-$F^\star$ directions left unconstrained by the fitted data. Propagating $\Sigma_{\mathrm{prior}}$ through this projector and mapping into any downstream observable $G$ via its Jacobian $J_G$ yields the raw in-ensemble covariance (\cref{eq:sigma_in_raw}):
  \begin{equation}
    \Sigma_{\mathrm{in}}^{\mathrm{raw}}(G)
    = J_G \bigl(I - K_{\mathrm{GN}} J_H\bigr)\,\Sigma_{\mathrm{prior}}\,\bigl(I - K_{\mathrm{GN}} J_H\bigr)^\top J_G^\top.
    \label{eq:sigma_in_proj}
  \end{equation}
  Equivalently, explicit prior or posterior model realizations can be sampled ($\Delta\alpha \sim \mathcal{N}(0, \Sigma_{\mathrm{prior}})$ or from the adapted total covariance) and propagated linearly via \cref{eq:tangent_linearization} or by explicit weight shifting $\Delta\theta = V\Delta\alpha$.
  \item \textbf{Rank-aware correlation stabilization:} Because $16$ discrete training generators span a lower effective rank than a finely binned multi-differential observable $G$, we apply Ledoit--Wolf/OAS correlation shrinkage~\cite{Ledoit:2004,Chen:2010_OAS} (\cref{eq:sigma_in_shrunk,eq:rank_aware_shrinkage}) to stabilize off-diagonal correlations in $\Sigma_{\mathrm{in}}^{\mathrm{raw}}(G)$ without distorting marginal uncertainties. The shrinkage parameters $(\eta_1, \tau_0)$ are evaluated on $C_{\mathrm{exp}}^{-1/2} \Sigma_{\mathrm{in}}^{\mathrm{raw}} C_{\mathrm{exp}}^{-1/2}$ using the target observable's own published experimental covariance $C_{\mathrm{exp}}$ (distinct from the fitted dataset's $C_{\mathrm{tot}}$) when evaluating against an external measurement of $G$, or on the dimensionless correlation matrix $\mathrm{Corr}(\Sigma_{\mathrm{in}}^{\mathrm{raw}})$ when predicting an unmeasured observable or far-detector spectrum with no target $C_{\mathrm{exp}}$; they preserve positive scaling invariance and vanish automatically for scalar observables, full-rank covariances, or large effective ensemble diversity (improving multi-differential NLL by $-2.8\text{ nats}$).
\end{enumerate}

The key design choice in Step~1 is assigning the ensemble weights $w_i$ across the training generators.
Naive weighting faces three pitfalls: (1) adding multiple parameter tunes from one codebase over-weights that generator family under uniform averaging, (2) manual codebase-label weighting is subjective and brittle, and (3) a single grossly mis-specified model blows up unvetoed spreads.
We eliminate model family labels completely by computing $w_i$ directly in the trace-balanced 18-channel Fisher-whitened $z'$ metric:
\begin{itemize}
  \item \textbf{Global Simplex Kernel Energy (\texttt{SKE}):} Minimizing the reproducing-kernel Hilbert-space (RKHS) energy $w^\top K_{\mathrm{mat}} w$ over the simplex with a positive-semidefinite Mat\'ern-3/2 Fisher-distance kernel $K_{\mathrm{mat}}$ is convex on the simplex and strictly convex across distinct equivalence classes in RKHS norm. This uniquely fixes each clone cluster's total weight, giving exact machine-precision clone invariance (duplicating a tune $200\times$ shifts the covariance by $\sim 10^{-15}$ vs.\ a $-31\%$ to $-37\%$ collapse under uniform weighting).
  \item \textbf{Local data-weighted BMA and hybrid outlier-vetoed \texttt{SKE}:} To weight base models by their compatibility with $F_{\mathrm{obs}}$ without losing diversity, each generator $i$ is scored via its Woodbury marginal-likelihood misfit $Q_i = r_i^\top (C_{\mathrm{tot}} + J_H \Sigma_{\mathrm{local}} J_H^\top)^{-1} r_i$, which measures how well model $i$'s local neighborhood $\mathcal{N}(\alpha_i, \Sigma_{\mathrm{local}})$ explains the data after integrating over both experimental errors $C_{\mathrm{tot}}$ and intra-model spread $\Sigma_{\mathrm{local}}$ (reduced by Woodbury from the measurement bin count to an $O(K_T^3)$ solve with $K_T = 112$). Combining these misfits with the kernel-diversity effective ensemble size $N_{\mathrm{eff},K}(\pi) = (\pi^\top K_{\mathrm{mat}} \pi)^{-1}$ (distinct from the event-reweighting effective sample size $\mathrm{ESS}$ used in \cref{sec:uq_validation,sec:release_workflows}) and a two-pass gross-outlier veto (\cref{app:math}) assigns zero weight ($0.000$) to broken models across $1\times$--$100\times$ exposures. While aggressive local data weighting risks diversity collapse on long-baseline extrapolation, pairing pass-1 outlier vetoing with \texttt{SKE} weighting on the surviving admissible models (\emph{hybrid vetoed \texttt{SKE}}) simultaneously rejects $100\%$ of broken $5\times$--$10\times$ contaminated models ($0.000$ weight, $1.000\times$ clean trace) and preserves broad geometric diversity ($N_{\mathrm{eff},K} = 7.06$ vs.\ $2.18$).
\end{itemize}
For any fixed linear gain $K$ under a specified prior $\Sigma_{\mathrm{prior}}$ and uncorrelated noise, the LMMSE excess-risk identity (\cref{eq:gm_excess_risk}) guarantees $[\Sigma_{\mathrm{in}}^{\mathrm{raw}}(K) + \Sigma_{\mathrm{data}}(K)] - \Sigma_{\mathrm{Bayes}}(G) \succeq 0$, while \cref{fig:uq_budget}b verifies empirical near-orthogonality of the full nonlinear procedure.

\subsection{Out-of-ensemble uncertainty (\texorpdfstring{$\Sigma_{\mathrm{OOD}}$}{Sigma\_OOD}) and exposure invariance}
\label{sec:uq_ood}
\begin{figure}[htbp]
  \centering
  \includegraphics[width=0.84\linewidth]{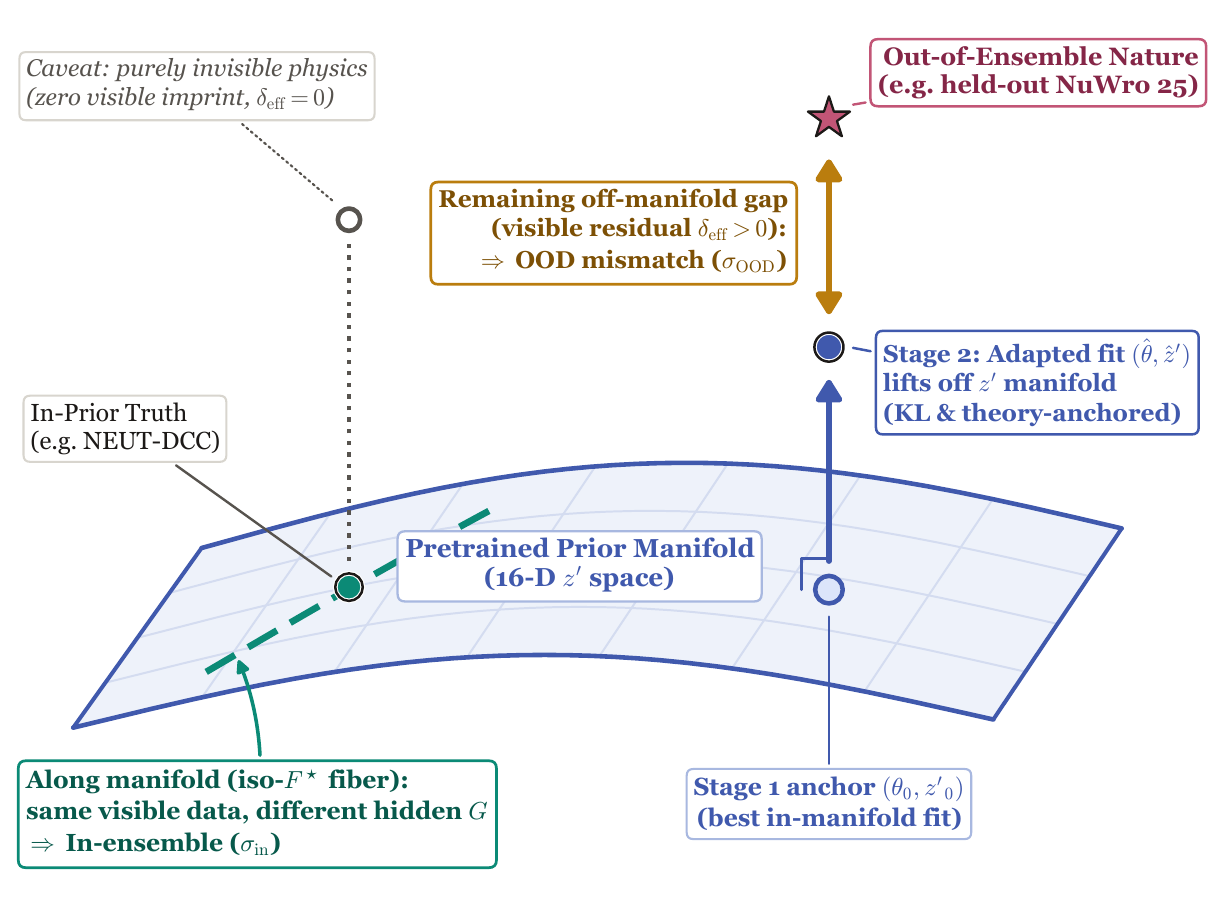}
  \caption{Geometric decomposition of physics-modeling uncertainty ($\Sigma_{\mathrm{struct}} = \Sigma_{\mathrm{in}} + \Sigma_{\mathrm{OOD}}$). Along the pretrained $16$-D $z'$ prior manifold, $\sigma_{\mathrm{in}}$ spans the iso-$F^\star$ fiber of models matching visible data identically while differing on unmeasured $G$. When nature lies off the $z'$ manifold, Stage~1 finds the best in-manifold anchor $(\theta_0, z'_0)$ and Stage~2 weight refinement lifts the adapted model $(\hat{\theta}, \hat{z}')$ partially off the manifold (anchored by KL regularization and soft theory guardrails); the remaining statistically significant residual ($\delta_{\mathrm{eff}} > 0$) activates $\sigma_{\mathrm{OOD}}$ to cover the remaining off-manifold gap. Purely invisible effects ($\delta_{\mathrm{eff}} = 0$, dotted grey) remain undetectable and are flagged via prior-dominance susceptibility tags.}
  \label{fig:uq_struct_geom}
\end{figure}

The in-ensemble covariance $\Sigma_{\mathrm{in}}$ spans the iso-$F^\star$ fiber inside the prior manifold, but cannot cover nuclear physics absent from every training generator (\cref{fig:uq_struct_geom}).
Although an unconstrained neural network can overfit an isolated histogram, off-manifold physics remains detectable for two reasons.
First, Stage-1 screening inside the prior manifold leaves a visible residual $r(\theta_0, z'_0) = F_{\mathrm{obs}} - H(\theta_0, z'_0)$ whenever the $16$-D $z'$ space cannot match $F_{\mathrm{obs}}$ within experimental noise.
Second, even after Stage-2 weight refinement, KL anchoring toward $(\theta_0, z'_0)$, soft theory guardrails, and exact event-level conservation across jointly fitted observables (simultaneously matching muon kinematics, proton multiplicities, and hadronic energy spectra with their experimental bin-to-bin correlations) resist unphysical bin-by-bin absorption, preserving a structured post-fit residual $r(\hat{\theta}, \hat{z}')$.
An out-of-ensemble error term must therefore balance two goals: remain identically zero whenever in-prior models already explain the data (avoiding unnecessary width inflation), yet turn on smoothly with an exposure-invariant physical amplitude whenever observed residuals exceed what in-prior variations and experimental noise can explain.

\begin{figure}[htbp]
  \centering
  \includegraphics[width=0.95\linewidth]{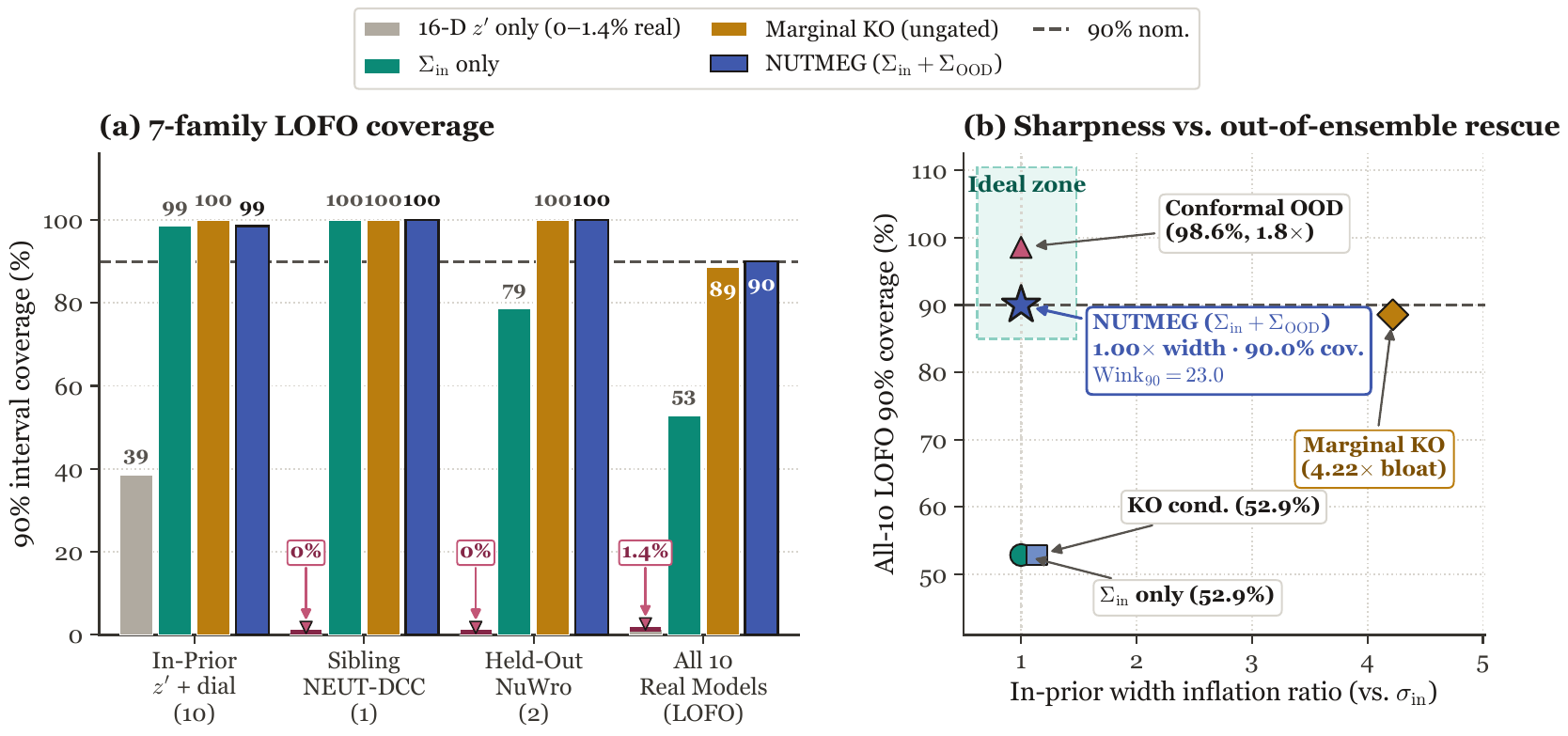}
  \caption{Zero-leakage 7-family LOFO validation (\texttt{GENIE-G18}, \texttt{CRPA}, \texttt{HF}, \texttt{NoRes}, \texttt{NEUT}, \texttt{NuWro}, plus CC-only \texttt{GiBUU}) across 10 real generator models and 10 in-prior $z'+\text{dial}$ worlds on seven hidden final-state observables ($\mathrm{CC}\,\ge\!1\pi^0$, $1p0\pi\,\ge\!1n$, $1p0\pi\,\gamma$, $\mathrm{CC}0\pi\,\ge\!1n$, $\mathrm{CC}\,0\pi^\pm$, $\mathrm{CC}1\pi\,\ge\!2p$, and $\mathrm{CC}0\pi\,0p$).
  \textbf{(a)} $90\%$ coverage across four regimes: 16-D $z'$ alone collapses to $1.4\%$ and $0\%$ (marked at floor) and $\Sigma_{\mathrm{in}}$ alone drops to $52.9\%$ on out-of-prior models, whereas gated $\Sigma_{\mathrm{in}} + \Sigma_{\mathrm{OOD}}$ (indigo) tracks the $90\%$ target everywhere.
  \textbf{(b)} In-prior width inflation vs.\ All-10 LOFO coverage: \nutmeg{} (star) hits $1.00\times$ width, $90.0\%$ coverage, and sharpest $\mathrm{Winkler}_{90} = 23.0$ (width plus miscoverage penalty), outperforming conditioned/marginal Kennedy--O'Hagan~\cite{Kennedy:2001} and conformal OOD.}
  \label{fig:uq_struct_tradeoff}
\end{figure}

To satisfy both requirements without projector drift as experimental statistics grow, \nutmeg{} computes $\Sigma_{\mathrm{OOD}}(G)$ in four steps (\cref{app:math}):
\begin{enumerate}
  \item \textbf{Exposure-invariant nuisance removal (frozen-reference projector):} Projecting residuals through an experiment's own nuisance-profiling projector $P_{\mathrm{prof}}^{\mathrm{exp}} = C_{\mathrm{stat}} C_{\mathrm{tot}}^{-1}$ fails under large exposure changes: scaling statistics $100\times$ (MicroBooNE $\to$ DUNE ND) shrinks $C_{\mathrm{stat}}$ relative to $C_{\mathrm{syst}}$, causing $76\text{--}79\%$ projector drift and an artificial $2.0\text{--}2.5\times$ collapse of the inferred discrepancy for the same nuclear physics. \nutmeg{} eliminates this drift by normalizing each observable block $m$ by its reference total cross section $\sum F_{0,m}$ into dimensionless bin probabilities, which maps $J_{\mathrm{aug}}$ to the block-normalized systematic Jacobian $J_{\mathrm{nuis}}$, and replacing $C_{\mathrm{stat}}$ with a fixed-exposure reference covariance $C_{\mathrm{ref}}$ evaluated at $N_{\mathrm{ref}} = 10^4$. Filtering residuals through the resulting frozen-reference projector $P_{\mathrm{prof}} = I - J_{\mathrm{nuis}} K_{\nu,\mathrm{ref}}$ (where $K_{\nu,\mathrm{ref}}$ is the nuisance gain evaluated on $C_{\mathrm{ref}}$; \cref{eq:frozen_projector}) gives exact $0.00$ drift in $P_{\mathrm{prof}}$ and the shape metric from $1\times$ to $100\times$ exposure, while the fitted residuals and downstream observable susceptibility (defined in Step~4) still vary naturally with experimental leverage.
  \item \textbf{Pure-shape physical discrepancy score:} Each normalized block $m$ ($n_m$ bins, reference bin probabilities $h_{0,m}$) is scored under the pure-shape frozen-reference precision metric $W_{\mathrm{phys},m} = (S_m C_{\mathrm{ref},m} S_m^\top)^+$, where the linear shape operator $S_m = I_{n_m} - h_{0,m}\mathbf{1}^\top$ removes overall per-block normalization shifts ($S_m h_{0,m} = 0$ and $\mathbf{1}^\top S_m = 0$, matching the blockwise norm--shape transform used on real data), $C_{\mathrm{ref},m}$ is the fixed-$N_{\mathrm{ref}}$ diagonal reference covariance, and $(\cdot)^+$ denotes the Moore--Penrose pseudoinverse. Dividing each block's quadratic score by $d_m = n_m - 1$ yields a raw physical discrepancy $e^2_{\mathrm{phys},m}$ per degree of freedom.
  \item \textbf{Parametric null bootstrap for debiasing and false-alarm gating:} To separate genuine model-form mismatch from finite-sample noise, we simulate $B = 256$ synthetic datasets under the null hypothesis that truth lies inside the prior manifold: drawing experimental fluctuations from $C_{\mathrm{tot}}$ (and, in the $16$-D manifold test, in-prior $z'$ displacements), passing each toy through the same linearized fit to obtain post-fit null residuals, and scoring both the global reduced $\chi^2$ and the worst single-block standardized excess. Subtracting each block's null-bootstrap mean $\mathbb{E}_{\mathrm{boot}}[e^2_{\mathrm{phys},m}]$ removes the finite-noise floor before combining blocks via the hybrid excess $\max(0.5\,\text{top-1}, \text{top-4})$ (sensitive to single-block anomalies yet immune to dilution by quiet blocks; per-$d_m$ division suppresses finely binned blocks and $S_m$ leaves pure absolute-rate discrepancies untriggered, deferred to future versions). In parallel, a leave-one-out finite-sample Bonferroni gate at the $97.5\%$ quantile of each null trigger caps false alarms at $\mathrm{FWER} \le 5\%$ and keeps $\Sigma_{\mathrm{OOD}} = 0$ (exact $1.00\times$ in-prior width) whenever neither trigger fires.
  \item \textbf{Susceptibility-scaled propagation to downstream observables $G$:} When triggered, the debiased physical amplitude $\delta_{\mathrm{eff}}$ scales into downstream observables as $\sigma_{\mathrm{OOD}}(g) \propto \delta_{\mathrm{eff}}\sqrt{\chi_g}$ via the observable \emph{susceptibility} $\chi_g \equiv \min(1,\, [\Sigma_{\mathrm{in}}^{\mathrm{raw}}(G)]_{gg} \allowbreak/ [\Sigma_{\mathrm{prior}}(G)]_{gg})$ ($\chi_g \in [0, 1]$), calibrated via Leave-One-Family-Out (LOFO) cross-validation across seven nuclear-physics families (\cref{fig:uq_struct_tradeoff}: $90.0\%$ overall coverage across $10$ clean real models; a separate four-codebase $80$-D suite is summarized in \cref{app:math}).
\end{enumerate}
Importantly, any purely invisible physics effect that leaves zero imprint on all measured bins ($\delta_{\mathrm{eff}} = 0$), along with any observable strongly pinned inside the fitted span ($\chi_g \to 0$), cannot grow $\Sigma_{\mathrm{OOD}}$; such directions are flagged via susceptibility tags and addressed through multi-domain data (\cref{sec:release_scope,sec:future_crossdomain}).
In \cref{fig:uq_struct_tradeoff}, we benchmark interval sharpness and calibration jointly via the proper scoring rule $\mathrm{Winkler}_{90}$ (interval width plus a miscoverage penalty, lower is better).

\FloatBarrier
\subsection{Simultaneous multi-experiment and multi-release fits}
\label{sec:uq_multiexp}
Because \nutmeg{} predicts all $18$ trained channels from one shared parameter vector $(\theta, z')$, the framework in \cref{sec:uq_data,sec:uq_sigma_data,sec:uq_struct,sec:uq_ood} extends directly to simultaneous fits across multiple experimental releases, nuclear targets, and beamlines (\cref{app:multi_exp_uq}):
\begin{itemize}
  \item \textbf{Independent vs.\ shared beamlines:} Releases from independent beams (such as BNB, NuMI, and J-PARC) enter as block-diagonal experimental covariances with separate flux and detector nuisances. Releases sharing a beamline (such as multiple MicroBooNE BNB publications) are coupled through a shared low-rank beamline flux basis with spectral eigenvalue capping so that each block's residual non-flux covariance remains strictly positive-definite, yielding a joint Woodbury precision $W_{\mathrm{joint}} = C_{\mathrm{joint}}^{-1}$ (\cref{eq:joint_cov}) while reproducing every standalone release covariance identically.
  \item \textbf{Overlapping projections and dataset-tension auditing:} When same-sample releases omit cross-observable covariances across overlapping projections, we either retain one primary projection to avoid Peelle's Pertinent Puzzle~\cite{DAgostini:1994} or audit sensitivity under symmetric panel down-weighting (e.g., across MicroBooNE's GKI panels in \cref{sec:exp_microboone}). Before combining releases, a regularized Satterthwaite-calibrated consistency test $p_{\mathrm{tens}}$ (\cref{eq:tension_stat}) checks whether their residuals can be reconciled by any common $112$-D tangent physics shift.
  \item \textbf{Joint adaptation and balanced panel weighting:} In the shared $112$-D tangent space, per-experiment nuisance-profiled Fisher matrices combine additively under optional panel-balancing weights ($w_e = 1$ in unscaled fits, or $w_e \propto n_e^{-1/2}$ in global multi-experiment fits so finely binned 2D releases do not drown out compact 1D panels; \cref{eq:multiexp_fisher}), while Stage-2 weight updates optimize the joint objective directly.
  \item \textbf{Unified propagation into $\Sigma_{\mathrm{data}}$, $\Sigma_{\mathrm{in}}$, and $\Sigma_{\mathrm{OOD}}$:} The joint Woodbury precision propagates self-consistently through all three uncertainty layers: bootstrap toys and the Gauss--Newton sandwich propagate $C_{\mathrm{joint}}$ into $\Sigma_{\mathrm{data}}$ (supporting Mode~A and Mode~B same-beamline transfers); the joint null-space projector $(I - K_{\mathrm{joint}} J_{\mathrm{tot}})$ narrows the iso-$F^\star$ fiber for $\Sigma_{\mathrm{in}}$ simultaneously across all fitted targets and channels while evaluating joint $O(K_T^3)$ Woodbury marginal likelihoods; and frozen-reference shape excesses $e^2_{\mathrm{exc},m}$ aggregate over all fitted blocks to gate $\Sigma_{\mathrm{OOD}}$ while retaining per-experiment attribution.
\end{itemize}

\subsection{Full-neural verification, unseen generators, and DUNE oscillation closure}
\label{sec:uq_validation}
\begin{figure}[htbp]
  \centering
  \includegraphics[width=0.95\linewidth]{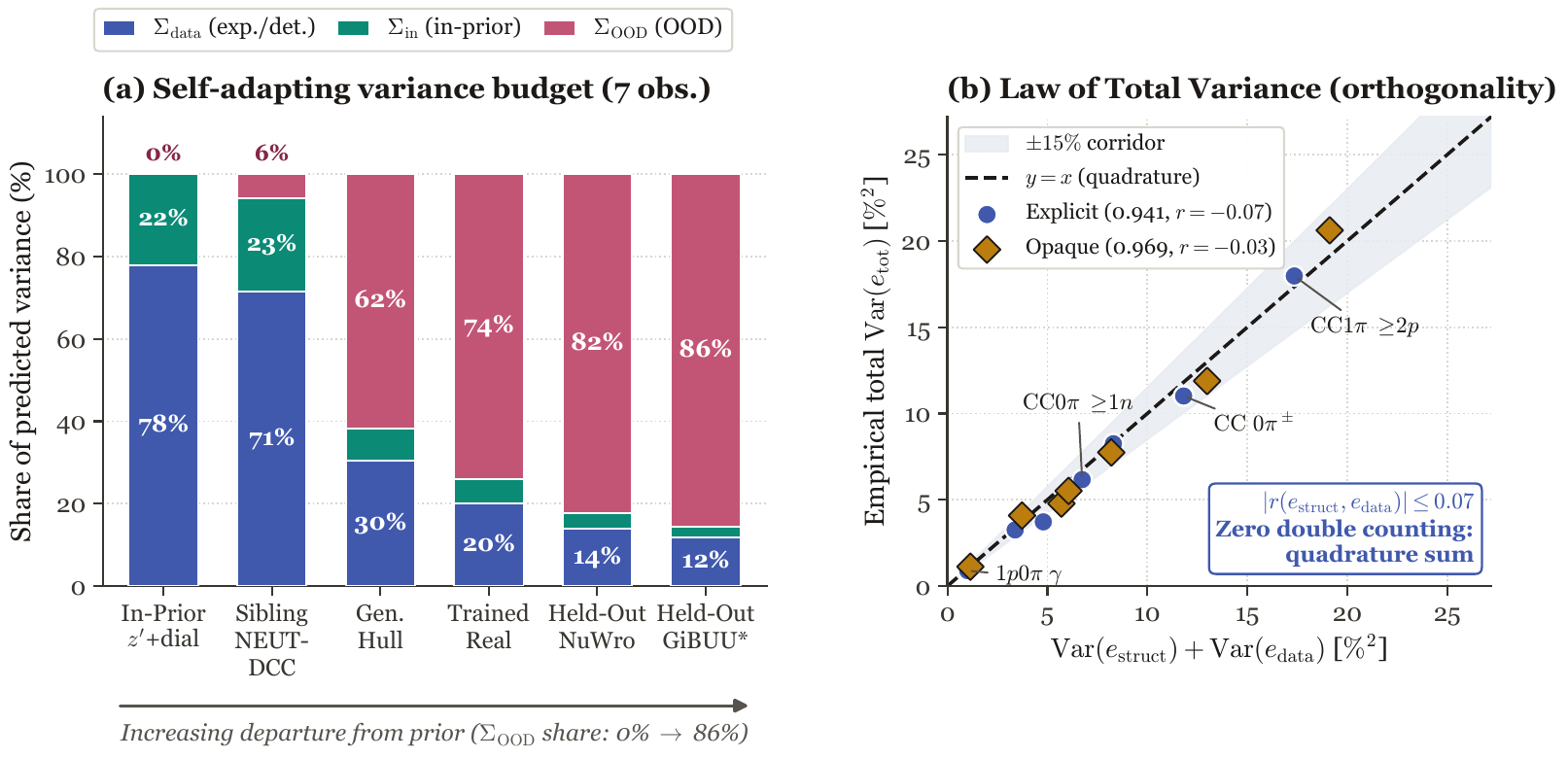}
  \caption{Adaptive variance budget and empirical orthogonality (30 reference truth models $\times$ 100 noisy toys $\times$ 7 hidden observables).
  \textbf{(a)} Variance shares of $\Sigma_{\mathrm{data}}$, $\Sigma_{\mathrm{in}}$, and $\Sigma_{\mathrm{OOD}}$ from in-prior worlds through synthetic hull mixtures (\texttt{Gen.\ Hull}) and out-of-fold LOFO real models (\texttt{Trained Real}) to held-out \texttt{NuWro} and \texttt{GiBUU*} (CC-only kinematics).
  \textbf{(b)} Empirical Law of Total Variance comparing $\mathrm{Var}(e_{\mathrm{tot}})$ vs.\ $\mathrm{Var}(e_{\mathrm{data}}) + \mathrm{Var}(e_{\mathrm{struct}})$ (pooled ratios $0.941$ explicit, $0.969$ opaque; $|r| \le 0.07$; $\mathrm{CC}\,0\pi^\pm$ denotes zero charged pions inclusive of $\pi^0$).}
  \label{fig:uq_budget}
\end{figure}

\begin{figure}[htbp]
  \centering
  \includegraphics[width=0.93\linewidth]{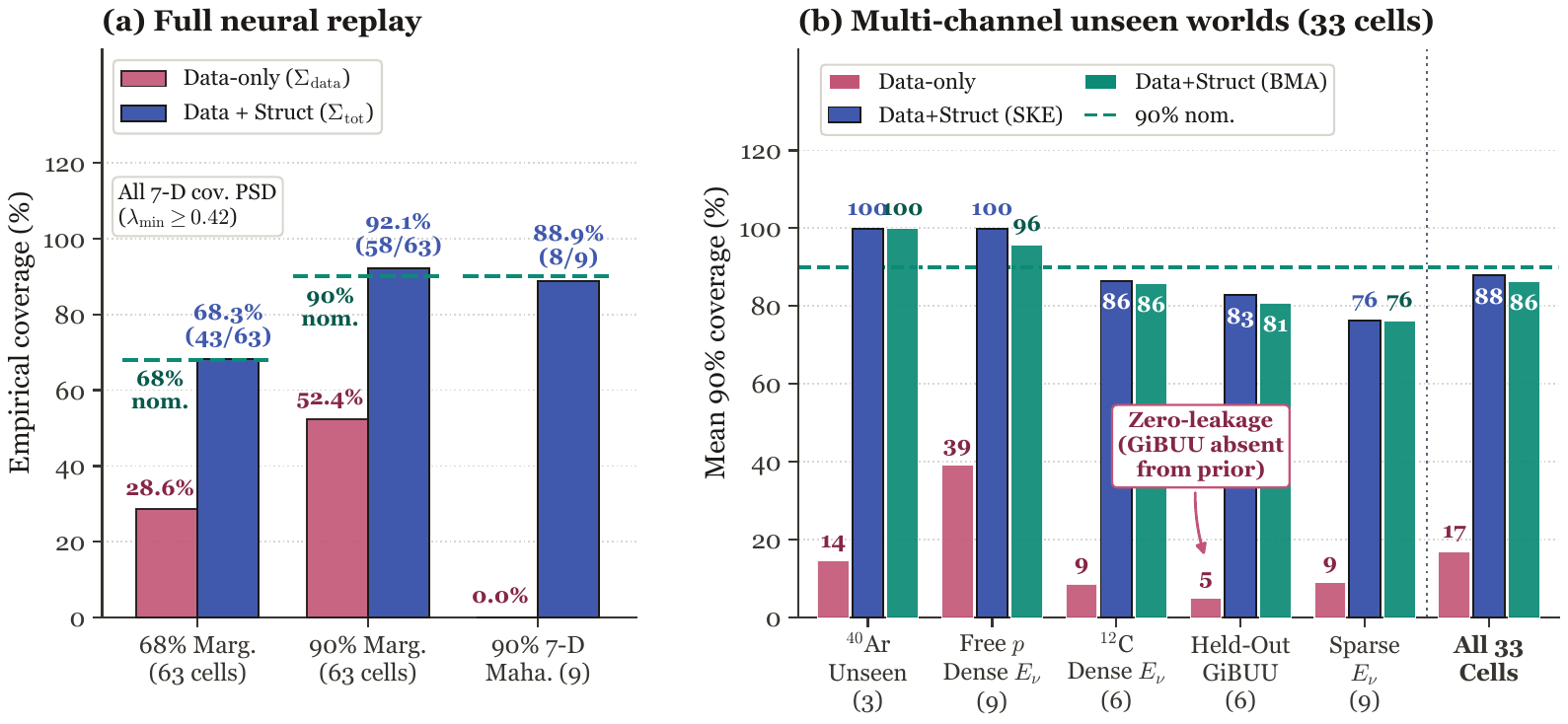}
  \caption{End-to-end $\Sigma_{\mathrm{data}} + \Sigma_{\mathrm{struct}}$ verification on full neural draws.
  \textbf{(a)} Full neural replay ($63$ cells): $\Sigma_{\mathrm{tot}}$ (indigo) attains calibrated $68.3\%$ ($43/63$) / $92.1\%$ marginal and $88.9\%$ 7-D Mahalanobis coverage vs.\ data-only (rose).
  \textbf{(b)} Multi-channel unseen-generator scorecard ($33$ cells across $\nu_\mu, \bar{\nu}_\mu, \nu_e, \bar{\nu}_e \times \{p, ^{12}\mathrm{C}, ^{16}\mathrm{O}, ^{40}\mathrm{Ar}\}$, including zero-leakage held-out \texttt{GiBUU} and dense- vs.\ sparse-$E_\nu$ training-grid channels): \texttt{SKE} ($87.8\%$ mean) and local BMA ($86.3\%$) rescue data-only under-coverage ($16.9\%$).}
  \label{fig:uq_scorecard}
\end{figure}

\begin{figure}[htbp]
  \centering
  \includegraphics[width=0.98\linewidth]{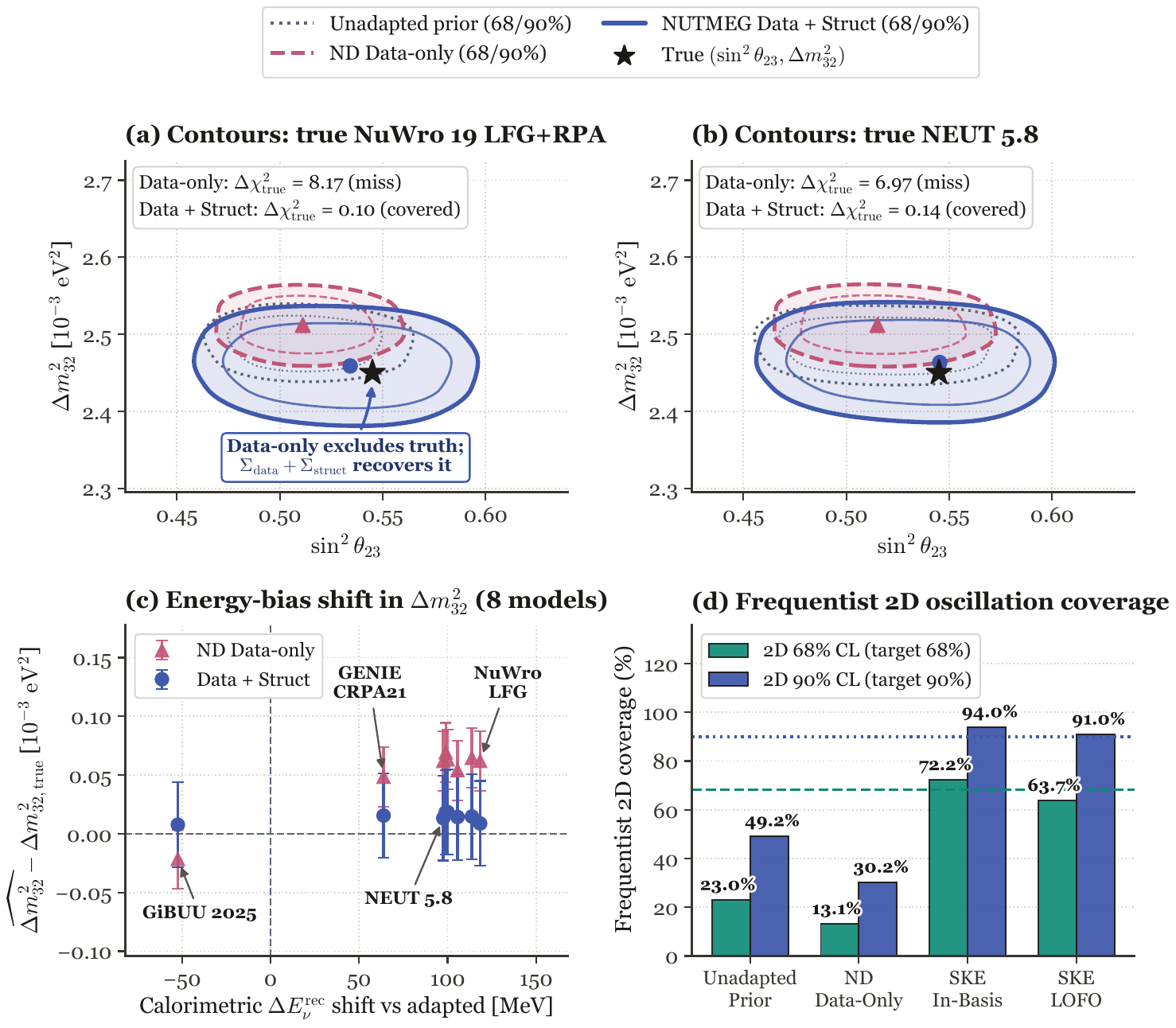}
  \caption{DUNE-like ($L = 1300\text{ km}$, $^{40}\mathrm{Ar}$, released \texttt{nutmeg-m2-50gev} / \texttt{nutmeg-m2-microboone-tune}) near-to-far oscillation benchmark across $8$ truth models from the 16-model pretraining roster (bundle-replay mode; $(\Delta m^2_{21}, \sin^2\theta_{12}, \sin^2\theta_{13}, \delta_{\mathrm{CP}})$ fixed at truth, $\rho_{\mathrm{ND,FD}} = 0.92$; unseen \texttt{G18\_10a\_hf\_qel} gives $76\%/92\%$ global \texttt{SKE} and $77\%/94\%$ hybrid vetoed \texttt{SKE}).
  \textbf{(a, b)} $68\%$ and $90\%$ CL 2D contours for \texttt{NuWro LFG} and \texttt{NEUT 5.8} (unadapted \texttt{GENIE G18\_10a} prior dotted, ND data-only dashed rose, \nutmeg{} combined solid indigo); panels~(a, b) highlight data-only contours excluding the truth star while combined $\Sigma_{\mathrm{data}} + \Sigma_{\mathrm{struct}}$ recovers it at $2.00\times$ contour area.
  \textbf{(c)} $\Delta E_\nu^{\mathrm{rec}}$ vs.\ $\Delta m^2_{32}$ bias ($\pm 1\sigma$ Asimov profile-likelihood bars; $4.0\times$ lower mean bias).
  \textbf{(d)} Frequentist 2D coverage: unadapted $23.0\%/49.2\%$, data-only $13.1\%/30.2\%$, in-basis \texttt{SKE} $72.2\%/94.0\%$, and true LOFO \texttt{SKE} $63.7\%/91.0\%$ ($1{,}600$ toys).}
  \label{fig:osc_coverage}
\end{figure}

To combine $<0.1\text{ s}$ pure-CPU uncertainty evaluation with full nonlinear model confidence, we organize validation and deployment into three tiers:
\begin{itemize}
  \item \textbf{Tier~1 (Fast 112-D tangent engine \& pure-CPU release):} Linearized score-basis propagation calibrated across 7-family LOFO and synthetic/real worlds ($<1.5\text{ s}$/toy bootstrap; $<0.1\text{ s}$ CPU in the released uncertainty bundle), guarded automatically by $\mathrm{ESS} < 0.30$ linearity alerts.
  \item \textbf{Tier~2 (Multi-backbone nonlinear ensemble \& shifted-weight verification):} Verification of calibrated $\Sigma_{\mathrm{data}} + \Sigma_{\mathrm{in}} + \Sigma_{\mathrm{OOD}}$ against independent nonlinear neural refits and explicit weight-shifted neural draws ($\Delta\alpha \mapsto \Delta\theta$) across unseen generators and fluxes.
  \item \textbf{Tier~3 (Full $21.5\mathrm{M}$ production replay \& downstream closure):} End-to-end validation with freshly generated unweighted events across 63 explicit and opaque replay cells, 33 unseen-generator multi-channel cells, and the DUNE-like oscillation closure test.
\end{itemize}
Across these three tiers, we establish four empirical verification milestones:
\begin{enumerate}
  \item \textbf{Orthogonality and adaptive budget (\cref{fig:uq_budget}):} Across 30 reference truth models $\times$ 100 noisy toys $\times$ 7 hidden observables, pooled error variance matches $\mathrm{Var}(e_{\mathrm{data}}) + \mathrm{Var}(e_{\mathrm{struct}})$ within $3\text{--}6\%$ (ratios $0.941$ explicit, $0.969$ opaque; $|r| \le 0.07$), while $\Sigma_{\mathrm{OOD}}$ adapts from $0\%$ (in-prior) to $61.8\%$ on synthetic 80-D convex-hull mixtures (whose $C+K$ components lie outside the 16-D $z'$ subspace) and $74\text{--}86\%$ on out-of-ensemble models.
  \item \textbf{Direct full-neural checks:} On $2.5\mathrm{M}+$ fresh draws from our $[0.11, 9.0)\GeV$ ($20.2\mathrm{M}$-parameter) companion checkpoint, JVP tangent shifts match shifted-weight neural draws ($\Delta\alpha \mapsto \Delta\theta$) to $r = 0.991$ ($+1\sigma$), $r = 0.974\text{--}0.994$ ($\pm 2\sigma$), and $r = 0.936$ ($+3\sigma$), agreeing within $0.17\%$ vs.\ independent neural refits; under an unseen $2.5\text{--}3.2\GeV$ flux, $\mathrm{ESS} < 0.30$ flags reweighting drift, and MicroBooNE $21.5\mathrm{M}$ paired central-difference checks confirm $r = 0.86\text{--}0.996$ (\cref{app:math}).
  \item \textbf{Full replay and unseen-generator scorecard (\cref{fig:uq_scorecard}):} Full neural replay ($63$ cells) yields $68.3\%$ ($68\%$ CL) / $92.1\%$ ($90\%$ CL) marginal and $88.9\%$ ($8/9$) 7-D Mahalanobis coverage. Across $33$ unseen-generator cells spanning four flavors $\times$ four targets, the OOD gate fires $100\%$ of the time with zero exposure drift, lifting data-only $90\%$ coverage ($16.9\%$ mean) to $87.8\%$ (\texttt{SKE}) / $86.3\%$ (local BMA)---hitting $88\text{--}93\%$ across the three held-out models and $76.2\%$ (vs.\ $9.0\%$ data-only) across the $9$ low-leverage sparse-$E_\nu$ cells (\cref{app:math}).
  \item \textbf{DUNE-like near-to-far oscillation closure (\cref{fig:osc_coverage}):} End-to-end propagation of $\Sigma_{\mathrm{data}} + \Sigma_{\mathrm{struct}}$ into 2D $(\sin^2\theta_{23}, \Delta m^2_{32})$ fits across $8$ truth generators restores frequentist coverage from $13.1\%/30.2\%$ (data-only) to $72.2\%/94.0\%$ ($63.7\%/91.0\%$ in strict four-codebase LOFO) while cutting mean $\Delta m^2_{32}$ bias by $4.0\times$, as detailed below.
\end{enumerate}

\paragraph{How the DUNE-like oscillation closure test works.}
We construct a DUNE-like long-baseline benchmark ($L = 1300\text{ km}$, $^{40}\mathrm{Ar}$, $250\mathrm{k}$ near-detector and $6\mathrm{k}$ unoscillated far-detector events, flux correlation $\rho_{\mathrm{ND,FD}} = 0.92$, $8.6\%$ flux normalization uncertainty, and $2.5\%$ FD / $1.8\%$ ND detector errors; full ND+FD likelihood, $H_{\nu_e} = 0.85\,H_{\nu_\mu}$ appearance response scaling, and calorimetric $E_\nu^{\mathrm{rec}}$ definition in \cref{app:math}).
To test frequentist coverage against realistic nuclear-model mismatch, each of $8$ generators from the $16$-model pretraining roster takes a turn playing true nature.
Each truth generator produces a distinct true-to-reconstructed calorimetric energy migration (driven by its predictions for invisible neutrons, sub-threshold protons, and hadronic absorption), yielding a noiseless oscillated FD spectrum at fixed true $(\sin^2\theta_{23}, \Delta m^2_{32}) = (0.545,\, 2.45\times 10^{-3}\,\mathrm{eV}^2)$ (with solar, reactor, and $\delta_{\mathrm{CP}}$ parameters fixed at truth).
For each truth model, we generate $100$ noisy FD pseudo-experiments ($800$ toys total; $1{,}600$ toys in the LOFO audit) by fluctuating FD statistics, detector response, and ND-correlated beam flux.
Every analysis arm below performs the same 2D $(\sin^2\theta_{23}, \Delta m^2_{32})$ oscillation fit to each noisy FD toy using that arm's fixed interaction model and FD covariance $\Sigma_{\mathrm{arm}}$; a toy is counted as covered at $68\%$ ($90\%$) CL if the true oscillation point lies inside its 2D profile-likelihood contour ($\Delta\chi^2_{\mathrm{true}} \le 2.30$ or $4.61$):
\begin{itemize}
  \item \textbf{Unadapted prior ($23.0\%/49.2\%$ coverage):} Here \emph{unadapted} means the interaction model was never tuned to cross-section data. The analyzer fits $(\sin^2\theta_{23}, \Delta m^2_{32})$ to the FD toys using the fixed baseline generator (\texttt{GENIE G18\_10a}) with FD experimental covariance only (zero nuclear-modeling error). Because \texttt{G18\_10a}'s mean calorimetric energy bias ($-251\MeV$) differs from the $8$ truth models by $-123$ to $+48\MeV$ while omitting interaction uncertainty, its fitted contours are shifted and under-cover truth more than half the time at $90\%$ CL.
  \item \textbf{ND data-only ($13.1\%/30.2\%$ coverage):} Next, the analyzer uses the frozen MicroBooNE-adapted central checkpoint (\texttt{nutmeg-m2-microboone-tune}) and includes FD experimental errors plus propagated adaptation noise $\Sigma_{\mathrm{data}}$ (while the ND constrains flux and detector nuisances), but still omits $\Sigma_{\mathrm{struct}}$. Because adapting to real MicroBooNE $^{40}\mathrm{Ar}$ data strengthens proton attenuation and lowers visible hadronic energy, it shifts the model's mean calorimetric bias downward by $-71\MeV$ (to $-321\MeV$). This moves closer to \texttt{GiBUU} ($90\%$ coverage rises from $35\%$ to $84\%$), but pulls the calorimetric scale further away from the other $7$ truth generators ($+64$ to $+118\MeV$ offset; \cref{fig:osc_coverage}c). Because an uncorrected energy-scale mismatch shifts the apparent oscillation dip ($E_{\mathrm{dip}} \propto \Delta m^2_{32} L$) directly into a $\Delta m^2_{32}$ bias while $\Sigma_{\mathrm{data}}$ tightens the contour slightly without spanning nuclear-model differences, the data-only $90\%$ contours miss truth outright (\cref{fig:osc_coverage}a,b) and pooled coverage collapses further to $13.1\%/30.2\%$.
  \item \textbf{Combined $\Sigma_{\mathrm{data}} + \Sigma_{\mathrm{struct}}$ ($72.2\%/94.0\%$ coverage):} Adding $\Sigma_{\mathrm{struct}}$ in Mode~A (standalone transfer canceling shared flux, with global \texttt{SKE} weighting $N_{\mathrm{eff},K} = 9.68$) propagates the correlated bin-to-bin energy-migration modes of the generator ensemble into $\Sigma_{\mathrm{arm}}$. This achieves two gains at once: it expands the $90\%$ contour by $2.00\times$ along interaction-degenerate directions to restore honest coverage ($72.2\%/94.0\%$; $73.4\%/94.8\%$ with $\Sigma_{\mathrm{OOD}}$ active; full-weight arm $71.0\%/91.8\%$), and it lets $\Sigma_{\mathrm{arm}}^{-1}$ down-weight migration-corrupted energy-scale combinations during the oscillation fit itself, cutting mean Asimov $|\Delta\Delta m^2_{32}|$ bias by $4.0\times$ ($0.0556 \to 0.0139 \times 10^{-3}\,\mathrm{eV}^2$, \cref{fig:osc_coverage}c).
\end{itemize}

\paragraph{Non-circularity, prior diversity, and unseen-target checks.}
To verify non-circularity, a strict four-family LOFO evaluation across $1{,}600$ toys excludes each truth model's entire codebase (\texttt{GENIE}, \texttt{NEUT}, \texttt{NuWro}, or \texttt{GiBUU}) from the $16$-world prior and still maintains $63.7\%/91.0\%$ Mode~A coverage ($64.6\%/91.4\%$ with $\Sigma_{\mathrm{OOD}}$ at $\beta_{\mathrm{OOD}} = 1.50$; $N_{\mathrm{eff},K} = 7.76$).
All $8$ truth models stay $\ge 55\%/87\%$, and hybrid outlier-vetoed \texttt{SKE} matches global \texttt{SKE} identically.
By contrast, transferring a BNB-only local BMA prior that concentrates on one generator ($N_{\mathrm{eff},K} = 2.18$) collapses structural variance along non-dominant migration modes and drops Mode~A coverage to $35.0\%/63.7\%$ in-basis ($34.8\%/68.8\%$ LOFO; an earlier synthetic $8{,}192$-event fallback test is reconciled in \cref{app:math}).
Finally, on the pretraining-unseen $^{40}\mathrm{Ar}$ model \texttt{GENIE G18\_10a\_hf\_qel}, data-only coverage rises from $52\%/81\%$ to $76\%/92\%$, and a companion T2K-like ($295\text{ km}$, $\mathrm{CH}$) benchmark rises from $55.5\%/81.9\%$ to $74.8\%/94.2\%$ (\cref{app:math}).

%% file: sections/05_theory_constraints.tex
\section{Soft Scattering-Theory Constraints and Extrapolation Control}
\label{sec:theory}

\subsection{Why differentiable generators need first-principles guardrails}
\label{sec:theory_motivation}
Recall from \cref{sec:intro_why_struggle} that real lepton--nucleus scattering departs from pure Born factorization at the percent level through Coulomb distortion, two-boson exchange, and QED radiation. Inside the convex hull of its training generators, \nutmeg{} naturally inherits one-boson-exchange scaling, hadronic-tensor positivity, lepton-flavor universality, and charge symmetry within standardized significance $|n_\sigma| \le 2$ (\cref{app:math}).
Outside training support, an unconstrained neural model can severely violate electroweak relations ($85.9\sigma$ Born violations, $76.4\sigma$ lepton-flavor violations, or $-54\%$ high-energy DIS droop). This occurs when extrapolating beyond the training convex hull along chords connecting pairs of training generators in $z'$ (for example, overshooting the hull endpoints by $50\%$, or $1.5\times$ the pairwise chord length), when predicting cross sections above $5\GeV$ for low-energy worlds, or when fitting narrow-band experimental histograms.

\subsection{Approximate lepton--nucleus symmetries and soft dead-zone penalties}
\label{sec:theory_laws}
To suppress unphysical extrapolations without imposing nuclear-model assumptions, we incorporate four model-independent weak-scattering constraints as differentiable \emph{soft dead-zone penalties} (explicit equations in \cref{app:math}).
Crucially, every one of these symmetries is only approximate in real lepton--nucleus scattering:
\begin{enumerate}
  \item \textbf{Finite-$m_\ell$ Born polynomial and helicity positivity cone ($\sim 1\text{--}5\%$ breaking):} Under pure one-boson exchange at fixed $(q_3, \omega, m_\ell)$, $d^2\sigma/d\omega\,dq_3$ obeys $\sigma(E_\nu) = C + B/E_\nu + A/E_\nu^2$ (\cref{eq:born_poly}) for $E_\nu \ge E_{\nu,\min}$, and $W_{\mu\nu} \succeq 0$ restricts $(C, B, A)$ to a convex cone $\mathcal{K}(q_3, \omega, m_\ell)$ (\cref{eq:positivity_cone}) outer-approximated by $5\text{--}8$ supporting half-spaces (verified at $0/12{,}000$ false positives down to $m_e$). On real nuclei such as $^{40}\mathrm{Ar}$ ($Z = 18$), Coulomb distortion and QED radiative effects break pure Born scaling at the $\sim 1\text{--}5\%$ level.
  \item \textbf{Lepton-flavor universality ($\nu_\mu \leftrightarrow \nu_e$, $\sim 1\text{--}5\%$ differential breaking):} The bare weak vertex is flavor-universal up to known $m_\ell$ kinematics. While Kinoshita--Lee--Nauenberg (KLN) cancellation suppresses $\log(E_\ell/m_\ell)$ terms in fully photon-inclusive total rates, bare-lepton differential spectra retain $\sim 1\text{--}5\%$ flavor-dependent QED radiation alongside threshold and Coulomb differences~\cite{Tomalak:2022_QED}.
  \item \textbf{Charge symmetry ($\nu \leftrightarrow \bar{\nu}$, $\sim 20\%$ nuclear-response breaking on $^{40}\mathrm{Ar}$):} On isoscalar nuclei ($N = Z$, such as $^{12}\mathrm{C}$), $\nu$ and $\bar{\nu}$ share identical vector and axial nuclear responses, while the $V\text{--}A$ interference term $F_3$ flips sign and creates a large $\sim 2\text{--}3\times$ kinematic $\nu/\bar{\nu}$ rate asymmetry. Rather than equating $\sigma^\nu$ and $\sigma^{\bar{\nu}}$, the constraint acts only on the two exact $F_3$-free combinations of the Born coefficients: the asymptotic coefficient difference $C^\nu - C^{\bar{\nu}} = 0$ and the linear combination of $A^\nu - A^{\bar{\nu}}$ and $B^\nu - B^{\bar{\nu}}$ in which $F_3$ cancels identically (\cref{app:math}), while bounding $|B^\nu - B^{\bar{\nu}}|$ only by hadronic-tensor positivity. On neutron-rich $^{40}\mathrm{Ar}$, $N/Z = 22/18 \approx 1.22$ additionally breaks even these isoscalar nuclear-response equalities by $\sim 20\%$ alongside opposite-sign Coulomb shifts. During adaptation, charge symmetry is therefore evaluated on isoscalar $^{12}\mathrm{C}$, and both base-anchored $\nu_e/\nu_\mu$ and $\nu/\bar{\nu}$ penalties discourage unphysical relative drifts away from the pretrained ratios rather than forcing $\nu = \bar{\nu}$ on $^{40}\mathrm{Ar}$.
  \item \textbf{High-energy regularity and within-cell hadron orthogonalization:} Smoothness and slope priors on log-derivatives of $\sigma_{\mathrm{tot}}(E_\nu)/E_\nu$ (including a smooth $E_\nu \ge 10\GeV$ DIS band) stabilize cross-section extrapolation both inside the training generator hull and along out-of-hull $z'$ extrapolations extending up to $55\%$ beyond pairwise training-generator chords (\cref{app:math}). During adaptation, projecting out within-$(q_3, \omega, E_\nu)$ hadronic score directions prevents lepton-level constraints from flattening exclusive hadronic spectra.
\end{enumerate}

Because real nuclear and QED physics breaks these relations at the percent to tens-of-percent level, enforcing them as soft dead-zone penalties (zero penalty inside $|n_\sigma| \le 2$ for differential LFU/charge symmetry and $n_\sigma \ge -0.5$ for the positivity cone, with smooth Huber forces outside) is a deliberate physical feature: hard architectural equalities would block learning true Coulomb, radiative, or neutron-excess physics from data.
Moreover, because these constraints enter modularly as differentiable terms on cross sections and event likelihoods, any additional theoretical requirements (such as conserved vector-current relations, lattice-QCD axial priors, or nuclear sum rules) can be incorporated seamlessly in the same way in future releases.

\subsection{Training-time extrapolation control}
\label{sec:theory_train}
\begin{figure}[htbp]
  \centering
  \includegraphics[width=0.98\linewidth]{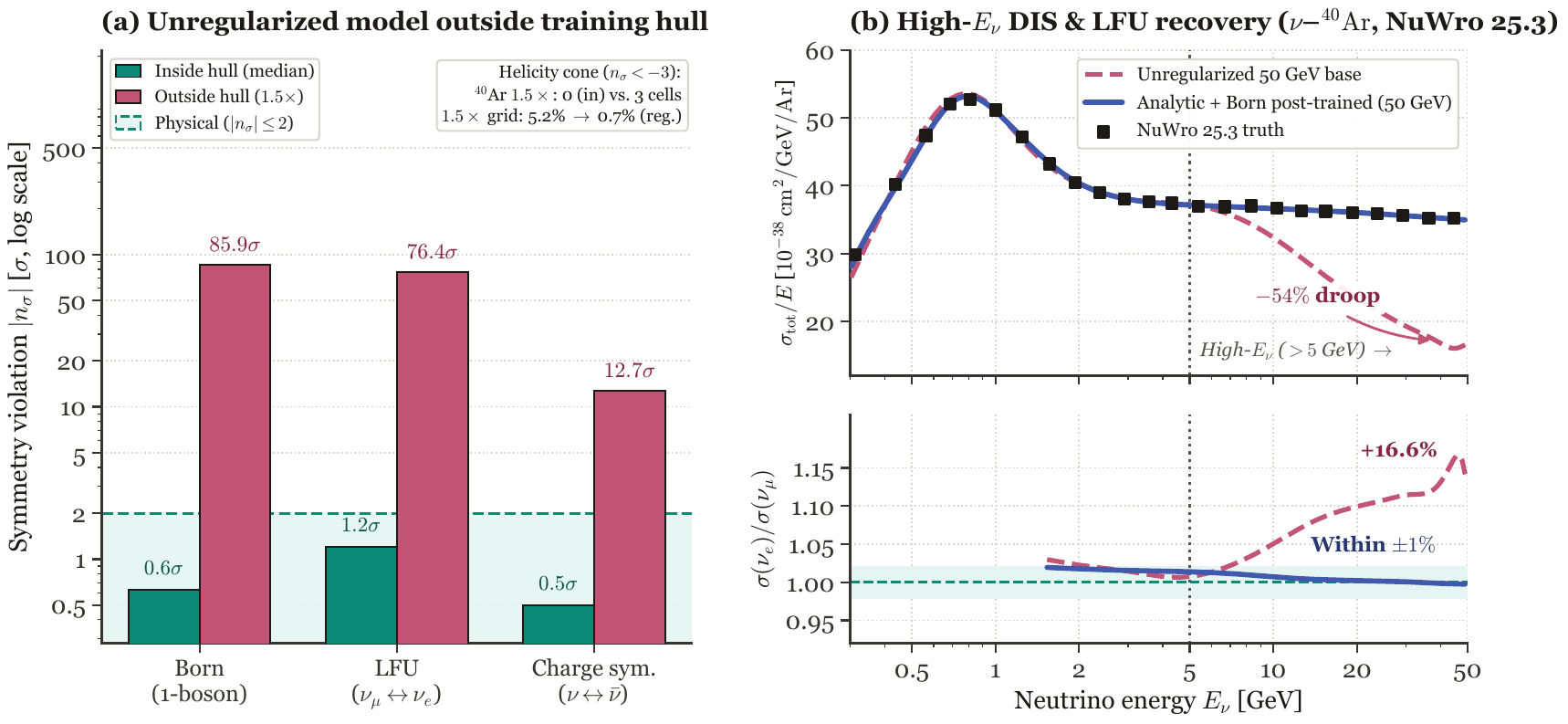}
  \caption{Training-time impact of soft weak-scattering regularization.
  \textbf{(a)} Median $|n_\sigma|$ (log scale) for Born, LFU, and charge symmetry inside the training hull (teal, within $|n_\sigma| \le 2$) vs.\ $50\%$ past pairwise training-generator chords ($1.5\times$ chord length) in an unregularized $9\GeV$ baseline model (rose, up to $85.9\sigma$); callout counts $n_\sigma < -3$ helicity-cone violating $(|\mathbf{q}|, \omega)$ cells at that single $1.5\times$-chord endpoint ($0$ vs.\ $3$), while the $50\GeV$ post-trained theory-regularized audit drops multi-direction out-of-hull violations from $5.2\%$ to $0.7\%$.
  \textbf{(b)} High-energy $\nu\text{--}^{40}\mathrm{Ar}$ $\sigma_{\mathrm{tot}}/E_\nu$ [$10^{-38}\,\mathrm{cm}^2/\GeV/\mathrm{Ar}$] and $\sigma(\nu_e)/\sigma(\nu_\mu)$ ($E_\nu \ge 1.5\GeV$) on \texttt{NuWro 25.3} (monoenergetic training grid ends at $5\GeV$): the optional $50\GeV$ post-trained analytic + Born checkpoint (indigo) cures the $-54\%$ droop and $+16.6\%$ LFU drift of an unregularized $50\GeV$ baseline (dashed rose).}
  \label{fig:theory_train}
\end{figure}

During foundation training of \texttt{nutmeg-m2-50gev}, analytic cross-section regularity (\cref{app:math}) reduces out-of-hull cross-section blowups (evaluated up to $55\%$ past pairwise training-generator chords in $z'$) by $112\text{--}149\times$ at neutral validation likelihood. When this rate regularity is combined with an optional, separately evaluated four-point Born twin-event post-training stage at $50\GeV$ (\cref{fig:theory_train}b, \cref{app:math}), the $-54\%$ DIS droop above $5\GeV$ disappears and $\sigma(\nu_e)/\sigma(\nu_\mu)$ stays within $\pm 1\%$ up to $50\GeV$. The same post-training lowers out-of-hull ($50\%$ chord-extrapolated) Born $\chi^2/\ndof$ from $1.90$ to $1.80$, cuts $n_\sigma < -3$ helicity-cone cell violations from $5.2\%$ to $0.7\%$ ($0$ vs.\ $3$ violating cells at the single $1.5\times$-chord endpoint of the unregularized $9\GeV$ control in \cref{fig:theory_train}a), and reduces the normalized LFU and charge-symmetry penalties from $2.89$ and $2.72$ to $1.85$ and $2.30$.
The corresponding blind real-data generalization gains from applying these multi-channel guardrails during experimental adaptation are quantified alongside our experimental benchmarks in \cref{sec:exp_theory}.

%% file: sections/06_experimental_results.tex
\section{Real-Data Tuning, Cross-Nucleus Transfer, and Global Fits}
\label{sec:exp_results}

We evaluate \nutmeg{}'s adaptation, soft theory constraints, and unified uncertainty ($\Sigma_{\mathrm{tot}} = \Sigma_{\mathrm{data}} + \Sigma_{\mathrm{in}} + \Sigma_{\mathrm{OOD}}$) across five real-data benchmarks using published MicroBooNE ($^{40}\mathrm{Ar}$, BNB)~\cite{MicroBooNE:2024WireCell,MicroBooNE:2024GKI,MicroBooNE:2026_4Dp}, T2K ND280 ($\mathrm{CH}$, FHC)~\cite{T2K:2018_CC0pi,T2K:2020_CC1pi}, and MINERvA LE ($\mathrm{CH}$, NuMI)~\cite{MINERvA:2018_STV,MINERvA:2020_STV,MINERvA:2015_CC1pi,MINERvA:2016_LowRecoil} $\nu_\mu$ measurements (\cref{tab:exp_scorecard}; full dataset and block inventory in \cref{app:datasets}):
\begin{itemize}
  \item \textbf{MicroBooNE $^{40}\mathrm{Ar}$ tuning and unfitted 704-bin Wire-Cell evaluation (\cref{sec:exp_microboone}):} Testing whether adapting on 1D and double-differential proton-multiplicity spectra generalizes to unfitted multi-differential kinematics and shifts exclusive hadronic physics toward data.
  \item \textbf{Zero-carbon-data $^{40}\mathrm{Ar} \to \mathrm{CH}$ transfer and joint cross-nucleus fits (\cref{sec:exp_transfer}):} Testing whether argon-tuned adaptations transfer blindly to external MINERvA and T2K hydrocarbon measurements, and how joint argon--carbon conditioning improves cross-target accuracy.
  \item \textbf{Matched-split ablations against mixtures, latent subspaces, and native GENIE reweighting (\cref{sec:exp_ablations}):} Benchmarking full \nutmeg{} on identical MicroBooNE and blind $\mathrm{CH}$ splits against the optimal $16$-model convex mixture, frozen-backbone subspaces, and native $32$-dial \texttt{GENIE GReWeight} fits.
  \item \textbf{Simultaneous 8-panel global fit (\cref{sec:exp_global}):} Testing how well a single adapted generator simultaneously fits MicroBooNE, T2K, and MINERvA across $\mathrm{CC}0\pi$, $\mathrm{CC}1\pi$, and 2D low-recoil $\mathrm{CCinc}$ relative to single base models and convex mixtures.
  \item \textbf{Adaptation-time theory-constraint gains (\cref{sec:exp_theory}):} Quantifying how multi-channel electroweak guardrails simultaneously restore symmetry compliance across unmeasured channels and improve blind real-data generalization.
\end{itemize}

For simultaneous multi-release and global fits, cross-beamline independence, shared BNB flux coupling, overlapping-projection safeguards, $p_{\mathrm{tens}}$ consistency checks, and joint uncertainty propagation follow the multi-experiment protocol in \cref{sec:uq_multiexp,app:multi_exp_uq}.

Throughout these benchmarks, Single Transverse Variables (STV: transverse momentum imbalance $\delta p_T$, boosting angle $\delta\alpha_T$, coplanarity angle $\delta\phi_T$, and transverse projection $\delta p_{Ty}$) and Generalized Kinematic Imbalance variables (GKI: reconstructed struck-neutron momentum $p_n$, longitudinal component $p_{n,\parallel}$, and 3D angle $\alpha_{3\mathrm{D}}$) isolate nuclear initial-state motion and final-state interactions~\cite{MINERvA:2018_STV,MicroBooNE:2024GKI,Wolfs:2025}.
All fits start from \texttt{nutmeg-m2-50gev} and are benchmarked against all 16 base models (evaluated via neural emulation at each generator's $z'$ coordinate, and cross-checked directly against native MC training banks in \cref{sec:exp_ablations,app:datasets}) and published native tunes.
Here $\chi^2_{\mathrm{exp}}/\ndof$ uses published experimental covariance $C_{\mathrm{exp}}$ only, while $\chi^2_{\mathrm{tot}}/\ndof$ uses $C_{\mathrm{exp}} + \Sigma_{\mathrm{data}} + \Sigma_{\mathrm{struct}}$; whereas repeated-experiment frequentist coverage was validated in \cref{sec:uq_validation}, here $C_{68}$ ($C_{90}$) denotes the fraction of correlated published data bins lying within the marginal $\pm 1\sigma_{\mathrm{tot}}$ ($\pm 1.645\sigma_{\mathrm{tot}}$) combined band.
Note that evaluating $\chi^2_{\mathrm{tot}}/\ndof$ via $C_{\mathrm{exp}} + \Sigma_{\mathrm{data}} + \Sigma_{\mathrm{struct}}$ assumes statistical independence between evaluation and fit samples and therefore double-counts correlated experimental variance on in-fit panels and same-sample unfitted blocks; we quantify the exact cross-covariance-subtracted Wire-Cell audit directly in \cref{sec:exp_microboone}.
Values $\chi^2_{\mathrm{tot}}/\ndof < 1$ reflect conservative total uncertainties whenever $\Sigma_{\mathrm{OOD}}$ activates for off-manifold nature.

\subsection{MicroBooNE \texorpdfstring{$^{40}\mathrm{Ar}$}{Ar40} tuning and unfitted 704-bin multi-differential predictions}
\label{sec:exp_microboone}
All three MicroBooNE evaluations fold predictions through each paper's published Wiener-SVD additional smearing matrix $A_C$~\cite{Tang:2017_WienerSVD} and evaluate full correlated $\chi^2$ on the range-projected non-null covariance eigenspace ($Np$ denotes $\ge\!1$ proton above MicroBooNE's $T_p > 35\MeV$ threshold, vs.\ $0p$ below threshold; full bin and block rank breakdowns appear in \cref{app:datasets}).
When we fit \texttt{nutmeg-m2-50gev} jointly to MicroBooNE's double-differential proton-multiplicity release~\cite{MicroBooNE:2026_4Dp} and five non-redundant Wire-Cell 1D $0p/Np$ blocks~\cite{MicroBooNE:2024WireCell} ($238\,\ndof$ total), the joint $\chi^2_{\mathrm{exp}}/\ndof$ drops by half from $572/238$ to $281.1/238$ ($1.18/\ndof$) in the full-weight arm (while the default merged-LoRA arm gives $329.3/238 = 1.38/\ndof$ under initial step settings; full side-by-side arm table in \cref{app:datasets}). This joint fit models shared BNB flux correlations while treating unreleased cross-paper stat/det covariances as independent, and shows no tension under the assumed cross-paper covariance ($p_{\mathrm{tens}} = 0.92$, Satterthwaite-calibrated regularized consistency test, \cref{eq:tension_stat}).

We then evaluate the full-weight adapted model on the seven unfitted blocks of the full 704-bin Wire-Cell release~\cite{MicroBooNE:2024WireCell} ($520\,\ndof$: three 1D energy-transfer blocks plus three 2D and one 3D multi-differential blocks; \cref{app:datasets}).
On those seven unfitted blocks ($520\,\ndof$), theory-regularized \nutmeg{} achieves $1.41/\ndof$ full-weight ($1.72/\ndof$ LoRA), beating all 16 base generators ($\#1$ \texttt{NuWro 19 LFG+RPA} $= 1.55$) and MicroBooNE's official \texttt{uB\_tune} ($1.90$, tuned to external T2K $\mathrm{CC}0\pi$ data~\cite{MicroBooNE:2022_uBTune}). Under additive total uncertainty, $\chi^2_{\mathrm{tot}}/\ndof = 0.85$ ($C_{68}/C_{90} = 76.5\%/92.5\%$ Full; $0.96$ LoRA). Subtracting the exact fit-to-unfitted cross-covariance from the published $704\times 704$ matrix under self-consistent $238\,\ndof$ conditioning (with singular-value capping on $17$ non-PSD cross-block modes; \cref{app:datasets}) yields $\chi^2_{\mathrm{tot}}/\ndof = 0.91$ ($C_{68}/C_{90} = 73.8\%/92.7\%$ Full; $1.07$, $74.4\%/90.4\%$ LoRA), confirming that double-counting elimination changes the verdict by only $0.06\text{--}0.11$.
On the three unfitted 1D energy-transfer blocks ($43\,\ndof$) and Table~IV of Ref.~\cite{MicroBooNE:2024WireCell} blockwise sums, full-weight \nutmeg{} scores $0.81/\ndof$ ($0.63$ additive / $0.66$ strictly PSD cross-cov-subtracted $\chi^2_{\mathrm{tot}}$; $0.98\,\chi^2_{\mathrm{exp}}$ / $0.69\,\chi^2_{\mathrm{tot}}$ LoRA) and $0.80\text{--}0.85/\ndof$ ($\sim 2\times$ below \texttt{uB\_tune}).
On the full correlated 14-block joint covariance ($621\,\ndof$) it scores $1.64/\ndof$ vs.\ $1.92$ (\texttt{NuWro}) and $2.66$ (\texttt{uB\_tune}), improving further to $1.49/\ndof$ (Full) / $1.80/\ndof$ (LoRA) vs.\ $1.94$ (\texttt{NuWro}) on the strictly non-redundant 12-block projection ($604\,\ndof$ dropping the redundant $Xp$ sum-rule blocks) and remaining $\#1$ across correlation-eigenvalue cutoffs $10^{-13}\text{--}10^{-6}$ (\cref{app:datasets}).

\begin{figure}[htbp]
  \centering
  \includegraphics[width=1.0\linewidth]{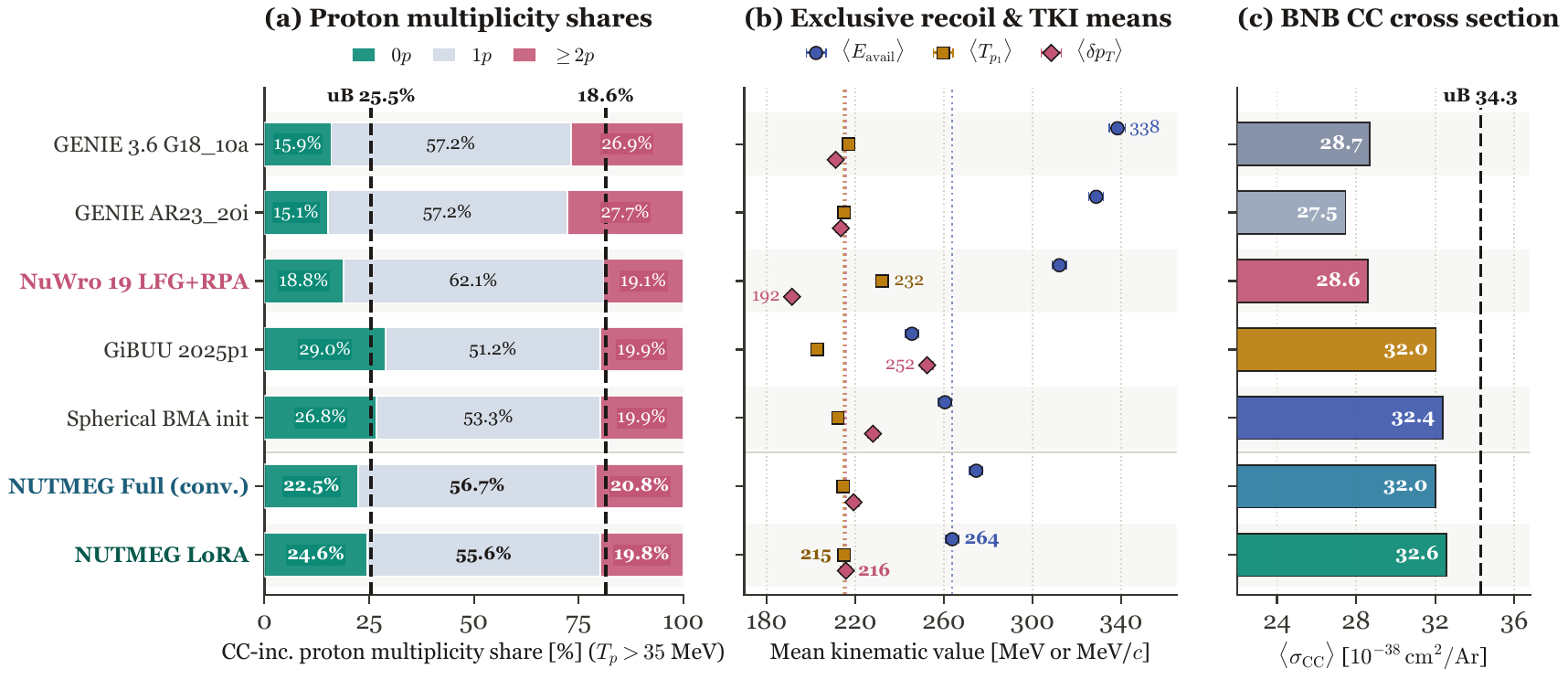}
  \caption{Physical shifts induced by MicroBooNE $^{40}\mathrm{Ar}$ adaptation ($T_p > 35\MeV$), comparing \texttt{GENIE 3.6 G18\_10a}, \texttt{GENIE AR23\_20i}, \texttt{NuWro 19 LFG+RPA}, \texttt{GiBUU 2025p1}, the spherical BMA initialization, and adapted \nutmeg{} (LoRA and full-weight arms) against MicroBooNE measurements~\cite{MicroBooNE:2024WireCell,MicroBooNE:2026_4Dp}.
  \textbf{(a)} CC-inclusive proton multiplicity fractions ($0p$, $1p$, $\ge\!2p$) versus MicroBooNE's measured $25.5\% / 56.0\% / 18.6\%$ (dashed markers).
  \textbf{(b)} Exclusive hadronic recoil and transverse-imbalance shifts: mean available energy $\langle E_{\mathrm{avail}}\rangle$, leading-proton kinetic energy $\langle T_{p_1}\rangle$, and $\mathrm{CC}0\pi 1p$ $\langle\delta p_T\rangle$ ($\pm 1\sigma$ MC statistical error bars; dotted vertical guides mark \nutmeg{} LoRA).
  \textbf{(c)} Flux-averaged BNB CC-inclusive cross section $\langle\sigma_{\mathrm{CC}}\rangle$ [$10^{-38}\,\mathrm{cm}^2/\mathrm{Ar}$] versus MicroBooNE's measured $34.3 \times 10^{-38}\,\mathrm{cm}^2/\mathrm{Ar}$ normalization.}
  \label{fig:exp_mb_shifts}
\end{figure}

Physically, MicroBooNE adaptation moves exclusive hadronic final states systematically away from every individual base generator (\cref{fig:exp_mb_shifts}).
Relative to \texttt{GENIE} and \texttt{NuWro}, adapted \nutmeg{} strengthens nuclear proton attenuation: it raises the $0p$ fraction ($22.5\%/56.7\%/20.8\%$ converged Full, $24.6\%/55.6\%/19.9\%$ LoRA) and suppresses $\ge\!2p$ multiplicities ($T_p > 35\MeV$) toward MicroBooNE's measured rates ($25.5 / 56.0 / 18.6\%$). At the same time, it softens leading-proton energies $\langle T_{p_1}\rangle$ ($214.6\MeV$ Full / $215.0\MeV$ LoRA) and visible hadronic energy $\langle E_{\mathrm{avail}}\rangle$ ($274.6\MeV$ / $263.8\MeV$), broadens $\mathrm{CC}0\pi 1p$ transverse momentum imbalance $\langle\delta p_T\rangle$ ($219.3$ / $215.8\MeV/c$) relative to \texttt{NuWro LFG+RPA}, lifts $\langle\sigma_{\mathrm{CC}}\rangle$ ($32.0$ Full / $32.6$ LoRA toward MicroBooNE's $34.3 \times 10^{-38}\,\mathrm{cm}^2/\mathrm{Ar}$), and moderates the strong $0p$ fraction and $\langle\delta p_T\rangle$ of \texttt{GiBUU} and the spherical BMA prior initialization.
Both the converged full-weight and default merged-LoRA arms are released as \texttt{nutmeg-m2-microboone-tune} (\cref{sec:release}).

\begin{figure}[htbp]
  \centering
  \includegraphics[width=1.0\linewidth]{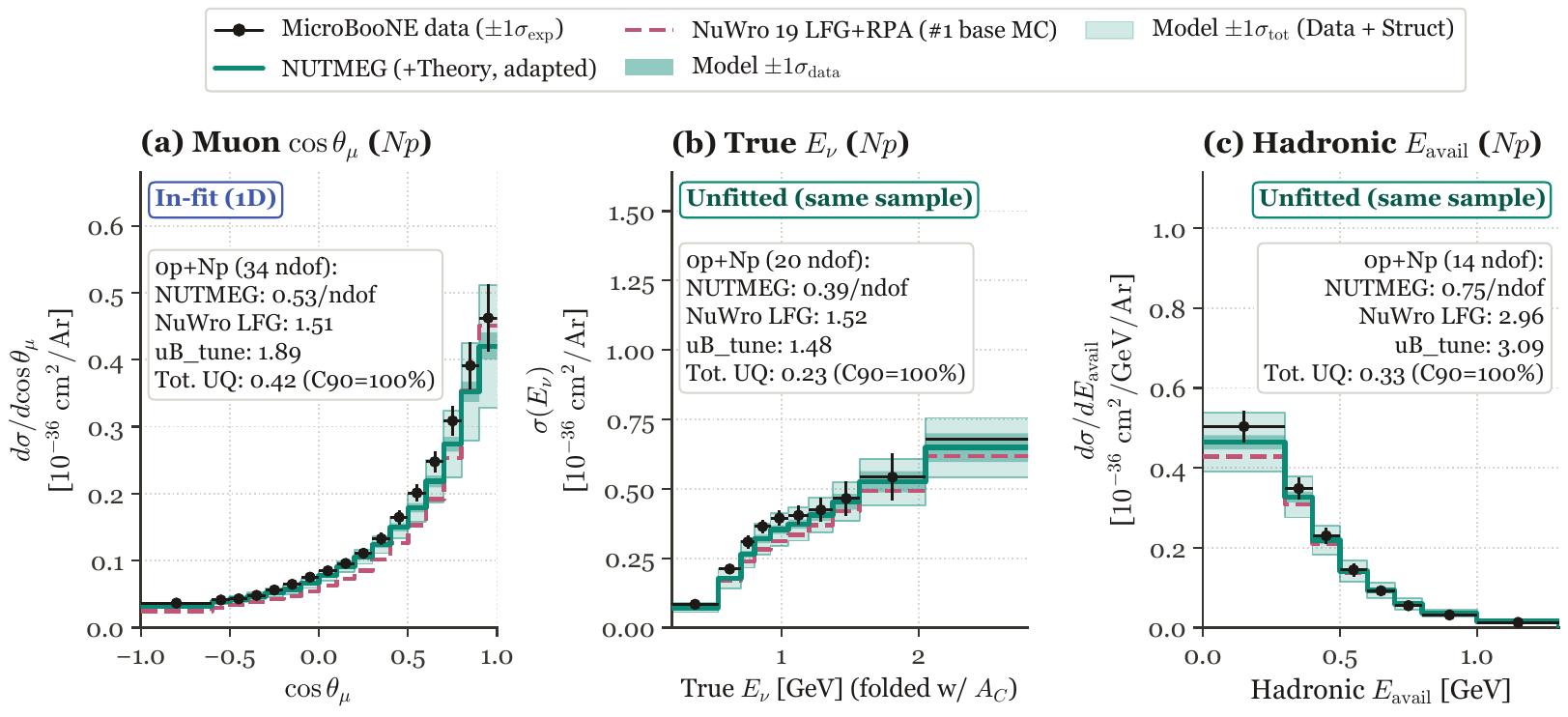}
  \caption{MicroBooNE $^{40}\mathrm{Ar}$ Wiener-SVD predictions from adapted \nutmeg{} (teal, with $\pm 1\sigma_{\mathrm{data}}$ and $\pm 1\sigma_{\mathrm{tot}}$ bands) vs.\ data~\cite{MicroBooNE:2024WireCell} and best base MC (\texttt{NuWro 19 LFG+RPA}, dashed rose). Curves show $Np$ ($T_p > 35\MeV$; insets report joint $0p+Np$ $\chi^2/\ndof$): \textbf{(a)} in-fit $\cos\theta_\mu$; \textbf{(b, c)} unfitted observables from the same MicroBooNE sample: binwise flux-averaged cross sections in true neutrino energy $E_\nu$ and available hadronic energy $E_{\mathrm{avail}}$ (both folded through published $A_C$).}
  \label{fig:exp_mb_hist}
\end{figure}

\begin{figure}[htbp]
  \centering
  \includegraphics[width=1.0\linewidth]{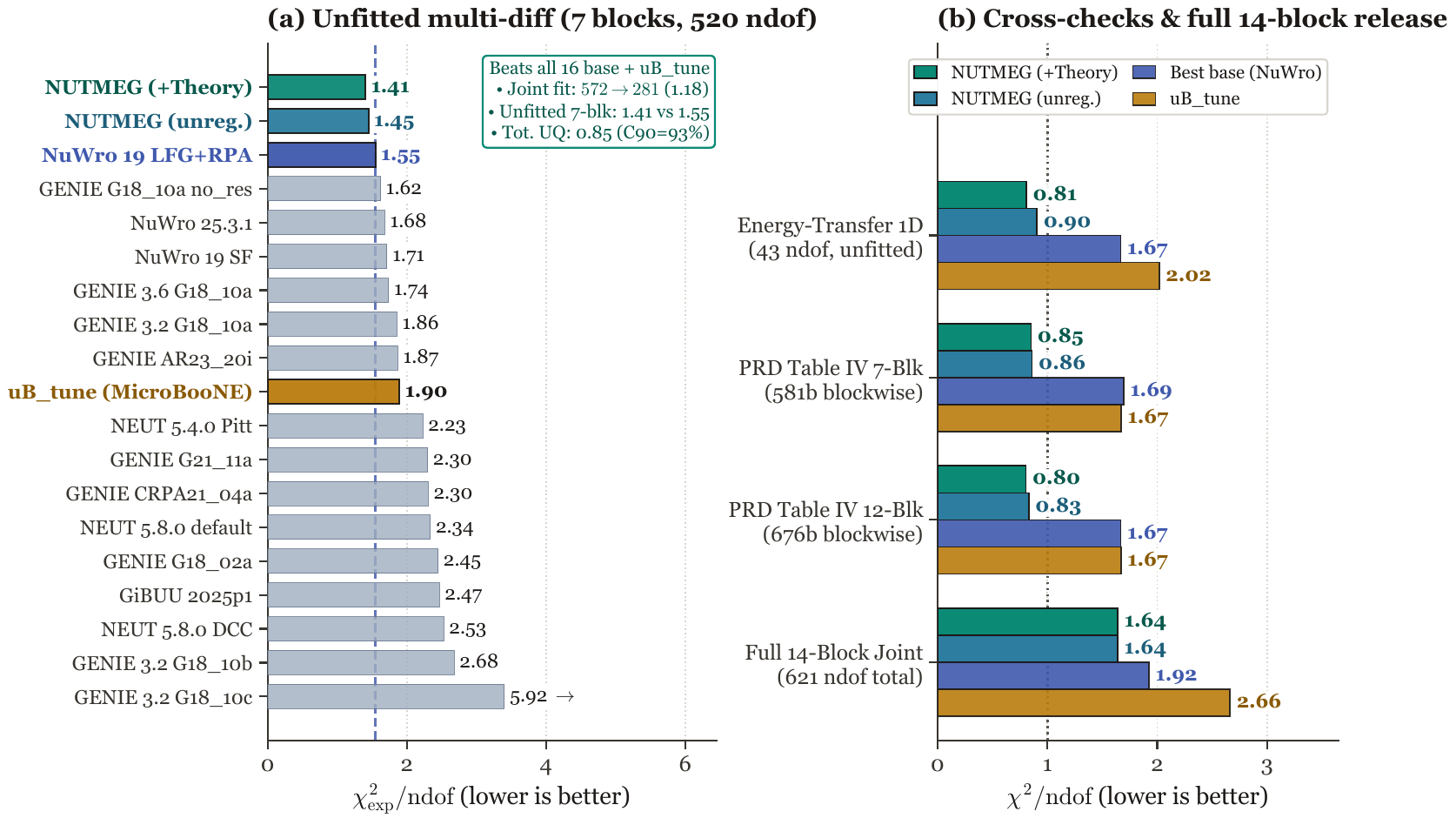}
  \caption{MicroBooNE $^{40}\mathrm{Ar}$ scorecard~\cite{MicroBooNE:2024WireCell}.
  \textbf{(a)} $\chi^2_{\mathrm{exp}}/\ndof$ across the $7$ unfitted same-sample blocks ($520\,\ndof$): \nutmeg{} ($1.41$ full-weight with theory, $1.45$ unconstrained; $1.72$ LoRA) beats all 16 base models ($\#1$ \texttt{NuWro 19 LFG+RPA} $= 1.55$) and \texttt{uB\_tune} ($1.90$~\cite{MicroBooNE:2022_uBTune}).
  \textbf{(b)} Cross-checks across unfitted 1D energy-transfer ($43\,\ndof$), Table~IV of Ref.~\cite{MicroBooNE:2024WireCell} blockwise sums ($7$- and $12$-block), and the full correlated $14$-block joint release ($621\,\ndof$: $1.64$ vs.\ $1.92$ and $2.66$).}
  \label{fig:exp_mb_score}
\end{figure}

\subsection{Zero-carbon \texorpdfstring{$^{40}\mathrm{Ar} \to \mathrm{CH}$}{Ar40 -> CH} transfer and cross-nucleus joint fits}
\label{sec:exp_transfer}
\begin{figure}[htbp]
  \centering
  \includegraphics[width=1.0\linewidth]{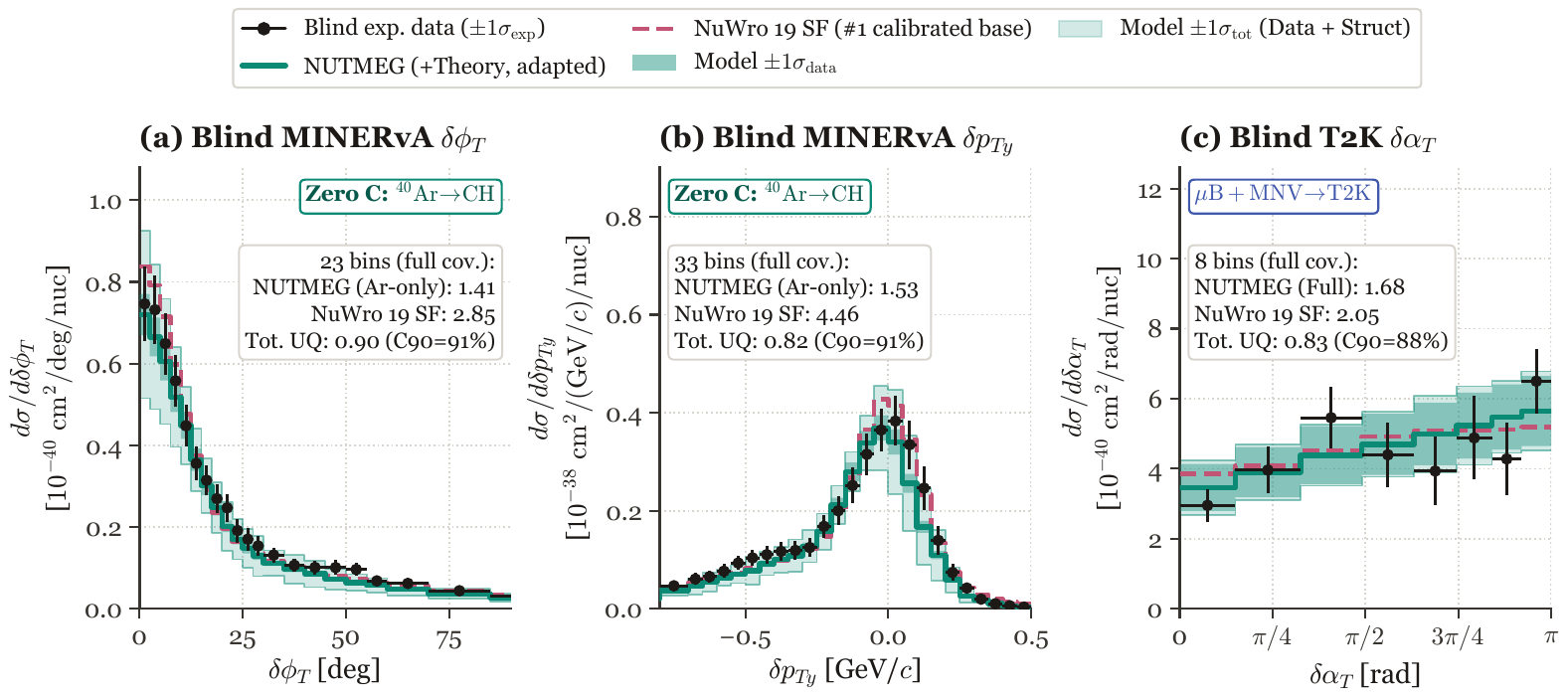}
  \caption{Blind cross-nucleus transfer histograms with $\pm 1\sigma_{\mathrm{data}}$ and $\pm 1\sigma_{\mathrm{tot}}$ bands.
  \textbf{(a, b)} Zero-carbon-data $^{40}\mathrm{Ar} \to \mathrm{CH}$ predictions of blind MINERvA $\mathrm{CC}0\pi$ $\delta\phi_T$ and $\delta p_{Ty}$~\cite{MINERvA:2018_STV,MINERvA:2020_STV} (MicroBooNE-only full-weight \nutmeg{} vs.\ \texttt{NuWro 19 SF}).
  \textbf{(c)} Blind T2K $\mathrm{CC}0\pi$ $\delta\alpha_T$~\cite{T2K:2018_CC0pi} ($\mu\mathrm{B}+\mathrm{MINERvA}$ full-weight \nutmeg{} vs.\ $\#1$ calibrated base \texttt{NuWro 19 SF}).}
  \label{fig:exp_tr_hist}
\end{figure}

\begin{figure}[htbp]
  \centering
  \includegraphics[width=0.95\linewidth]{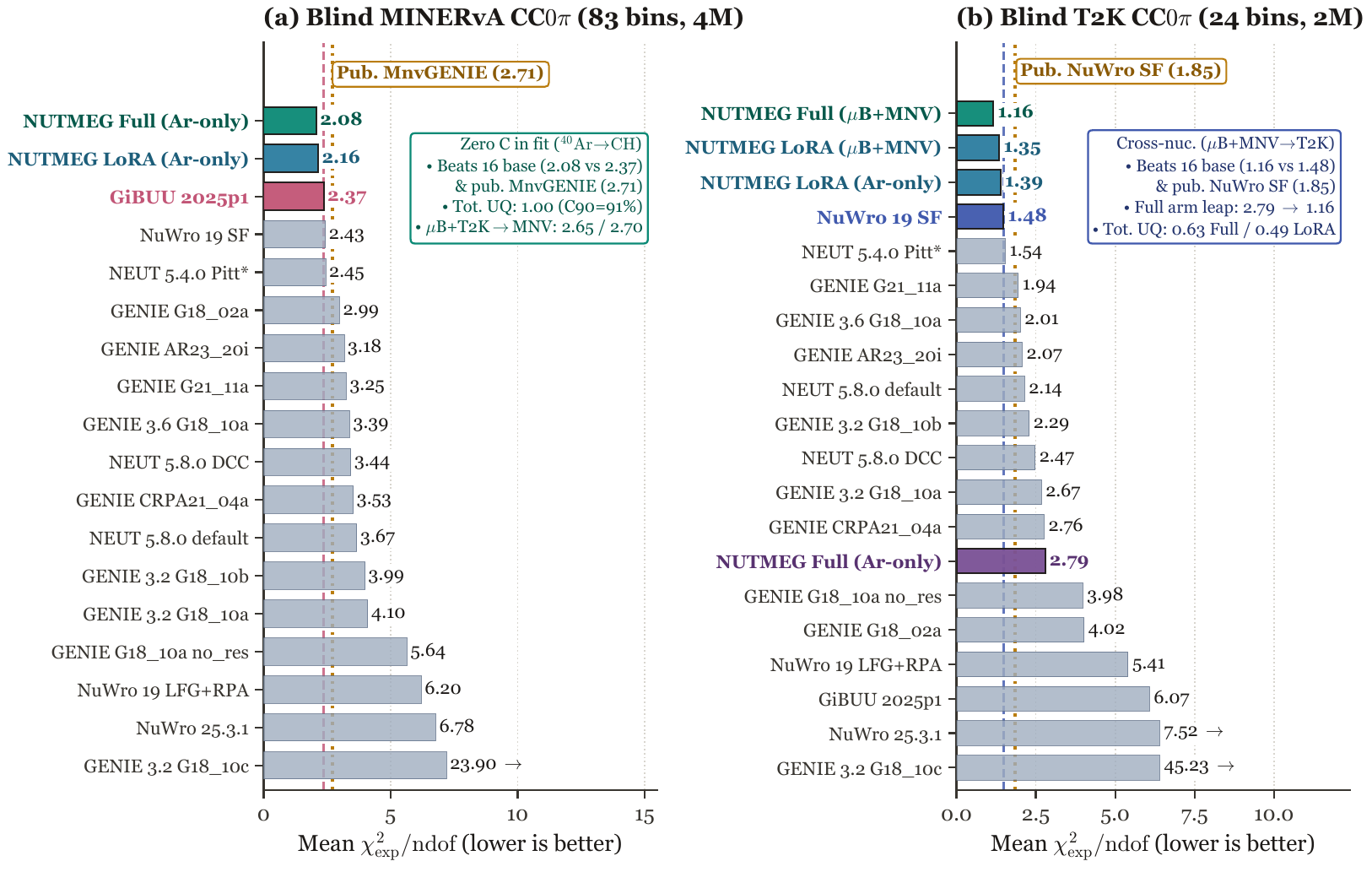}
  \caption{Cross-nucleus transfer scorecards (unweighted observable-mean $\chi^2_{\mathrm{exp}}/\ndof$) comparing adapted \nutmeg{} against all $16$ base models (uniformly emulated bars; native training-bank cross-checks in \cref{tab:app_ch_parity}) and published native references (dotted amber; $^*$marks uncalibrated \texttt{NEUT 5.4.0}).
  \textbf{(a)} Blind MINERvA $\mathrm{CC}0\pi$ ($83$ bins)~\cite{MINERvA:2018_STV,MINERvA:2020_STV}: both zero-carbon-data $^{40}\mathrm{Ar}\to\mathrm{CH}$ \nutmeg{} arms ($2.08$ Full, $2.16$ LoRA) beat all $16$ base models ($2.37$ \texttt{GiBUU}, $2.69$ native \texttt{NuWro 19 SF}) and \texttt{MnvGENIE} ($2.71$).
  \textbf{(b)} Blind T2K $\mathrm{CC}0\pi$ ($24$ bins)~\cite{T2K:2018_CC0pi}: joint $\mu\mathrm{B}+\mathrm{MINERvA}$ conditioning reaches $1.16$ Full ($1.35$ LoRA; Ar-only LoRA $1.39$), beating all $16$ base models ($1.50$ native \texttt{NuWro 19 SF}) and \texttt{NuWro 11q SF} ($1.85$).}
  \label{fig:exp_tr_score}
\end{figure}

For $\mathrm{CH}$ hydrocarbon targets, \nutmeg{} evaluates the per-nucleon cross section $(\sigma_{^{12}\mathrm{C}} + \sigma_p)/13$ for $\mathrm{CC}1\pi$ and $\mathrm{CCinc}$, while for $\nu_\mu\text{--}\mathrm{CH}\;\mathrm{CC}0\pi$ the free-proton contribution vanishes under the published signal definition and cuts, leaving $\sigma_{^{12}\mathrm{C}}/13$.
To suppress finite-sample Monte Carlo noise in sparse transverse tails, all $\mathrm{CH}$ benchmarks in this section use high-statistics unweighted samples ($4\mathrm{M}$ MINERvA and $2\mathrm{M}$ T2K draws per model, keeping finite-MC bias below $0.1/\ndof$; details and native-vs.-emulated cross-checks in \cref{app:datasets}).
When adapted \emph{solely} to MicroBooNE $^{40}\mathrm{Ar}$ data (with zero carbon data in the fit, while retaining $^{12}\mathrm{C}$ in pretraining and the soft theory guardrails of \cref{sec:theory,sec:exp_theory}), both released arms predict blind MINERvA $\mathrm{CC}0\pi$ transverse imbalance~\cite{MINERvA:2018_STV,MINERvA:2020_STV} ($4$ headline observables, $83$ bins; unweighted observable mean $\frac{1}{M}\sum_k \chi^2_k/\ndof_k$) better than all $16$ base models and published \texttt{MnvGENIE v1.0.1} ($2.71$). Converged full-weight \nutmeg{} reaches $2.08/\ndof$ ($\chi^2_{\mathrm{tot}}/\ndof = 1.00$, $C_{90} = 90.5\%$; $6$-observable mean $1.83$ adding $\delta p_{Tx}$ and $\delta p_{Ty}$), and the default merged-LoRA arm reaches $2.16/\ndof$ ($\chi^2_{\mathrm{tot}} = 1.00$, $C_{90} = 89.4\%$; $6$-observable mean $1.86$), versus the top base models \texttt{GiBUU 2025p1} ($2.37$, emulated) and \texttt{NuWro 19 SF} ($2.69$, native bank; \cref{fig:exp_tr_hist,fig:exp_tr_score}).
On blind T2K $\mathrm{CC}0\pi$~\cite{T2K:2018_CC0pi} ($3$ observables, $24$ bins), the argon-only merged-LoRA arm achieves $1.39/\ndof$ ($\chi^2_{\mathrm{tot}}/\ndof = 0.97$, $C_{90} = 91.7\%$; $1.91$ unconstrained), beating all $16$ base models (best native base \texttt{NuWro 19 SF} $= 1.50$; \texttt{NEUT 5.4.0} $= 2.36$) and published \texttt{NuWro 11q SF} ($1.85$), whereas the argon-only full-weight arm scores $2.79/\ndof$ ($\chi^2_{\mathrm{tot}} = 1.06$, $C_{90} = 91.7\%$; $2.32$ unconstrained).

Joint cross-nucleus conditioning (LoRA and full-weight arms with dual $^{40}\mathrm{Ar}+{}^{12}\mathrm{C}$ holdout audits; full tables in \cref{app:datasets}) reveals how joint argon--carbon data shape target-to-target transfer:
\begin{itemize}
  \item \textbf{$\mu\mathrm{B} + \mathrm{MINERvA} \to \text{blind T2K}$:} Adding MINERvA $\mathrm{CH}$ yields a sharp within-arm full-weight leap ($2.79 \to \mathbf{1.16}/\ndof$; LoRA $1.39 \to 1.35/\ndof$) on blind T2K~\cite{T2K:2018_CC0pi} ($\chi^2_{\mathrm{tot}}/\ndof = 0.63$, $C_{90} = 95.8\%$ Full; $0.49$, $100.0\%$ LoRA), clearly beating all $16$ base models (native \texttt{NuWro 19 SF} $= 1.50$) and published \texttt{NuWro 11q SF} ($1.85$).
  \item \textbf{$\mu\mathrm{B} + \mathrm{T2K} \to \text{blind MINERvA}$:} Adding sub-GeV T2K ($p_{\mathrm{tens}} = 0.91$ LoRA / $0.98$ Full) anchors total rate normalization (flux-averaged cross-section ratio $0.90 \to 1.03$ Full / $0.95 \to 1.01$ LoRA) while shifting central $\chi^2_{\mathrm{exp}}/\ndof$ from $2.08$ ($2.16$ LoRA) to $2.65/\ndof$ Full ($2.38$ across all six observables) and $2.70/\ndof$ LoRA ($2.38$ across all six). Simultaneously, finite $^{12}\mathrm{C}$+T2K conditioning noise ($4.1\text{--}4.8\times$ Full / $3.3\text{--}5.7\times$ LoRA larger diagonal $\Sigma_{\mathrm{data}}$ variance across headline STVs) and a broader local BMA ensemble ($N_{\mathrm{eff},K}: 2.18 \to 6.60$ Full / $5.27$ LoRA, with $\beta_{\mathrm{OOD}}: 0.10 \to 0.50$) lower $\chi^2_{\mathrm{tot}}/\ndof$ ($1.00 \to 0.85$, $C_{90} = 90.6\%$ Full / $93.7\%$ LoRA).
\end{itemize}

\subsection{Matched baselines: mixtures, latent subspaces, and native GENIE reweighting}
\label{sec:exp_ablations}
\begin{figure}[htbp]
  \centering
  \includegraphics[width=1.0\linewidth]{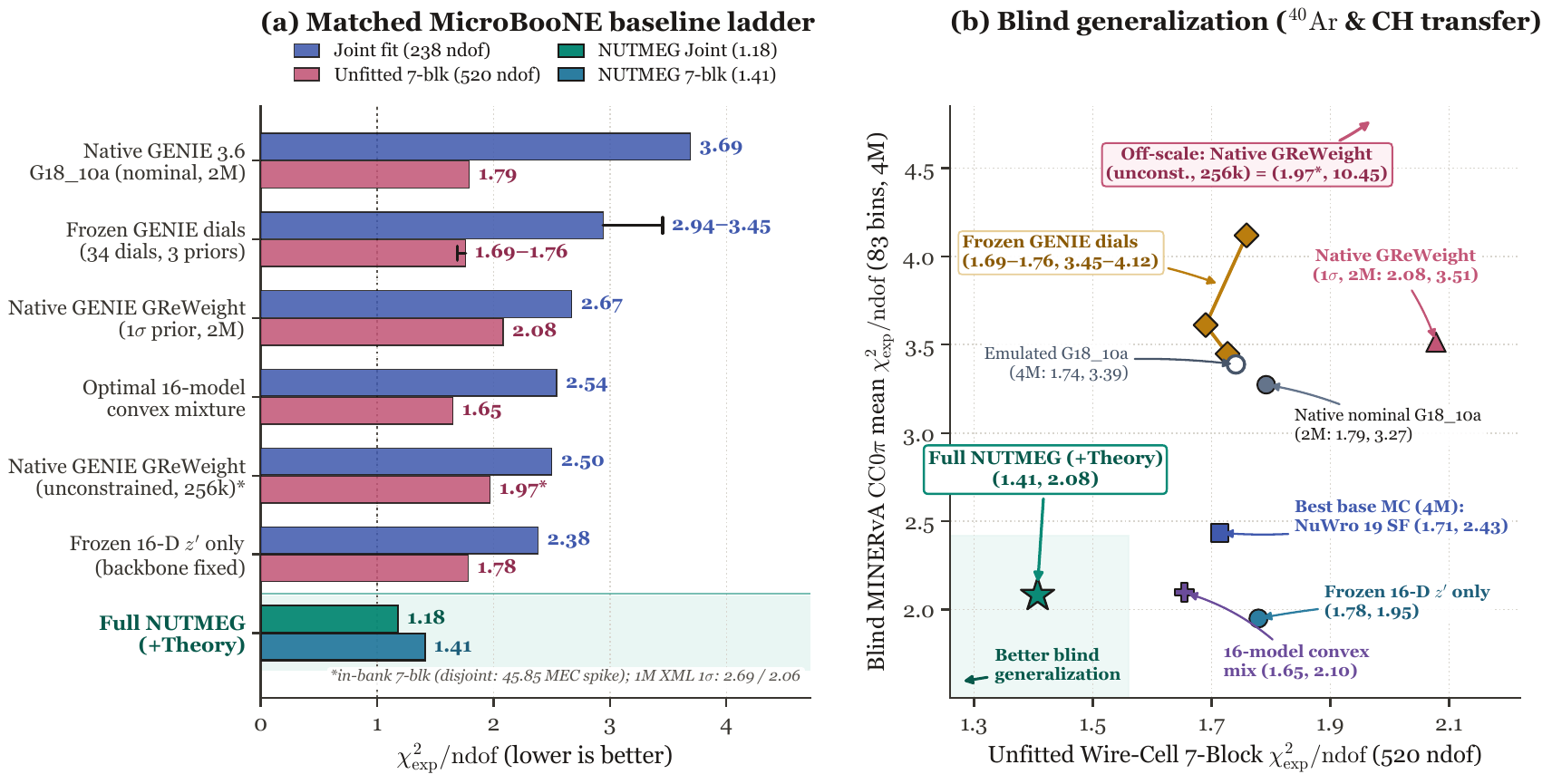}
  \caption{Matched-split MicroBooNE and blind cross-experiment ablation baselines (\cref{tab:exp_ablations}).
  \textbf{(a)} Paired $\chi^2_{\mathrm{exp}}/\ndof$ on the MicroBooNE joint fit ($238\,\ndof$) and unfitted 7-block Wire-Cell suite ($520\,\ndof$): all manifold-restricted baselines stall at $2.38\text{--}3.45/\ndof$ fitted, whereas full \nutmeg{} reaches $1.18$ and $1.41/\ndof$ simultaneously.
  \textbf{(b)} Blind generalization trade-off comparing unfitted Wire-Cell 7-block ($520\,\ndof$) vs.\ blind MINERvA $\mathrm{CC}0\pi$ ($83$ bins): emulated \texttt{G18\_10a} ($1.74, 3.39$) closely tracks native nominal \texttt{GENIE 3.6} ($1.79, 3.27$), full \nutmeg{} (star) occupies the Pareto lower-left corner ($1.41, 2.08$), and native $1\sigma$ \texttt{GReWeight} ($2.08, 3.51$) degrades both blind targets (unconstrained off-scale at $(1.97, 10.45)$).}
  \label{fig:exp_ablations}
\end{figure}

To isolate the gain from adapting off the Monte Carlo manifold, we evaluate a matched baseline ladder on the identical $238\,\ndof$ MicroBooNE fit, the unfitted Wire-Cell suites, and blind $\mathrm{CH}$ transfer to MINERvA and T2K (\cref{tab:exp_ablations,fig:exp_ablations}; full statistical, XML, and native-bank protocols in \cref{app:datasets}).
As a fidelity baseline, nominal emulated \nutmeg{} (at the \texttt{G18\_10a} coordinate) closely tracks native \texttt{GENIE 3.6 G18\_10a} on both $^{40}\mathrm{Ar}$ ($3.70$ vs.\ $3.69/\ndof$ joint; $1.74$ vs.\ $1.79/\ndof$ unfitted 7-block) and $\mathrm{CH}$ ($3.39$ vs.\ $3.36/\ndof$ MINERvA; $2.01$ vs.\ $2.02/\ndof$ T2K). Direct scoring of native $^{12}\mathrm{C}$ training banks further confirms \texttt{NuWro 19 SF} as the strongest native base model on both MINERvA ($2.69$) and T2K ($1.50$), leaving adapted \nutmeg{} ahead of every native base generator (\cref{tab:app_ch_parity}).

Every alternative confined to the pretraining generator manifold or a fixed generator's dial space hits a hard structural floor more than $2\times$ worse than full \nutmeg{} ($1.18/\ndof$) on MicroBooNE. Frozen \texttt{GENIE} dials stall at $2.94\text{--}3.45/\ndof$ across prior strengths, native $32$-dial \texttt{GENIE GReWeight} stalls at $2.67/\ndof$ under a $1\sigma$ prior (or $2.50/\ndof$ unconstrained, driving $13$ dials onto box bounds), the optimal $16$-model convex mixture reaches $2.54/\ndof$ ($60\%$ \texttt{GiBUU} $+$ $40\%$ \texttt{GENIE}), and frozen 16-D $z'$ reaches $2.38/\ndof$. Moreover, native \texttt{GReWeight} worsens blind generalization on both unfitted Wire-Cell ($1.79 \to 2.08/\ndof$) and blind MINERvA ($3.27 \to 3.51/\ndof$ with a $1\sigma$ prior; $10.45/\ndof$ unconstrained), driven largely by strong MEC suppression that distorts kinematic shapes. Regenerating fresh unweighted XML-tuned \texttt{GENIE} events at the $1\sigma$ fit solution reproduces these scores ($2.69$ MicroBooNE, $2.06$ Wire-Cell, $3.86$ MINERvA), confirming that this floor reflects genuine model rigidity rather than importance-sampling variance (\cref{app:datasets}).

On blind MINERvA $\mathrm{CH}$ alone, frozen 16-D $z'$ ($1.95/\ndof$) and the $16$-model convex mixture ($2.10/\ndof$) match or slightly edge argon-only \nutmeg{} ($2.08$ Full / $2.16$ LoRA), because blending \texttt{GiBUU} and \texttt{GENIE} shifts predictions closer to MINERvA. Yet both remain more than $2\times$ worse on the MicroBooNE fit ($2.38\text{--}2.54$ vs.\ $1.18$), trail on unfitted Wire-Cell ($1.65\text{--}1.78$ vs.\ $1.41$), and underperform on blind T2K ($2.08\text{--}2.10$ vs.\ $1.39$ Ar-only LoRA and $1.16$ joint Full). Reconciling exclusive observables across targets simultaneously, while still generating $100\%$ unit-weight events, requires off-manifold generative flexibility.

\begin{table}[htbp]
  \centering
  \footnotesize
  \setlength{\tabcolsep}{3.6pt}
  \resizebox{\linewidth}{!}{%
  \begin{tabular}{lcccccc}
    \toprule
    Baseline / Model & $\mu\mathrm{B}$ Joint ($238$) & WC 7-blk ($520$) & WC 14-blk ($621$) & Blind MNV ($83$) & Blind T2K ($24$) & $\mathrm{ESS}_{\mathrm{rel}}$ \\
    \midrule
    Nominal native \texttt{GENIE 3.6} & $3.69$ & $1.79$ & $2.66$ & $3.27$ & $2.21$ & $100\%$ \\
    Nominal \nutmeg{} (\texttt{G18\_10a} coord.) & $3.70$ & $1.74$ & $2.70$ & $3.39$ & $2.01$ & $100\%$ \\
    Optimal $16$-model convex mixture & $2.54$ & $1.65$ & $2.11$ & $2.10$ & $2.10$ & $100\%$ \\
    Frozen-backbone \texttt{GENIE} dials ($34$) & $2.94\text{--}3.45$ & $1.69\text{--}1.76$ & $2.33\text{--}2.46$ & $3.45\text{--}4.12$ & $1.90\text{--}2.20$ & $100\%$ \\
    Frozen-backbone 16-D $z'$ only & $2.38$ & $1.78$ & $2.06$ & $\mathbf{1.95}$ & $2.08$ & $100\%$ \\
    Native \texttt{GReWeight} ($1\sigma$ prior) & $2.67$ ($2.69^{\mathrm{x}}$) & $2.08$ ($2.06^{\mathrm{x}}$) & $2.69$ ($2.67^{\mathrm{x}}$) & $3.51$ ($3.86^{\mathrm{x}}$) & $2.02$ ($2.07^{\mathrm{x}}$) & $25\text{--}47\%$ ($95\text{--}100\%^{\mathrm{x}}$) \\
    Native \texttt{GReWeight} (unconstrained) & $2.50$ & $1.97^\dagger$ & $2.39^\dagger$ & $10.45$ & $1.40^\ddagger$ & $1.1\text{--}9.5\%$ \\
    \textbf{\nutmeg{} Full (LoRA in parens)} & $\mathbf{1.18}$ ($1.38$) & $\mathbf{1.41}$ ($1.72$) & $\mathbf{1.64}$ ($2.08$) & $2.08$ ($2.16$) & $2.79$ ($1.39$; $\mathbf{1.16}^{\S}$) & $100\%$ \\
    \bottomrule
  \end{tabular}%
  }
  \caption{Matched-split ablation baselines ($\chi^2_{\mathrm{exp}}/\ndof$ on the identical $238\,\ndof$ MicroBooNE fit, $520$- and $621\,\ndof$ Wire-Cell suites, and blind MINERvA / T2K $\mathrm{CH}$ STV; bank sizes and native training-bank parity in \cref{app:datasets}). Footnotes: $^{\mathrm{x}}$fresh unweighted XML-tuned \texttt{gevgen} regeneration at the $1\sigma$ fit solution (plus residual reweighting for non-XML dials); $^\dagger$in-bank evaluation (disjoint-bank MEC weight spikes audited in \cref{app:datasets}); $^\ddagger$importance-weight collapse ($\mathrm{ESS}_{\mathrm{rel}} = 1.1\%$) on T2K; $^{\S}$joint $\mu\mathrm{B}+\mathrm{MINERvA}$ conditioning ($1.16$ Full / $1.35$ LoRA, \cref{sec:exp_transfer}).}
  \label{tab:exp_ablations}
\end{table}

\subsection{Simultaneous 8-panel global fit (\texorpdfstring{$\mu\mathrm{B} + \mathrm{T2K} + \mathrm{MINERvA}$}{uB + T2K + MINERvA})}
\label{sec:exp_global}
\begin{figure}[htbp]
  \centering
  \includegraphics[width=0.95\linewidth]{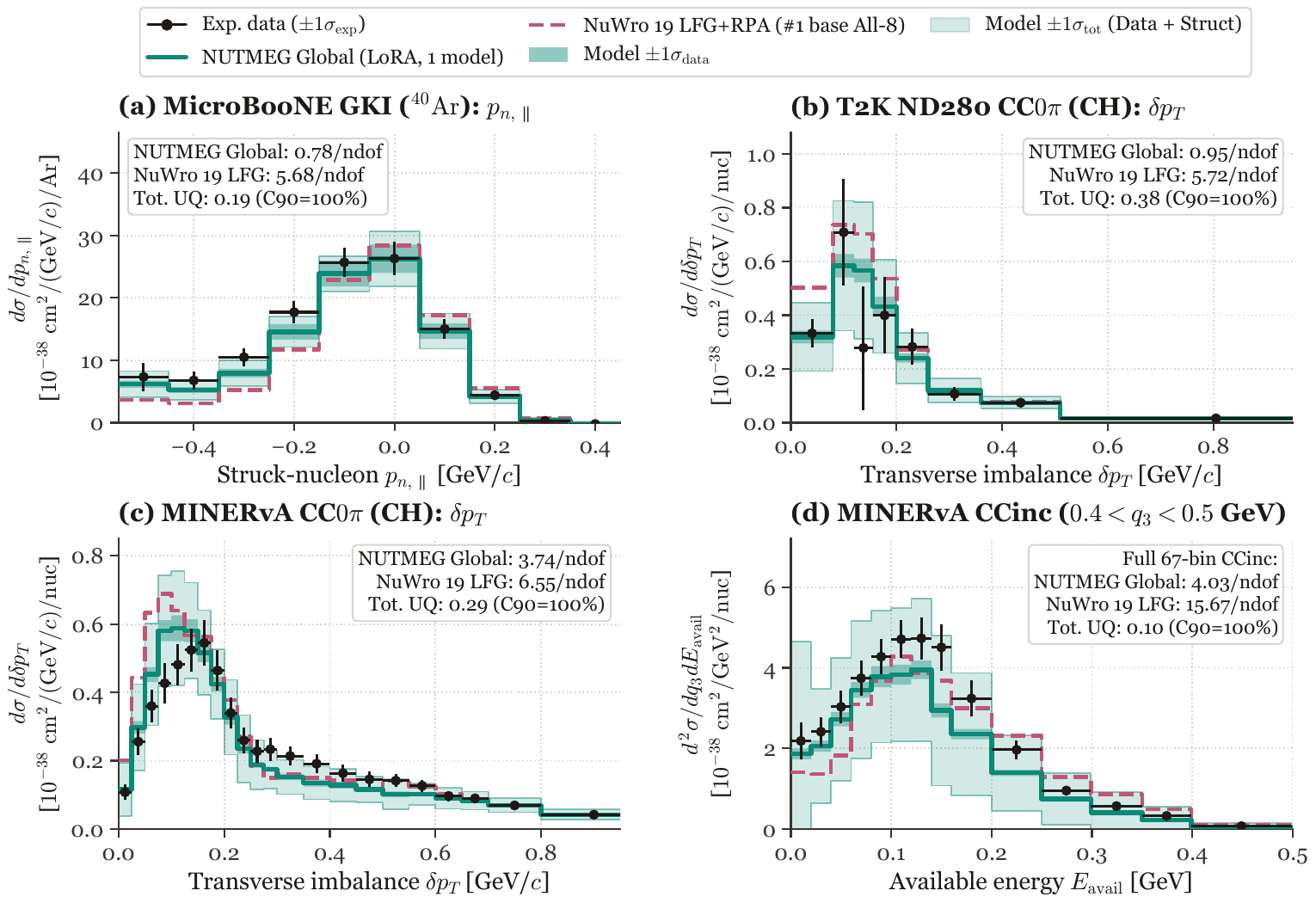}
  \caption{Four representative \emph{in-fit} panels from the 8-panel global fit ($161$ bins, published $C_{\mathrm{exp}}$; blind LOEO in \cref{fig:exp_gl_score}b), comparing adapted \nutmeg{} Global LoRA (teal, with $\pm 1\sigma_{\mathrm{data}}$ and $\pm 1\sigma_{\mathrm{tot}}$ bands) vs.\ \texttt{NuWro 19 LFG+RPA} (dashed rose) on \textbf{(a)} MicroBooNE $p_{n,\parallel}$~\cite{MicroBooNE:2024GKI}, \textbf{(b)} T2K $\delta p_T$~\cite{T2K:2018_CC0pi}, \textbf{(c)} MINERvA $\delta p_T$~\cite{MINERvA:2018_STV,MINERvA:2020_STV}, and \textbf{(d)} MINERvA 2D $\mathrm{CCinc}$ ($0.4 < q_3 < 0.5\GeV$)~\cite{MINERvA:2016_LowRecoil}. Wide $\pm 1\sigma_{\mathrm{tot}}$ bands (e.g., panel~d, yielding $\chi^2_{\mathrm{tot}}/\ndof < 1$) reflect conservative total uncertainties when $\Sigma_{\mathrm{OOD}}$ activates for off-manifold nature.}
  \label{fig:exp_gl_hist}
\end{figure}

\begin{figure}[htbp]
  \centering
  \includegraphics[width=0.95\linewidth]{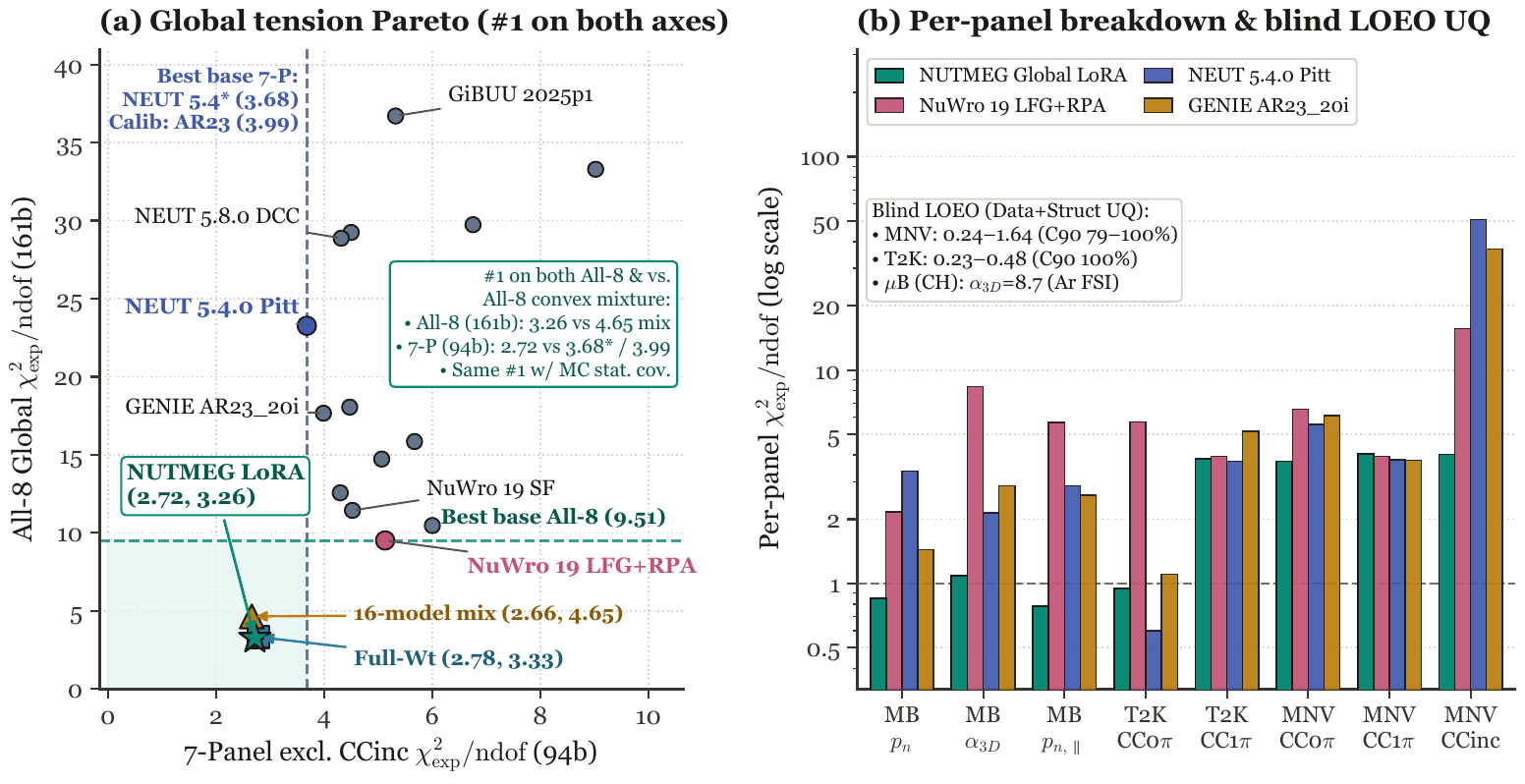}
  \caption{Global 8-panel scorecard~\cite{NuSTEC:2022}.
  \textbf{(a)} Pooled 7-panel subtotal excluding 2D \texttt{MINERvA CCinc} ($94$ bins) vs.\ All-8 global $\chi^2_{\mathrm{exp}}/\ndof$ ($161$ bins) across $18$ models plus the optimal $16$-model convex mixture ($2.66, 4.65$): \nutmeg{} LoRA ranks $\#1$ on All-8 ($3.26$ vs.\ $4.65$ mixture and $9.51$ \texttt{NuWro}) and beats every calibrated base model on the 7-panel subtotal ($2.72$ vs.\ $3.99$ \texttt{GENIE AR23\_20i}; $^*$uncalibrated \texttt{NEUT 5.4.0} sits at $3.68$), unchanged with MC-bank statistical covariance.
  \textbf{(b)} Grouped bar comparison of per-panel $\chi^2_{\mathrm{exp}}/\ndof$ (log scale) for \nutmeg{} Global LoRA and representative base models (\texttt{NuWro 19 LFG+RPA}, \texttt{NEUT 5.4.0 Pitt*}, \texttt{GENIE AR23\_20i}), alongside the blind LOEO $\Sigma_{\mathrm{tot}}$ bin-band summary.}
  \label{fig:exp_gl_score}
\end{figure}

We also extend the NuSTEC multi-experiment benchmark~\cite{NuSTEC:2022} to a simultaneous 8-panel global fit across $161$ bins, evaluated directly against the published experimental covariance matrices $C_{\mathrm{exp}}$ as released (without ad-hoc error inflation). The pool spans three experiments and three distinct interaction topologies: three MicroBooNE $^{40}\mathrm{Ar}$ GKI projections ($28$ bins)~\cite{MicroBooNE:2024GKI}, T2K $\mathrm{CC}0\pi\;\delta p_T$ ($8$) and $\mathrm{CC}1\pi^+$ ($20$)~\cite{T2K:2018_CC0pi,T2K:2020_CC1pi}, and MINERvA $\mathrm{CC}0\pi\;\delta p_T$ ($24$), $\mathrm{CC}1\pi^\pm$ ($14$), and 2D low-recoil $\mathrm{CCinc}$ ($67$)~\cite{MINERvA:2018_STV,MINERvA:2020_STV,MINERvA:2015_CC1pi,MINERvA:2016_LowRecoil}. Separate-beamline and cross-release blocks enter block-diagonally (\cref{tab:exp_datasets,fig:exp_gl_hist,fig:exp_gl_score}), and during optimization we apply inverse-square-root panel balancing ($w_p \propto n_p^{-1/2}$) so larger panels do not overwhelm smaller ones.

A central subtlety of this benchmark is the odd-one-out role of 2D \texttt{MINERvA CCinc}. Statistically, it accounts for $67/161$ ($42\%$) of all bins; physically, unlike the other seven exclusive $\mathrm{CC}0\pi$ and $\mathrm{CC}1\pi$ panels, it is an inclusive $(q_3, E_{\mathrm{avail}})$ measurement spanning the quasielastic--$\Delta$ dip region dominated by $2p2h$/MEC and $\Delta$-absorption dynamics (\cref{sec:intro_why_struggle}), where conventional generators show extreme tension ($\chi^2_{\mathrm{exp}}/\ndof \approx 15\text{--}50$; \cref{fig:exp_gl_score}b). We therefore report both the full 8-panel pooled score ($\sum_k\chi^2_k / \sum_k\ndof_k$) and the 7-panel exclusive subtotal excluding 2D \texttt{MINERvA CCinc} ($94$ bins), verifying that global gains do not come solely from that single inclusive panel.

On the full 8-panel benchmark, a single adapted \nutmeg{} LoRA model ranks $\#1$ in-fit at $3.26/\ndof$ ($3.33/\ndof$ full-weight), nearly $3\times$ lower than the best single base model (\texttt{NuWro 19 LFG+RPA} $= 9.51$) and $1.4\times$ better than the optimal $16$-model convex mixture ($4.65/\ndof$). On the 7-panel exclusive subtotal, the same LoRA model achieves $2.72/\ndof$ ($2.78/\ndof$ full-weight), matching the All-8-fitted $16$-model convex mixture ($2.66/\ndof$) and clearly beating every calibrated base generator (best calibrated base \texttt{GENIE AR23\_20i} $= 3.99/\ndof$; uncalibrated \texttt{NEUT 5.4.0} sits at $3.68$ while exploding to $23.27$ on All-8). Notably, fitting a $16$-model convex mixture to those $7$ panels alone improves the subtotal ($2.34/\ndof$) only by driving All-8 to $9.61/\ndof$, whereas \nutmeg{} reconciles both simultaneously. Because cross-projection experimental covariances among the three MicroBooNE GKI panels are unpublished, we verify that down-weighting the three panels equally by $1/3$, keeping any single GKI panel, or dropping MicroBooNE entirely leaves \nutmeg{} ranked $\#1$ on both metrics (full sensitivity table and tension checks in \cref{app:datasets}). Satterthwaite tension diagnostics further isolate MINERvA as the primary source of global inter-experiment tension ($p_{\mathrm{tens}} = 1.8\times 10^{-6}$ globally vs.\ $0.17$ when MINERvA is omitted).

Finally, blind Leave-One-Experiment-Out (LOEO) tests probe out-of-experiment generalization and uncertainty calibration (\cref{fig:exp_gl_score}b; per-panel scores in \cref{app:datasets}). Propagating $\Sigma_{\mathrm{tot}}$ yields conservative bin-band consistency on blind MINERvA ($\chi^2_{\mathrm{tot}}/\ndof = 0.24\text{--}1.64$, $C_{90} = 79\text{--}100\%$, with $\Sigma_{\mathrm{OOD}}$ absorbing the off-manifold tension on 2D $\mathrm{CCinc}$) and blind T2K ($0.23\text{--}0.48/\ndof$, $C_{90} = 100\%$). By contrast, holding out MicroBooNE and fitting solely on $\mathrm{CH}$ gives pooled $\chi^2_{\mathrm{exp}}/\ndof = 4.96$ LoRA ($3.75$ Full) and $\chi^2_{\mathrm{tot}}/\ndof = 2.75$ LoRA ($1.66$ Full; $C_{90} = 82.1\%$), driven by the angular FSI variable $\alpha_{3\mathrm{D}}$ ($8.73/\ndof$). This transparently shows that heavy-nucleus $^{40}\mathrm{Ar}$ FSI cannot be extrapolated purely from light-nucleus $\mathrm{CH}$ data alone.

\FloatBarrier
\subsection{Adaptation-time theory-constraint gains}
\label{sec:exp_theory}
\begin{figure}[htbp]
  \centering
  \includegraphics[width=0.92\linewidth]{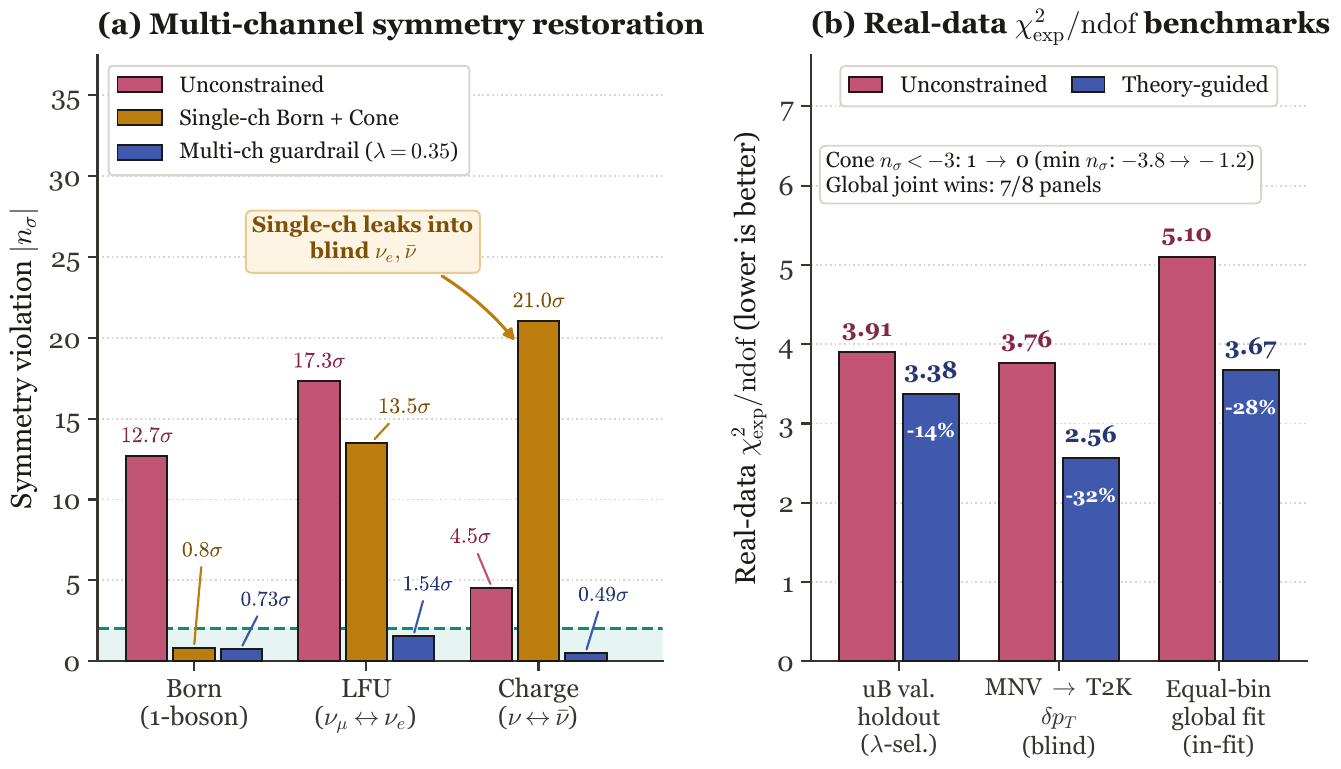}
  \caption{Adaptation-time multi-channel weak-scattering guardrail on real data ($\lambda = 0.35$, selected on the 55-bin MicroBooNE validation holdout in \cref{fig:theory_pareto_app} and held fixed on all untouched benchmarks).
  \textbf{(a)} Born, LFU, and charge-symmetry $|n_\sigma|$ after MicroBooNE $\nu_\mu\text{--}^{40}\mathrm{Ar}$ tuning: unconstrained (rose), single-channel (amber, leaking $13.5\text{--}21.0\sigma$ into $\nu_e$/$\bar{\nu}_\mu$), and full multi-channel guardrail (indigo, all inside $|n_\sigma| \le 2$).
  \textbf{(b)} Real-data $\chi^2_{\mathrm{exp}}/\ndof$ gains across the validation-selected MicroBooNE LoRA holdout ($-14\%$), untouched blind 112-D cross-energy MINERvA $\delta p_T \to$ T2K $\delta p_T$ ($-32\%$), and the in-fit equal-bin global LoRA fit ($-28\%$, $5.10 \to 3.67$).}
  \label{fig:theory_adapt}
\end{figure}

Across these real-data fits, applying the multi-channel soft weak-scattering guardrail of \cref{sec:theory_laws} over a broadband $[0.15, 6.0]\GeV$ pool ($\nu_\mu\text{--}^{40}\mathrm{Ar}$, $\nu_e\text{--}^{40}\mathrm{Ar}$, $\nu_\mu\text{--}^{12}\mathrm{C}$, $\bar{\nu}_\mu\text{--}^{12}\mathrm{C}$) simultaneously restores electroweak consistency and stabilizes blind real-data generalization (\cref{fig:theory_adapt}):
\begin{itemize}
  \item \textbf{Multi-channel symmetry restoration (\cref{fig:theory_adapt}a):} Constraining only the fitted $\nu_\mu$ channel leaves unmeasured $\nu_e$ and $\bar{\nu}_\mu$ channels drifting by $13.5\text{--}21.0\sigma$. The full multi-channel guardrail cuts Born violations by $89\text{--}94\%$, removes $>3\sigma$ positivity violations ($1 \to 0$), and keeps all blind channels inside $|n_\sigma| \le 2$.
  \item \textbf{Choosing the guardrail strength and preventing overfitting (\cref{fig:theory_adapt}b):} During adaptation, the soft theory constraints enter the loss with an overall scalar penalty weight $\lambda$ setting their strength relative to the experimental data $\chi^2$ ($\lambda = 0$ disables the guardrail; larger $\lambda$ enforces the electroweak priors more strongly). We calibrate $\lambda = 0.35$ once on a 55-bin MicroBooNE validation holdout (\cref{fig:theory_pareto_app}, cutting validation $\chi^2_{\mathrm{exp}}/\ndof$ by $-14\%$) and hold it fixed across every external benchmark. At this fixed strength, the guardrail improves blind cross-energy $\mathrm{CH}$ transfer (fitting MINERvA $\delta p_T$ and predicting T2K $\delta p_T$) by $-32\%$ ($3.76 \to 2.56/\ndof$), and stabilizes the equal-bin 8-panel global LoRA fit by $-28\%$ ($5.10 \to 3.67/\ndof$), preventing the importance-weight collapse and rejected optimization steps seen without regularization (\cref{app:datasets}).
  \item \textbf{Impact on the main MicroBooNE and cross-nucleus arms:} On the argon-only MicroBooNE adaptations (\cref{sec:exp_microboone,sec:exp_transfer}), enabling the guardrail improves unfitted Wire-Cell predictions ($1.45 \to 1.41/\ndof$ Full) and blind T2K LoRA transfer ($1.91 \to 1.39/\ndof$). On full-weight blind $\mathrm{CH}$ transfer, central $\chi^2_{\mathrm{exp}}/\ndof$ shifts modestly upward ($1.92 \to 2.08$ MINERvA; $2.32 \to 2.79$ T2K) as the penalty resists over-extrapolating argon-only shifts into carbon, while total-uncertainty $\chi^2_{\mathrm{tot}}/\ndof$ improves on both ($1.14 \to 1.00$ MINERvA; $1.26 \to 1.06$ T2K, the latter reflecting wider propagated total uncertainty).
\end{itemize}

\begin{table}[htbp]
  \centering
  \footnotesize
  \setlength{\tabcolsep}{3.4pt}
  \resizebox{\linewidth}{!}{%
  \begin{tabular}{lccccc}
    \toprule
    Benchmark & $\ndof$ / Bins & Full-Weight & LoRA (\texttt{model.pt}) & Best Base MC & Best $\chi^2_{\mathrm{tot}}/\ndof$ ($C_{68}/C_{90}$) \\
    \midrule
    $\mu\mathrm{B}$ Joint Fit (2D $N_p$ + 1D $0p/Np$) & $238\,\ndof$ & $\mathbf{1.18}$ & $1.38$ & $3.01$ (\texttt{GiBUU}) & In-fit ($p_{\mathrm{tens}} = 0.92$) \\
    $\mu\mathrm{B}$ Unfitted Wire-Cell (7 blocks) & $520\,\ndof$ & $\mathbf{1.41}$ & $1.72$ & $1.55$ (\texttt{NuWro LFG}) & $\mathbf{0.85}$ [$0.91^\dagger$] ($76.5/92.5\%$) \\
    $\mu\mathrm{B}$ Unfitted $E$-Transfer (3 blocks) & $43\,\ndof$ & $\mathbf{0.81}$ & $0.98$ & $1.67$ (\texttt{NuWro SF}) & $\mathbf{0.63}$ [$0.66^\dagger$] ($81.4/93.0\%$) \\
    $\mu\mathrm{B}(^{40}\mathrm{Ar}) \to$ Blind MINERvA ($\mathrm{CH}$) & $83$ bins & $\mathbf{2.08}$ & $2.16$ & $2.69^*$ (\texttt{NuWro SF}) & $\mathbf{1.00}$ ($74/89\%$ LoRA; $64/91\%$ Full) \\
    $\mu\mathrm{B}(^{40}\mathrm{Ar}) \to$ Blind T2K ($\mathrm{CH}$) & $24$ bins & $2.79$ & $\mathbf{1.39}$ & $1.50^*$ (\texttt{NuWro SF}) & $\mathbf{0.97}$ ($75/92\%$ LoRA) \\
    $\mu\mathrm{B} + \mathrm{MNV} \to$ Blind T2K ($\mathrm{CH}$) & $24$ bins & $\mathbf{1.16}$ & $1.35$ & $1.50^*$ (\texttt{NuWro SF}) & $\mathbf{0.49}$ ($83/100\%$ LoRA; $0.63$, $83/96\%$ Full) \\
    $\mu\mathrm{B} + \mathrm{T2K} \to$ Blind MINERvA ($\mathrm{CH}$) & $83$ bins & $\mathbf{2.65}$ & $2.70$ & $2.69^*$ (\texttt{NuWro SF}) & $\mathbf{0.85}$ ($73/94\%$ LoRA; $73/91\%$ Full) \\
    \textbf{In-fit} Global 8-Panel (All-8 / excl.\ CCinc) & $161 / 94$ & $3.33 / 2.78$ & $\mathbf{3.26} / \mathbf{2.72}$ & $9.51 / 3.99^a$ (mix $4.65/2.66$) & LOEO $\chi^2_{\mathrm{exp}}$ ($3.75\text{--}44.2$); $\chi^2_{\mathrm{tot}} \le 1.64$ CH ($1.66\text{--}2.75$ $\mu\mathrm{B}$) \\
    \bottomrule
  \end{tabular}%
  }
  \caption{Summary of \nutmeg{} real-data benchmarks across converged full-weight and default merged-LoRA arms (all theory-regularized from \texttt{nutmeg-m2-50gev}; LoRA Wire-Cell and Ar-only transfer rows evaluated directly on the default released \texttt{model.pt} arm). Estimator definitions: full correlated $\chi^2/\ndof$ on range-projected published $C_{\mathrm{exp}}$ for MicroBooNE (rows 1--3), unweighted observable-mean $\frac{1}{M}\sum_k \chi^2_k/\ndof_k$ for STV transfer (rows 4--7), and bin-weighted pooled $\sum_k \chi^2_k / \sum_k \ndof_k$ for the 8-panel global fit (row 8). $^*$Best native MC training-bank score (emulated \texttt{GiBUU 2025p1} scores $2.37$ on MINERvA; full native-vs.-emulated audit in \cref{tab:app_ch_parity}); $^a$$\#1$ calibrated base on the 7-panel subtotal (\texttt{GENIE AR23\_20i}; uncalibrated \texttt{NEUT 5.4.0} sits at $3.68$, $23.27$ All-8); $^\dagger$PSD cross-covariance-subtracted Wire-Cell $\chi^2_{\mathrm{tot}}/\ndof$ ($0.91$ on $520\,\ndof$, $0.66$ on $43\,\ndof$; \cref{sec:exp_microboone}).}
  \label{tab:exp_scorecard}
\end{table}

%% file: sections/07_release_and_scope.tex
\section{Community Release, Practical Usage, and Scope Boundaries}
\label{sec:release}

\subsection{Released software, verified checkpoints, and uncertainty bundles}
\label{sec:release_artifacts}
The v0.1 community release ships public code, verified Hugging Face checkpoints, and lightweight pure-CPU uncertainty bundles (\cref{tab:release_artifacts}):
\begin{itemize}
  \item \textbf{Public package \& CLI:} \texttt{nutmeg} (\url{https://github.com/NUTMEG-Generator/nutmeg}, MIT license; tagged release \texttt{v0.1}, with Zenodo archival metadata for DOI minting), providing \texttt{nutmeg download}, \texttt{sample}, \texttt{adapt}, \texttt{validate}, \texttt{uq}, and input converters (\texttt{convert-gst}, \texttt{convert-nuisflat}).
  \item \textbf{Foundation model} (\texttt{nutmeg-m2-50gev}): $21.5\mathrm{M}$-parameter $[0.11, 50.0)\GeV$ foundation checkpoint (\texttt{model.pt}, $82.7\text{ MB}$), 16-model/18-channel registry, config contract, and Fisher-metric/rate tables (\url{https://huggingface.co/NUTMEG-Generator/nutmeg-m2-50gev}).
  \item \textbf{MicroBooNE tune \& 112-D UQ bundles} (\texttt{nutmeg-m2-microboone-tune}, \url{https://huggingface.co/NUTMEG-Generator/nutmeg-m2-microboone-tune}): Two checkpoints adapted to joint MicroBooNE BNB $^{40}\mathrm{Ar}$ data~\cite{MicroBooNE:2026_4Dp,MicroBooNE:2024WireCell}, paired with $16{,}384$-event evaluation banks and two complementary pure-CPU uncertainty bundles:
  \begin{itemize}
    \item \emph{Choosing a checkpoint:} The default \texttt{model.pt} applies a low-rank (LoRA) adaptation and is the recommended general-purpose choice, preserving the best balance across beam energies and targets (including blind T2K at $1.39/\ndof$ and blind MINERvA at $2.16/\ndof$). The companion \texttt{model\_r10\_bma\_full.pt} updates all $21.5\mathrm{M}$ weights, achieving the tightest $^{40}\mathrm{Ar}$ fit ($1.18/\ndof$ joint; $1.41/\ndof$ unfitted Wire-Cell) and lowest blind MINERvA score ($2.08/\ndof$), at the trade-off of larger drift on sub-GeV blind T2K ($2.79/\ndof$).
    \item \emph{In-domain BNB UQ bundle (\texttt{jvp\_release\_112d*.npz}, $7.6\text{ MB}$):} Built for standalone Booster Neutrino Beam / SBN-like $^{40}\mathrm{Ar}$ analyses (propagating uncertainties without assuming shared-beamline flux correlations with MicroBooNE, i.e., Mode~A in \cref{app:multi_exp_uq}). It packages $B = 128$ precomputed tangent-space bootstrap parameter draws (encoding experimental-noise uncertainty $\Sigma_{\mathrm{data}}$) alongside MicroBooNE-weighted local Bayesian Model Average (BMA) prior weights, allowing users to compute full uncertainties on custom observables in milliseconds on CPU without refitting.
    \item \emph{Long-baseline / out-of-domain UQ bundle ($0.62\text{--}1.05\text{ MB}$):} Because BNB-specific local BMA weights concentrate tightly on the few generators closest to MicroBooNE, extrapolating to different energies or long-baseline beams (such as DUNE or Hyper-K) requires broader model diversity (\cref{sec:uq_struct,sec:uq_validation}). The compact companion archives \texttt{uq/\allowbreak track2\_\allowbreak uq\_\allowbreak bundle\_\allowbreak r10\_\allowbreak bma\_\allowbreak \{lora,full\}.npz} store the full 16-generator tangent-space basis needed to evaluate geometry-based global (\texttt{SKE}) or hybrid vetoed (\texttt{SKE}) priors.
  \end{itemize}
\end{itemize}

\begin{table}[htbp]
  \centering
  \footnotesize
  \renewcommand{\arraystretch}{1.06}
  \setlength{\tabcolsep}{4.5pt}
  \resizebox{\linewidth}{!}{%
  \begin{tabular}{lll}
    \toprule
    Artifact File & Description & SHA-256 Prefix \\
    \midrule
    \multicolumn{3}{l}{\textbf{Repository:} \texttt{NUTMEG-Generator/nutmeg-m2-50gev}} \\
    \texttt{model.pt} & Step-$80{,}000$ foundation weights ($82.7\text{ MB}$) & \texttt{2111eefaf59c}\ldots \\
    \texttt{worlds.json} & 16-model / 18-channel registry & \texttt{55c158b56161}\ldots \\
    \texttt{config.json} & Resolved $[0.11, 50.0)\GeV$ contract & \texttt{5133828cf458}\ldots \\
    \texttt{uq/zmap\_fisher.npz} & 18-channel Fisher matrices \& $z'$ coordinates & \texttt{ff6f45ea74ee}\ldots \\
    \texttt{uq/world\_rates\_bnb.npz} & BNB flux-folded cross-section table & \texttt{ca91409e6fa1}\ldots \\
    \midrule
    \multicolumn{3}{l}{\textbf{Repository:} \texttt{NUTMEG-Generator/nutmeg-m2-microboone-tune}} \\
    \texttt{model.pt} & Merged LoRA MicroBooNE tune ($82.7\text{ MB}$) & \texttt{ac5ee0acc858}\ldots \\
    \texttt{lora\_adapter\_r10\_bma.pt} & Standalone LoRA adapter delta ($2.7\text{ MB}$) & \texttt{bda89d994ff0}\ldots \\
    \texttt{model\_r10\_bma\_full.pt} & Converged full-weight MicroBooNE tune ($82.8\text{ MB}$) & \texttt{61c2f0390d8a}\ldots \\
    \texttt{jvp\_release\_112d.npz} & 112-D tangent UQ bundle, LoRA arm ($7.6\text{ MB}$) & \texttt{1a83ec1ba54d}\ldots \\
    \texttt{jvp\_release\_112d\_full.npz} & 112-D tangent UQ bundle, converged full ($7.6\text{ MB}$) & \texttt{3af781be12c0}\ldots \\
    \texttt{uq\_central\_events\_lora.npz} & $16{,}384$ central BNB events, LoRA ($11.1\text{ MB}$) & \texttt{6b52c724324f}\ldots \\
    \texttt{uq\_central\_events\_full.npz} & $16{,}384$ central BNB events, converged full ($13.5\text{ MB}$) & \texttt{dd7d67df50e6}\ldots \\
    \texttt{uq/track2\_uq\_bundle\_r10\_bma\_lora.npz} & Full 16-world SKE/LOFO UQ bundle, LoRA ($0.62\text{ MB}$) & \texttt{d677f456f3f1}\ldots \\
    \texttt{uq/track2\_uq\_bundle\_r10\_bma\_full.npz} & Full 16-world SKE/LOFO UQ bundle, converged full ($1.05\text{ MB}$) & \texttt{36160c06f040}\ldots \\
    \bottomrule
  \end{tabular}%
  }
  \caption{Verified v0.1 Hugging Face release artifacts and 12-character SHA-256 prefixes (full 64-character digests are provided in \texttt{SHA256SUMS.txt} in each repository).}
  \label{tab:release_artifacts}
\end{table}

\subsection{Three practical community workflows}
\label{sec:release_workflows}
\begin{enumerate}
  \item \textbf{Drop-in unweighted event generation:} Generate unit-weight exclusive events for any supported channel and energy (either fixed via \texttt{-{}-energy} or uniform range via \texttt{-{}-energy-min}/\texttt{-{}-energy-max}) into \texttt{.h5} or \texttt{.npz} files at $\sim 1{,}600\text{--}5{,}000\text{ events/s}$ per A100 GPU (selecting generator coordinate via \texttt{-{}-world <tune|centroid>} or \texttt{-{}-zprime}; omitting \texttt{-{}-world} defaults to \texttt{GENIE 3.6 G18\_10a} on \texttt{nutmeg-m2-50gev} and the adapted central tune on tuned checkpoints, while custom fluxes and external ROOT/NUISANCE event banks enter via the Python API and \texttt{nutmeg} conversion helpers \texttt{convert-gst} and \texttt{convert-nuisflat}):
  \begin{quote}\begin{minipage}{\linewidth}\footnotesize\ttfamily
  nutmeg sample -{}-model NUTMEG-Generator/nutmeg-m2-50gev \textbackslash\\
  \hspace*{1.5em}-{}-channel nu14\_Ar40 -{}-world G18\_10a -{}-events 10000 \textbackslash\\
  \hspace*{1.5em}-{}-energy-min 0.2 -{}-energy-max 5.0 -{}-out events.h5
  \end{minipage}\end{quote}
  \item \textbf{Pure-CPU, zero-PyTorch uncertainty evaluation on custom observables \& new fluxes:} Load \texttt{jvp\_release\_112d.npz} together with its coupled $16{,}384$-event BNB $\nu_\mu\text{--}^{40}\mathrm{Ar}$ bank \texttt{uq\_central\_events\_lora.npz} (from which observable arrays \texttt{num\_values}, selection masks, and flux ratios are constructed) in pure NumPy ($<0.5\text{ GB}$ RAM, $<0.1\text{ s}$ CPU; defaulting to standalone local BMA propagation with scale-invariant correlation-matrix shrinkage whenever no target $C_{\mathrm{exp}}$ is passed):
  \begin{quote}\begin{minipage}{\linewidth}\footnotesize\ttfamily
  from nutmeg.uq.jvp\_release import UQReleaseBundle\\
  bundle = UQReleaseBundle.load("jvp\_release\_112d.npz")\\
  res = bundle.evaluate\_custom\_observable(\\
  \hspace*{1.5em}num\_values, den\_mask=sel, flux\_ratio=w\_flux)\\
  central, cov\_tot, ess\_min = res.central, res.cov\_tot, res.ess\_min
  \end{minipage}\end{quote}
  An automatic event-reweighting $\mathrm{ESS} < 0.30$ flag (\texttt{res.low\_ess\_warning}) signals when large flux shifts require falling back from pure-CPU reweighting to shifted-weight PyTorch neural sampling ($\Delta\alpha \mapsto \Delta\theta$) using the full checkpoint. One important domain caveat applies: because \texttt{jvp\_release\_112d.npz} uses BNB-only local BMA weighting ($N_{\mathrm{eff},K} = 2.00$, $65.7\%$ \texttt{GiBUU}), applying it to out-of-domain long-baseline fluxes collapses oscillation coverage (\cref{sec:uq_validation}) even when $\mathrm{ESS} \ge 0.96$ (so \texttt{ESS} $< 0.30$ does not warn); for off-BNB or long-baseline fluxes, evaluate global or hybrid vetoed \texttt{SKE} using the multi-world bundle (\texttt{uq/\allowbreak track2\_uq\_\allowbreak bundle\_r10\_\allowbreak bma\_\{lora,full\}.npz}) via \texttt{compute\_\allowbreak invariant\_\allowbreak v25\_t1\_cov}.
  \item \textbf{Tuning to new measurements:} Adapt \texttt{nutmeg-m2-50gev} to any published release (explicit $J_{\mathrm{det}}$, separated $(C_{\mathrm{stat}}, C_{\mathrm{syst}})$, or $C_{\mathrm{tot}}$) with Woodbury profiling and soft theory guardrails via \texttt{nutmeg adapt}.
\end{enumerate}

\subsection{Honest scope boundaries}
\label{sec:release_scope}
Key limitations defining the v0.1 scope and active follow-up work:
\begin{itemize}
  \item \textbf{Unpropagated meta-uncertainties:} $\Sigma_{\mathrm{tot}}$ does not yet include training-seed variance, neural-architecture inductive bias, or residual surrogate error against base MCs.
  \item \textbf{Purely orthogonal, normalization-only, and unspanned directions:} Effects leaving zero imprint on all measured bins ($\delta_{\mathrm{eff}} = 0$) or pure overall normalization mismatches annihilated by $S_m$ cannot trip the $\Sigma_{\mathrm{OOD}}$ gate and rely on prior-dominance susceptibility tags ($\chi_g$) and multi-domain data. Conversely, strongly pinned directions ($\chi_g \to 0$ when $J_G$ lies inside $\mathrm{row}(J_H)$ at high statistics) drive $\Sigma_{\mathrm{OOD}}(G) \to 0$ even when $\delta_{\mathrm{eff}} > 0$. Normalizing shape blocks by $d_m = n_m - 1$ also suppresses finely binned multi-differential discrepancies relative to coarse blocks; a binning-invariant formulation and expanded $\nu_e / \bar{\nu}_\mu / {}^{16}\mathrm{O}$ / $10\text{--}50\GeV$ probes are deferred to future versions alongside nested-CV calibration directly in 112-D. Finally, both $\Sigma_{\mathrm{in}}$ and $\Sigma_{\mathrm{OOD}}$ assign zero variance orthogonal to the 112-D tangent subspace built on broadband $\nu_\mu\text{--}^{40}\mathrm{Ar}$ probes.
  \item \textbf{Genuine dataset tension and multi-release covariance:} Physical tensions across pulled datasets (e.g., $\mu\mathrm{B}+\mathrm{MNV}+\mathrm{T2K}$ globally at $p_{\mathrm{tens}} = 1.8\times 10^{-6}$ LoRA / $4.5\times 10^{-45}$ Full, vs.\ $0.92$ within MicroBooNE) are exposed diagnostically via $p_{\mathrm{tens}}$ rather than masked by $\Sigma_{\mathrm{struct}}$; coupling cross-release J-PARC (T2K) and NuMI (MINERvA) beamline flux correlations and parametric cross-paper MicroBooNE stat/det correlations is planned for future versions.
  \item \textbf{Likelihood emission-order conditioning and large-step audits:} As detailed in \cref{app:arch}, downstream likelihoods evaluate the augmented density conditioned on the emitted sequence (\texttt{c63\_perm}); permutation-marginalized external-event likelihoods (\cref{sec:future_inversion}) and large-step importance-ratio audits are slated for future versions.
  \item \textbf{QED radiative corrections and real $eA \to \nu A$ bridge:} The published neutrino cross sections fitted in v0.1 do not unfold outgoing-charged-lepton QED bremsstrahlung or Coulomb distortion (effects that enter at the $1\text{--}5\%$ level and are significantly larger for $e^\pm$ than $\mu^\pm$~\cite{Tomalak:2022_QED}). Extending synthetic electron-to-neutrino transfer (\cref{sec:future_crossdomain}) to real $eA$ data requires consistent QED radiative treatment alongside acceptance and source-geometry modeling.
  \item \textbf{Channel, species, and detector-simulation scope:} \texttt{nutmeg-m2-50gev} omits CE$\nu$NS ($<0.11\GeV$) and $\nu_\tau$, and requesting an unseen target absent from v0.1's 18-channel \texttt{worlds.json} registry (such as $^{56}\mathrm{Fe}$) is rejected at load time rather than silently extrapolated. Within the 18 trained channels, real-data tuning and validation in v0.1 cover few-GeV charged-current $\nu_\mu$ scattering ($\lesssim 5\text{--}10\GeV$) on $^{40}\mathrm{Ar}$ and $\mathrm{CH}$; experimental validation on $^{16}\mathrm{O}$/water, $\bar{\nu}_\mu$, $\nu_e$, $\bar{\nu}_e$, neutral-current channels, and $10\text{--}50\GeV$ DIS remains open follow-up work. Finally, the DUNE-like and T2K-like benchmarks (\cref{sec:uq_validation}) run in linearized bundle-replay mode over frozen calorimetric/QE FD banks with solar/reactor/$\delta_{\mathrm{CP}}$ parameters fixed (and the 8 primary truth models drawn from the 16-model roster alongside unseen \texttt{G18\_10a\_hf\_qel}), rather than full Geant4/LArTPC detector simulation.
\end{itemize}

%% file: sections/08_future_avenues.tex
\section{Future Avenues: Cross-Domain Priors, Theory-Space Geometry, and Likelihood Inversion}
\label{sec:future}

\subsection{Broad cross-domain prior program (\texorpdfstring{$eA$, $hA$, $\nu\mathrm{H}$/Lattice, DIS}{eA, hA, nuH/Lattice, DIS})}
\label{sec:future_crossdomain}
From a representation-learning perspective, pretraining a shared exact-conservation generator jointly across theory-grounded synthetic banks and diverse experimental domains ($eA$, $hA$, $\nu\mathrm{H}$/$\nu\mathrm{D}$, DIS/SIDIS), guided by soft scattering-theory constraints, compels the network to internalize a unified representation of nuclear ground states, weak vertices, and hadron transport.
Subsequent fine-tuning to sparse neutrino measurements then perturbs coherent physics concepts rather than memorizing isolated histogram bins.

\begin{figure}[htbp]
  \centering
  \includegraphics[width=0.85\linewidth]{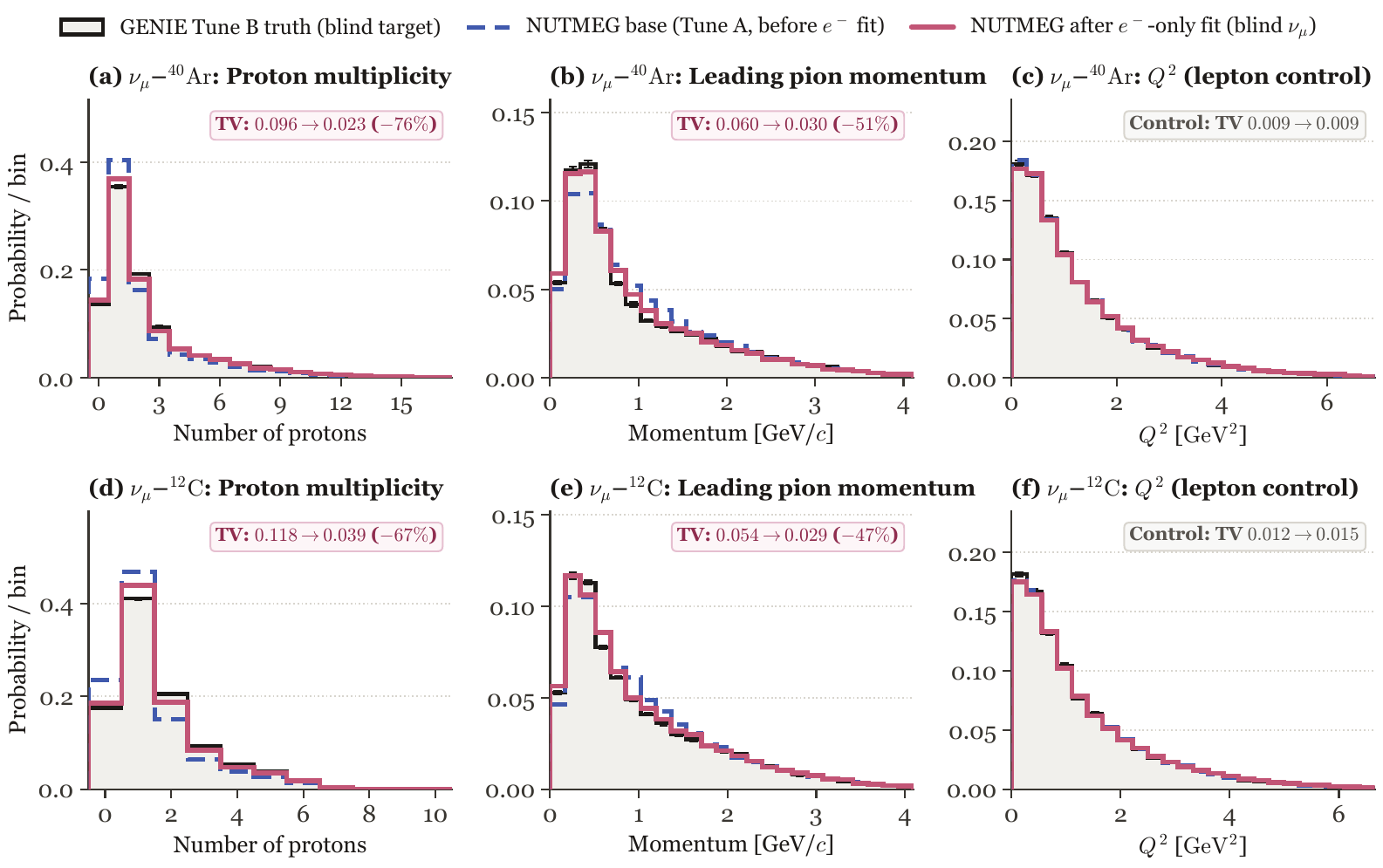}
  \caption{Preliminary $e^- \to \nu_\mu$ FSI-transfer proof-of-concept ($4$-channel \nutmeg{} adapted solely on Tune~B $e^-$ events and tested blindly on held-out $\nu_\mu\text{--}^{40}\mathrm{Ar}$ (top) and $\nu_\mu\text{--}^{12}\mathrm{C}$ (bottom)). Solid rose (adapted) tracks blind Tune~B truth (shaded) vs.\ frozen Tune~A (dashed indigo), cutting per-panel TV error by $-76\%/-67\%$ on $n_p$ and $-51\%/-47\%$ on $p_\pi$ ($63\text{--}71\%$ suite-wide) while keeping $Q^2$ flat.}
  \label{fig:electron_transfer}
\end{figure}

\begin{figure}[htbp]
  \centering
  \includegraphics[width=0.85\linewidth]{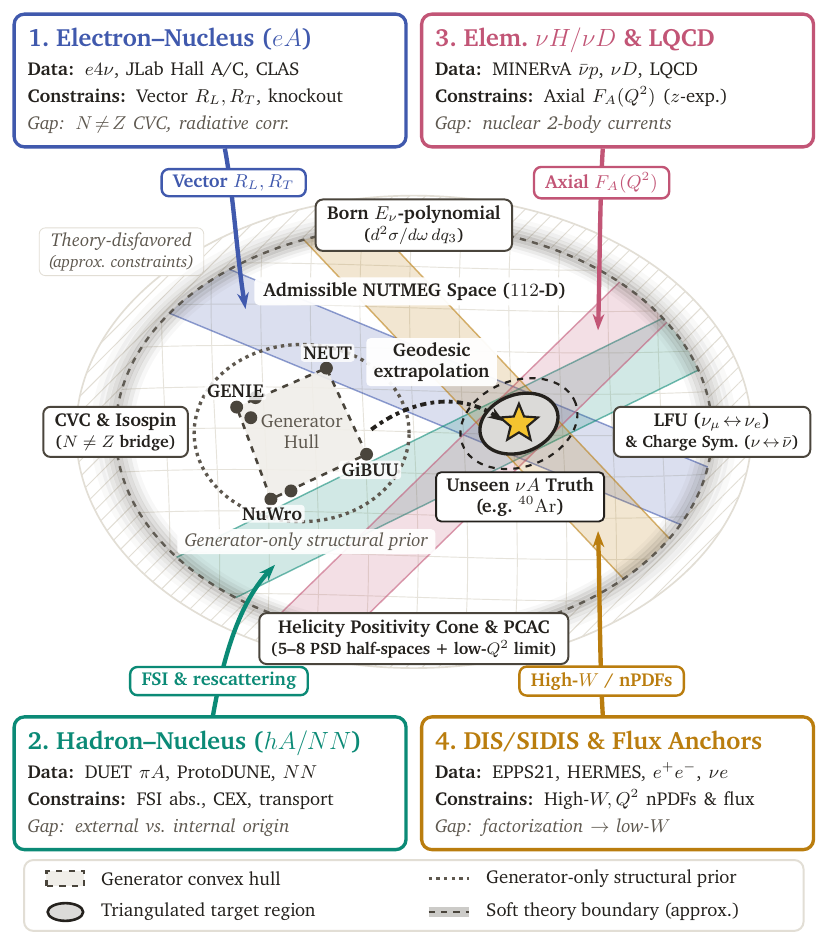}
  \caption{Cross-domain constraint triangulation around the neutrino--nucleus scattering manifold: combining $eA$, $hA$, elementary $\nu\mathrm{H}/\nu\mathrm{D}$ + lattice QCD, nuclear DIS/SIDIS, and weak-scattering symmetries inside a shared differentiable \nutmeg{} representation.}
  \label{fig:crossdomain_map}
\end{figure}

Because \nutmeg{} shares target, remnant, and kinematics representations across projectiles, it provides a natural statistical engine to triangulate non-neutrino constraints around the neutrino manifold~\cite{Papadopoulou:2021_e4nu,HallA:2022_Ar,e4nu:2025_transparency,DUET:2016,ProtoDUNE:2026,MINERvA:2023_Hydrogen,SuSAv2:2014,EPPS21:2022} (\cref{fig:crossdomain_map}):
\begin{itemize}
  \item \textbf{Preliminary $e \to \nu$ FSI-transfer proof-of-concept (\cref{fig:electron_transfer}):} We first train a $21.5\mathrm{M}$-parameter 4-channel model ($e^-, \nu_\mu \times \{^{40}\mathrm{Ar}, ^{12}\mathrm{C}\}$, $E \in [1, 7)\GeV$) on \texttt{GENIE 3.6 G18\_10a} (Tune~A) and then full-weight adapt it \emph{exclusively} on event-level $e^-$ exclusive four-momenta from a modified pion-FSI world (Tune~B, $0.25\times$ pion mean free path; zero Tune~B neutrinos seen). The adaptation set comprises $129{,}816$ $^{40}\mathrm{Ar}$ and $127{,}442$ $^{12}\mathrm{C}$ events across $24$ uniform $0.25\GeV$ energy bins ($\langle E_e\rangle = 4.44\GeV$, $Q^2 > 0.25\GeV^2$) trained under pure native-weighted event NLL with zero KL or theory penalties. This electron-only update transfers blindly to held-out $1\text{--}7\GeV$ $\nu_\mu\text{--}^{40}\mathrm{Ar}$ and $\nu_\mu\text{--}^{12}\mathrm{C}$ events (reweighted slice-by-slice to the neutrino energy spectrum, $\langle E_\nu\rangle = 4.67\GeV$), slashing suite-wide composition and hadron-kinematics total-variation (TV) errors by $63\text{--}71\%$ ($-89\%$ on $\nu_\mu\text{--}^{40}\mathrm{Ar}$ neutron multiplicity) while leaving inclusive lepton $Q^2$ flat (reflecting exact cascade unitarity in the underlying Tune~A $\to$ Tune~B shift). As an idealized proof-of-concept, this test alters only a single FSI parameter while keeping primary-vertex currents identical and supplies full-$4\pi$ truth-level exclusive four-momenta (including neutrons and remnants), motivating real limited-acceptance $(e,e'p) \to \nu A$ tests in future versions.
  \item \textbf{Multi-domain roadmap:} Real $(e,e')$/$(e,e'p)$ data ($e4\nu$/CLAS12~\cite{Khachatryan:2021_e4nu,Papadopoulou:2021_e4nu,e4nu:2025_transparency}, JLab Hall~A~\cite{HallA:2022_Ar}, SuSAv2~\cite{SuSAv2:2014}, and joint $eA/\nu A$ frameworks such as \texttt{ACHILLES}~\cite{Isaacson:2023_ACHILLES}), together with hadron--nucleus absorption (DUET~\cite{DUET:2016}, ProtoDUNE~\cite{ProtoDUNE:2026}), $\bar{\nu}p$/$\nu d$ and lattice QCD axial form factors~\cite{MINERvA:2023_Hydrogen,Meyer:2016_Deuterium,Bali:2020_RQCD,Djukanovic:2022_Mainz}, $\nu e$ flux constraints, and nuclear DIS/SIDIS (EPPS21~\cite{EPPS21:2022}), will anchor vector, axial, parton, and FSI physics inside one differentiable prior.
\end{itemize}

\subsection{Toward a geometry on theory space: plans and hurdles}
\label{sec:future_theory_geometry}
\begin{figure}[htbp]
  \centering
  \begin{subfigure}[t]{0.49\linewidth}
    \centering
    \includegraphics[width=\linewidth]{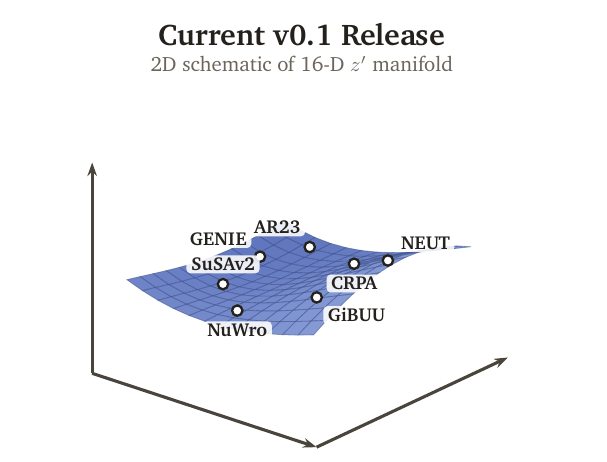}
    \caption{Current v0.1: empirical 16-D $z'$ manifold.}
    \label{fig:theory_space_left}
  \end{subfigure}\hfill
  \begin{subfigure}[t]{0.49\linewidth}
    \centering
    \includegraphics[width=\linewidth]{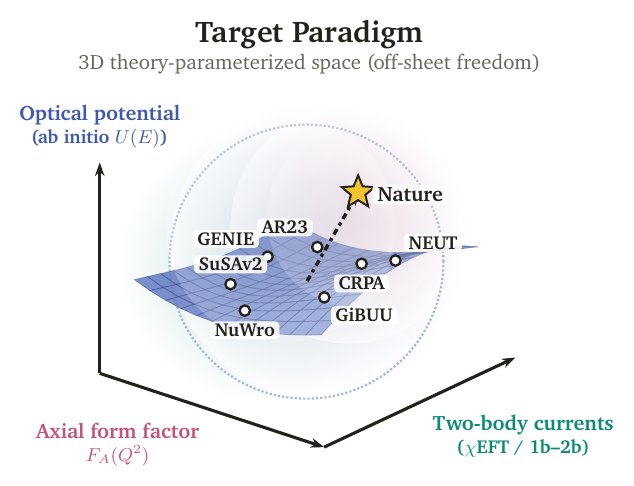}
    \caption{Target: theory-parameterized Riemannian space.}
    \label{fig:theory_space_right}
  \end{subfigure}
  \caption{Long-term geometric roadmap: moving from (a) the v0.1 multi-generator hull stabilized by soft theory guardrails to (b) a theory-charted Riemannian manifold aligned to CVC, $z$-expansion $F_A(Q^2)$, PCAC, ab initio nuclear responses, and other theory coordinates with off-sheet freedom.}
  \label{fig:theory_space_transition}
\end{figure}

To move beyond the discrete hull of conventional MC generators, we must endow $z'$ and the tangent space with an intrinsic Riemannian geometry aligned directly to theoretical coordinates (\cref{fig:theory_space_transition}):
(1) \emph{theory-parameterized pretraining families} spanning CVC vector responses, $z$-expansion axial $F_A(Q^2)$, PCAC bounds, and neutron-excess nuclear spectral functions;
(2) \emph{Fisher-metric theory submanifolds} separating elementary form factors, nuclear removal energy, and hadronic attenuation along interpretable geodesics; and
(3) \emph{multi-domain anchored structural priors} incorporating $eA$, $hA$, and lattice QCD constraints with explicit transfer covariances.
In particular, this geometry lets us replace v0.1's generator-dial-informed intra-model covariance $\Sigma_{\mathrm{local}}$ (\cref{sec:uq_struct}) with a model-agnostic, theory-compliant Fisher prior $\Sigma_{\mathrm{local}}^{\mathrm{theory}} \propto (I + \gamma J_{\mathrm{theory}}^\top J_{\mathrm{theory}})^{-1}$. Starting from an isotropic Fisher--Rao prior across $(z', C, K)$, the constraint Jacobian $J_{\mathrm{theory}}$ damps directions that violate first-principles symmetries or external $eA$, $\nu\mathrm{H}$, and lattice bounds while leaving theory-consistent physical freedom unconstrained.

Five key technical hurdles must be overcome explicitly. First is geodesic identifiability and primary--FSI entanglement, where 2p2h, binding energy, and rescattering project degenerately onto coarse histograms. Second is the channel- and flux-dependence of the Fisher--Rao metric, since statistical $\mathcal{I}_{ab}(E_\nu, c)$ depends on channel, flux, and kinematic threshold singularities whereas microscopic theory parameters are intrinsic. Third are QED radiative and source-geometry transfer biases between fixed-beam $eA$ and broadband $\nu A$. Fourth is inclusive-to-exclusive ab initio mapping, bridging inclusive QMC/coupled-cluster response tensors to high-multiplicity exclusive final states up to $50\GeV$. Fifth are unresolved elementary axial-current tensions between lattice QCD, deuterium bubble chambers, and $\bar{\nu}p$ scattering~\cite{MINERvA:2023_Hydrogen,Meyer:2016_Deuterium,Bali:2020_RQCD,Djukanovic:2022_Mainz}.

\subsection{Event-by-event likelihood inversion and unbinned inference}
\label{sec:future_inversion}
Because \nutmeg{} evaluates the closed-form, FSI-marginalized per-event likelihood $p_\theta(x \mid E_\nu, c, z')$ (\cref{eq:exact_loglik}) alongside $\sigma_{\mathrm{tot}}(E_\nu \mid c, z')$, running it \emph{backward} via Bayes' theorem enables a nuclear analogue of the collider Matrix-Element Method~\cite{Kondo:1988,D0:2004MEM} (Nuclear MEM).
If we split a final state into visible particles $x_{\mathrm{vis}}$ and unobserved components $x_{\mathrm{miss}}$ (neutrons, sub-threshold protons, escaped $\pi^0$ photons, or the remnant), the posterior given an observed event is
\begin{multline}
  p_\theta(E_\nu, x_{\mathrm{vis}}, x_{\mathrm{miss}} \mid x_{\mathrm{reco}}, c, z')
  \propto \phi_\nu(E_\nu)\,\sigma_{\mathrm{tot}}(E_\nu \mid c, z')\, p_\theta(x_{\mathrm{vis}}, x_{\mathrm{miss}} \mid E_\nu, c, z') \\
  \times p_{\mathrm{det}}(x_{\mathrm{reco}} \mid x_{\mathrm{vis}}, x_{\mathrm{miss}}),
  \label{eq:bayes_inversion}
\end{multline}
where $\phi_\nu(E_\nu)$ is the incoming flux and $x_{\mathrm{vis}}$ is marginalized to obtain $p_\theta(E_\nu, x_{\mathrm{miss}} \mid x_{\mathrm{reco}}, c, z')$. Here $p_{\mathrm{det}}(x_{\mathrm{reco}} \mid x_{\mathrm{vis}}, x_{\mathrm{miss}})$ incorporates both detector resolution on $x_{\mathrm{vis}}$ and non-detection probability over $x_{\mathrm{miss}}$; for remnant-free or fixed-mass events, the exact $\delta^{(4)}(P_{\mathrm{in}}(E_\nu) - \sum_i p_i)$ constraint restricts $(E_\nu, x_{\mathrm{vis}}, x_{\mathrm{miss}})$ to a lower-dimensional hypersurface folded against detector smearing. This unlocks three capabilities:
\begin{enumerate}[itemsep=0pt,topsep=2pt]
  \item \textbf{Event-by-event energy and missing-neutron posteriors:} Direct evaluation on low-missing-dimension topologies (or self-normalized importance sampling (SNIS) with an amortized neural proposal for higher-dimensional $x_{\mathrm{miss}}$) replaces biased point estimators ($E_\nu^{\mathrm{QE}}$, $E_\nu^{\mathrm{cal}}$) with full posteriors $p(E_\nu, x_{\mathrm{miss}} \mid x_{\mathrm{reco}})$ carrying propagated $\Sigma_{\mathrm{data}} + \Sigma_{\mathrm{struct}}$ uncertainties.
  \item \textbf{Unbinned, unfolding-free oscillation inference:} Marginalizing \cref{eq:bayes_inversion} against $P_{\alpha\to\beta}(E_\nu; \boldsymbol{\vartheta}_{\mathrm{osc}})$ yields an event-level oscillation likelihood over the full exclusive final state, bypassing scalar $E_\nu^{\mathrm{rec}}$ compression and regularized unfolding while propagating interaction systematics continuously in the 112-D tangent space.
  \item \textbf{Coupling \nutmeg{} to a differentiable detector simulation:} Connecting \nutmeg{} directly to a differentiable detector simulation unlocks joint detector and cross-section calibration, gradient-guided experimental optimization, and fully unbinned end-to-end oscillation inference. Since forward event sampling includes discrete composition and routing draws, interaction parameter gradients $\nabla_\theta$ can be propagated through importance reweighting, score-function estimators ($\nabla_\theta \log p_\theta$), or differentiable detector likelihoods $p_{\mathrm{det}}(x_{\mathrm{reco}} \mid x_{\mathrm{vis}}, x_{\mathrm{miss}})$.
\end{enumerate}
Applying exact event-by-event inversion at full experimental scale also poses three technical challenges. First is marginalization over discrete unobserved particle multiplicities and species, which alter the kinematic cascade tree of $x_{\mathrm{vis}}$. Second is marginalization over unobserved particle emission orders or adoption of a permutation-invariant density estimator, so physical event likelihoods $p_\theta(x_{\mathrm{vis}}, x_{\mathrm{miss}})$ do not undercount non-canonical orderings on real detector events lacking a latent emission sequence. Third is fast evaluation of $(\boldsymbol{\vartheta}_{\mathrm{osc}}, \theta)$-dependent expected-rate and detector-acceptance normalizations required for extended unbinned oscillation fits under 112-D tangent systematics.

%% file: sections/09_conclusions.tex
\section{Conclusions}
\label{sec:conclusions}

We have introduced \nutmeg{}, a differentiable, exact-conservation neural neutrino event-generator framework, and evaluated its $21.5\mathrm{M}$-parameter foundation checkpoint (\texttt{nutmeg-\allowbreak m2-\allowbreak 50gev}) pretrained across $16$ GENIE, NEUT, NuWro, and GiBUU models over $18$ reaction channels in $[0.11, 50.0)\GeV$.
By modeling complete exclusive final states directly with a closed-form differentiable log-likelihood, \nutmeg{} turns multi-generator pretraining into a structured physics prior and lets real-data adaptation lift the generator off the Monte Carlo manifold.

Adapted solely to MicroBooNE $^{40}\mathrm{Ar}$ measurements, \texttt{nutmeg-m2-microboone-tune} outperforms all $16$ base generators and the GENIE MicroBooNE tune on unfitted same-sample Wire-Cell spectra ($\chi^2_{\mathrm{exp}}/\ndof = 1.41$ full-weight vs.\ $1.55$ best base model and $1.90$ GENIE MicroBooNE tune).
Without any carbon data in the fit, it transfers blindly to MINERvA $\mathrm{CH}$ transverse-imbalance measurements ($2.08$ full-weight vs.\ $2.69$ best native base bank and $2.71$ GENIE MINERvA tune), while joint argon--carbon conditioning reaches $1.16/\ndof$ on blind T2K (vs.\ $1.50$ best native base).
In a simultaneous 8-panel global fit, a single adapted model reduces multi-experiment misfit nearly threefold relative to the best base generator ($3.26$ vs.\ $9.51/\ndof$, and $2.72$ vs.\ $3.99$ excluding 2D \texttt{CCinc}) while isolating MINERvA as the primary driver of global tension.
Matched MicroBooNE ablations confirm that moving off the generator manifold is essential: optimal $16$-model mixtures ($2.54/\ndof$), frozen-backbone subspaces ($2.38\text{--}3.45/\ndof$), and native $32$-dial \texttt{GENIE GReWeight} ($2.67/\ndof$) all stall more than $2\times$ above full \nutmeg{} ($1.18/\ndof$) while degrading blind generalization.

Embedding model-independent weak-scattering symmetries as soft dead-zone penalties suppresses out-of-hull cross-section blowups by more than two orders of magnitude ($112\text{--}149\times$) during training, keeps unmeasured $\nu_e$ and $\bar{\nu}_\mu$ channels physically consistent during adaptation, and improves blind cross-energy transfer ($-32\%$) and equal-bin global-fit stability ($-28\%$).
To make adapted neural generators reliable for precision oscillation analyses, we formulated a unified experimental plus physics-modeling uncertainty covariance ($\Sigma_{\mathrm{tot}} = \Sigma_{\mathrm{data}} + \Sigma_{\mathrm{in}} + \Sigma_{\mathrm{OOD}}$) inside a 112-dimensional observable-agnostic tangent basis.
On a DUNE-like near-to-far oscillation benchmark in linearized bundle-replay mode, near-detector data-only fits collapse 2D $(\sin^2\theta_{23}, \Delta m^2_{32})$ coverage to $13.1\%/30.2\%$ ($68\%/90\%$ CL).
Adding $\Sigma_{\mathrm{struct}}$ with global \texttt{SKE} priors restores calibrated $72.2\%/94.0\%$ coverage ($63.7\%/91.0\%$ under strict Leave-One-Family-Out exclusion, and $76\%/92\%$ on a pretraining-unseen model) while cutting mean $\Delta m^2_{32}$ bias $4.0\times$, with consistent recovery on a companion T2K-like benchmark ($55.5\%/81.9\% \to 74.8\%/94.2\%$).

Clear v0.1 scope boundaries remain: $\Sigma_{\mathrm{tot}}$ does not yet include training-seed or architecture meta-uncertainties, real-data benchmarks currently cover few-GeV charged-current $\nu_\mu$ scattering on $^{40}\mathrm{Ar}$ and $\mathrm{CH}$ (leaving $^{16}\mathrm{O}$, $\bar{\nu}_\mu$, $\nu_e$, NC, and $10\text{--}50\GeV$ DIS for follow-up validation), unseen nuclear targets outside the 18-channel registry are explicitly rejected, and fitted datasets are not yet QED-radiatively unfolded.
Addressing these boundaries charts a concrete roadmap toward cross-domain $eA$ and $hA$ priors, theory-guided latent geometry, and unbinned event-by-event likelihood inversion.
With open-source code, verified Hugging Face checkpoints, drop-in CLI sampling, and compact pure-CPU uncertainty bundles for both in-domain BNB and long-baseline studies, \nutmeg{} is ready for evaluation and testing by DUNE, Hyper-Kamiokande, SBN, and cross-section working groups.

%% file: sections/app_a_architecture.tex
\section{Model Architecture, Conservation, and Latent Regularization Details}
\label{app:arch}

\begin{figure}[htbp]
  \centering
  \includegraphics[width=\linewidth]{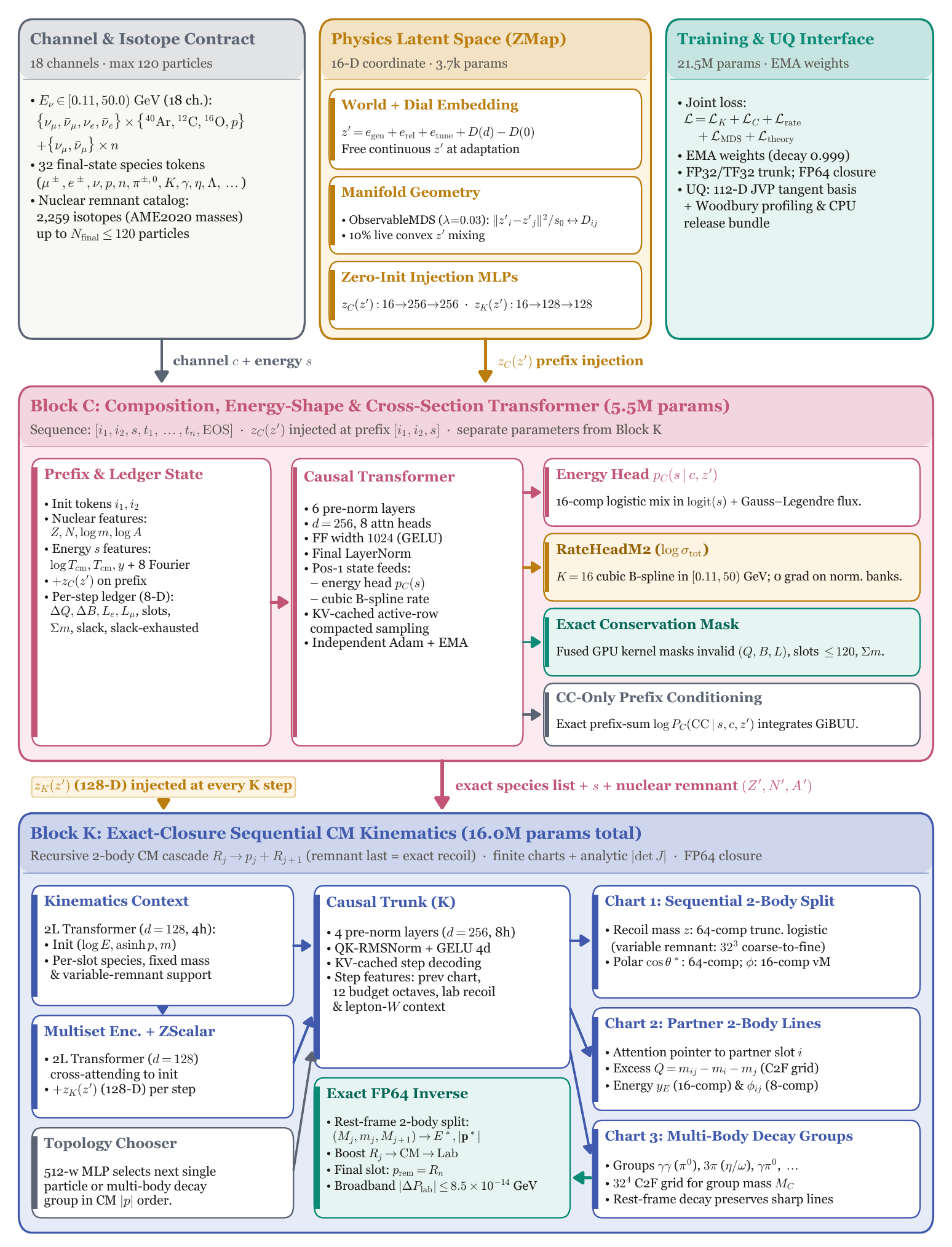}
  \caption{Detailed architecture of \texttt{nutmeg-m2-50gev}: \texttt{ZMap} (\cref{eq:zmap}) maps generator identity and GENIE dials into $z' \in \mathbb{R}^{16}$, driving $p_C$ (with exact $(Z, N, A)$ conservation masks), \texttt{RateHeadM2}, and $p_K$ (sequential CM charts with exact closure). Training combines exact likelihoods with \texttt{ObservableMDS} (\cref{eq:obs_mds_loss}) and soft theory regularization $\mathcal{L}_{\mathrm{theory}}$ (\cref{sec:theory}).}
  \label{fig:arch_detailed}
\end{figure}

This appendix summarizes the implementation of \texttt{nutmeg-m2-50gev} ($[0.11, 50.0)\GeV$, \texttt{slot\_cap = 120}, $21.5\mathrm{M}$ parameters, evaluated with exponential moving average [EMA] weights at $\text{decay} = 0.999$; \cref{fig:arch_detailed}); complete chart derivations and ablations will appear in the companion technical paper.

\begin{itemize}
  \item \textbf{Composition ($p_C$, $\sim 5.5\mathrm{M}$) and energy encoding:} Causal transformer over $32$ particle tokens plus open nuclear-remnant mode with fused GPU exact $(Z, N, A)$ masking over $2{,}259$ residual nuclides (up to $119$ ordinary final-state particles plus the nuclear remnant in the $120$-slot representation using 128-bit masks). Mandelstam $s = M_T^2 + 2M_T E_\nu$ is mapped linearly to $u_s = (s - s_{\mathrm{lo}})/(s_{\mathrm{hi}} - s_{\mathrm{lo}}) \in (0, 1)$ over $[0.11, 50.0)\GeV$. CC-only banks enter without NC bias via KV-cached prefix-sum conditioning $\log P_C(\mathrm{CC} \mid s, c, z')$.
  \item \textbf{Built-in cross-section head (\texttt{RateHeadM2}):} $16$-knot orthonormal clamped cubic B-spline in $\log E_\nu$ supervised only on absolute-rate-calibrated worlds (exact zero gradient on normalized/flux-tilted banks). On CC-only absolute-rate worlds, $\log\sigma_{\mathrm{CC}} = \log\sigma_{\mathrm{tot}} + \log P_C(\mathrm{CC} \mid s, c, z')$ is supervised with $\log P_C$ detached (\texttt{stop\_grad}) so rate loss does not bias inclusive vs.\ CC branching.
  \item \textbf{Kinematics ($p_K$, $\sim 15.3\mathrm{M}$), emission-order augmented density, and route marginalization ($\sim 0.7\mathrm{M}$):} Causal transformer over sequential CM coordinate charts (\cref{eq:exact_loglik}) with discrete partner-line/branch-routing log-probabilities and $16$-component Cartesian von Mises azimuth mixtures. During training, non-remnant particles in active slots $0 \dots n-2$ are canonically ordered by descending CM $|\mathbf{p}|$ with the highest \texttt{closure-rank} particle placed terminal in slot $n-1$, where \texttt{closure-rank} sorts candidate hadronic species deterministically by ascending tuple $(\text{kind\_count}, n_{\max,\text{kind}}, \mathrm{pdg\_code})$. At sampling time (\texttt{K91.sample}), $p_C$ emits particles sequentially ($\pi = \texttt{c63\_perm}$) and \texttt{K91.nll} evaluates an exact per-step route-summed log-likelihood conditioned on that emitted order $\pi$:
  \begin{equation}
    \log p_K(x_{\pi,j} \mid x_{\pi,<j}, s, c, z')
    = \log \sum_{r \in \mathcal{R}_j} \pi_r(h_j)\, p_r\bigl(u_j^{(r)} \mid h_j\bigr)\, \left|\det J_r^{-1}\right|,
    \label{eq:route_summed_k91}
  \end{equation}
  where $\mathcal{R}_j \subseteq \{1, 2, 3\}$ lists the finite-support kinematic routes at step $j$ ($83.9\%$ / $89.2\%$ of splits have $\ge 2$ finite routes on low- / high-$E$ $\nu_\mu\text{--}^{40}\mathrm{Ar}$, mean $5.67$ / $6.60$). Passing \texttt{prev\_chart} to the Causal Trunk introduces no cross-step route conflict because both \texttt{K91.nll} and \texttt{K91.sample} deterministically project every realized preceding four-momentum $p_{0..j-1}$ into canonical Chart-1 plain coordinates and pass that deterministic representation tag rather than a hidden sampled route. Because $p_K$ does not reject sampled momenta outside the descending-$|\mathbf{p}|$ wedge, re-sorting sampled events post-hoc agrees with \texttt{c63\_perm} on $89.7\%$ of low-$E$ events ($98.7\%$ on free-proton target $\nu_\mu\text{--}p$) and $61.1\%$ of high-$E$ events ($73.0\%$ on $\nu_\mu\text{--}p$). Consequently, \cref{eq:exact_loglik} defines a properly normalized \emph{augmented} density $p_\theta(x_{\mathrm{phys}}, \pi \mid E_\nu, c, z')$ over both the physical final state and $\pi$: self-sampled importance weights and tangent scores strictly preserve the emitted \texttt{c63\_perm} sequence, yielding unbiased normalization within $\le 0.3\%$ ($1.0020 \pm 0.0021$, $\mathrm{ESS} = 96.6\%$ low-$E$ and $0.9999 \pm 0.0001$, $\mathrm{ESS} = 99.99\%$ high-$E$ at $\|\Delta\theta_K\|_2 = 0.02$; $1.0032$ / $1.0014$ at $\|\Delta z'\|_2 = 0.02$), whereas post-hoc re-sorting degrades high-$E$ $\mathrm{ESS}$ to $47.6\%$ ($6.3\times 10^{17}$ variance at $\|\Delta z'\| = 0.25$). For external events lacking a sampled $\pi$, evaluating \cref{eq:exact_loglik} at canonical descending order $\pi_{\mathrm{desc}}(x)$ computes the single-order slice $p_\theta(x_{\mathrm{phys}}, \pi_{\mathrm{desc}}(x)) \le \sum_\pi p_\theta(x_{\mathrm{phys}}, \pi)$, and augmented Fisher information satisfies $\mathcal{I}_{x,\pi}(\theta) = \mathcal{I}_x(\theta) + \mathbb{E}_x[\mathcal{I}_{\pi \mid x}(\theta)] \succeq \mathcal{I}_x(\theta)$; permutation-marginalized physical likelihoods and large-step ($\|\Delta\theta_K\|_2 \sim 30$) normalization checks are deferred to future versions.
  \item \textbf{Continuum mass floor and invalid-draw diagnosis:} For open nuclear remnants with residual mass number $A'$, \nutmeg{} defines the channel continuum mass floor (\texttt{stock\_argon\_continuum\_floor}) at reference energy $E_{\mathrm{ref}} = 9.0\GeV$ from empirical lower envelope $L(A')$ ($A' \in [33, 40]$) as $M_{\mathrm{floor}}(A') = \sqrt{\max\!\bigl(\Delta_{\mathrm{floor}}(A'),\, 0\bigr)}$ with $\Delta_{\mathrm{floor}}(A') = L(A')^2 - (M_{^{40}\mathrm{Ar}} + 2E_{\mathrm{ref}} - L(A'))^2$ (and $0$ for $A' \le 32$). Above $E_\nu = 9.3\GeV$, omitting this training-time support bound at inference broke training--inference parity; restoring $M_{\mathrm{rem}} \ge M_{\mathrm{floor}}(A')$ restores exact parity, leaving $\le 0.02\%$ below-ground outliers only on rare multi-body final states where $M_{\mathrm{gs}}(Z', N') > M_{\mathrm{floor}}(A') + 0.5\GeV$ (\cref{sec:model_validation}). Across all $8{,}062{,}797$ broadband validation draws in \cref{tab:model_validation}, all $7$ invalid draws ($5$ in \texttt{G18\_02a} $\nu_\mu\text{--}p$, $2$ in \texttt{GiBUU} $^{40}\mathrm{Ar}$) exhibit zero conservation errors and are CC-only rejection-sampling timeouts (\texttt{max\_cc\_tries} $= 20$) in low-$E$ NC-dominated rows ($3/524{,}288$ in $9\text{--}50\GeV$ $\nu_\mu\text{--}^{40}\mathrm{Ar}$ arise from rare kinematic solver rejections).
  \item \textbf{Latent embedding (\texttt{ZMap}) and \texttt{ObservableMDS}:} In \cref{eq:zmap}, $D(d) - D(0) = 0$ at $d = 0$ (encoding $34$ active GENIE dials, namely $28$ Gaussian and $6$ $[0,1]$ morphing dials, inside a $38$-slot interface with $4$ inactive zero slots), while free adaptation optimizes $z' \in \mathbb{R}^{16}$ directly; trained models sit on a shell $R_{\mathrm{shell}} \approx 6.31$ ($6.13\text{--}6.55$). In \cref{eq:obs_kl,eq:obs_mds_loss}, cross-generator reference log-densities and $D_{ij}$ targets are stop-gradient detached (\texttt{torch.no\_grad()}), $p_C(s \mid c, z')$ and unobservable terminal remnant-bookkeeping terms (the discrete remnant-mode indicator in $p_C$ and terminal variable-remnant mass coordinate in $p_K$, which preserves normalized observable probability densities) are stripped, pair weights $w_{ij}$ balance channel coverage, and Huber protection ($\delta = 6$, $s_0 = 1$) bounds disjoint-support pairs (\texttt{G18\_10a\_no\_res}). Because symmetric KL is locally quadratic in the Fisher metric ($\delta z'^\top \mathcal{I} \delta z'$), $\mathcal{L}_{\mathrm{MDS}}$ produces a smooth low-distortion embedding rather than a global Euclidean isometry.
  \item \textbf{112-D Universal Tangent Basis Construction Protocol (\cref{sec:latent_manipulation}):} The $112$-D basis ($16\,z' + 32\,C + 64\,K$) is constructed around the adapted EMA checkpoint $(\theta_0, z'_0)$ on $\nu_\mu\text{--}^{40}\mathrm{Ar}$ under the BNB flux ($[0.11, 50.0)\GeV$, $N_{\mathrm{fit}} = N_{\mathrm{eval}} = 16{,}384$ in release bundles and $32{,}768 + 32{,}768$ in the oracle comparison). We assemble $M_{\mathrm{probe}} = 128$ probes $\{\phi_k(x)\}$: $48$ PCA components of standardized 120-bin lab histograms, $56$ marginal/2D quantile cells over $(E_\nu, p_\mu, \cos\theta_\mu, Q^2, W, \omega, q_3, T_p, n_p, n_\pi)$, and $24$ Block-ANOVA random Fourier feature PCA probes. Each probe is zero-centered and unit-variance standardized ($\mathrm{sd}_{\mathrm{raw}}$ on the fit bank) prior to forming the dual Fisher Gram matrix $G_{kl} = N_{\mathrm{fit}}^{-1}\sum_i s_k(x_i) s_l(x_i)$ so scaling invariance holds across heterogeneous probes. We diagonalize $G_{kl}$ separately over $\theta_C$ (excluding $z'$-maps and \texttt{RateHeadM2}) and $\theta_K$, project out the $16$-D $z'$ subspace, and Fisher-whiten the result to obtain an orthonormal basis matrix $V$ and score vector $\psi(x) = V^\top \nabla_\theta \log p_\theta(x) \in \mathbb{R}^{112}$ ($\mathbb{E}[\psi\psi^\top] = I_{112}$). Independent \texttt{RateHeadM2} B-spline parameters lie outside $\psi(x)$; linearized rate perturbations $d_{\log\sigma}/d\alpha$ project only $(z', \theta_C)$ derivatives through $V$ and combine multiplicatively with the independent 5-knot adaptation spline $\theta_{\mathrm{rate}}$ via $\sigma_{\mathrm{tot}}(\alpha, \theta_{\mathrm{rate}}) = \sigma_{\mathrm{tot},0}(\theta_{\mathrm{rate}}) \exp(\mathrm{clip}(d_{\log\sigma}^\top \alpha, -0.5, 0.5))$. The hand-coded physics oracle (\texttt{phys96}, $96$ probes: $80$ curated physics observables plus $16$ fine $(\delta p_T, \delta\alpha_T, W_{\mathrm{rec}}, \Delta\omega)$ probes) establishes $94.1\%$ peak sensitivity on $\Delta(1232)$ and $+38.5\%$ higher sensitivity on $\mathrm{CC}1\pi$ inelasticity.
  \item \textbf{Constrained latent continuation and observable-grafting protocols (\cref{fig:qe_geodesic,fig:chimera_surgery}):} In \cref{fig:qe_geodesic}, rather than performing formal Levi-Civita parallel transport of a fixed initial vector, the trajectory executes a constrained Riemannian natural-gradient continuation over $(z' [16\text{D}], K [64\text{D}])$. At each step, the solver re-orthonormalizes the local Fisher basis, applies diagonal drift penalties $(1 + \|\Delta z'\|_2^2/0.5^2 + \|\Delta\theta_K\|_2^2/14^2)^{-1/2}$, ridge-projects out $9$ locked tangent invariants, steps along unit Fisher-Rao speed toward the Implicit-Function-Theorem KDE mode gradient of $\Delta\omega$ ($h = 40\MeV$ Gaussian kernel over $0.40 \le q_3 < 0.75\GeV/c$), and applies a deadzoned Gauss--Newton anchor corrector across $7$ invariants ($\|\alpha_{\mathrm{corr}}\|_2 \le 0.14$). It steps past Step~10 ($3.36\sigma$, plotted in \cref{fig:qe_geodesic}) and halts after Step~11 at cumulative path length $s_{\mathrm{cum}} = 3.81\sigma$ ($\|\Delta z'\|_2 = 0.87$, $\|\Delta\theta_K\|_2 = 45.8$). In \cref{fig:chimera_surgery}, observable grafting from \texttt{GENIE 3.2 G18\_10a} host toward \texttt{GiBUU 2025p1} FSI donor solves in the 112-D tangent space using $17$ locked host invariants (lepton momentum/angle histograms, inclusive $\langle p_\ell\rangle$, $\langle Q^2\rangle$, QE peak/width, low-$Q^2$ suppression, $\Delta(1232)$ peak, total CC fraction) and $12$ donor FSI targets ($\mathrm{CC}0\pi 1p$ $T_{p_1}$, low-$T_p$ tail, $p/n$ multiplicities, $0p/Np$, STV $\delta p_T, \delta\alpha_T$, $\mathrm{CC}1\pi^0$, $\mathrm{CC}0\pi$, $\langle T_\pi\rangle$). This trajectory reaches Fisher--Rao path length $s_{\mathrm{cum}} = 3.52\sigma$ (raw parameter norm $\|\Delta\theta\|_2 = 62.23$: $\|\Delta z'\|_2 = 0.78$, $\|\Delta\theta_C\|_2 = 55.27$, $\|\Delta\theta_K\|_2 = 28.60$). Across $2.62\mathrm{M}$ endpoint draws, five unconstrained physical FSI observables co-move coherently toward \texttt{GiBUU}: $\mathrm{CC}0\pi 1p$ $E_{\mathrm{miss}}$ ($80.8 \to 98.7$ vs.\ $99.6\MeV$, $95\%$ closure), $\mathrm{CC}0\pi$ $E_{\mathrm{avail}}$ ($242.8 \to 210.3$ vs.\ $170.0\MeV$, $44\%$), $\mathrm{CC}1\pi$ $\langle\cos\theta_\pi\rangle$ ($0.289 \to 0.258$ vs.\ $0.241$, $65\%$), $\delta p_T$ bulk width ($74.4 \to 72.3$ vs.\ $72.3\MeV/c$, $98\%$), and $\mathrm{CC}1\pi^+$ fraction ($18.2 \to 16.7$ vs.\ $16.9\%$, $109\%$).
\end{itemize}

%% file: sections/app_b_uq_and_theory_math.tex
\begingroup
\renewcommand{\baselinestretch}{0.89}\normalsize
\setlength{\abovedisplayskip}{3.5pt plus 1pt minus 1pt}
\setlength{\belowdisplayskip}{3.5pt plus 1pt minus 1pt}
\section{Uncertainty Quantification, Oscillation Benchmark, and Theory Constraints}
\label{app:math}

\subsection{Woodbury profiling, Gauss--Newton estimator, and LMMSE excess-risk bound}
Throughout this appendix, we write $\theta$ compactly for the full adaptable generator state $(\theta, z')$ (with $\theta_0$ denoting the anchor $(\theta_0, z'_0)$ and $\hat{\theta}$ the adapted solution $(\hat{\theta}, \hat{z}')$). For residuals $r(\theta) = F_{\mathrm{obs}} - H(\theta)$ and standardized systematic nuisances $\nu \sim \mathcal{N}(0, I)$ with Jacobian $J_{\mathrm{aug}}$, analytic profiling gives the Woodbury precision matrix
\begin{equation}
  W_{\mathrm{wood}}
  = \bigl(C_{\mathrm{base}} + J_{\mathrm{aug}} J_{\mathrm{aug}}^\top\bigr)^{-1}
  = C_{\mathrm{base}}^{-1} - C_{\mathrm{base}}^{-1} J_{\mathrm{aug}} \bigl(I + J_{\mathrm{aug}}^\top C_{\mathrm{base}}^{-1} J_{\mathrm{aug}}\bigr)^{-1} J_{\mathrm{aug}}^\top C_{\mathrm{base}}^{-1},
  \label{eq:woodbury}
\end{equation}
with $C_{\mathrm{tot}} = W_{\mathrm{wood}}^{-1}$. This handles explicit Jacobians ($J_{\mathrm{aug}} = [J_{\mathrm{det}}, J_{\mathrm{nl4}}]$), opaque $(C_{\mathrm{stat}}, C_{\mathrm{syst}})$ ($C_{\mathrm{syst}} \approx J_{\mathrm{eff}} J_{\mathrm{eff}}^\top + D_{\mathrm{rem}}$ with $D_{\mathrm{rem}} = \mathrm{diag}(C_{\mathrm{syst}} - J_{\mathrm{eff}} J_{\mathrm{eff}}^\top)$ and $C_{\mathrm{base}} = C_{\mathrm{stat}} + D_{\mathrm{rem}}$), single $C_{\mathrm{tot}}$ via Kaiser-criterion IPFA ($C_{\mathrm{tot}} \to (C_{\mathrm{base}}, J_{\mathrm{aug}})$), and same-beamline transfers via $J_{\mathrm{aug}} = [J_{\mathrm{flux}}, J_{\mathrm{det}}]$.

If we linearize $H(\theta)$ and $G(\theta)$ around $\theta_0$ in the Fisher-orthonormal $K_T = 112$-D tangent space (where a $1\sigma$ step has unit Fisher--Rao norm $\|\Delta\alpha\|_{\mathcal{I}} = \|\Delta\alpha\|_2 = 1$, corresponding to $D_{\mathrm{KL}} \approx \frac{1}{2}\text{ nat}$) with Jacobians $J_H, J_G$ and regularization $R_\theta \succeq 0$, we obtain the Gauss--Newton gain, analytic data sandwich, and raw iso-$F^\star$ structural covariance:
\begin{align}
  K_{\mathrm{GN}} &= \bigl(J_H^\top W_{\mathrm{wood}} J_H + R_\theta\bigr)^{-1} J_H^\top W_{\mathrm{wood}}, \label{eq:gn_gain} \\
  \Sigma_{\mathrm{data}}(G) &= J_G K_{\mathrm{GN}} C_{\mathrm{tot}} K_{\mathrm{GN}}^\top J_G^\top, \label{eq:gn_sandwich} \\
  \Sigma_{\mathrm{in}}^{\mathrm{raw}}(G) &= J_G \bigl(I - K_{\mathrm{GN}} J_H\bigr)\, \Sigma_{\mathrm{prior}}\, \bigl(I - K_{\mathrm{GN}} J_H\bigr)^\top J_G^\top. \label{eq:sigma_in_raw}
\end{align}
In released \texttt{jvp\_release\_112d.npz} bundles (\cref{fig:uq_pipeline}), $\Sigma_{\mathrm{data}}(G)$ is evaluated via $B = 128$ nonlinear joint Gauss--Newton bootstraps cross-checked against \cref{eq:gn_sandwich}. For optimal linear Bayes gain $K_{\mathrm{Bayes}} = \Sigma_{\mathrm{prior}} J_H^\top (J_H \Sigma_{\mathrm{prior}} J_H^\top + C_{\mathrm{tot}})^{-1}$ and posterior $\Sigma_{\mathrm{Bayes}}(G) = J_G (I - K_{\mathrm{Bayes}} J_H) \Sigma_{\mathrm{prior}} J_G^\top$, any fixed linear estimator $K$ under specified prior $\Sigma_{\mathrm{prior}}$ and uncorrelated prior and measurement noise satisfies the LMMSE excess-risk identity
\begin{equation}
  \begin{aligned}
    \bigl[\Sigma_{\mathrm{in}}^{\mathrm{raw}}(K) + \Sigma_{\mathrm{data}}(K)\bigr] - \Sigma_{\mathrm{Bayes}}(G)
    = J_G (K - K_{\mathrm{Bayes}})&\bigl(J_H \Sigma_{\mathrm{prior}} J_H^\top + C_{\mathrm{tot}}\bigr) \\
    &\times (K - K_{\mathrm{Bayes}})^\top J_G^\top \succeq 0,
  \end{aligned}
  \label{eq:gm_excess_risk}
\end{equation}
guaranteeing positive-semidefinite excess risk (never anti-conservative), provided the prior mean coincides with the expansion anchor $\theta_0$ ($\bar{\alpha} = 0$) and $\Sigma_{\mathrm{prior}}$ is fixed independently of $F_{\mathrm{obs}}$---pairing a fixed adapted checkpoint with a shifted-mean or data-dependent prior (such as Local BMA) breaks both premises and introduces an omitted mean-offset bias. Note also that $(I - K_{\mathrm{GN}} J_H)$ retains residual sensitivity along regularized directions; empirical near-orthogonality of the full nonlinear, local-BMA, shrinkage, and OOD procedure is verified in \cref{fig:uq_budget}b.

\subsection{Frozen-reference OOD law, gross-outlier veto, and rank-aware shrinkage}
For reference normalized bin probabilities $h_0$ at fixed $N_{\mathrm{ref}} = 10^4$ (obtained by dividing fitted residuals $r(\hat{\theta})$ and nuisance Jacobians $J_{\mathrm{nuis}}$ per block $m$ by $\sum F_{0,m}$, and covariance blocks $(m, m')$ of $C_{\mathrm{syst}}$ by $(\sum F_{0,m})(\sum F_{0,m'})$, into dimensionless probability units), let $C_{\mathrm{ref}} = \mathrm{diag}\!\bigl(h_0(1-h_0)/N_{\mathrm{ref}}\bigr)$ (exposure-independent) and define the frozen-reference nuisance projector
\begin{equation}
  K_{\nu,\mathrm{ref}} = \bigl(I + J_{\mathrm{nuis}}^\top C_{\mathrm{ref}}^+ J_{\mathrm{nuis}}\bigr)^{-1} J_{\mathrm{nuis}}^\top C_{\mathrm{ref}}^+, \qquad
  P_{\mathrm{prof}} = I - J_{\mathrm{nuis}} K_{\nu,\mathrm{ref}},
  \label{eq:frozen_projector}
\end{equation}
with exact opaque form $P_{\mathrm{prof}} = I - C_{\mathrm{syst}} U (\Lambda + U^\top C_{\mathrm{syst}} U)^{-1} U^\top$ on $C_{\mathrm{ref}} = U\Lambda U^\top$.
We set $r_{\mathrm{phys}} = P_{\mathrm{prof}}\, r(\hat{\theta})$. For each block $m$ of bin count $n_m$ and normalized reference shape $h_{0,m} = [h_0]_{\mathcal{I}_m} / \sum [h_0]_{\mathcal{I}_m}$, the exact multiplicative-normalization-annihilating linear shape operator $S_m = I_{n_m} - h_{0,m}\mathbf{1}^\top$ ($\mathrm{rank}\,d_m = n_m - 1$) removes arbitrary per-block overall scale factors $c_m h_{0,m}$ and matches the exact logarithmic shape Jacobian used in real-data evaluations. With $S_m$ defined, we form $r_m = S_m [r_{\mathrm{phys}}]_{\mathcal{I}_m}$, $W_{\mathrm{phys},m} = (S_m C_{\mathrm{ref},m} S_m^\top)^+$ (independent of both $C_{\mathrm{stat}}$ and $C_{\mathrm{syst}}$), and $e^2_{\mathrm{phys},m} = r_m^\top W_{\mathrm{phys},m} r_m / d_m$ (normalized per degree of freedom $d_m$).
The debiased OOD amplitude and unified covariance are
\begin{align}
  e^2_{\mathrm{exc},m} &= \max\!\bigl(e^2_{\mathrm{phys},m} - \mathbb{E}_{\mathrm{boot}}[e^2_{\mathrm{phys},m}],\; 0\bigr), \quad
  d^2_{\mathrm{phys}} = \max\!\bigl(0.5\, e^2_{\mathrm{exc},(1)},\; \mathrm{top4}(e^2_{\mathrm{exc}})\bigr), \\
  \delta_{\mathrm{eff}} &= \mathbb{I}_{\mathrm{gate}} \sqrt{\max\!\bigl(d^2_{\mathrm{phys}} - \delta_0^2,\, 0\bigr)}, \qquad
  \Sigma_{\mathrm{OOD}}(G) = \beta_{\mathrm{OOD}}^2\,\delta_{\mathrm{eff}}^2\, D_{s\sqrt{\chi}} R_{\mathrm{OOD}} D_{s\sqrt{\chi}},
  \label{eq:uq_total_math}
\end{align}
where $\mathrm{top4}(e^2_{\mathrm{exc}})$ denotes the mean of the largest $\min(4, M)$ block excesses, and $\mathbb{I}_{\mathrm{gate}}$ is the leave-one-out finite-sample Bonferroni gate ($\mathrm{FWER} \le 5\%$ calibrated across $B = 256$ in-ensemble parametric bootstrap null draws with Student-$t$ fallback). Here $D_{s\sqrt{\chi}} = \mathrm{diag}(s_g\sqrt{\chi_g})$ combines prior scale $s_g = \sqrt{[\Sigma_{\mathrm{prior}}(G)]_{gg}}$ with clipped susceptibility $\chi_g = \min(1, r_g) \in [0, 1]$, where $r_g = [\Sigma_{\mathrm{in}}^{\mathrm{raw}}(G)]_{gg} / [\Sigma_{\mathrm{prior}}(G)]_{gg}$, and $R_{\mathrm{OOD}} = \lambda_{\mathrm{corr}}\,\mathrm{Corr}(\Sigma_{\mathrm{in}}^{\mathrm{raw}}) + (1 - \lambda_{\mathrm{corr}}) I_d$ ($\lambda_{\mathrm{corr}} = 0.65$). Note that the code parameter \texttt{beta2} enters linearly as $\beta_{\mathrm{OOD}}$ inside $\beta_{\mathrm{OOD}}^2\delta_{\mathrm{eff}}^2$: LOFO calibration yields $(\delta_0, \beta_{\mathrm{OOD}}) = (2.5, 0.399)$ for explicit releases (so $\beta_{\mathrm{OOD}}^2 = 0.159$) and $(2.0, 0.653)$ for opaque splits ($\beta_{\mathrm{OOD}}^2 = 0.426$). In these fits, $\beta_{\mathrm{OOD}}$, $\lambda_{\mathrm{corr}}$, and $T_{\mathrm{loc}}$ are LOO-calibrated per fold, whereas $\delta_0$ and $(\eta_{1,\mathrm{floor}}, \tau_{0,\mathrm{floor}}, \mathrm{df}, \min_{\delta,\mathrm{cal}})$ were pooled-tuned on the six cascade families in the legacy $80$-D precursor suite ($16\,z' + 16\,C + 48\,K$ probes; nested-CV directly in $112$-D is slated for future versions). Because $s_g\sqrt{\chi_g} = \sqrt{[\Sigma_{\mathrm{in}}^{\mathrm{raw}}(G)]_{gg}}$ whenever unclipped, $\Sigma_{\mathrm{OOD}}$ amplifies conditional in-prior blind spots proportionally to $\beta_{\mathrm{OOD}}\delta_{\mathrm{eff}}$. Blind directions where all models agree instead rely on the intra-model tangent floor $\Sigma_{\mathrm{local}}$ inside $\Sigma_{\mathrm{prior}}$: discrete model differences lift via $\alpha_i = [(z'_i - z'_{\mathrm{cent}}) T_{z\to\alpha}^\top,\, \mathbf{0}_{96}]^\top \in \mathbb{R}^{112}$, with $\Sigma_{\mathrm{prior},z} = 0.55\,C_{\mathrm{emp}} + 0.25\,C_{\mathrm{dial,blk}} + 0.20\,D_{\mathrm{iso}} + 10^{-6}I_{16}$ in $z'$, $\Sigma_{\mathrm{local}} = [(0.25\,C_{\mathrm{dial,blk}} + 0.20\,D_{\mathrm{iso}})/0.45]_{\text{cap } 0.75 d_{\mathrm{typ}}^2} \oplus 0.015 I_{96}$ across $C,K$, and $\Sigma_{\mathrm{bank}} = K_{200} C_{\mathrm{mc,joint}} K_{200}^\top$. Directions orthogonal to the 112-D tangent subspace receive zero structural variance, high-statistics pinning ($\chi_g \to 0$) suppresses $\Sigma_{\mathrm{OOD}}(G)$, and $1/d_m$ normalization plus $S_m$ leave finely binned or pure-rate anomalies less sensitive (addressed in future versions). In LOFO evaluations on the legacy $80$-D suite, Pure-T1 (\texttt{2B\_Conf\_OOD}) lifts data-only coverage ($38.1\%$ \texttt{GENIE} [$n=6$], $67.6\%$ \texttt{NEUT} [$n=2$], $47.9\%$ \texttt{NuWro} [$n=2$], $13.0\%$ \texttt{GiBUU} [$n=1$]) to $100.0\%$, $100.0\%$, $100.0\%$, and $85.7\%$. The precursor signed-bootstrap $\Sigma_{\mathrm{tot}}$ (\texttt{Excess\_SignedBoot}) achieves $84.8\%$, $82.1\%$, $93.8\%$, and $30.3\%$ (whereas the released v0.1 formulation reaches $92.1\%$ across the 10-model 7-family suite, $94.4\%$ \texttt{NuWro}, $90.1\%$ \texttt{NEUT-DCC}, $59.0\%$ CC-only \texttt{GiBUU}).

Global \texttt{SKE} sets the Mat\'ern-3/2 kernel length scale to $0.45\times$ the weighted-median pairwise distance using clone-invariant nested diversity weights over single Euclidean distances in the trace-balanced 18-channel Fisher-whitened $z'$ metric (guaranteeing positive-definiteness of $K_{\mathrm{mat}}$). In local BMA, pass~1 of the outlier veto aligns both statistic and scale strictly on full degrees of freedom $\mathrm{dof}_{\mathrm{eff}} = \max(\ndof, 1)$, retaining admissible models satisfying $(q_i - q_{\min})/s_q \le \Delta q_{\mathrm{veto}}$ ($\Delta q_{\mathrm{veto}} = 6$), where $q_i = Q_i / \mathrm{dof}_{\mathrm{eff}}$ from the Woodbury marginal-likelihood misfit $Q_i = r_i^\top (C_{\mathrm{tot}} + J_H \Sigma_{\mathrm{local}} J_H^\top)^{-1} r_i$ and $s_q = \max(1, \min_j q_j)$ (assigning exact $0.000$ weight to broken $5\times$--$10\times$ outliers). Pass~2 solves diversity-regularized misfit weights via inverse-temperature $\tau$ bisection ($\max_w [-w^\top q - \lambda_{\mathrm{BMA}} w^\top K w]$ with $\lambda_{\mathrm{BMA}} = 1/(2\tau)$) targeting diversity floor $\min(2.0, N_{\mathrm{eff,min}}, 0.995\,N_{\mathrm{eff,prior}})$ ($N_{\mathrm{eff,min}} = 2.0$). If we combine pass~1 outlier veto with global \texttt{SKE} on surviving models (\emph{hybrid outlier-vetoed global \texttt{SKE}}), the prior preserves exact $0.000$ weight on broken models and $1.000\times$ clean prior trace up to $27.3\%$ contamination while eliminating \texttt{GiBUU}-concentration collapse ($N_{\mathrm{eff},K} = 2.18 \to 7.06$ pre-patch; post-patch full-DoF veto retains all $16$ real generators at $N_{\mathrm{eff},K} = 9.68$).
High-dimensional rank deficiency in $\Sigma_{\mathrm{in}}^{\mathrm{raw}}$ is stabilized by shrinking correlations and adding $\Sigma_{\mathrm{bank}}$ plus the rank-deficiency diagonal floor (defining $D_{\mathrm{sd}} = \mathrm{diag}\!\bigl(\sqrt{[\Sigma_{\mathrm{in}}^{\mathrm{raw}}(G)]_{gg}}\bigr)$):
\begin{align}
  R_{\mathrm{in}} &= (1 - \eta_1)\,\mathrm{Corr}\!\bigl(\Sigma_{\mathrm{in}}^{\mathrm{raw}}\bigr) + \eta_1 I_d, \nonumber \\
  \Sigma_{\mathrm{in}}(G) &= D_{\mathrm{sd}} R_{\mathrm{in}} D_{\mathrm{sd}} + \Sigma_{\mathrm{bank}} + \mathrm{diag}\!\bigl((\tau_0 \sqrt{\chi_g}\, s_g)^2\bigr),
  \label{eq:sigma_in_shrunk}
\end{align}
where the $\mathrm{GL}(d)$-invariant shrinkage parameters use the OAS coefficient $\rho_{\mathrm{OAS}}$ evaluated with clone-invariant sample count $N_{\mathrm{eff},K}$ on $S = C_{\mathrm{exp}}^{-1/2} \Sigma_{\mathrm{in}}^{\mathrm{raw}} C_{\mathrm{exp}}^{-1/2}$ (or $S = \mathrm{Corr}(\Sigma_{\mathrm{in}}^{\mathrm{raw}})$ when no $C_{\mathrm{exp}}$ is supplied, guaranteeing $\eta_1 = \tau_0 = 0$ at $d = 1$ or maximal effective rank $r_{\mathrm{eff}} = d$, i.e., isotropic $S \propto I_d$):
\begin{equation}
  \eta_1 = \rho_{\mathrm{OAS}}\, f_{\mathrm{def}}\, h_{\mathrm{def}}\, \phi_{\mathrm{rank}}^2, \qquad
  \tau_0 = \frac{f_{\mathrm{def}}\, h_{\mathrm{def}}}{N_{\mathrm{eff},K} + 2},
  \label{eq:rank_aware_shrinkage}
\end{equation}
where $\rho_{\mathrm{OAS}}$ is the OAS coefficient~\cite{Chen:2010_OAS}, $r_{\mathrm{eff}} = \mathrm{tr}(S)^2/\mathrm{tr}(S^2)$, $f_{\mathrm{def}} = 1 - r_{\mathrm{eff}}/d$, $h_{\mathrm{def}} = \log(d/r_{\mathrm{eff}})/(\log(d/r_{\mathrm{eff}})+1)$, and $\phi_{\mathrm{rank}} = r_{\mathrm{eff}}/(N_{\mathrm{eff},K} + r_{\mathrm{eff}})$.

\subsection{Multi-experiment and multi-release uncertainty propagation}
\label{app:multi_exp_uq}
Let $E \ge 2$ experimental releases be grouped by beamline $b$ with shared-flux correlation $\rho_b \in [0, 1]$ ($\rho_b = 1$ within BNB; $\rho_b = 0$ across independent beamlines). On each beamline's incoming neutrino energy grid, fractional flux variations are parameterized in a shifted Legendre log-energy basis $\Psi_b$ as $\delta\Phi_b(E)/\Phi_b(E) = \Psi_b G_b \nu_{\mathrm{flux},b}$ with $\nu_{\mathrm{flux},b} \sim \mathcal{N}(0, I_{r_b})$, inducing the linear flux Jacobian $J_{\mathrm{flux},e} = H_e \Psi_b G_b$ for any release $e$ on beamline $b$ whose bin-by-energy cross-section density is $H_e$. Before coupling, generalized eigenvalues of $C_e^{-1/2} J_{\mathrm{flux},e} J_{\mathrm{flux},e}^\top C_e^{-1/2}$ (or $(C_e - J_{\mathrm{det},e}J_{\mathrm{det},e}^\top)^{-1/2} \dots$ whenever an explicit detector split is present so $C_{\mathrm{base},e} \succ 0$ is guaranteed) are capped strictly below unity ($0.95$ for explicit flux covariances; $0.85$ for opaque total covariances) so that each residual non-flux covariance $C_{\mathrm{rem},e} = C_e - \rho_b J_{\mathrm{flux},e} J_{\mathrm{flux},e}^\top$ remains strictly positive-definite (SPD). Each block decomposes as $C_{\mathrm{rem},e} = C_{\mathrm{base},e} + J_{\mathrm{det},e} J_{\mathrm{det},e}^\top$ via explicit detector nuisances or an exact leading-eigenmode spectral split, yielding the strictly SPD joint experimental covariance
\begin{equation}
  C_{\mathrm{joint}}
  = \mathrm{blockdiag}(C_{\mathrm{base},e})
  + J_{\mathrm{det,blk}} J_{\mathrm{det,blk}}^\top
  + J_{\mathrm{flux,shared}} J_{\mathrm{flux,shared}}^\top,
  \label{eq:joint_cov}
\end{equation}
where $J_{\mathrm{flux,shared}}$ carries the blockwise factor $\sqrt{\rho_b}$ so that every standalone diagonal block $C_e$ is reproduced identically for all $\rho_b \in [0, 1]$, inverting analytically via partitioned Woodbury (\cref{eq:woodbury}) to give $W_{\mathrm{joint}} = C_{\mathrm{joint}}^{-1}$. When transferring from a training release to an external target on the same beamline, Mode~A standalone generator evaluation produces the complete target-minus-prediction residual covariance $C_{\mathrm{tgt}} + L C_{\mathrm{tr}} L^\top - \rho_b (J_{f,\mathrm{tgt}} J_{f,\mathrm{tr}}^\top L^\top + L J_{f,\mathrm{tr}} J_{f,\mathrm{tgt}}^\top)$ (where $L = J_G K_{\mathrm{GN}}$). In contrast, Mode~B in-situ beamline-calibrated prediction shifts the central target prediction by $+\rho_b J_{f,\mathrm{tgt}} \hat{\nu}_{\mathrm{flux,tr}}$ using $L_B = L + \rho_b J_{f,\mathrm{tgt}} K_{\nu,\mathrm{flux}}$ with $K_{\nu,\mathrm{flux}} = J_{f,\mathrm{tr}}^\top W_{\mathrm{wood}}(I - J_H K_{\mathrm{GN}})$ acting on pre-fit residuals (with Mode~B's $\Sigma_{\mathrm{in}}^{\mathrm{raw}}$ propagating $J_G(I - K_{\mathrm{GN}} J_H)$ in v0.1).

Within the shared $K_T = 112$-dimensional tangent space, the joint nuisance-profiled Fisher matrix and ensemble model misfits combine under nonnegative panel balancing weights $w_e > 0$ ($w_e \propto n_e^{-1/2}$ in \cref{sec:exp_global}, $w_e = 1$ in unscaled fits; note $w_e \neq 1$ forms a panel-weighted pseudo-likelihood whose $\Sigma_{\mathrm{data}}$ sandwich retains unscaled $C_e$ with inner factor $\sum_e w_e^2 J_e^\top W_e J_e$) as
\begin{equation}
  H_{\mathrm{tot}} = \sum_{e=1}^{E} w_e J_e^\top W_e J_e, \qquad
  q_{\mathrm{raw},i} = \sum_{e=1}^{E} w_e r_{i,e}^\top W_e r_{i,e}
  \label{eq:multiexp_fisher}
\end{equation}
for independent beamlines (replacing blockwise sums by $J_{\mathrm{all}}^\top W_{\mathrm{joint}} J_{\mathrm{all}}$ and $r_{i,\mathrm{all}}^\top W_{\mathrm{joint}} r_{i,\mathrm{all}}$ when releases share a beamline). Exact joint Woodbury marginal likelihoods for local BMA then evaluate in $O(K_T^3)$ operations without forming a dense multi-experiment matrix. Under isotropic KL prior regularization $R_\theta = \lambda_{\mathrm{KL}} I$, the joint null-space projector $I - K_{\mathrm{joint}} J_{\mathrm{tot}} = \lambda_{\mathrm{KL}} (H_{\mathrm{tot}} + \lambda_{\mathrm{KL}} I)^{-1}$ replaces the single-experiment projector in \cref{eq:sigma_in_raw}, constraining $\Sigma_{\mathrm{in}}$ along directions pinned by any combination of fitted targets and channels. Meanwhile, per-experiment misfits retain diagnostic attribution of which measurement disqualifies which base model, and frozen-reference shape excesses $e^2_{\mathrm{exc},m}$ aggregate over all fitted blocks to gate $\Sigma_{\mathrm{OOD}}$. When same-sample releases omit cross-observable covariances across overlapping projections, fits either restrict to one primary projection to avoid Peelle's Pertinent Puzzle~\cite{DAgostini:1994} or verify robustness under symmetric panel down-weighting (e.g., $1/3$ weighting across MicroBooNE's three GKI panels), while auditing inter-dataset tension with $p_{\mathrm{tens}}$ (\cref{eq:tension_stat}).

\subsection{Dataset-tension diagnostic (\texorpdfstring{$p_{\mathrm{tens}}$}{p\_tens}) and oscillation benchmarks}
For $E \ge 2$ experiments with pre-fit whitened residuals $r_w = C_{\mathrm{joint}}^{-1/2} (F_{\mathrm{obs}} - H(\theta_0))$, shared Jacobian $J_{0,w}$, block-diagonal Jacobian $J_{1,w}$, and orthogonal projector $P_0^\perp = I - U_0 U_0^\top$ onto $\mathrm{col}(J_{0,w})^\perp$, setting $r_\perp = P_0^\perp r_w$, $B_\perp = P_0^\perp J_{1,w}$, and $R_{\mathrm{diff}} = \mathrm{blockdiag}(R_\theta, \dots, R_\theta)$ ($E$ identical copies of each arm's regularization $R_\theta$) yields
\begin{equation}
  \Delta\chi^2_{\mathrm{reg}} = r_\perp^\top B_\perp \bigl(B_\perp^\top B_\perp + R_{\mathrm{diff}}\bigr)^{-1} B_\perp^\top r_\perp \ge 0,
  \label{eq:tension_stat}
\end{equation}
invariant to any common \emph{linearized $112$-D tangent} physics shift (with $p_{\mathrm{tens}} \equiv 1$ when $B_\perp = 0$; off-manifold nonlinear or cross-target shifts outside $\mathrm{col}(J_{0,w})$, together with arm-dependent $R_\theta$, contribute to $p_{\mathrm{tens}}$ sensitivity across adaptation arms). For $B_\perp \neq 0$, matching the first two cumulants of $Q_{\mathrm{tens}} = B_\perp (B_\perp^\top B_\perp + R_{\mathrm{diff}})^{-1} B_\perp^\top$ gives $c_{\mathrm{SW}} = \mathrm{tr}(Q_{\mathrm{tens}}^2)/\mathrm{tr}(Q_{\mathrm{tens}})$, $\nu_{\mathrm{SW}} = [\mathrm{tr}(Q_{\mathrm{tens}})]^2/\mathrm{tr}(Q_{\mathrm{tens}}^2)$, and $p_{\mathrm{tens}} = P(\chi^2_{\nu_{\mathrm{SW}}} \ge \Delta\chi^2_{\mathrm{reg}} / c_{\mathrm{SW}})$.

{\sloppy In the DUNE-like oscillation benchmark (\cref{sec:uq_validation}), all experimental flux, detector, $T_1$, and $T_2$ nuisances are marginalized analytically into the $D_{\mathrm{FD}} \times D_{\mathrm{FD}}$ covariance $\Sigma_{\mathrm{arm}}$ ($D_{\mathrm{FD}} = 40$ concatenating $20$ $\nu_\mu$ and $20$ $\nu_e$ bins, with unoscillated appearance $H_{\nu_e} = 0.85\,H_{\nu_\mu}$ scaled from the shared $\nu_\mu\text{--}^{40}\mathrm{Ar}$ event bank and Jacobian). We then profile $\chi^2_{\mathrm{arm}}(\Delta m^2_{32}, \sin^2\theta_{23}) = (y_{\mathrm{FD,obs}} - y_{\mathrm{pred,arm}})^\top \Sigma_{\mathrm{arm}}^{-1} (y_{\mathrm{FD,obs}} - y_{\mathrm{pred,arm}})$ over a $35 \times 31$ grid ($[1.90, 3.10]\times 10^{-3}\,\mathrm{eV}^2 \times [0.45, 0.70]$) at fixed solar/reactor/$\delta_{\mathrm{CP}} = -\pi/2$ ($\rho = 2.848\,\mathrm{g/cm}^3$, $Y_e = 0.5$, $\rho_{\mathrm{ND,FD}} = 0.92$, $6{,}000$ unoscillated FD events with $2\%$ NC and $1.2\%$ intrinsic $\nu_e$ backgrounds, $250{,}000$ unoscillated ND events in identical $E_\nu^{\mathrm{rec}}$ bins, $2.5\%$ FD / $1.8\%$ ND det errors, $8.59\%$ LoRA / $8.85\%$ Full flux normalization, $\eta_1 = 0.00362, \tau_0 = 0.06276, \mathrm{ESS} \ge 0.962$). Events use the LBNF-like $\nu_\mu$ flux $\propto E^{2.6} e^{-E/0.92} + 0.045\,E^{1.5} e^{-E/2.20}$ across $54$ true energy bins and $20$ calorimetric $E_\nu^{\mathrm{rec}}$ bins ($20\%$ visible neutron KE, $30\MeV$ proton binding offset) at $\sin^2\theta_{23} = 0.545$, $\Delta m^2_{32} = 2.45\times 10^{-3}\,\mathrm{eV}^2$. Crucially, the MicroBooNE-adapted model stays frozen at its central tune ($y_{\mathrm{pred}}$ without per-truth nonlinear refitting, while ND constrains flux/detector nuisances). Because `gpu\_fd\_event\_bank.npz` omitted `cent\_\_psi`, a synthesized $33$-D proxy damped by $\lambda_{\mathrm{KL}} = 200$ yields $\|L_{T_2,\mathrm{ND}\to\mathrm{FD}}\|_F = 2.03\times 10^{-4}$; `Unadapted Prior` uses $C_{\mathrm{exp,FD}}(y_{\mathrm{base}})$ at `W00 G18\_10a` without structural terms. In the default 8-world comparison (\texttt{GENIE CRPA21\_04a}, \texttt{NEUT 5.8.0 default/DCC}, \texttt{NEUT 5.4.0 Pittsburgh}, \texttt{NuWro 19.02.2 LFG+RPA/SF}, \texttt{NuWro 25.3.1}, \texttt{GiBUU 2025p1}), primary NERSC replay leaves $\Sigma_{\mathrm{OOD}}$ inactive ($\delta_{\mathrm{eff}} = 0$ because the reader checked legacy summary keys), giving $72.2\%/94.0\%$ in-basis Mode~A coverage for Global \texttt{SKE} ($71.0\%/91.8\%$ full-weight arm; $35.0\%/63.7\%$ local BMA at $N_{\mathrm{eff},K} = 2.18$), rising to $73.4\%/94.8\%$ when enabling MicroBooNE-calibrated $\delta_{\mathrm{eff}} = 0.277, \beta_{\mathrm{OOD}} = 1.50$ ($\beta_{\mathrm{OOD}}^2 = 2.25$). Under a true $1{,}600$-toy Leave-One-Family-Out (LOFO) evaluation excluding each truth model's entire codebase, Global \texttt{SKE} ($N_{\mathrm{eff},K} = 7.76$) achieves $63.7\%/91.0\%$ at $\delta_{\mathrm{eff}} = 0$ and $64.6\%/91.4\%$ at $\beta_{\mathrm{OOD}} = 1.50$ ($0/16$ real worlds vetoed under post-patch full-DoF Pass-1 vetoing, so Hybrid \texttt{SKE} matches Global \texttt{SKE}). All $8$ truth models stay $\ge 55\%/87\%$. In contrast, the Round-10 CPU synthetic $8{,}192$-event fallback that gave $66.9\%/89.0\%$ SKE vs.\ $21.3\%/33.1\%$ local BMA traced directly to omitting `event\_bank\_npz`, and pre-patch truncated veto masks collapse LOFO \texttt{NuWro} to $31.5\%/66.0\%$. On pretraining-unseen \texttt{G18\_10a\_hf\_qel} ($2.18\mathrm{M}$ $<9\GeV$ events, $100$ toys), Mode~A coverage lifts from $52\%/81\%$ to $76\%/92\%$ (\texttt{SKE}) and $77\%/94\%$ (pre-patch hybrid; zeroing \texttt{GiBUU} maintains $71\%/91\%$). In the companion T2K-like benchmark ($L = 295\text{ km}$, $\mathrm{CH}$, official T2K 2016 $+250\text{ kA}$ flux, $18$ QE $E_\nu^{\mathrm{rec}}$ bins in $[0.2, 3.0]\GeV$, $57$ true bins, $2{,}500$ FD / $120{,}000$ ND events, $3.0\%$ FD / $1.8\%$ ND det, $\rho_{\mathrm{ND,FD}} = 0.90$, identical $8$ truth worlds at $100$ toys/world, in-basis $\delta_{\mathrm{eff}} = 0$), data-only LoRA coverage ($55.5\%/81.9\%$) rises to $74.8\%/94.2\%$ (Mode~A) and $71.9\%/92.0\%$ (Mode~B) at $1.48\times$ $90\%$ area (full-weight Mode~A: $75.5\%/94.5\%$). For Milestones~2 and~3 (\cref{sec:uq_validation}), Milestone~2 tests shifted-weight neural draws ($\Delta\alpha \mapsto \Delta\theta$) across $2.5\mathrm{M}+$ events on the $20.2\mathrm{M}$ companion checkpoint plus $21.5\mathrm{M}$ paired central differences on MicroBooNE. Milestone~3 evaluates $63$ neural replay cells ($9$ models $\times 7$ observables/channels) and $33$ unseen-generator cells ($3$ $^{40}\mathrm{Ar}$ held-out cells + $15$ dense $p$/$^{12}\mathrm{C}$ cells + $9$ low-count \texttt{Sparse} $E_\nu$ cells on $\{\nu_e\text{--}\mathrm{C}, \bar{\nu}_e\text{--}\mathrm{C}, \bar{\nu}_e\text{--}p\} \times \{\texttt{SuSAv2}, \texttt{NuWro SF}, \texttt{AR23\_20i}\}$ + $6$ no-GiBUU cells, with $^{16}\mathrm{O}$ tested solely via held-out \texttt{GiBUU}), while \texttt{Gen.\ Hull} averages $10$ synthetic $80$-D hull mixtures ($\Sigma_{\mathrm{OOD}} = 61.8\%$ vs.\ $\Sigma_{\mathrm{data}} = 30.5\%, \Sigma_{\mathrm{in}} = 7.7\%$). \par}

\subsection{Soft weak-scattering theory penalties}
Under one-boson exchange ($Q^2 = q_3^2 - \omega^2 > 0$, $E_\nu \ge E_{\nu,\min} = \tfrac{q_3+\omega}{2} + \tfrac{m_\ell^2}{2(q_3-\omega)}$),
\begin{equation}
  \sigma(E_\nu; q_3, \omega, m_\ell)
  = \mathrm{Re}\bigl(L_{\mathrm{avg}}^{\mu\nu}(E_\nu)\, W_{\mu\nu}\bigr)/E_\nu^2
  = C + \frac{B}{E_\nu} + \frac{A}{E_\nu^2}.
  \label{eq:born_poly}
\end{equation}
When $W_{\mu\nu} \succeq 0$ is decomposed into $\{\epsilon_+, \epsilon_-, \epsilon_L, \epsilon_0\}$, it yields transverse rays $W_{\pm\pm} \ge 0$ and a $2\times 2$ $(L, 0)$ PSD block whose affine slice $C = 1$, $(x, y) = (B/C, A/C)$ is the exact parabolic epigraph $y \ge P(x) = \frac{Q^2 + m_\ell^2}{4}\!\left(\frac{(x + \omega)^2}{m_\ell^2} - 1\right)$.
The resulting convex helicity positivity cone is the piecewise-$C^1$ convex lower envelope
\begin{equation}
  \mathcal{K}(q_3, \omega, m_\ell)
  = \bigl\{(C, B, A) \in \mathbb{R}^3 : C \ge 0,\; A \ge C\, y_{\mathrm{env}}(B/C;\, q_3, \omega, m_\ell)\bigr\},
  \label{eq:positivity_cone}
\end{equation}
outer-approximated on each $(q_3, \omega)$ cell ($\Delta q_3 = 0.25\GeV/c$, $\Delta\omega = 0.125\GeV$, evaluated at weighted cell means with $E_{\nu,\mathrm{lo}} = 1.05\max_{\text{corners}} E_{\nu,\min}$ and weighted Legendre regression up to degree $k_{\max} = 6$ in $u = 2(\ln E_\nu - \ln E_{\mathrm{lo}})/(\ln E_{\mathrm{hi}} - \ln E_{\mathrm{lo}}) - 1$) by $5\text{--}8$ supporting unit-norm half-spaces $n_f^\top(C,B,A)^\top \ge 0$. Specifically, this outer approximation uses $5$ facets for $m_e$, $6$ for NC (adding the exact massless upper edge $s_S \ge 0$), and $6\text{--}8$ for $m_\mu$ (verified at $0/12{,}000$ false positives across pointwise rank-1 and Wishart PSD hadronic tensors $W^{\mu\nu}$ for $m_\ell \in \{0, m_e, m_\mu\}$). Negative cone projections $n_\sigma = (n_f^\top \mathrm{cba})/\max(\sqrt{n_f^\top \Sigma_{\mathrm{cba}} n_f}, 10^{-12}) < 0$ enter without any fractional floor via $\rho_\delta(\max(-n_\sigma - n_{\sigma,\mathrm{dz}}, 0))$ ($n_{\sigma,\mathrm{dz}} = 0.5$, $\delta = 3.0$).
The remaining penalty families complement \cref{eq:born_poly,eq:positivity_cone} over the $8{,}192$-event/channel $[0.15, 6.0]\GeV$ multi-channel adaptation pool ($\delta = 3.0$ Huber dead zone; Born standardized by $z_{\mathrm{born}} = \Sigma_\perp^{-1/2}\Pi_\perp M_c$ with $10^{-4}$ covariance ridge and per-component adaptation threshold $\tau_{\mathrm{born}} = 0.75$ vs.\ $n_{\sigma,\mathrm{dz}} = 2.0$ for differential LFU/charge equalities, combining all four families with equal DoF-scaled weights and Pareto-selected $\lambda = 0.35$ vs.\ runtime hook default $0.50$). Lepton-flavor universality ($\nu_\mu \leftrightarrow \nu_e$) enforces $C^{\nu_\mu} - C^{\nu_e} = 0$ (relative slack $0.01\,C_{\mathrm{scale}}$, where $C_{\mathrm{scale}} = \tfrac{1}{2}(|C_{a,0}|+|C_{b,0}|)$) with calibrated slack $\min(m_{\max}^2 / (Q^2 + m_{\max}^2), 0.30)$ times $q_3 C_{\mathrm{scale}}$ and $q_3^2 C_{\mathrm{scale}}$ on $(B, A)$. Charge symmetry ($\nu \leftrightarrow \bar{\nu}$) enforces $C^\nu - C^{\bar{\nu}} = 0$ and $(A^\nu - A^{\bar{\nu}}) + \frac{\omega(Q^2+m_\ell^2)}{2Q^2}(B^\nu - B^{\bar{\nu}}) = 0$ in runtime adaptation. Foundation rate-head regularization probes both interior convex combinations and out-of-hull chord extrapolations $z'(\alpha) = (1 - \alpha) z'_a + \alpha z'_b$ with $\alpha \in [-0.55, -0.05] \cup [1.05, 1.55]$ (up to $55\%$ past pairwise generator chords), and additionally enforces $\sigma_{\mathrm{LFU}} = 0.15(m_\mu / E_\nu)^2 + 0.01$ ($E_\nu \ge 0.5\GeV$), the discrete differential $|B^\nu - B^{\bar{\nu}}| \le 2|\mathbf{q}|(1 + |N-Z|/A + s_{\mathrm{floor}})C_{\mathrm{avg}}$ ($C_{\mathrm{avg}} = \tfrac{1}{2}(C_1+C_2)$, $s_{\mathrm{floor}} = 0.01$), and a broad rate-ratio envelope $\frac{1}{3} \le \sigma_{\bar{\nu}}/\sigma_\nu \le 3$ ($E_\nu \ge 1.50\GeV$ on calibrated $^{12}\mathrm{C}/^{16}\mathrm{O}$ partners). It also imposes high-energy log-derivative bounds on discrete differences of $\log(\sigma_{\mathrm{tot}}/E_\nu)$ ($d_1 \ge -0.05$ everywhere; $d_1 \in [0.80, 1.12]$, $|d_2| \le 0.45$, $|d_3| \le 0.65$ for $E_\nu \ge 10\GeV$, plus $3$rd-order divided-difference smoothing scaled by $0.05$). During adaptation, Born and cone constraints remain unanchored whereas LFU and charge symmetry are base-anchored (penalizing deviations from the pretrained model's differential $(C,B,A)$ differences). To protect exclusive hadronic spectra, within-cell Fisher-orthogonal projection solves the Cholesky-whitened symmetric eigenproblem $(L_{\mathrm{tot}}^{-1} F_{\mathrm{had}} L_{\mathrm{tot}}^{-\top}) u = \lambda u$, where $F_K = L_{\mathrm{tot}} L_{\mathrm{tot}}^\top$ is the kinematics-block Fisher matrix and $U^\top U = I$ corresponds to generalized eigenvectors $u = L_{\mathrm{tot}}^\top v$. The projected natural-gradient operator $P_{\mathrm{grad}} = L_{\mathrm{tot}} U \mathrm{diag}(\mathbb{I}[\lambda < 0.85]) U^\top L_{\mathrm{tot}}^{-1} = F_K V_{\mathrm{gen}} \mathrm{diag}(\mathbb{I}[\lambda < 0.85]) V_{\mathrm{gen}}^\top$ ensures that updates $\delta\theta \propto F_K^{-1} P_{\mathrm{grad}} g$ project out predominantly hadronic within-cell modes ($\lambda \ge 0.85$) while leaving coupled modes ($0 < \lambda < 0.85$) active. During foundation-model training of \texttt{nutmeg-m2-50gev}, analytic rate-head soft-theory regularization adds $+1.4\%$ wall time; the optional $50\GeV$ post-training step in \cref{sec:model_validation,sec:theory_train} adds a binning-free $4$-point rotated/mirrored Born twin-event stencil (rotating events in the scattering plane to four energies $E_1 < E_2 < E_3 < E_4$ at fixed $(|\mathbf{q}|,\omega,Q^2,W)$ and averaging $\pi$-mirrored $q$-frame hadronic configurations to cancel azimuthal interference, $+4.2\%$ wall time). During experimental adaptation (\cref{sec:exp_theory}), the overall penalty weight $\lambda = 0.35$ is selected via a Pareto sweep on a 55-bin MicroBooNE validation holdout (withheld hadronic bins from Ref.~\cite{MicroBooNE:2026_4Dp}, \cref{fig:theory_pareto_app}) and held fixed on all untouched external benchmarks.

\begin{figure}[htbp]
  \centering
  \includegraphics[width=0.62\linewidth]{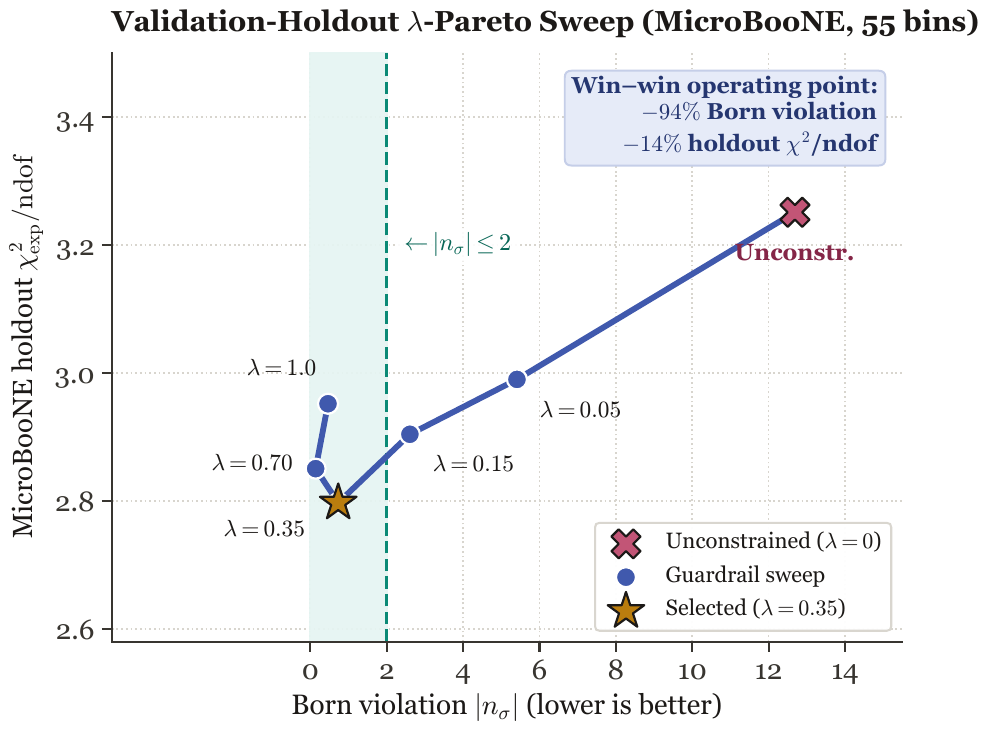}
  \caption{Penalty-weight $\lambda$-Pareto sweep for the adaptation-time multi-channel weak-scattering guardrail on the 55-bin MicroBooNE validation holdout~\cite{MicroBooNE:2026_4Dp}. Selecting $\lambda = 0.35$ (star, held fixed on all untouched external benchmarks in \cref{sec:exp_theory}) cuts Born violation by $-94\%$ while simultaneously reducing validation $\chi^2_{\mathrm{exp}}/\ndof$ by $-14\%$ ($3.25 \to 2.80$ in 112-D tangent space; $3.91 \to 3.38$ in LoRA refinement).}
  \label{fig:theory_pareto_app}
\end{figure}
\endgroup

%% file: sections/app_c_datasets_and_worlds.tex
\section{Experimental Datasets and Generator Roster}
\label{app:datasets}

\begin{table}[htbp]
  \centering
  \scriptsize
  \setlength{\tabcolsep}{4pt}
  \resizebox{\linewidth}{!}{%
  \begin{tabular}{lllr}
    \toprule
    Experiment & Beam / Target & Measurement & Bins / $\ndof$ \\
    \midrule
    MicroBooNE~\cite{MicroBooNE:2026_4Dp} & BNB / $^{40}\mathrm{Ar}$ & Double-diff.\ proton mult.\ \& kin.\ $\mathrm{CC}0\pi N_p$ (11 blocks) & $183$ bins ($145\,\ndof$) \\
    MicroBooNE~\cite{MicroBooNE:2024WireCell} & BNB / $^{40}\mathrm{Ar}$ & Wire-Cell: 7 1D (5 fit, 2 red.) + 7 unfit (3 1D $E$-tr., 3 2D, 1 3D) & $704$ bins ($621\,\ndof$) \\
    MicroBooNE~\cite{MicroBooNE:2024GKI} & BNB / $^{40}\mathrm{Ar}$ & GKI $\mathrm{CC}1p0\pi$ ($p_n$: $10$, $\alpha_{3\mathrm{D}}$: $8$, $p_{n,\parallel}$: $10$) & $28$ bins \\
    T2K ND280~\cite{T2K:2018_CC0pi} & FHC / $\mathrm{CH}$ & $\mathrm{CC}0\pi N_p$ STV ($\delta p_T$: $8$, $\delta\alpha_T$: $8$, $\delta\phi_T$: $8$) & $24$ bins \\
    T2K ND280~\cite{T2K:2020_CC1pi} & FHC / $\mathrm{CH}$ & $\mathrm{CC}1\pi^+$ ($\cos\theta_{\mathrm{Adler}}$) & $20$ bins \\
    MINERvA LE~\cite{MINERvA:2018_STV,MINERvA:2020_STV} & NuMI FHC / $\mathrm{CH}$ & $\mathrm{CC}0\pi$ STV (4 head.: $\delta p_T$: $24$, $\delta\alpha_T$, $\delta\phi_T$, $p_n$; plus $\delta p_{Tx}$: $32$, $\delta p_{Ty}$: $33$) & $83$ ($+65$) bins \\
    MINERvA LE~\cite{MINERvA:2015_CC1pi} & NuMI FHC / $\mathrm{CH}$ & $\mathrm{CC}1\pi^\pm$ ($\theta_\pi$, 2017 updated release) & $14$ bins \\
    MINERvA LE~\cite{MINERvA:2016_LowRecoil} & NuMI FHC / $\mathrm{CH}$ & Low-recoil 2D $\mathrm{CCinc}$ $(q_3, E_{\mathrm{avail}})$ & $67$ cells \\
    \bottomrule
  \end{tabular}%
  }
  \caption{Published cross-section releases used in \cref{sec:exp_results} (MicroBooNE folded with published Wiener-SVD $A_C$). The 8-panel global fit (\cref{sec:exp_global}) combines MicroBooNE GKI ($28$), T2K $\mathrm{CC}0\pi\;\delta p_T$ ($8$) and $\mathrm{CC}1\pi^+$ ($20$), and MINERvA $\mathrm{CC}0\pi\;\delta p_T$ ($24$) and $\mathrm{CC}1\pi^\pm$ ($14$) ($= 94$ bins) plus MINERvA 2D $\mathrm{CCinc}$ ($67$) $= 161$ bins.}
  \label{tab:exp_datasets}
\end{table}

{\sloppy
\paragraph{MicroBooNE Wiener-SVD block, rank, and cross-covariance inventory (\cref{sec:exp_microboone}).}
Range-projected non-null covariance ranks are $183 \to 145\,\ndof$ for the double-differential proton-multiplicity release~\cite{MicroBooNE:2026_4Dp} and $704 \to 621\,\ndof$ for the 14-block Wire-Cell release~\cite{MicroBooNE:2024WireCell} (reduced by $0p/Np/Xp$ sum rules and evaluated using a scale-free correlation-eigenvalue cutoff $\lambda_k/\lambda_{\max} > 10^{-11}$ on $\mathrm{Corr}(C) = D^{-1} C D^{-1}$ to drop near-null and cross-block indefinite modes). The Wire-Cell release comprises $7$ 1D kinematic blocks ($123$ bins: $5$ fitted $0p/Np$ blocks [$95$ bins / $93\,\ndof$] plus $2$ linearly dependent $Xp$ blocks [$28$ bins]) and $7$ unfitted same-sample blocks ($581$ bins / $520\,\ndof$: $3$ unfitted 1D energy-transfer blocks [$43\,\ndof$] plus $3$ 2D and $1$ 3D multi-differential blocks [$538$ bins]); the joint MicroBooNE fit combines $145 + 93 = 238\,\ndof$.
Between the fitted $93\,\ndof$ and unfitted $520\,\ndof$ blocks, the published $704\times 704$ covariance exhibits $17$ canonical cross-block singular values above unity ($\max = 1.438$; $0$ on the $43\,\ndof$ $E$-transfer blocks, $\max = 0.984$). Under self-consistent $238\,\ndof$ conditioning, subtracting the fit-to-holdout cross-covariance produces a strictly PSD total covariance directly on $43\,\ndof$ ($\chi^2_{\mathrm{tot}}/\ndof = 0.659$ Full, $0.690$ LoRA; PSD-capped $0.650$ / $0.686$ vs.\ $0.629$ / $0.685$ additive) and, after capping the $17$ non-PSD canonical singular values at $0.999$, yields $\chi^2_{\mathrm{tot}}/\ndof = 0.912$ ($C_{68}/C_{90} = 73.8\%/92.7\%$) Full and $1.072$ ($74.4\%/90.4\%$) LoRA on $520\,\ndof$.
On the non-redundant 12-block Wire-Cell projection ($676 \to 604\,\ndof$ dropping the two $Xp$ 1D blocks), converged full-weight \nutmeg{} improves to $1.488/\ndof$ and LoRA to $1.799/\ndof$ (vs.\ $1.941$ \texttt{NuWro LFG+RPA} and $2.719$ \texttt{uB\_tune}). Across a $10^5$ variation of the 14-block correlation-eigenvalue cutoff ($\lambda_k/\lambda_{\max} > \{10^{-13}, 10^{-11}, 10^{-8}, 10^{-6}\}$, spanning $\{634, 621, 546, 430\}\,\ndof$), converged full-weight \nutmeg{} remains $\#1$ throughout ($1.662 \to 1.641 \to 1.556 \to 1.443$ vs.\ $1.960 \to 1.924 \to 1.733 \to 1.675$ \texttt{NuWro LFG+RPA} and $2.717 \to 2.662 \to 2.440 \to 2.325$ \texttt{uB\_tune}).
\par}

{\sloppy
\paragraph{Matched baseline, cross-experiment arms, and native $\mathrm{CH}$ training-bank protocols (\cref{sec:exp_ablations,sec:exp_results}).}
The optimal $16$-model convex mixture minimizes the exact $238\,\ndof$ MicroBooNE $\chi^2_{\mathrm{exp}}$ over the simplex ($w_i \ge 0$, $\sum_i w_i = 1$) to zero KKT residual, placing non-zero weights on five models: $60.1\%$ \texttt{GiBUU 2025p1}, $13.3\%$ \texttt{GENIE 3.2 G18\_10a}, $12.5\%$ \texttt{GENIE 3.2 G18\_10b}, $9.2\%$ \texttt{GENIE 3.2 G18\_10c}, and $4.9\%$ \texttt{GENIE 3.0.6 G18\_02a} (an unphysical signed affine lower bound allowing $w_i < 0$ still stalls at $2.02/\ndof$). On $\mathrm{CH}$, the same simplex mixture is evaluated at $4{,}194{,}304$ draws/world on MINERvA ($2.10/\ndof$) and $2{,}097{,}152$ draws/world on T2K ($2.10/\ndof$). In the 8-panel global fit (\cref{sec:exp_global}), multi-start SLSQP solves of the $16$-model convex mixture over All-8 reach $4.65/\ndof$ ($2.66$ on the 7-panel subtotal) under the identical balanced panel weights ($4.64\text{--}4.72/\ndof$ All-8 and $2.63\text{--}2.73$ 7-panel across equal-bin, $n_p^{-1/2}$, balanced-$\sqrt{}$, and balanced-experiment objectives). Uniform $1/16$ averaging gives $9.84$ / $3.61$, whereas optimizing solely on the 7 panels yields $2.34\text{--}2.37/\ndof$ only by exploding All-8 to $8.82\text{--}9.95/\ndof$.
Frozen-backbone subspace fits optimize either 16-D $z'$ plus $5$ rate-spline knots or the $34$ active \texttt{GENIE} dials across three prior regimes: standard dial prior ($\lambda_{\mathrm{dial}} = 1.0$, $\lambda_{\mathrm{KL}} = 0$, $820.80/238 = 3.45$, $\|d\|_2 = 0.43$), weak prior ($\lambda_{\mathrm{dial}} = 0.1$, $\lambda_{\mathrm{KL}} = 0$, $714.39/238 = 3.00$, $\|d\|_2 = 1.95$), and standard dial prior plus theory-regularized KL ($\lambda_{\mathrm{dial}} = 1.0$, $\lambda_{\mathrm{KL}} = 200$, $699.36/238 = 2.94$). Each point is evaluated with $524{,}288$ unweighted BNB $^{40}\mathrm{Ar}$ draws and $4{,}194{,}304$ MINERvA / $2{,}097{,}152$ T2K $\mathrm{CH}$ draws. All \texttt{nutmeg} $\mathrm{CH}$ evaluations in \cref{tab:app_arms,tab:app_ch_parity} use $4{,}194{,}304$ MINERvA and $2{,}097{,}152$ T2K draws unless noted; using the native $^{12}\mathrm{C}$ cross-section head on $\mathrm{CH}$, scoring the $11\mathrm{M}$-event $\mathrm{C}_8\mathrm{H}_8$ \texttt{GENIE 3.2 G18\_10a} bank divided by $104$ vs.\ $^{12}\mathrm{C}$-only divided by $13$ agrees identically at $3.639$ vs.\ $3.639/\ndof$.
Published native references in \cref{sec:exp_transfer} are taken directly from official releases as shape$+$norm per-nucleon differential cross sections: \texttt{MnvGENIE v1.0.1} ($2.71$, unweighted mean across MINERvA \cite{MINERvA:2018_STV,MINERvA:2020_STV} $\delta p_T, \delta\alpha_T, \delta\phi_T, p_n$) and \texttt{NuWro 11q SF} ($1.85$, unregularized T2K \cite{T2K:2018_CC0pi} $\delta p_T, \delta\alpha_T, \delta\phi_T$).

For native \texttt{GENIE v3.6.0} (\texttt{G18\_10a\_02\_11a}) \texttt{GReWeight}, we generated both initial $256\mathrm{k}$ banks per channel (\texttt{-{}-event-generator-list CC}, zero spline fallbacks, sparse bin-operator parity $<10^{-15}$) and high-statistics validation banks. The validation banks consist of $1{,}792{,}000$ additional nominal events per channel ($2{,}048{,}000$ blind events total with reweighting), plus $1{,}024{,}000$ fresh unweighted events per channel regenerated directly from modified XML/spline tables at the $1\sigma$-prior fit solution (\texttt{NormCCMEC} $= 0.15$, $M_A^{\mathrm{QE}} = 0.987\GeV$, $M_A^{\mathrm{RES}} = 1.278\GeV$). At $100\%$ unweighted $\mathrm{ESS}_{\mathrm{rel}}$ over the $26$ XML$+$spline dials, this regenerated bank yields $2.710$ uB / $2.015$ WC 7-blk / $2.588$ WC 14-blk / $3.709$ MNV / $2.119$ T2K, and after residual reweighting for the remaining $8$ non-XML dials ($\mathrm{ESS}_{\mathrm{rel}} = 94.9\text{--}97.7\%$), it yields $2.686 / 2.056 / 2.672 / 3.861 / 2.074$.
Smooth batched Gauss--Newton optimization required: (i)~setting \texttt{UseOldWeightFromFile(false)} across all $20$ weight calculators to eliminate \texttt{GReWeightNuXSecCCRES} cached-denominator discontinuities; (ii)~using a deterministic $32$-dial basis ($26$ continuous Gaussian plus $6$ $[0,1]$ morphing dials) excluding defective coherent dials (\texttt{MaCOHpi}, \texttt{R0COHpi}), redundant FSI unitarity cushions (\texttt{FrInel\_pi}, \texttt{FrInel\_N}), and stochastic \texttt{AGKY} phase-space re-decays; and (iii)~hoisting linear morphing weights (\texttt{VecFFCCQEshape}, \texttt{XSecShape\_CCMEC}) once per bank (lossless to $1.3\times 10^{-7}$).
On the disjoint $256\mathrm{k}$ $^{40}\mathrm{Ar}$ bank, a single rare non-$\Delta$ CCMEC event in a region where nominal $f_\Delta \approx 1$ triggers an importance-sampling weight spike when \texttt{FracDelta\_CCMEC} is decreased ($w = 53{,}868$ unconstrained; $w = 1{,}521$ under $1\sigma$ priors), explaining the entire $+0.43/\ndof$ apparent $256\mathrm{k}$ gap ($2.70 \to 3.13$, which vanishes to $2.67\text{--}2.69/\ndof$ at $2\mathrm{M}$ / $1\mathrm{M}$ XML). Similarly, at $2\mathrm{M}$ MINERvA events, removing the $+1.20/\ndof$ $256\mathrm{k}$ MC variance drops MINERvA $4.01 \to 3.51$ ($3.86$ XML), yet \texttt{GReWeight} remains worse than $2\mathrm{M}$ nominal ($3.27$) and nearly doubles shape-only $\chi^2/\ndof$ ($2.96 \to 5.59$).
In the equal-bin-weighted 8-panel global LoRA fit (\cref{sec:exp_theory}), unconstrained adaptation collapses effective sample sizes to $\mathrm{ESS}_{\mathrm{rel}} = 0.00\text{--}0.14$ (triggering $8$ rejected Gauss--Newton steps, stalling at $5.10/\ndof$), whereas soft theory regularization restores $\mathrm{ESS}_{\mathrm{rel}} = 0.65\text{--}0.75$ ($3.67/\ndof$; inverse-square-root panel balancing reaches $3.26/\ndof$); in the untouched cross-energy transfer check (\cref{fig:theory_adapt}b), the $112$-D tangent solver is fitted solely to 24-bin MINERvA $\delta p_T$ and evaluated blindly on 8-bin T2K $\delta p_T$ ($3.76 \to 2.56/\ndof$).
Inter-dataset Satterthwaite tension diagnostics yield $p_{\mathrm{tens}} = 0.91$ LoRA / $0.98$ Full on $\mu\mathrm{B}+\mathrm{T2K}$, $0.49$ LoRA / $0.15$ Full on $\mu\mathrm{B}+\mathrm{MINERvA}$ ($0.19/0.0043$ Ar--$\mathrm{CH}$), and $1.8\times 10^{-6}$ LoRA / $4.5\times 10^{-45}$ Full globally versus $0.17$ LoRA / $0.024$ Full when MINERvA is left out.
In the 8-panel global fit (\cref{sec:exp_global}), \nutmeg{} Global LoRA remains $\#1$ across every GKI weighting sensitivity check: down-weighting the three MicroBooNE GKI panels equally by $1/3$ ($1$ effective panel; $142.3$ / $75.3$ effective $\ndof$) yields $3.58$ vs.\ $10.08$ (\texttt{NuWro 19 LFG+RPA}) on All-8 and $3.17$ vs.\ $3.89$ (uncalibrated \texttt{NEUT 5.4.0}) / $4.18$ (\texttt{GENIE AR23\_20i}) on the non-\texttt{CCinc} subtotal; retaining any single GKI panel yields $3.55\text{--}3.61$ (All-8) / $3.14\text{--}3.23$ (subtotal); and dropping GKI altogether on the $\mathrm{CH}$-only subset gives $3.76$ vs.\ $10.43$ (All-8) and $3.50$ vs.\ $4.04$ (subtotal). On the 7-panel subtotal, calibrated \texttt{GENIE 3.6 G18\_10a} sits at $4.30/\ndof$ and shape-only scores are $1.87$ (\texttt{GENIE AR23\_20i}) and $2.07$ (\texttt{NEUT 5.4.0}), with rankings unchanged when adding MC-bank statistical covariance. Per-panel blind Leave-One-Experiment-Out (LOEO) central $\chi^2_{\mathrm{exp}}/\ndof$ values for Global LoRA are $1.38/5.53/8.73$ on blind MicroBooNE ($p_n/p_{n,\parallel}/\alpha_{3\mathrm{D}}$; pooled $4.96$ LoRA / $3.75$ Full; $\chi^2_{\mathrm{tot}}/\ndof = 2.75$, $C_{68}/C_{90} = 60.7\%/82.1\%$ LoRA vs.\ $1.66$, $64.3\%/82.1\%$ Full), $2.87/6.31$ on blind T2K ($\delta p_T/\mathrm{CC}1\pi$), and $3.49/3.67/44.18$ on blind MINERvA ($\delta p_T/\theta_\pi/2\text{D}\;\mathrm{CCinc}$, with $\Sigma_{\mathrm{OOD}}$ lowering 2D $\mathrm{CCinc}$ from $44.18 \to 0.24/\ndof$).
Side-by-side benchmark metrics across the default released LoRA arm, initial full-weight arm, and converged full-weight arm appear in \cref{tab:app_arms}, while \cref{tab:app_ch_parity} audits native MC training banks directly against high-statistics $4\mathrm{M}/2\mathrm{M}$ (and legacy $262\mathrm{k}$) emulated \nutmeg{} on $\mathrm{CH}$.
\par}

\begin{table}[htbp]
  \centering
  \scriptsize
  \setlength{\tabcolsep}{4pt}
  \resizebox{\linewidth}{!}{%
  \begin{tabular}{lccc}
    \toprule
    Benchmark ($\ndof$ / bins) & Default LoRA (\texttt{exp} / \texttt{tot} [$C_{68}/C_{90}$]) & Initial Full (\texttt{exp} / \texttt{tot} [$C_{68}/C_{90}$]) & Converged Full (\texttt{exp} / \texttt{tot} [$C_{68}/C_{90}$]) \\
    \midrule
    $\mu\mathrm{B}$ Joint Fit ($238$) & $1.384$ ($p_{\mathrm{tens}} = 0.52$) & $1.437$ ($p_{\mathrm{tens}} = 0.25$) & $\mathbf{1.181}$ ($p_{\mathrm{tens}} = 0.92$) \\
    Wire-Cell 7-blk ($520$) & $1.722$ / $0.964$ ($75.2/90.8\%$) & $1.362$ / $0.960$ ($74.8/90.0\%$) & $\mathbf{1.407}$ / $0.849$ ($76.5/92.5\%$) \\
    Wire-Cell $E$-Trans ($43$) & $0.979$ / $0.685$ ($86.0/93.0\%$) & $0.985$ / $0.779$ ($76.7/86.0\%$) & $\mathbf{0.809}$ / $0.629$ ($81.4/93.0\%$) \\
    Wire-Cell 14-blk ($621$) & $2.076$ / $1.012$ ($74.9/90.7\%$) & $1.642$ / $1.007$ ($74.7/92.3\%$) & $\mathbf{1.641}$ / $0.898$ ($76.2/91.3\%$) \\
    Ar-only $\to$ Blind MNV ($83$, $4\mathrm{M}$) & $2.157$ / $1.004$ ($73.7/89.4\%$) & $1.748$ / $0.985$ ($67.4/86.4\%$) & $\mathbf{2.081}$ / $1.004$ ($64.3/90.5\%$) \\
    Ar-only $\to$ Blind T2K ($24$, $2\mathrm{M}$) & $\mathbf{1.391}$ / $0.970$ ($75.0/91.7\%$) & $4.418$ / $1.023$ ($58.3/91.7\%$) & $2.793$ / $1.061$ ($70.8/91.7\%$) \\
    $\mu\mathrm{B}+\mathrm{T2K} \to$ Blind MNV ($83$, $4\mathrm{M}$) & $2.698$ / $0.846$ ($72.6/93.7\%$) & --- & $\mathbf{2.646}$ / $0.846$ ($72.6/90.6\%$) \\
    $\mu\mathrm{B}+\mathrm{MNV} \to$ Blind T2K ($24$, $2\mathrm{M}$) & $1.349$ / $0.491$ ($83.3/100.0\%$) & --- & $\mathbf{1.163}$ / $0.632$ ($83.3/95.8\%$) \\
    Global 8-Panel ($161 / 94$) & $\mathbf{3.264} / \mathbf{2.720}$ & --- & $3.332 / 2.781$ \\
    Blind $\mu\mathrm{B}$ LOEO ($28$ GKI) & $4.962$ / $2.746$ ($60.7/82.1\%$) & --- & $3.747$ / $1.655$ ($64.3/82.1\%$) \\
    \bottomrule
  \end{tabular}%
  }
  \caption{Side-by-side MicroBooNE, high-statistics $\mathrm{CH}$ transfer ($4\mathrm{M}$ MINERvA / $2\mathrm{M}$ T2K draws), and global benchmark comparison across the default merged-LoRA (\texttt{model.pt}), initial full-weight, and converged full-weight (shown in \cref{fig:exp_mb_shifts} and released as \texttt{model\_r10\_bma\_full.pt}) adaptation arms (\cref{sec:exp_results}). Note that Ar-only \texttt{Initial Full} has a low MINERvA rate ratio ($0.659$) and diverges on T2K ($4.42$), whereas converged full-weight restores consistent physical rates and $\chi^2_{\mathrm{exp}}/\ndof = 1.181$ on MicroBooNE.}
  \label{tab:app_arms}
\end{table}

\begin{table}[htbp]
  \centering
  \scriptsize
  \setlength{\tabcolsep}{3.6pt}
  \resizebox{\linewidth}{!}{%
  \begin{tabular}{lccccccc}
    \toprule
    Generator Model & Native MNV & Emul.\ MNV ($262\mathrm{k} \to 4\mathrm{M}$) & MNV MC Bias ($262\mathrm{k} \to 4\mathrm{M}$) & Native T2K & Emul.\ T2K ($262\mathrm{k} \to 2\mathrm{M}$) & Notes / Offset Diagnosis \\
    \midrule
    \texttt{GENIE 3.6 G18\_10a} (bank) & $3.358$ & $5.274 \to \mathbf{3.388}$ & $+1.135 \to +0.071$ & $2.021$ & $1.852 \to \mathbf{2.008}$ & Matches native bank within $0.03$ MNV / $0.01$ T2K \\
    \texttt{GENIE v3.6.0} ($2\mathrm{M}$ standalone) & $3.273$ ($3.510^*$) & --- & $+0.109$ ($+0.877^*$) & $2.207$ ($2.360^*$) & --- & Consistent with bank ($\chi^2_{\mathrm{MC}}=84.4/83$ at $256\mathrm{k}^*$) \\
    \texttt{GENIE 3.2 G18\_10a} & $3.639$ & $4.591 \to 4.099$ & $+1.267 \to +0.078$ & $2.457$ & $2.766 \to 2.670$ & $\mathrm{C}_8\mathrm{H}_8/104 \equiv {}^{12}\mathrm{C}/13$ ($3.639$ vs.\ $3.639$) \\
    \texttt{NuWro 19.02.2 LFG+RPA} & $5.476$ & $7.286 \to 6.203$ & $+1.135 \to +0.071$ & $6.333$ & $5.583 \to 5.407$ & $262\mathrm{k}$ $+0.68$ shift was finite-MC realization noise \\
    \texttt{NEUT 5.4.0 Pittsburgh} & $3.441$ & $3.322 \to 2.445$ & $+0.890 \to +0.057$ & $2.361$ ($1.77$ shp.) & $1.486 \to 1.535$ & Unsupervised $^{12}\mathrm{C}$ rate ($-14.9\%$ MNV / $-20.9\%$ T2K) \\
    \texttt{NuWro 19.02.2 SF} & $\mathbf{2.690}$ & $\mathbf{2.841} \to \mathbf{2.434}$ & $+1.045 \to +0.066$ & $\mathbf{1.503}$ & $\mathbf{1.599} \to \mathbf{1.482}$ & Rank $\#1$ native CH; $994\mathrm{k}$ nat.\ bank had $+0.89$ bias $+$ $+10.1\%$ high-$E$ rate \\
    \bottomrule
  \end{tabular}%
  }
  \caption{Direct native MC training-bank evaluation versus high-statistics $4\mathrm{M}$ MINERvA / $2\mathrm{M}$ T2K (and earlier $262\mathrm{k}$) emulated \nutmeg{} under the identical evaluator (\cref{sec:exp_ablations}). $^*$Earlier $256\mathrm{k}$ standalone \texttt{GENIE v3.6.0} reference ($2\mathrm{M}$ gives $3.273$ MNV / $2.207$ T2K). Once the $+1.1\text{--}1.3/\ndof$ finite-MC sampling bias is removed at $4\mathrm{M}$ draws, the results establish exact parity on \texttt{GENIE 3.6 G18\_10a} ($3.39$ vs.\ $3.36$ MINERvA; $2.01$ vs.\ $2.02$ T2K) and isolate the blind high-$E$ / unsupervised rate offsets in \texttt{NuWro 19 SF} ($994\mathrm{k}$ training bank) and uncalibrated \texttt{NEUT 5.4.0} (\texttt{has\_abs\_rate = False}).}
  \label{tab:app_ch_parity}
\end{table}

{\sloppy
\paragraph{18-channel coverage, cross-section bounds, and generator roster (\texttt{nutmeg-m2-50gev}).}
The model covers $18$ \texttt{(projectile, target)} channels across $261$ registered training banks (\cref{tab:training_banks}) spanning $[0.11, 9.0)$ and $[0.11, 50.0)\GeV$: $\nu_\mu, \bar{\nu}_\mu, \nu_e, \bar{\nu}_e$ on $^{40}\mathrm{Ar}, {}^{12}\mathrm{C}, {}^{16}\mathrm{O}, p$ ($9\text{--}15$ interaction models per channel, peaking at $15$ models on $\nu_\mu\text{--}^{40}\mathrm{Ar}$ and $\nu_\mu\text{--}^{12}\mathrm{C}$) plus $\nu_\mu, \bar{\nu}_\mu$ on free $n$ ($1$ model each). Across $37$ evaluated non-GiBUU pairs on \texttt{nutmeg-m2-50gev}, \texttt{RateHeadM2} achieves $0.41\%$ median ($0.20\text{--}1.09\%$; $0.22\text{--}0.69\%$ on $^{40}\mathrm{Ar}, {}^{12}\mathrm{C}$) RMS relative error for $E_\nu \ge 0.25\GeV$ ($0.51\%$ median in validation); across all $189$ non-GiBUU worlds of the 18-channel $50\GeV$ post-trained audit (\cref{fig:sec2_xsec}), median RMS is $0.51\%$, with nuclear worst case $1.73\%$ ($\bar{\nu}_e\text{--}^{16}\mathrm{O}$) and overall worst case $3.63\%$ ($\nu_e\text{--}p$).
In \cref{tab:training_banks}, \texttt{GENIE 3.2.0 G18\_10a/10b/10c/CRPA21\_04a} correspond to the NUISANCE \texttt{MC\_IOP\_review}~\cite{Andreopoulos:2009rq} tunes (\texttt{G18\_10a\_00\_000}, etc.), while three held-out models (\texttt{GENIE G18\_10a\_hf\_qel} on $^{40}\mathrm{Ar}$, \texttt{NEUT 5.9.2} on $\mathrm{CH}$, and \texttt{NuWro 25.11.1} on $\mathrm{CH}$) are strictly excluded from all training shards for blind uncertainty evaluation (\cref{sec:uq_validation}).
\par}

\begin{table}[htbp]
  \centering
  \scriptsize
  \setlength{\tabcolsep}{3.5pt}
  \resizebox{\linewidth}{!}{%
  \begin{tabular}{@{}llcrp{7.6cm}@{}}
    \toprule
    Generator & Exact Tune & Ch.\ (Sel.) & Events & Energy Distribution, Support [GeV], and Event Breakdown \\
    \midrule
    \texttt{GENIE 3.6} & \texttt{G18\_10a\_02\_11a} & 2 (incl.) & $15.89\mathrm{M}$ & Uniform $[0.2, 8.0)$: $8.02\mathrm{M}$ ($^{40}\mathrm{Ar}, {}^{12}\mathrm{C}$) $+$ $3.46\mathrm{M}^*$ ($34$-dial $^{40}\mathrm{Ar}$); Uniform $[8, 10)$: $2.49\mathrm{M}$; $1/E$ $[10, 50)$: $1.92\mathrm{M}$ \\
    \texttt{GENIE 3.6} & \texttt{G18\_10a\_no\_res} & 1 (incl.) & $3.71\mathrm{M}$ & Uniform $[0.2, 8.0)$: $1.98\mathrm{M}$; Uniform $[8, 10)$: $0.99\mathrm{M}$; $1/E$ $[10, 50)$: $0.74\mathrm{M}$ ($\nu_\mu\text{--}^{40}\mathrm{Ar}$) \\
    \texttt{GENIE 3.4.0} & \texttt{AR23\_20i\_00\_000} & 9 (incl.) & $10.97\mathrm{M}$ & Uniform $[0.11, 9.0)$: $4.95\mathrm{M}$ ($^{40}\mathrm{Ar}$) \& $[8, 10)$: $1.42\mathrm{M}$; $1/E$ $[10, 50)$: $1.42\mathrm{M}$; T2K ND FHC $[0.11, 23]$: $2.84\mathrm{M}^*$; MINERvA LE $[0.11, 50)$: $0.34\mathrm{M}^*$ \\
    \texttt{GENIE 3.4.0} & \texttt{G21\_11a\_00\_000} & 9 (incl.) & $10.97\mathrm{M}$ & Uniform $[0.11, 9.0)$: $4.95\mathrm{M}$ ($^{40}\mathrm{Ar}$) \& $[8, 10)$: $1.42\mathrm{M}$; $1/E$ $[10, 50)$: $1.42\mathrm{M}$; T2K ND FHC $[0.11, 23]$: $3.17\mathrm{M}^*$ \\
    \texttt{GENIE 3.2.0} & \texttt{G18\_10a\_00\_000} & 18 (incl.) & $17.56\mathrm{M}$ & Mono.\ grid $[0.115, 4.98]$: $10.14\mathrm{M}$ ($12$); DUNE ND FHC/RHC $[0.11, 50)$: $5.84\mathrm{M}$ ($10$); T2K ND/SK $[0.11, 25]$: $1.58\mathrm{M}$ ($6$) \\
    \texttt{GENIE 3.2.0} & \texttt{G18\_10b\_00\_000} & 14 (incl.) & $12.20\mathrm{M}$ & DUNE ND FHC/RHC $[0.11, 50)$: $7.82\mathrm{M}$ ($8$); T2K ND/SK $[0.11, 25]$: $4.38\mathrm{M}$ ($6$) \\
    \texttt{GENIE 3.2.0} & \texttt{G18\_10c\_00\_000} & 14 (incl.) & $12.20\mathrm{M}$ & DUNE ND FHC/RHC $[0.11, 50)$: $7.82\mathrm{M}$ ($8$); T2K ND/SK $[0.11, 25]$: $4.38\mathrm{M}$ ($6$) \\
    \texttt{GENIE 3.2.0} & \texttt{CRPA21\_04a\_00\_000} & 16 (incl.) & $14.56\mathrm{M}$ & Mono.\ grid $[0.115, 4.98]$: $10.14\mathrm{M}$ ($12$); DUNE ND FHC/RHC $[0.11, 50)$: $2.84\mathrm{M}$ ($8$); T2K ND/SK $[0.11, 25]$: $1.58\mathrm{M}$ ($6$) \\
    \texttt{GENIE 3.0.6} & \texttt{G18\_02a\_02\_11a} & 6 (CC) & $3.48\mathrm{M}$ & MicroBooNE BNB $[0.11, 7.1]$: $2.04\mathrm{M}^*$; MINERvA LE $[0.11, 50)$: $0.72\mathrm{M}^*$; T2K ND280 $[0.11, 23]$: $0.72\mathrm{M}^*$ \\
    \addlinespace[2.5pt]
    \texttt{NEUT 5.8.0}~\cite{Hayato:2021heg} & \texttt{default} & 12 (incl.) & $13.48\mathrm{M}$ & Mono.\ grid $[0.115, 4.98]$: $10.14\mathrm{M}$ ($12$); DUNE ND FHC/RHC $[0.11, 50)$: $2.14\mathrm{M}$ ($6$); T2K ND/SK $[0.11, 25]$: $1.20\mathrm{M}^*$ ($4$) \\
    \texttt{NEUT 5.8.0}~\cite{Hayato:2021heg} & \texttt{DCC} & 12 (incl.) & $13.48\mathrm{M}$ & Mono.\ grid $[0.115, 4.98]$: $10.14\mathrm{M}$ ($12$); DUNE ND FHC/RHC $[0.11, 50)$: $2.14\mathrm{M}$ ($6$); T2K ND/SK $[0.11, 25]$: $1.20\mathrm{M}^*$ ($4$) \\
    \texttt{NEUT 5.4.0}~\cite{Hayato:2021heg} & \texttt{Pittsburgh2019} & 3 (incl.) & $2.73\mathrm{M}$ & MicroBooNE BNB $[0.11, 7.1]$: $1.73\mathrm{M}^*$; MINERvA LE $[0.11, 50)$: $0.50\mathrm{M}^*$; T2K ND FHC/RHC $[0.11, 23]$: $0.50\mathrm{M}^*$ \\
    \addlinespace[2.5pt]
    \texttt{NuWro 19.02.2}~\cite{Golan:2012wx} & \texttt{LFG\_RPA} & 16 (incl.) & $14.56\mathrm{M}$ & Mono.\ grid $[0.115, 4.98]$: $10.14\mathrm{M}$ ($12$); DUNE ND FHC/RHC $[0.11, 50)$: $2.84\mathrm{M}$ ($8$); T2K ND/SK $[0.11, 25]$: $1.58\mathrm{M}$ ($6$) \\
    \texttt{NuWro 19.02.2}~\cite{Golan:2012wx} & \texttt{SF} & 8 (incl.) & $3.17\mathrm{M}$ & T2K ND FHC $[0.11, 23]$: $3.17\mathrm{M}^*$ ($8$ banks: $\nu_\mu, \bar{\nu}_\mu, \nu_e, \bar{\nu}_e$ on $^{12}\mathrm{C}, p$) \\
    \texttt{NuWro 25.3.1}~\cite{Golan:2012wx} & \texttt{default} & 16 (incl.) & $14.56\mathrm{M}$ & Mono.\ grid $[0.115, 4.98]$: $10.14\mathrm{M}$ ($12$); DUNE ND FHC/RHC $[0.11, 50)$: $2.84\mathrm{M}$ ($8$); T2K ND/SK $[0.11, 25]$: $1.58\mathrm{M}$ ($6$) \\
    \addlinespace[2.5pt]
    \texttt{GiBUU 2025p1}~\cite{Buss:2011mx} & \texttt{default} & 12 (CC) & $13.73\mathrm{M}$ & Mono.\ grid $[0.145, 4.98]$: $10.32\mathrm{M}$ ($12$); DUNE ND FHC/RHC $[0.11, 50)$: $1.69\mathrm{M}$ ($4$); T2K ND/SK $[0.11, 25]$: $1.24\mathrm{M}$ ($4$); NuMI ME $[0.11, 50)$: $0.48\mathrm{M}$ ($2$) \\
    \midrule
    \textbf{Total} & \textbf{16 models (261 banks)} & \textbf{18} & \textbf{177.25M} & Exact total $177{,}249{,}100$ training events (\texttt{GENIE} $101.54\mathrm{M}$, \texttt{NuWro} $32.29\mathrm{M}$, \texttt{NEUT} $29.68\mathrm{M}$, \texttt{GiBUU} $13.73\mathrm{M}$); $0$ events from held-out \texttt{G18\_10a\_hf\_qel}, \texttt{NEUT 5.9.2}, and \texttt{NuWro 25.11.1}. \\
    \bottomrule
  \end{tabular}%
  }
  \caption{Complete training-bank inventory for released \texttt{nutmeg-m2-50gev} ($261$ training banks across $16$ interaction models and $18$ channels). Columns list the codebase/version, exact tune identifier, number of covered reaction channels (and inclusive vs.\ CC-only selection), total training events, and sub-bank breakdown by energy distribution, $[E_{\min}, E_{\max}]$ support in GeV (clipped to $[0.11, 50.0)\GeV$), and event count (parentheses list sub-bank counts where multiple channels/fluxes enter). Monoenergetic grids span up to $129$ discrete energies in $[0.115, 4.98]\GeV$ ($[0.145, 4.98]\GeV$ for \texttt{GiBUU}). Legacy $[0.2, 10)\GeV$ \texttt{GENIE} banks are strictly capped at $8.0\GeV$ ($0$ legacy $9\text{--}10\GeV$ events) and joined by dedicated $[8, 10)\GeV$ uniform and $[10, 50)\GeV$ $1/E$ spline banks. Superscript $^*$ denotes uncalibrated shape-only banks excluded from absolute cross-section supervision (\texttt{has\_abs\_rate = False}).}
  \label{tab:training_banks}
\end{table}

%% file: references.bib
@article{MicroBooNE:2024WireCell,
  author        = "Abratenko, P. and others",
  collaboration = "MicroBooNE",
  title         = "{Measurement of inclusive charged-current $\nu_\mu$ scattering on argon with and without final-state protons in MicroBooNE}",
  journal       = "Phys. Rev. D",
  volume        = "110",
  number        = "1",
  pages         = "013006",
  year          = "2024",
  eprint        = "2402.19216",
  archivePrefix = "arXiv",
  primaryClass  = "hep-ex"
}

@article{MicroBooNE:2024GKI,
  author        = "Abratenko, P. and others",
  collaboration = "MicroBooNE",
  title         = "{Measurement of nuclear effects in neutrino-argon interactions using generalized kinematic imbalance variables with the MicroBooNE detector}",
  journal       = "Phys. Rev. D",
  volume        = "109",
  number        = "9",
  pages         = "092007",
  year          = "2024",
  eprint        = "2310.06082",
  archivePrefix = "arXiv",
  primaryClass  = "hep-ex"
}

@article{MicroBooNE:2026_4Dp,
  collaboration = "MicroBooNE",
  title         = "{First double-differential cross-section measurements in proton multiplicity and kinematics for mesonless $\nu_\mu$ charged-current interactions on argon using the MicroBooNE detector}",
  year          = "2026",
  eprint        = "2609.40237",
  archivePrefix = "arXiv",
  primaryClass  = "hep-ex"
}

@article{T2K:2018_CC0pi,
  author        = "Abe, K. and others",
  collaboration = "T2K",
  title         = "{Characterization of nuclear effects in muon-neutrino scattering on hydrocarbon with a measurement of final-state kinematics and correlations in charged-current pionless interactions at T2K}",
  journal       = "Phys. Rev. D",
  volume        = "98",
  number        = "3",
  pages         = "032003",
  year          = "2018",
  eprint        = "1802.05078",
  archivePrefix = "arXiv",
  primaryClass  = "hep-ex"
}

@article{T2K:2020_CC1pi,
  author        = "Abe, K. and others",
  collaboration = "T2K",
  title         = "{Measurement of the muon neutrino charged-current single $\pi^+$ production on hydrocarbon using the T2K off-axis near detector ND280}",
  journal       = "Phys. Rev. D",
  volume        = "101",
  number        = "1",
  pages         = "012007",
  year          = "2020",
  eprint        = "1909.03936",
  archivePrefix = "arXiv",
  primaryClass  = "hep-ex"
}

@article{MINERvA:2018_STV,
  author        = "Lu, X.-G. and others",
  collaboration = "MINERvA",
  title         = "{Measurement of final-state correlations in neutrino muon-proton zero-pion events on hydrocarbon}",
  journal       = "Phys. Rev. Lett.",
  volume        = "121",
  number        = "2",
  pages         = "022504",
  year          = "2018",
  eprint        = "1805.05486",
  archivePrefix = "arXiv",
  primaryClass  = "hep-ex"
}

@article{MINERvA:2020_STV,
  author        = "Cai, T. and others",
  collaboration = "MINERvA",
  title         = "{Nucleon binding energy and transverse momentum imbalance in neutrino-nucleus reactions}",
  journal       = "Phys. Rev. D",
  volume        = "101",
  number        = "9",
  pages         = "092001",
  year          = "2020",
  eprint        = "1910.08658",
  archivePrefix = "arXiv",
  primaryClass  = "hep-ex"
}

@article{MINERvA:2015_CC1pi,
  author        = "Eberly, B. and others",
  collaboration = "MINERvA",
  title         = "{Charged pion production in $\nu_\mu$ interactions on hydrocarbon at $\langle E_\nu \rangle = 4.0$ GeV}",
  journal       = "Phys. Rev. D",
  volume        = "92",
  number        = "9",
  pages         = "092008",
  year          = "2015",
  eprint        = "1406.6415",
  archivePrefix = "arXiv",
  primaryClass  = "hep-ex"
}

@article{MINERvA:2016_LowRecoil,
  author        = "Rodrigues, P. A. and others",
  collaboration = "MINERvA",
  title         = "{Identification of nuclear effects in neutrino-carbon interactions at low three-momentum transfer}",
  journal       = "Phys. Rev. Lett.",
  volume        = "116",
  number        = "7",
  pages         = "071802",
  year          = "2016",
  note          = "[Erratum: Phys. Rev. Lett. 121, 209902 (2018)]",
  eprint        = "1511.05944",
  archivePrefix = "arXiv",
  primaryClass  = "hep-ex"
}

@article{MINERvA:2023_Hydrogen,
  author        = "Cai, T. and others",
  collaboration = "MINERvA",
  title         = "{Measurement of the axial vector form factor from antineutrino--proton scattering}",
  journal       = "Nature",
  volume        = "614",
  pages         = "48--53",
  year          = "2023"
}

@article{NuSTEC:2022,
  author        = "Buizza Avanzini, M. and others",
  title         = "{Comparisons and challenges of modern neutrino-scattering experiments (TENSIONS 2019 report)}",
  journal       = "Phys. Rev. D",
  volume        = "105",
  number        = "9",
  pages         = "092004",
  year          = "2022",
  eprint        = "2112.09194",
  archivePrefix = "arXiv",
  primaryClass  = "hep-ph"
}

@article{Papadopoulou:2021_e4nu,
  author        = "Papadopoulou, A. and others",
  collaboration = "{$e4\nu$}",
  title         = "{Inclusive electron scattering and the GENIE neutrino event generator}",
  journal       = "Phys. Rev. D",
  volume        = "103",
  number        = "11",
  pages         = "113003",
  year          = "2021",
  eprint        = "2009.07228",
  archivePrefix = "arXiv",
  primaryClass  = "nucl-ex"
}

@article{e4nu:2025_transparency,
  collaboration = "{$e4\nu$}",
  title         = "{Data-driven proton transparency measurements on helium, carbon, and iron}",
  year          = "2025",
  eprint        = "2508.01905",
  archivePrefix = "arXiv",
  primaryClass  = "nucl-ex"
}

@article{HallA:2022_Ar,
  collaboration = "Jefferson Lab Hall A",
  title         = "{Measurement of the spectral function of $^{40}\mathrm{Ar}$ through $(e,e'p)$ scattering}",
  year          = "2022",
  eprint        = "2203.01748",
  archivePrefix = "arXiv",
  primaryClass  = "nucl-ex"
}

@article{DUET:2016,
  collaboration = "DUET",
  title         = "{Measurement of pion absorption and charge exchange cross sections on carbon}",
  year          = "2016",
  eprint        = "1611.05612",
  archivePrefix = "arXiv",
  primaryClass  = "nucl-ex"
}

@article{ProtoDUNE:2026,
  collaboration = "DUNE",
  title         = "{Measurement of pion--argon and proton--argon inelastic cross sections in ProtoDUNE-SP}",
  year          = "2026",
  eprint        = "2511.11925",
  archivePrefix = "arXiv",
  primaryClass  = "hep-ex"
}

@article{SuSAv2:2014,
  author        = "Gonzalez-Jimenez, R. and others",
  title         = "{Constraints on superscaling from inclusive electron scattering}",
  year          = "2014",
  eprint        = "1407.8346",
  archivePrefix = "arXiv",
  primaryClass  = "nucl-th"
}

@article{EPPS21:2022,
  author        = "Eskola, K. J. and Paakkinen, P. and Paukkunen, H. and Salgado, C. A.",
  title         = "{EPPS21: a global QCD analysis of nuclear PDFs}",
  year          = "2022",
  eprint        = "2112.12462",
  archivePrefix = "arXiv",
  primaryClass  = "hep-ph"
}

@article{Khachatryan:2021_e4nu,
  author        = "Khachatryan, M. and others",
  collaboration = "{CLAS and $e4\nu$}",
  title         = "{Electron-beam energy reconstruction for neutrino oscillation measurements}",
  journal       = "Nature",
  volume        = "599",
  number        = "7886",
  pages         = "565--570",
  year          = "2021",
  doi           = "10.1038/s41586-021-04046-5"
}

@article{Andreopoulos:2009rq,
  author        = "Andreopoulos, C. and others",
  title         = "{The GENIE Neutrino Monte Carlo Generator}",
  journal       = "Nucl. Instrum. Meth. A",
  volume        = "614",
  pages         = "87--104",
  year          = "2010",
  eprint        = "0905.2517",
  archivePrefix = "arXiv",
  primaryClass  = "hep-ph"
}

@article{Hayato:2021heg,
  author        = "Hayato, Y. and Pickering, L.",
  title         = "{The NEUT neutrino interaction simulation program library}",
  journal       = "Eur. Phys. J. ST",
  volume        = "230",
  number        = "24",
  pages         = "4469--4481",
  year          = "2021",
  eprint        = "2106.15809",
  archivePrefix = "arXiv",
  primaryClass  = "hep-ph"
}

@article{Golan:2012wx,
  author        = "Golan, T. and Juszczak, C. and Sobczyk, J. T.",
  title         = "{Final State Interactions Effects in Neutrino-Nucleus Interactions}",
  journal       = "Phys. Rev. C",
  volume        = "86",
  pages         = "015505",
  year          = "2012",
  eprint        = "1202.4197",
  archivePrefix = "arXiv",
  primaryClass  = "nucl-th"
}

@article{Buss:2011mx,
  author        = "Buss, O. and Gaitanos, T. and Gallmeister, K. and van Hees, H. and Kaskulov, M. and Lalakulich, O. and Larionov, A. B. and Leitner, T. and Weil, J. and Mosel, U.",
  title         = "{Transport-theoretical Description of Nuclear Reactions}",
  journal       = "Phys. Rept.",
  volume        = "512",
  pages         = "1--124",
  year          = "2012",
  eprint        = "1106.1344",
  archivePrefix = "arXiv",
  primaryClass  = "nucl-th"
}

@article{DUNE:2020ypp,
  author        = "Abi, B. and others",
  collaboration = "DUNE",
  title         = "{Deep Underground Neutrino Experiment (DUNE), Far Detector Technical Design Report, Volume II: DUNE Physics}",
  year          = "2020",
  eprint        = "2002.03005",
  archivePrefix = "arXiv",
  primaryClass  = "hep-ex"
}

@article{Hyper-Kamiokande:2018ofw,
  author        = "Abe, K. and others",
  collaboration = "Hyper-Kamiokande",
  title         = "{Hyper-Kamiokande Design Report}",
  year          = "2018",
  eprint        = "1805.04163",
  archivePrefix = "arXiv",
  primaryClass  = "physics.ins-det"
}

@article{SBN:2015,
  author        = "Antonello, M. and others",
  collaboration = "MicroBooNE, LAr1-ND, ICARUS-WA104",
  title         = "{A Proposal for a Three Detector Short-Baseline Neutrino Oscillation Program in the Fermilab Booster Neutrino Beam}",
  year          = "2015",
  eprint        = "1503.01520",
  archivePrefix = "arXiv",
  primaryClass  = "physics.ins-det"
}

@article{Kennedy:2001,
  author        = "Kennedy, M. C. and O'Hagan, A.",
  title         = "{Bayesian calibration of computer models}",
  journal       = "J. R. Stat. Soc. B",
  volume        = "63",
  number        = "3",
  pages         = "425--464",
  year          = "2001"
}

@article{Ledoit:2004,
  author        = "Ledoit, O. and Wolf, M.",
  title         = "{A well-conditioned estimator for large-dimensional covariance matrices}",
  journal       = "J. Multivar. Anal.",
  volume        = "88",
  number        = "2",
  pages         = "365--411",
  year          = "2004"
}

@article{Chen:2010_OAS,
  author        = "Chen, Y. and Wiesel, A. and Eldar, Y. C. and Hero, A. O.",
  title         = "{Shrinkage Algorithms for MMSE Covariance Estimation}",
  journal       = "IEEE Trans. Signal Process.",
  volume        = "58",
  number        = "10",
  pages         = "5016--5029",
  year          = "2010",
  eprint        = "0907.4698",
  archivePrefix = "arXiv",
  primaryClass  = "stat.ME"
}

@article{Kondo:1988,
  author        = "Kondo, K.",
  title         = "{Dynamical Likelihood Method for Reconstruction of Events with Missing Momentum. I. Method and Toy Models}",
  journal       = "J. Phys. Soc. Jpn.",
  volume        = "57",
  number        = "12",
  pages         = "4126--4140",
  year          = "1988"
}

@article{D0:2004MEM,
  author        = "Abazov, V. M. and others",
  collaboration = "D0",
  title         = "{A precision measurement of the mass of the top quark}",
  journal       = "Nature",
  volume        = "429",
  pages         = "638--642",
  year          = "2004",
  eprint        = "hep-ex/0406031",
  archivePrefix = "arXiv",
  primaryClass  = "hep-ex"
}

@article{Wolfs:2025,
  author        = "Wolfs, J. and Marshall, C. M.",
  title         = "{Event Generator Tuning as a Robustness Test}",
  year          = "2025",
  eprint        = "2509.22526",
  archivePrefix = "arXiv",
  primaryClass  = "hep-ph"
}

@article{MicroBooNE:2022_uBTune,
  author        = "Abratenko, P. and others",
  collaboration = "MicroBooNE",
  title         = "{New $\mathrm{CC}0\pi$ GENIE model tune for MicroBooNE}",
  journal       = "Phys. Rev. D",
  volume        = "105",
  number        = "7",
  pages         = "072001",
  year          = "2022",
  eprint        = "2110.14028",
  archivePrefix = "arXiv",
  primaryClass  = "hep-ex"
}

@article{Tang:2017_WienerSVD,
  author        = "Tang, W. and Li, X. and Qian, X. and Wei, H. and Zhang, C.",
  title         = "{Data Unfolding with Wiener-SVD Method}",
  journal       = "JINST",
  volume        = "12",
  pages         = "P10002",
  year          = "2017",
  eprint        = "1705.03568",
  archivePrefix = "arXiv",
  primaryClass  = "physics.data-an"
}

@article{Stowell:2017_NUISANCE,
  author        = "Stowell, P. and others",
  title         = "{NUISANCE: a neutrino cross-section generator tuning and comparison framework}",
  journal       = "JINST",
  volume        = "12",
  pages         = "P01016",
  year          = "2017",
  eprint        = "1612.07393",
  archivePrefix = "arXiv",
  primaryClass  = "hep-ex"
}

@article{GENIE:2021_Tunes,
  author        = "Tena-Vidal, J. and others",
  collaboration = "GENIE",
  title         = "{Neutrino-nucleon cross-section model tuning in GENIE v3}",
  journal       = "Phys. Rev. D",
  volume        = "104",
  number        = "7",
  pages         = "072009",
  year          = "2021",
  eprint        = "2104.09179",
  archivePrefix = "arXiv",
  primaryClass  = "hep-ph"
}

@article{DAgostini:1994,
  author        = "D'Agostini, G.",
  title         = "{On the use of the covariance matrix to fit correlated data}",
  journal       = "Nucl. Instrum. Meth. A",
  volume        = "346",
  pages         = "306--311",
  year          = "1994"
}

@inproceedings{Hu:2022_LoRA,
  author        = "Hu, E. J. and others",
  title         = "{LoRA: Low-Rank Adaptation of Large Language Models}",
  booktitle     = "International Conference on Learning Representations (ICLR)",
  year          = "2022",
  eprint        = "2106.09685",
  archivePrefix = "arXiv",
  primaryClass  = "cs.CL"
}

@article{Isaacson:2023_ACHILLES,
  author        = "Isaacson, J. and Jay, W. I. and Lovato, A. and Machado, P. A. N. and Rocco, N.",
  title         = "{ACHILLES: A novel event generator for electron- and neutrino-nucleus scattering}",
  journal       = "Phys. Rev. D",
  volume        = "107",
  number        = "3",
  pages         = "033007",
  year          = "2023",
  eprint        = "2205.06378",
  archivePrefix = "arXiv",
  primaryClass  = "hep-ph"
}

@article{Butter:2023_MLGen,
  author        = "Butter, A. and others",
  title         = "{Machine Learning and LHC Event Generation}",
  journal       = "SciPost Phys.",
  volume        = "14",
  pages         = "079",
  year          = "2023",
  eprint        = "2203.07460",
  archivePrefix = "arXiv",
  primaryClass  = "hep-ph"
}

@article{Bothmann:2020_iflow,
  author        = "Bothmann, E. and Jan{\ss}en, T. and Knobbe, M. and Schmale, T. and Schumann, S.",
  title         = "{Exploring phase space with Neural Importance Sampling}",
  journal       = "SciPost Phys.",
  volume        = "8",
  pages         = "069",
  year          = "2020",
  eprint        = "2001.05478",
  archivePrefix = "arXiv",
  primaryClass  = "hep-ph"
}

@article{Nieves:2011_2p2h,
  author        = "Nieves, J. and Ruiz Simo, I. and Vicente Vacas, M. J.",
  title         = "{Inclusive Charged-Current Neutrino-Nucleus Reactions}",
  journal       = "Phys. Rev. C",
  volume        = "83",
  pages         = "045501",
  year          = "2011",
  eprint        = "1102.2777",
  archivePrefix = "arXiv",
  primaryClass  = "hep-ph"
}

@article{Benhar:2005_SF,
  author        = "Benhar, O. and Farina, N. and Nakamura, H. and Sakuda, M. and Seki, R.",
  title         = "{Electron- and neutrino-nucleus scattering in the impulse approximation regime}",
  journal       = "Phys. Rev. D",
  volume        = "72",
  pages         = "053005",
  year          = "2005",
  eprint        = "hep-ph/0506116",
  archivePrefix = "arXiv",
  primaryClass  = "hep-ph"
}

@article{Tomalak:2022_QED,
  author        = "Tomalak, O. and Chen, Q. and Hill, R. J. and McFarland, K. S.",
  title         = "{QED radiative corrections for accelerator neutrinos}",
  journal       = "Nature Commun.",
  volume        = "13",
  pages         = "5286",
  year          = "2022",
  eprint        = "2105.07939",
  archivePrefix = "arXiv",
  primaryClass  = "hep-ph"
}

@article{ElBaz:2025,
  author        = "El Baz, M. and S{\'a}nchez, F. and Jachowicz, N. and Niewczas, K. and Jha, A. K. and Nikolakopoulos, A.",
  title         = "{Efficient Monte Carlo Event Generation for Neutrino-Nucleus Exclusive Cross Sections}",
  journal       = "Phys. Rev. D",
  volume        = "111",
  pages         = "113001",
  year          = "2025",
  eprint        = "2502.14452",
  archivePrefix = "arXiv",
  primaryClass  = "hep-ph"
}

@article{JesusValls:2026,
  author        = "Jes{\'u}s-Valls, C.",
  title         = "{ADoNIS: A Differentiable generatOr of Neutrino Interaction Samples}",
  year          = "2026",
  eprint        = "2608.25107",
  archivePrefix = "arXiv",
  primaryClass  = "hep-ph"
}

@article{Meyer:2016_Deuterium,
  author        = "Meyer, A. S. and Betancourt, M. and Gran, R. and Hill, R. J.",
  title         = "{Deuterium target data for precision neutrino-nucleus cross sections}",
  journal       = "Phys. Rev. D",
  volume        = "93",
  number        = "11",
  pages         = "113015",
  year          = "2016",
  eprint        = "1603.03048",
  archivePrefix = "arXiv",
  primaryClass  = "hep-ph"
}

@article{Bali:2020_RQCD,
  author        = "Bali, G. S. and Barca, L. and Collins, S. and Gruber, M. and L{\"o}ffler, M. and Sch{\"a}fer, A. and S{\"o}ldner, W. and Wein, P. and Weish{\"a}upl, S. and Wurm, T.",
  collaboration = "RQCD",
  title         = "{Nucleon axial structure from lattice QCD}",
  journal       = "JHEP",
  volume        = "05",
  pages         = "126",
  year          = "2020",
  eprint        = "1911.13150",
  archivePrefix = "arXiv",
  primaryClass  = "hep-lat"
}

@article{Djukanovic:2022_Mainz,
  author        = "Djukanovic, D. and von Hippel, G. and Koponen, J. and Meyer, H. B. and Ottnad, K. and Schulz, T. and Wittig, H.",
  title         = "{The isovector axial form factor of the nucleon from lattice QCD}",
  journal       = "Phys. Rev. D",
  volume        = "106",
  number        = "7",
  pages         = "074503",
  year          = "2022",
  eprint        = "2207.03440",
  archivePrefix = "arXiv",
  primaryClass  = "hep-lat"
}

@article{GENIE:2022_CC0pi,
  author        = "Tena-Vidal, J. and others",
  collaboration = "GENIE",
  title         = "{Neutrino-nucleus $\mathrm{CC}0\pi$ cross-section tuning in GENIE v3}",
  journal       = "Phys. Rev. D",
  volume        = "106",
  number        = "11",
  pages         = "112001",
  year          = "2022",
  eprint        = "2206.11050",
  archivePrefix = "arXiv",
  primaryClass  = "hep-ph"
}

@article{Chakrani:2024_SF,
  author        = "Chakrani, J. and others",
  title         = "{Parametrized uncertainties in the spectral function model of neutrino charged-current quasielastic interactions for oscillation analyses}",
  journal       = "Phys. Rev. D",
  volume        = "109",
  number        = "7",
  pages         = "072006",
  year          = "2024",
  eprint        = "2308.01838",
  archivePrefix = "arXiv",
  primaryClass  = "hep-ph"
}

@article{PinzonGuerra:2019_FSI,
  author        = "Pinzon Guerra, E. S. and others",
  title         = "{Using world charged pion--nucleus scattering data to constrain an intranuclear cascade model}",
  journal       = "Phys. Rev. D",
  volume        = "99",
  number        = "5",
  pages         = "052007",
  year          = "2019",
  eprint        = "1812.06912",
  archivePrefix = "arXiv",
  primaryClass  = "hep-ex"
}

@article{NOvA:2020_Tune,
  author        = "Acero, M. A. and others",
  collaboration = "NOvA",
  title         = "{Adjusting Neutrino Interaction Models and Evaluating Uncertainties using NOvA Near Detector Data}",
  journal       = "Eur. Phys. J. C",
  volume        = "80",
  pages         = "1119",
  year          = "2020",
  eprint        = "2006.08727",
  archivePrefix = "arXiv",
  primaryClass  = "hep-ex"
}

@article{Ruso:2025_TheoryTools,
  author        = "Alvarez-Ruso, L. and others",
  title         = "{Theoretical tools for neutrino scattering: interplay between lattice QCD, EFTs, nuclear physics, phenomenology, and neutrino event generators}",
  journal       = "J. Phys. G",
  volume        = "52",
  number        = "4",
  pages         = "043001",
  year          = "2025",
  eprint        = "2203.09030",
  archivePrefix = "arXiv",
  primaryClass  = "hep-ph"
}

@inproceedings{Bathe-Peters:2025_DUNE2p2h,
  author        = "Bathe-Peters, L.",
  title         = "{2p-2h Cross-Section Systematics in DUNE}",
  booktitle     = "{25th International Workshop on Neutrinos from Accelerators (NuFact 2024)}",
  year          = "2025",
  eprint        = "2501.08725",
  archivePrefix = "arXiv",
  primaryClass  = "hep-ex"
}
